\documentclass[aps, prx, reprint, amsmath, amssymb, superscriptaddress, longbibliography]{revtex4-2}
\usepackage[T1]{fontenc}
\usepackage{lmodern}
\usepackage{graphicx}
\usepackage{bm}
\usepackage{hyperref}
\usepackage{booktabs}
\usepackage{listings}
\newcommand{\paperfigure}[2][]{%
  \IfFileExists{#2}{\includegraphics[#1]{#2}}{%
    \fbox{\parbox[c][35mm][c]{0.82\linewidth}{\centering
    Original figure required: \texttt{\detokenize{#2}}}}}}

\begin{document}
\title{Collective Field Theory of Neural Systems.
III. Nonequilibrium Collective Dynamics and Phase Organization}
\author{Byung Gyu Chae}
\affiliation{Electronics and Telecommunications Research Institute, 218 Gajeong-ro, 
Yuseong-gu, Daejeon 34129, Republic of Korea}
\email{bgchae@etri.re.kr}
%\date{\today}

\begin{abstract}

Biological neural systems exhibit collective dynamics, including
oscillations, temporal coherence, and dynamical transitions across
broad spatial and temporal scales. Building on the microscopic theory
of collective neural order in Part I and internal structural dynamics
in Part II, we extend Cognitive Field Theory to nonequilibrium
collective dynamics and phase organization. 
Starting from microscopic neural dynamics with nonreciprocal
interactions, we derive a collective field theory with a
matrix-valued memory kernel and frequency-dependent self-energy.
Under rotational symmetry, the collective dynamics admits
a complex scalar field representation with coupled amplitude
and phase dynamics. Finite-frequency collective
instabilities are governed by the joint organization of microscopic
relaxation rates, circulation frequencies, and coupling weights,
with distinct instability thresholds emerging even for identical
relaxation-rate distributions. Collective-field-mediated retarded
interactions yield generalized Kuramoto--Sakaguchi-type phase
dynamics under controlled reduction conditions. A spatial extension
distinguishes collective amplitude formation, internal phase
alignment, and dynamical phase stiffness. Numerical results
demonstrate that memory-induced temporal renormalization can slow
spatial phase diffusion without increasing static spatial stiffness
and narrow the collective oscillatory linewidth under prescribed
phase-noise conditions. Synthetic observations reveal the coexistence
of broad relaxation backgrounds, oscillatory spectral peaks, and
frequency-selective phase coherence, while demonstrating that these
signatures alone do not establish autonomous collective order.
This work provides a unified nonequilibrium framework connecting
microscopic neural dynamics, collective order, internal structural
organization, and observable temporal coherence.

\end{abstract}

\maketitle

%==============================================
\section{Introduction}
%==============================================

Biological neural systems exhibit collective phenomena across a broad
range of spatial and temporal scales. In addition to the spatial
organization of neural activity associated with sensory perception and
information processing, these systems exhibit spontaneous and
stimulus-induced oscillations, temporal synchronization, propagating
activity patterns, and transitions between distinct dynamical states.
Such phenomena can be investigated through electroencephalography,
magnetoencephalography, local field potential recordings, and
measurements of individual neuronal activity
\cite{buzsaki2004,fries2015,buzsaki2012}.
Experimental studies have revealed associations between neural
oscillations and sensory processing, attention, and memory
\cite{buzsaki2004,fries2015,varela2001,canolty2006}. Long-range temporal
correlations and hierarchies of intrinsic timescales further indicate
that neural dynamics cannot generally be characterized by a single
relaxation
rate or oscillation frequency
\cite{linkenkaer2001,palva2013,murray2014,chaudhuri2015}.
A fundamental physical question is how these diverse forms of temporal
organization emerge from interacting microscopic neural degrees of
freedom \cite{hopfield1982,mastrogiuseppe2018,schuessler2020,
buice2007,dick2024}.

Important theoretical foundations for studying these phenomena have
been established by population-level models of excitatory and
inhibitory neural dynamics \cite{wilson1972,gerstner2014},
spatially distributed neural field theories
\cite{amari1977,bressloff2009,cook2022}, and theories of coupled
oscillators and synchronization
\cite{kuramoto1984,acebron2005,sakaguchi1986}.
Nonlinear dynamical systems theory further provides a general
description of oscillatory instabilities, Hopf bifurcations, and
amplitude--phase dynamics \cite{stuart1958,cross1993,aranson2002}.
The present work complements these approaches by investigating how
collective oscillations and effective phase interactions are related to
the microscopic relaxation spectrum and retarded dynamical feedback of
interacting neural systems within a common projection framework.

In Part I of this work \cite{cft_part1}, we developed a microscopic
framework for the emergence and memory-dressed dynamics of collective
neural order. Projection onto a collective channel and elimination of
the complementary neural degrees of freedom generated a retarded memory
kernel and a frequency-dependent self-energy governing the collective
response \cite{zwanzig1961,mori1965,mori1965cf,chorin2002}.
This formulation distinguished the formation of collective order from
extended temporal persistence
and connected collective memory to the infrared spectral organization
of the underlying relaxation modes and their coupling to the
collective field.

In Part II \cite{cft_part2}, we investigated the complementary
physical problem of how collective neural order modifies the dynamics
of learned internal structures. By eliminating collective field
perturbations around the ordered state, we obtained effective
interactions among the internal modes mediated by the collective field.
The resulting structural response contains an additional contribution
proportional to the collective susceptibility, which modifies the
excitation, interactions, and temporal persistence of internal neural
structures. Together, Parts I and II established the bidirectional
dynamical relationship between collective order and internal
structural organization.

The preceding formulations primarily addressed the reciprocal
relaxational sector of neural dynamics. Biological neural systems,
however, also involve asymmetric interactions, active driving, and
nonconservative processes that can generate circulation in neural
state space and oscillatory relaxation
\cite{hennequin2012,fruchart2021}. In our earlier formulation
of Cognitive Field Theory \cite{cft_chae}, the dissipative and
nonconservative sectors provided a basis for describing complex
relaxation spectra, written as $\mu_\alpha=\lambda_\alpha+i\omega_\alpha$,
where $\lambda_\alpha$ and $\omega_\alpha$ characterize relaxation and
intrinsic circulation, respectively. The present work develops
this perspective on the microscopic foundations of Parts I and II,
thereby extending the description of collective memory to oscillatory
collective dynamics and temporal phase organization.

An essential aspect of this extension is that the collective field
is no longer restricted to a single real-valued relaxation coordinate.
We construct a two-component collective variable whose complex
representation, $\phi=Ae^{i\theta}$, admits an amplitude--phase
description. Eliminating the complementary neural degrees of freedom
from the projected linear dynamics yields a matrix-valued retarded
memory kernel and a corresponding collective self-energy. For a
source coupled to the collective patterns, the memory-dressed
collective susceptibility is
\begin{equation}
\boldsymbol{\chi}_J^R(\Omega)
=A_c\big[-i\Omega\mathsf I_2+\mathsf L_{PP}
-JA_c\mathsf I_2-\boldsymbol{\Sigma}^R(\Omega)
\big]^{-1}.
\label{eq:intro_collective_susceptibility}
\end{equation}
Here $\mathsf L_{PP}$ is the projected reference stability operator,
$J$ is the collective interaction strength, $A_c$ is the normalization
factor of the collective patterns, and $\boldsymbol{\Sigma}^R$
represents the retarded feedback generated by the complementary
neural modes. The general matrix response reduces to a scalar complex
response in a rotationally invariant collective sector. In contrast
to a purely relaxational instability, the dressed collective
response may become unstable at a finite frequency. When the
corresponding nonlinear amplitude dynamics provides stable saturation,
a self-sustained collective oscillation can emerge
\cite{stuart1958,cross1993,aranson2002,wallace2011}.

The complementary reduction of the collective field reveals a
microscopic mechanism for temporal phase organization. The
collective field, generated by the distributed neural activity,
simultaneously mediates retarded interactions among internal modes
\cite{cft_part2,schwab2012}.
When these modes possess oscillatory components, the same field--mode
coupling modifies both their amplitudes and their relative phases.
For a linear scalar collective mediator, the interaction kernel has
the form $\mathcal J_{\alpha\beta}(z)
=k_\alpha G_{\phi,0}(z)h_\beta$, where $k_\alpha$ and $h_\beta$
describe excitation and feedback, respectively. This interaction
structure is not introduced as an independent phenomenological
phase coupling. Under conditions permitting a local reduction of
memory and a controlled treatment of amplitude dynamics, the
retarded interaction leads to generalized Kuramoto--Sakaguchi-type
phase equations \cite{sakaguchi1986,acebron2005,nakao2016,yeung1999,
schwab2012}.

A further physical distinction concerns collective amplitude,
internal phase alignment, and spatial phase rigidity. A related
distinction is familiar from the physics of superconductivity and
superfluidity \cite{bcs1957,landau1941,fisher1973}, where the amplitude and
phase of a complex order parameter characterize complementary
aspects of collective organization. The analogy here concerns the
structure of the collective description rather than its microscopic
origin. In neural systems, the formation of a finite collective
amplitude does not by itself establish phase alignment or a finite
resistance to spatial phase deformations.

For a spatially extended nonequilibrium collective field, we
investigate phase stiffness through the response to a spatially
dependent angular perturbation, without assuming an equilibrium
free-energy functional. After accounting for coupled amplitude
fluctuations, the inverse phase susceptibility in a regular
long-wavelength and low-frequency regime takes the form
\begin{equation}
[\chi_{\theta\theta}^R(\mathbf q,\Omega)]^{-1}
=
m_\theta-iZ_\theta\Omega+\rho_\theta q^2+\cdots.
\label{eq:intro_phase_susceptibility}
\end{equation}
Here $m_\theta$ is the uniform phase-restoring coefficient,
$Z_\theta$ characterizes the temporal phase response, and
$\rho_\theta$ is the dynamical phase-stiffness coefficient.
In a phase-rotation-invariant ordered state without explicit
pinning, $m_\theta=0$. The resulting phase diffusion coefficient
is $D_\theta=\rho_\theta/Z_\theta$ when a regular diffusive phase
mode exists \cite{hohenberg1977,cross1993,aranson2002,tauber2014}.
Microscopic memory may thus modify the temporal
relaxation of phase fluctuations even when the static spatial
phase stiffness remains unchanged.

This formulation provides a route toward experimentally accessible
observables, including neural power spectra, cross-spectral
coherence, phase-locking values, and oscillatory linewidths
\cite{buzsaki2012,lachaux1999,varela2001,donoghue2020,bastos2016}.
Their connection to the collective response and microscopic noise
correlations does not require an equilibrium
fluctuation--dissipation relation \cite{kubo1966,tauber2014}.
In particular, noise-sustained damped oscillations and self-sustained
collective oscillations
may exhibit essentially indistinguishable power spectra, while
their underlying dynamical mechanisms remain distinct \cite{wallace2011}.
Likewise, high coherence between observation channels may arise from
common oscillatory sources without demonstrating autonomous collective
order
or direct interactions between those channels
\cite{bastos2016,nolte2004}.

The theoretical development begins with the microscopic
nonequilibrium dynamics and its complex relaxation spectrum
(Sec.~II), followed by the memory-dressed collective response
(Sec.~III) and collective-field-mediated phase interactions
(Sec.~IV). We then investigate spatial phase stiffness and infrared
phase dynamics (Sec.~V), followed by collective oscillatory
instabilities and observable neural dynamics (Sec.~VI).
The controlled numerical
models in Sec.~VII illustrate collective oscillatory instabilities,
memory-modified internal responses, phase organization, and
phase-diffusion suppression. Synthetic observation signals further
demonstrate the coexistence of broad relaxation backgrounds and
oscillatory spectral peaks, together with frequency-selective
coherence. These calculations examine consequences of the theory
rather than establish its experimental applicability to a
particular biological neural system.

Together with Parts I and II, the present work establishes a
microscopic theoretical framework in which the formation of
collective neural order, the dynamical manifestation of internal
structures, and their temporal phase organization can be
investigated as complementary aspects of the recursive dynamics
of interacting neural systems.

\begin{figure*}[t]
\centering
\paperfigure[scale=0.7, trim=0cm 0.7cm 0cm 0cm]{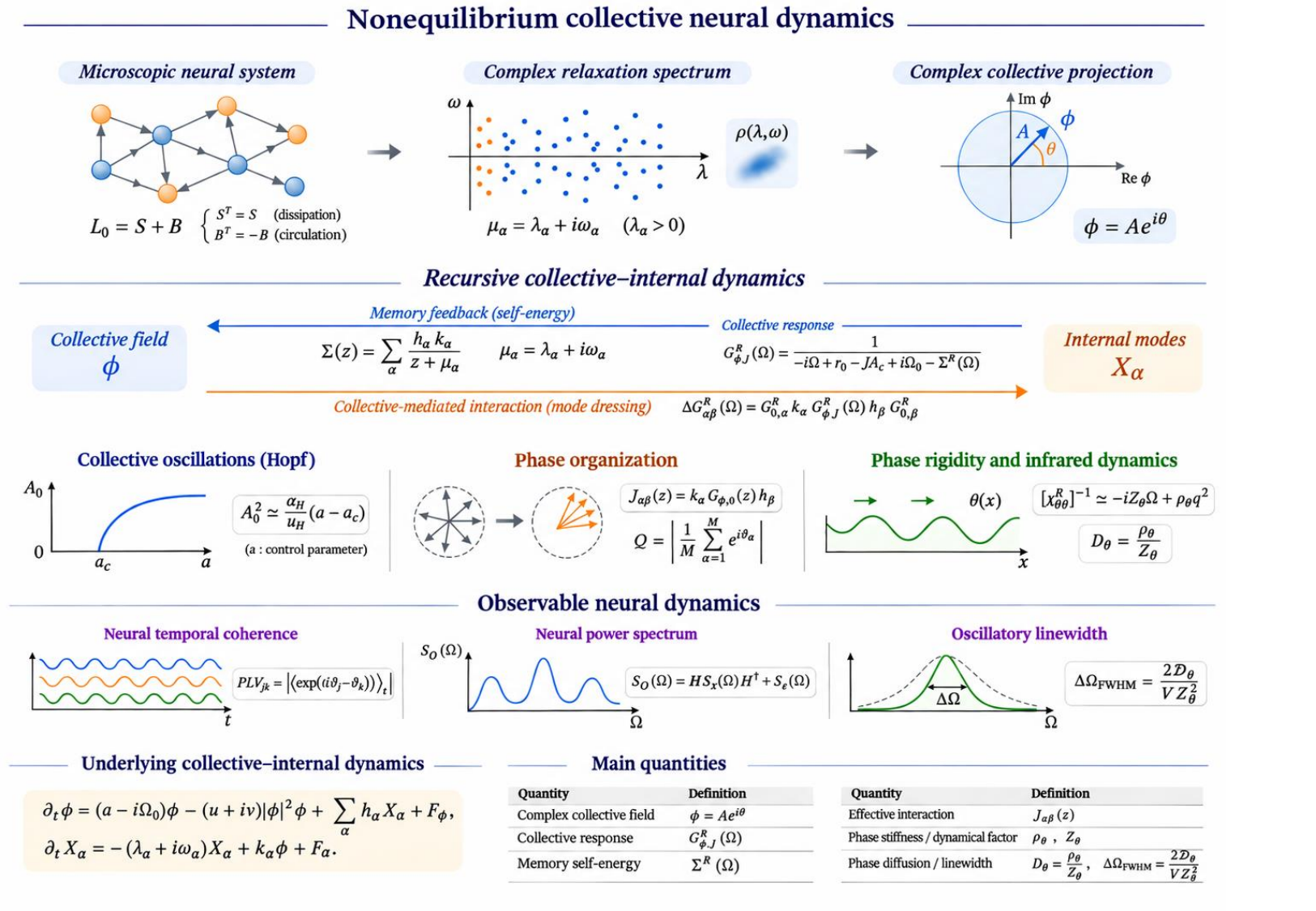}
\caption{Microscopic origin of nonequilibrium collective oscillations
and phase organization in neural systems. Nonreciprocal neural
interactions can generate a complex relaxation spectrum characterized
by the joint distribution of relaxation rates and circulation
frequencies. Projection of the microscopic neural dynamics defines
a complex collective field whose amplitude and phase are dynamically
coupled to the internal neural modes. This recursive coupling
generates a frequency-dependent memory self-energy and collective-
field-mediated interactions among the internal modes, providing a
common physical framework for collective oscillations, internal
phase organization, and spatial phase rigidity. Microscopic memory
renormalizes the spatial and temporal phase responses, connecting
the dynamical phase stiffness to collective phase relaxation and
oscillatory linewidths. These dynamics further provide a basis
for interpreting experimentally accessible quantities, including
neural power spectra, phase coherence, and spectral linewidths.
Such observables alone do not establish autonomous collective order.
The illustrated spectra and dynamical configurations are schematic.}
\label{fig:collective_phase_dynamics}
\end{figure*}

%==========================================================
\section{Microscopic Nonequilibrium Dynamics and Complex Collective Fields}
%==========================================================

We extend the microscopic framework developed in Parts I and II
to nonreciprocal neural systems, in which dissipative relaxation
and nonconservative circulation coexist, giving rise to complex
relaxation spectra and collective dynamics.
Figure~\ref{fig:collective_phase_dynamics} summarizes the
microscopic origin of complex collective dynamics and its
relation to phase organization and observable neural signals.

\subsection{Microscopic neural dynamics beyond reciprocal interactions}

Following the microscopic formulation developed in Part I, we
consider a neural system consisting of $N$ real-valued neural
activities $\mathbf{x}(t)=(x_1(t),\ldots,x_N(t))^T$. The variables
$x_i$ represent effective neural output activities rather than
preactivation internal fields. The local nonlinear properties of
these activities are incorporated into local potentials $U_i(x_i)$,
which, for monotonically increasing invertible activation functions
$\sigma_i$, can be constructed through
\begin{equation}
U_i'(x_i)=\sigma_i^{-1}(x_i),
\qquad
U_i(x_i)=\int_{x_{i,0}}^{x_i}ds\,\sigma_i^{-1}(s),
\end{equation}
where $x_{i,0}$ is an arbitrary reference value within the output domain. This
formulation provides a minimal continuous-state neural model in which local
nonlinearities and interactions between neural activities are treated
explicitly. As in Part I, we adopt an overdamped realization with unit mobility
and additive stochastic fluctuations, rather than identifying the dynamics with
an exact transformation of a conventional preactivation-based recurrent neural
network. For bounded activation functions, appropriate boundary conditions or a
smooth confining extension of the local potential are assumed.

To extend the reciprocal microscopic model to nonequilibrium neural dynamics, we
allow the reference interaction matrix $W$ to contain both symmetric and
antisymmetric components, $W=W^{(s)}+W^{(a)}$, where
\begin{equation}
W^{(s)}=\frac{W+W^T}{2},
\qquad
W^{(a)}=\frac{W-W^T}{2},
\end{equation}
satisfying $(W^{(s)})^T=W^{(s)}$ and $(W^{(a)})^T=-W^{(a)}$. The symmetric
interaction sector defines the reference potential
\begin{equation}
H_0(\mathbf{x})
=
\sum_i U_i(x_i)
-\frac{1}{2}\mathbf{x}^TW^{(s)}\mathbf{x}.
\label{eq:microscopic_reciprocal_potential}
\end{equation}
Since $\mathbf{x}^TW^{(a)}\mathbf{x}=0$, the antisymmetric interaction sector
cannot be incorporated into this quadratic interaction potential. Instead, it
enters the microscopic dynamics as a nonconservative interaction field,
providing a microscopic mechanism for circulation and oscillatory relaxation in
the neural state space.

The resulting stochastic dynamics is given by
\begin{equation}
\partial_t\mathbf{x}
=-\nabla_{\mathbf{x}}H_0(\mathbf{x})
+W^{(a)}\mathbf{x}
+\mathbf{I}(t)+\boldsymbol{\eta}(t),
\label{eq:microscopic_nonequilibrium_dynamics}
\end{equation}
or, equivalently, in component form,
\begin{equation}
\frac{dx_i}{dt}
=
-U_i'(x_i)
+\sum_{j=1}^{N}W_{ij}x_j
+I_i(t)+\eta_i(t).
\label{eq:microscopic_neural_dynamics}
\end{equation}
Here, $U_i(x_i)$ describes the local nonlinear properties of the neural
activity, $W_{ij}$ represents the microscopic interaction between neural degrees
of freedom, $I_i(t)$ denotes an external or internal driving field, and
$\eta_i(t)$ represents stochastic fluctuations. The reference interaction matrix
$W$ excludes the explicit collective interaction channel, which will be
introduced separately below. For $W^{(a)}=0$, the microscopic dynamics reduces
to the reciprocal relaxational reference dynamics employed in Parts I and II.
Nonzero $W^{(a)}$ extends this framework to nonreciprocal neural interactions
without changing the physical definition of the microscopic neural variables.

Let $\mathbf{x}_*$ denote a stationary reference configuration of the
deterministic dynamics in the absence of time-dependent perturbations.
Introducing the deviation $\delta\mathbf{x}(t)=\mathbf{x}(t)-\mathbf{x}_*$ and
expanding Eq.~(\ref{eq:microscopic_neural_dynamics}) around this configuration,
we obtain
\begin{equation}
\partial_t\delta\mathbf{x}
=-L_0\delta\mathbf{x}
+\mathbf{F}_{\rm nl}(\delta\mathbf{x})
+\delta\mathbf{I}(t)+\boldsymbol{\eta}(t),
\label{eq:linearized_microscopic_dynamics}
\end{equation}
where the microscopic stability operator $L_0$ has matrix elements
\begin{equation}
(L_0)_{ij}
=
U_i''(x_{i,*})\delta_{ij}-W_{ij}.
\label{eq:microscopic_stability_operator}
\end{equation}
The nonlinear contribution $\mathbf{F}_{\rm nl}$ contains the higher-order terms
generated by the local potentials, with components
\begin{equation}
\begin{aligned}
(F_{\rm nl})_i
=-U_i'(x_{i,*}+\delta x_i)
+U_i'(x_{i,*})
+U_i''(x_{i,*})\delta x_i.
\end{aligned}
\end{equation}
In the following, we denote the deviations from the reference configuration
simply by $\mathbf{x}$. Unless otherwise stated, the reference dynamics is
assumed to be linearly stable, such that all eigenvalues of $L_0$ possess
positive real parts.

The real stability operator $L_0$ can be decomposed uniquely into symmetric and
antisymmetric components,
\begin{equation}
L_0=S+B,
\label{eq:stability_operator_decomposition}
\end{equation}
where
\begin{equation}
S=\frac{L_0+L_0^T}{2},
\qquad
B=\frac{L_0-L_0^T}{2}.
\end{equation}
For the microscopic realization introduced above, these components are given
explicitly by
\begin{align}
S_{ij}
&=U_i''(x_{i,*})\delta_{ij}-W_{ij}^{(s)},
\\
B_{ij}
&=-W_{ij}^{(a)},
\end{align}
satisfying $S^T=S$ and $B^T=-B$. The symmetric component $S$ incorporates the
local restoring properties and reciprocal interactions of the microscopic neural
activities, whereas the antisymmetric component $B$ originates directly from the
nonreciprocal interaction sector.

To clarify their distinct dynamical roles, consider the deterministic linear
reference dynamics
\begin{equation}
\partial_t\mathbf{x}
=
-S\mathbf{x}-B\mathbf{x}.
\label{eq:dissipative_circulatory_dynamics}
\end{equation}
The temporal evolution of the squared norm follows from
$\mathbf{x}^T\partial_t\mathbf{x}$. Since $B$ is antisymmetric,
$\mathbf{x}^TB\mathbf{x}=0$, and hence
\begin{equation}
\frac{d}{dt}
\left(\frac{1}{2}\|\mathbf{x}\|^2\right)
=
-\mathbf{x}^TS\mathbf{x}.
\label{eq:microscopic_norm_evolution}
\end{equation}
The symmetric component therefore determines the instantaneous contraction or
expansion of microscopic fluctuations, whereas the antisymmetric component
generates rotational motion without directly changing the Euclidean norm of the
microscopic state. When $S$ is positive definite, the deterministic linear
dynamics is dissipative. This norm-preserving property of the antisymmetric
sector does not generally imply conservation of the microscopic potential $H_0$.
More generally, when $S$ possesses negative eigenvalues, the interplay between
local amplification, dissipation, and circulation may produce transient
amplification even when the full stability operator remains asymptotically
stable.

The antisymmetric sector alone does not supply the amplification required to
sustain collective oscillations against positive dissipation. Self-sustained
oscillatory states require an additional mechanism of dynamical instability or
active driving, together with nonlinear saturation. Nonreciprocal interactions
nevertheless provide a microscopic mechanism through which relaxational neural
dynamics can acquire oscillatory components, thereby allowing collective
instabilities to develop at nonzero frequencies.

This decomposition provides a microscopic realization of the dissipative and
circulatory sectors introduced in our earlier formulation of Cognitive Field
Theory, in which the nonequilibrium dynamics in the neural state space was
expressed in the geometric form
\begin{equation}
\partial_t x^i
=
-G^{ij}(\mathbf{x})\partial_j\Phi(\mathbf{x})
+R^i(\mathbf{x})+\xi^i(t),
\label{eq:geometric_nonequilibrium_dynamics}
\end{equation}
where $G^{ij}$ denotes the inverse metric tensor, $\Phi$ is an effective
potential, and $R^i$ represents a nonconservative dynamical field. In a local
Euclidean representation of the linear reference dynamics, the symmetric sector
is associated with the quadratic potential $\Phi_0(\mathbf{x}) =
\frac{1}{2}\mathbf{x}^TS\mathbf{x}$, whereas the antisymmetric sector defines
the circulatory field $\mathbf{R}_0(\mathbf{x})=-B\mathbf{x}$.
Equation~(\ref{eq:dissipative_circulatory_dynamics}) can therefore be expressed
as
\begin{equation}
\partial_t\mathbf{x}
=
-\nabla_{\mathbf{x}}\Phi_0(\mathbf{x})
+\mathbf{R}_0(\mathbf{x}).
\end{equation}
The reciprocal relaxational reference model investigated in Parts I and II is
recovered in the limit $B=0, \; L_0=S>0$.

\subsection{Complex relaxation spectrum and circulation modes}

The coexistence of dissipative and circulatory dynamics modifies the spectral
organization of the microscopic neural system. Whereas the reciprocal stability
operator considered in Part I possesses a real relaxation spectrum, the general
nonreciprocal operator $L_0=S+B$ is not necessarily symmetric and may possess
complex eigenvalues. Assuming initially that $L_0$ is diagonalizable, we
introduce its right and left eigenvectors through
\begin{equation}
L_0\mathbf{v}_{\alpha}
=
\mu_{\alpha}\mathbf{v}_{\alpha},
\qquad
\mathbf{w}_{\alpha}^{\dagger}L_0
=
\mu_{\alpha}\mathbf{w}_{\alpha}^{\dagger}.
\end{equation}
The right and left eigenvectors are chosen to satisfy the biorthogonality and
completeness relations
\begin{equation}
\mathbf{w}_{\alpha}^{\dagger}\mathbf{v}_{\beta}
=
\delta_{\alpha\beta},
\qquad
\sum_{\alpha=1}^{N}
\mathbf{v}_{\alpha}\mathbf{w}_{\alpha}^{\dagger}
=
I.
\label{eq:biorthogonal_completeness}
\end{equation}
The complex eigenvalues are expressed as
\begin{equation}
\mu_{\alpha}=\lambda_{\alpha}+i\omega_{\alpha},
\label{eq:complex_relaxation_eigenvalues}
\end{equation}
where $\lambda_{\alpha}$ denotes the relaxation rate and $\omega_{\alpha}$
characterizes the intrinsic circulation frequency of the corresponding
microscopic mode. For the linearly stable reference dynamics,
$\lambda_{\alpha}>0$. Since $L_0$ is a real matrix, nonreal eigenvalues occur in
complex-conjugate pairs, $\mu_{\bar{\alpha}} = \mu_{\alpha}^{*} =
\lambda_{\alpha}-i\omega_{\alpha}$. The corresponding eigenvectors can also be
chosen in complex-conjugate pairs, ensuring that the reconstructed microscopic
state remains real.

The microscopic stability operator and its reference propagator admit the
spectral representations
\begin{equation}
L_0
=
\sum_{\alpha=1}^{N}
\mu_{\alpha}\mathbf{v}_{\alpha}
\mathbf{w}_{\alpha}^{\dagger},
\end{equation}
and
\begin{equation}
e^{-L_0t}
=
\sum_{\alpha=1}^{N}
e^{-(\lambda_{\alpha}+i\omega_{\alpha})t}
\mathbf{v}_{\alpha}\mathbf{w}_{\alpha}^{\dagger}.
\label{eq:complex_spectral_propagator}
\end{equation}
Introducing the microscopic mode amplitudes
$X_{\alpha}(t)=\mathbf{w}_{\alpha}^{\dagger}\mathbf{x}(t)$, the microscopic
state can be reconstructed as
\begin{equation}
\mathbf{x}(t)
=
\sum_{\alpha=1}^{N}
\mathbf{v}_{\alpha}X_{\alpha}(t).
\end{equation}
The deterministic linear reference dynamics is then diagonal in the biorthogonal
mode representation,
\begin{equation}
\partial_t X_{\alpha}(t)
=
-(\lambda_{\alpha}+i\omega_{\alpha})X_{\alpha}(t),
\end{equation}
with the solution
\begin{equation}
X_{\alpha}(t)
=
X_{\alpha}(0)e^{-\lambda_{\alpha}t}
e^{-i\omega_{\alpha}t}.
\label{eq:complex_mode_evolution}
\end{equation}
Writing the mode amplitude in polar form,
$X_{\alpha}(t)=A_{\alpha}(t)e^{i\vartheta_{\alpha}(t)}$, we obtain, for nonzero
mode amplitudes,
\begin{equation}
\partial_t A_{\alpha}
=
-\lambda_{\alpha}A_{\alpha},
\qquad
\partial_t\vartheta_{\alpha}
=
-\omega_{\alpha}.
\label{eq:bare_mode_amplitude_phase}
\end{equation}
The real and imaginary parts of the microscopic spectrum therefore characterize
two complementary aspects of neural dynamics. The relaxation rate determines the
temporal persistence of the mode amplitude, whereas the circulation frequency
determines its phase evolution. In the reciprocal limit, $\omega_{\alpha}=0$,
and the microscopic modes reduce to the purely relaxational modes considered in
Part I.

The spectral representation also clarifies the role of non-normality. A real
stability operator is non-normal when $[L_0,L_0^T]\neq 0$, in which case its
right eigenvectors do not generally form an orthogonal basis. Consequently, the
temporal response of the microscopic system cannot be inferred from the
eigenvalue distribution alone. The left and right eigenvectors, together with
their projections onto the driving and observation channels, determine how the
microscopic modes are excited, propagated, and collectively observed.

For the decomposition $L_0=S+B$, the non-normality is characterized by
\begin{equation}
[L_0,L_0^T]=-2[S,B].
\label{eq:nonnormality_commutator}
\end{equation}
Thus, the coexistence of dissipation and circulation does not necessarily imply
non-normality. When $S$ and $B$ commute, the stability operator is normal and
may possess a complex spectrum while retaining an orthonormal complex
eigenbasis. When they do not commute, the interplay between dissipative
and circulatory dynamics can generate nonorthogonal mode
structures and transient amplification, even when all
eigenvalues have positive real parts
\cite{trefethen1997,hennequin2012}.

To characterize the statistical organization of the microscopic relaxation and
circulation modes, we introduce the joint relaxation--frequency density of
states,
\begin{equation}
\rho_{\rm mode}(\lambda,\omega)
=
\frac{1}{N}\sum_{\alpha=1}^{N}
\delta(\lambda-\lambda_{\alpha})
\delta(\omega-\omega_{\alpha}).
\label{eq:complex_tdos}
\end{equation}
This distribution satisfies the normalization condition $\int
d\lambda\,d\omega\, \rho_{\rm mode}(\lambda,\omega)=1$. For a real stability
operator, the complex-conjugate pairing of the eigenvalues implies
frequency-reversal symmetry, $\rho_{\rm mode}(\lambda,\omega) = \rho_{\rm
mode}(\lambda,-\omega)$.

The relaxation-rate density of states introduced in Part I is recovered as the
marginal distribution
\begin{equation}
\rho(\lambda)
=
\int d\omega\,\rho_{\rm mode}(\lambda,\omega),
\label{eq:relaxation_marginal_tdos}
\end{equation}
whereas the circulation-frequency distribution is given by
\begin{equation}
\rho_{\rm circ}(\omega)
=
\int d\lambda\,\rho_{\rm mode}(\lambda,\omega).
\label{eq:circulation_frequency_density}
\end{equation}
In the reciprocal limit, the joint spectral density reduces to $\rho_{\rm
mode}(\lambda,\omega)=\rho(\lambda)\delta(\omega)$. The joint distribution
therefore provides a natural extension of the relaxation-rate density of states
to neural systems possessing both dissipative and circulatory degrees of
freedom.

The normalized trace of the reference propagator can be expressed directly in
terms of the joint spectral density,
\begin{align}
K_{\rm tr}(t)
&=
\frac{1}{N}\operatorname{Tr}
\left(e^{-L_0t}\right)
\nonumber\\
&=
\int d\lambda\,d\omega\,
\rho_{\rm mode}(\lambda,\omega)
e^{-\lambda t}e^{-i\omega t}.
\label{eq:complex_trace_kernel}
\end{align}
Using the frequency-reversal symmetry, this expression becomes
\begin{equation}
K_{\rm tr}(t)
=
\int d\lambda\,d\omega\,
\rho_{\rm mode}(\lambda,\omega)
e^{-\lambda t}\cos(\omega t).
\label{eq:real_complex_trace_kernel}
\end{equation}
Equation~(\ref{eq:real_complex_trace_kernel}) reveals an essential distinction
between purely relaxational and oscillatory neural dynamics. In the reciprocal
limit, the temporal behavior of the trace kernel is determined entirely by the
relaxation-rate distribution. In the general nonequilibrium case, however, its
long-time behavior is controlled jointly by slow relaxation and phase
interference among oscillatory modes.

To illustrate these two contributions, suppose that the joint spectral density
approximately factorizes as $\rho_{\rm mode}(\lambda,\omega) \simeq
\rho(\lambda)p(\omega)$, where $p(\omega)$ is a normalized frequency
distribution. The trace kernel then takes the factorized form
\begin{equation}
K_{\rm tr}(t)
\simeq
K_{\rm rel}(t)F_{\rm circ}(t),
\end{equation}
where
\begin{align}
K_{\rm rel}(t)
&=
\int d\lambda\,\rho(\lambda)e^{-\lambda t},
\\
F_{\rm circ}(t)
&=
\int d\omega\,p(\omega)e^{-i\omega t}.
\end{align}
The first factor describes the temporal relaxation associated with the
distribution of microscopic relaxation rates, whereas the second factor
describes the phase interference associated with the distribution of circulation
frequencies.

If the relaxation-rate distribution exhibits the infrared scaling
$\rho(\lambda)\sim C\lambda^{\beta}, \; \lambda\rightarrow0^+$, with $\beta>-1$,
the corresponding relaxational contribution in the gapless continuum limit
behaves as
\begin{equation}
K_{\rm rel}(t)
\sim
C\Gamma(1+\beta)t^{-(1+\beta)}.
\end{equation}
The oscillatory trace kernel, however, contains the additional factor $F_{\rm
circ}(t)$, which may introduce oscillations, dephasing, or additional temporal
decay. For a finite infrared cutoff, the algebraic relaxational behavior is
restricted to an intermediate temporal regime.

Consequently, an infrared accumulation of slowly relaxing modes does not by
itself guarantee a persistent oscillatory contribution to the trace response.
The organization of the circulation-frequency sector, including its correlations
with the relaxation-rate sector, constitutes an additional physical condition
governing the temporal organization of oscillatory neural dynamics.

The trace kernel defined above must nevertheless be distinguished from the
collective-channel-weighted response kernel and the irreducible memory kernel.
As established in Part I, these quantities possess distinct spectral weights.
Their generalization to nonreciprocal neural systems requires the explicit
inclusion of the left and right eigenvector projections onto the collective
channel.

\subsection{Microscopic construction of the complex collective field}

In Part I, the macroscopic collective field was constructed by projecting the
real microscopic neural state onto a distinguished collective direction,
$\phi(t)=\mathbf{e}^T\mathbf{x}(t)$. The resulting scalar collective variable
characterized the emergence of collective neural order and its memory-dressed
relaxational dynamics. In the presence of nonreciprocal interactions, however,
the microscopic neural dynamics may possess complex relaxation eigenvalues and
intrinsically oscillatory modes, as established in the preceding subsection.
This spectral structure motivates a generalization of the real collective field
to a complex collective field capable of describing both collective amplitude
and phase dynamics.

Although the microscopic neural activities remain real, the corresponding mode
amplitudes are generally complex. To distinguish the eigenmodes of the full
reference operator $L_0$ from the projected internal modes introduced below, we
denote the microscopic mode amplitudes defined in the preceding subsection by
$X_\alpha^{(0)}(t) = \mathbf{w}_\alpha^\dagger\mathbf{x}(t)$. Their free
evolution is given by $X_\alpha^{(0)}(t)=X_\alpha^{(0)}(0)
e^{-(\lambda_\alpha+i\omega_\alpha)t}$. A nonreal eigenvalue and its complex
conjugate describe relaxation and circulation within a two-dimensional real
invariant subspace of the microscopic neural state space. The complex
representation thus arises naturally from the spectral organization of the real
microscopic dynamics, without requiring the individual neural activities
themselves to be complex.

Motivated by this microscopic spectral structure, we introduce a complex
collective direction $\mathbf{e}_c\in\mathbb{C}^N$ and define the macroscopic
complex collective field through
\begin{equation}
\phi(t)=\mathbf{e}_c^\dagger\mathbf{x}(t).
\label{eq:complex_collective_projection}
\end{equation}
Unlike an individual microscopic eigenmode, the collective field generally
involves contributions from many microscopic relaxation and circulation modes.
Using the spectral representation of the microscopic state, the collective field
can be expressed as
\begin{equation}
\phi(t)
=
\sum_{\alpha=1}^{N}a_\alpha X_\alpha^{(0)}(t),
\qquad
a_\alpha=\mathbf{e}_c^\dagger\mathbf{v}_\alpha.
\label{eq:complex_collective_mode_superposition}
\end{equation}
The coefficients $a_\alpha$ characterize the overlap between the collective
channel and the microscopic eigenmodes. The complex collective field thus
represents a collective superposition of microscopic relaxation and circulation
modes rather than an individual complex eigenmode.

The collective direction is not required to coincide with a microscopic
eigenvector. In particular, the collective subspace generally remains
dynamically coupled to the complementary microscopic degrees of freedom. The
resulting excitation and feedback between the collective and internal sectors
provide the microscopic mechanism underlying collective memory and the
subsequent dressing of the collective dynamics.

To construct a minimal microscopic realization of the complex collective
channel, we introduce a complex collective pattern
$\mathbf{c}_c=\mathbf{c}_1-i\mathbf{c}_2$, where $\mathbf{c}_1$ and
$\mathbf{c}_2$ are real patterns defined over the same microscopic neural
degrees of freedom. We initially consider the case in which these patterns are
orthogonal and possess equal normalization,
\begin{equation}
\mathbf{c}_a^T\mathbf{c}_b
=
NA_c\delta_{ab},
\qquad a,b=1,2,
\label{eq:collective_pattern_normalization}
\end{equation}
where $A_c$ denotes the collective-channel normalization introduced in Part I.
The corresponding complex collective direction is defined by
\begin{equation}
\mathbf{e}_c
=
\frac{\mathbf{c}_c}{\sqrt{NA_c}}
=
\mathbf{e}_1-i\mathbf{e}_2,
\end{equation}
with $\mathbf{e}_a=\mathbf{c}_a/\sqrt{NA_c}$ and
$\mathbf{e}_a^T\mathbf{e}_b=\delta_{ab}$. Under this normalization convention,
the complex collective direction satisfies $\mathbf{e}_c^\dagger\mathbf{e}_c=2,
\; \mathbf{e}_c^T\mathbf{e}_c=0$. The orthogonality and equal normalization of
the real and imaginary components constitute a minimal isotropic realization of
the complex collective channel, rather than a general property of microscopic
complex eigenvectors.

Since the microscopic neural state $\mathbf{x}(t)$ is real,
Eq.~(\ref{eq:complex_collective_projection}) can equivalently be expressed as
\begin{equation}
\phi(t)
=
\left(\mathbf{e}_1^T+i\mathbf{e}_2^T\right)\mathbf{x}(t)
=
\phi_1(t)+i\phi_2(t),
\end{equation}
where $\phi_a(t)=\mathbf{e}_a^T\mathbf{x}(t)$. The two real collective
coordinates therefore arise as the real and imaginary components of the complex
collective projection. They do not represent two independent microscopic neural
systems.

The complex collective field admits the amplitude--phase representation
\begin{equation}
\phi(t)=\phi_1(t)+i\phi_2(t)=A(t)e^{i\theta(t)}.
\label{eq:complex_collective_field}
\end{equation}
The collective amplitude and phase are determined directly from the microscopic
neural state,
\begin{align}
A(t)
&=
\left|\mathbf{e}_c^\dagger\mathbf{x}(t)\right|,
\\
\theta(t)
&=
\arg\left[\mathbf{e}_c^\dagger\mathbf{x}(t)\right],
\end{align}
where the phase is defined for $A(t)>0$. Equivalently, $\phi_1=A\cos\theta$ and
$\phi_2=A\sin\theta$. The amplitude characterizes the magnitude of collective
organization, whereas the phase characterizes its orientation within the real
collective subspace associated with the complex collective channel.

For the subsequent microscopic projection, it is convenient to introduce the
real collective-channel matrix
\begin{equation}
E=
\begin{pmatrix}
\mathbf{e}_1 & \mathbf{e}_2
\end{pmatrix},
\qquad
E^TE=I_2.
\end{equation}
The real vector representation of the complex collective field is then given by
\begin{equation}
\boldsymbol{\phi}(t)
=
E^T\mathbf{x}(t)
=
\begin{pmatrix}
\phi_1(t)\\
\phi_2(t)
\end{pmatrix}.
\label{eq:two_component_collective_field}
\end{equation}
The projection operators onto the collective and complementary microscopic
subspaces are defined by
\begin{equation}
P=
\operatorname{Re}
\left(\mathbf{e}_c\mathbf{e}_c^\dagger\right)
=
EE^T, \quad
Q=I-P.
\label{eq:two_component_projection}
\end{equation}
These operators satisfy $P^T=P$, $Q^T=Q$, $P^2=P$, $Q^2=Q$, and $PQ=QP=0$. The
complex collective channel thus defines a rank-two orthogonal projection within
the original real microscopic neural state space.

Following the notation introduced in Part II, we define the internal neural
activity by
\begin{equation}
\boldsymbol{\mathcal X}(t)=Q\mathbf{x}(t).
\label{eq:internal_neural_activity}
\end{equation}
The microscopic neural state can then be decomposed exactly as
\begin{equation}
\mathbf{x}(t)
=
\operatorname{Re}\left[\mathbf{e}_c\phi(t)\right]
+\boldsymbol{\mathcal X}(t)
=
E\boldsymbol{\phi}(t)+\boldsymbol{\mathcal X}(t).
\label{eq:microscopic_collective_decomposition}
\end{equation}
The internal neural activity $\boldsymbol{\mathcal X}(t)$ remains a real
microscopic vector satisfying $Q\boldsymbol{\mathcal X}=\boldsymbol{\mathcal X}$
and $E^T\boldsymbol{\mathcal X}=0$. Its physical definition is therefore
identical to that introduced in Part II, although the collective subspace is now
associated with a complex collective field.

In terms of the collective amplitude and phase, the collective contribution to
the microscopic state becomes
\begin{equation}
P\mathbf{x}(t)
=
A(t)\left[
\mathbf{e}_1\cos\theta(t)
+\mathbf{e}_2\sin\theta(t)
\right].
\label{eq:collective_amplitude_phase_reconstruction}
\end{equation}
A variation of the collective amplitude changes the magnitude of this
microscopic contribution, whereas a variation of the collective phase changes
the relative contributions of the two real collective patterns. The complex
collective field therefore retains a direct microscopic interpretation in terms
of the original real neural activities.

The corresponding intensive complex collective order parameter is defined by
\begin{equation}
m(t)
=
\frac{1}{N}\mathbf{c}_c^\dagger\mathbf{x}(t)
=
\sqrt{\frac{A_c}{N}}\,\phi(t).
\label{eq:intensive_complex_collective_field}
\end{equation}
Its real and imaginary components satisfy
\begin{equation}
m_a(t)
=
\frac{1}{N}\mathbf{c}_a^T\mathbf{x}(t)
=
\sqrt{\frac{A_c}{N}}\,\phi_a(t),
\qquad a=1,2.
\end{equation}
This normalization preserves the distinction between the intensive collective
order parameter and the normalized projected collective coordinate established
in Part I.

We now generalize the microscopic collective interaction introduced in Part I.
Whereas the real collective interaction was proportional to
$(\mathbf{c}^T\mathbf{x})^2$, the corresponding complex collective interaction
is constructed from the squared magnitude of the complex collective projection,
\begin{equation}
H_{\rm int}(\mathbf{x})
=
-\frac{J}{2N}
\left|\mathbf{c}_c^\dagger\mathbf{x}\right|^2.
\label{eq:complex_collective_interaction_potential}
\end{equation}
Here, $J>0$ denotes the collective interaction strength. Since $\mathbf{x}$ is
real, the squared magnitude is equivalently
$|\mathbf{c}_c^\dagger\mathbf{x}|^2=\sum_{a=1}^{2}(\mathbf{c}_a^T\mathbf{x})^2$.
Using the collective field defined above, the interaction potential takes the
compact form
\begin{equation}
H_{\rm int}
=
-\frac{JA_c}{2}|\phi|^2.
\label{eq:complex_collective_potential}
\end{equation}
The complex collective interaction therefore generalizes the rank-one
interaction of Part I while treating the real and imaginary components of the
collective field on an equal footing.

The corresponding contribution to the microscopic dynamics is obtained from the
gradient of the collective interaction potential, $-\nabla_{\mathbf{x}}H_{\rm
int} = \mathsf{W}_{\rm coll}\mathbf{x}$, where the real collective interaction
matrix is given by
\begin{equation}
\mathsf{W}_{\rm coll}
=
\frac{J}{N}
\operatorname{Re}
\left(\mathbf{c}_c\mathbf{c}_c^\dagger\right)
=
\frac{J}{N}\sum_{a=1}^{2}
\mathbf{c}_a\mathbf{c}_a^T.
\label{eq:rank_two_collective_interaction}
\end{equation}
Using the normalization condition (\ref{eq:collective_pattern_normalization}),
we obtain $\mathsf{W}_{\rm coll}=JA_cP$. The complex collective interaction thus
generates a rank-two interaction in the real microscopic neural state space.
Although this collective interaction admits a potential representation, the full
nonreciprocal microscopic dynamics need not be governed by an equilibrium
Hamiltonian or satisfy detailed balance.

Introducing the collective interaction in the deviation coordinates of the
microscopic reference dynamics, we obtain
\begin{equation}
\begin{aligned}
\partial_t\mathbf{x}
=-L_0\mathbf{x}
+JA_cP\mathbf{x}
+\mathbf{F}_{\rm nl}(\mathbf{x})
+\mathbf{I}(t)+\boldsymbol{\eta}(t).
\end{aligned}
\label{eq:rank_two_microscopic_dynamics}
\end{equation}
The corresponding linear stability operator becomes
\begin{equation}
L_J=L_0-JA_cP.
\label{eq:collectively_modified_stability_operator}
\end{equation}
The collective interaction reduces the bare restoring contribution within the
collective subspace while leaving the complementary microscopic block and the
off-diagonal coupling blocks unchanged. It therefore provides a direct
microscopic generalization of the collective interaction investigated in Parts I
and II.

Projecting Eq.~(\ref{eq:rank_two_microscopic_dynamics}) onto the collective
subspace gives
\begin{align}
\partial_t\boldsymbol{\phi}
={}&-\left(L_{PP}-JA_cI_2\right)\boldsymbol{\phi}
-L_{PQ}\boldsymbol{\mathcal X}
\nonumber\\
&+\mathbf{F}_P+\mathbf{I}_P+\boldsymbol{\eta}_P,
\label{eq:projected_two_component_dynamics}
\end{align}
where the projected microscopic operators are defined by
\begin{equation}
L_{PP}=E^TL_0E,
\qquad
L_{PQ}=E^TL_0Q.
\end{equation}
The projected nonlinear, driving, and noise contributions are
$\mathbf{F}_P=E^T\mathbf{F}_{\rm nl}$, $\mathbf{I}_P=E^T\mathbf{I}$, and
$\boldsymbol{\eta}_P=E^T\boldsymbol{\eta}$, respectively.

Similarly, projection onto the complementary microscopic subspace yields the
internal neural dynamics,
\begin{equation}
\begin{aligned}
\partial_t\boldsymbol{\mathcal X}
=-L_{QQ}\boldsymbol{\mathcal X}
-L_{QP}\boldsymbol{\phi}
+\mathbf{F}_Q+\mathbf{I}_Q+\boldsymbol{\eta}_Q,
\end{aligned}
\label{eq:projected_complementary_dynamics}
\end{equation}
where
\begin{equation}
L_{QQ}=QL_0Q\big|_{\operatorname{ran}Q},
\qquad
L_{QP}=QL_0E.
\end{equation}
The complementary nonlinear, driving, and noise contributions are
$\mathbf{F}_Q=Q\mathbf{F}_{\rm nl}$, $\mathbf{I}_Q=Q\mathbf{I}$, and
$\boldsymbol{\eta}_Q=Q\boldsymbol{\eta}$, respectively. The coupled equations
retain the microscopic interaction between the complex collective field and the
internal neural activity.

The internal neural activity can subsequently be resolved into the eigenmodes of
the projected stability operator $L_{QQ}$. Assuming that this operator is
diagonalizable within the complementary subspace, we write
\begin{equation}
\boldsymbol{\mathcal X}(t)
=
\sum_{\alpha=1}^{N-2}
\mathbf{u}_\alpha X_\alpha(t),
\label{eq:projected_internal_mode_expansion}
\end{equation}
where $\mathbf{u}_\alpha$ denotes a right eigenvector of $L_{QQ}$ and
$X_\alpha(t)$ is the corresponding internal mode amplitude. Unlike the purely
relaxational internal modes considered in Part II, these amplitudes may
generally be complex and possess both amplitude and phase dynamics. The reality
of $\boldsymbol{\mathcal X}(t)$ is preserved by the complex-conjugate pairing of
the internal oscillatory modes.

The internal mode amplitudes $X_\alpha(t)$ must be distinguished from the
microscopic reference mode amplitudes $X_\alpha^{(0)}(t)$ introduced above. The
former are associated with the projected operator $L_{QQ}$, whereas the latter
are associated with the full reference operator $L_0$. Their eigenvalues and
eigenvectors do not generally coincide.

Unlike the reciprocal case, the off-diagonal coupling operators are not
generally related by transposition,
\begin{equation}
L_{PQ}\neq L_{QP}^T.
\label{eq:nonreciprocal_collective_couplings}
\end{equation}
More explicitly, using $L_0=S+B$, their difference is given by
\begin{equation}
L_{PQ}-L_{QP}^T=2E^TBQ.
\end{equation}
The excitation of the internal modes by the collective field and the feedback of
the internal modes onto the collective field can therefore be characterized by
distinct microscopic coupling operators. This distinction is essential for the
nonequilibrium generalization of collective memory and collective-field-mediated
interactions.

The coupling to the internal microscopic sector also distinguishes the
collective field from an isolated microscopic oscillatory eigenmode. If the
collective subspace coincides with an invariant subspace of $L_0$, then
$L_{QP}=0$, and the linear memory feedback generated by excursions into the
complementary sector vanishes. A general collective channel, however, can remain
dynamically coupled to multiple internal modes and acquire nontrivial
memory-dressed amplitude and phase dynamics.

To illustrate the physical meaning of the complex collective representation,
consider the minimal rotationally invariant realization of the projected
reference operator,
\begin{equation}
L_{PP}
=
r_0I_2+\Omega_0\mathsf{J}_2,
\qquad
\mathsf{J}_2=
\begin{pmatrix}
0 & -1\\
1 & 0
\end{pmatrix}.
\label{eq:rotational_collective_block}
\end{equation}
Its symmetric and antisymmetric components are given by $S_{PP}=r_0I_2, \;
B_{PP}=\Omega_0\mathsf{J}_2$. Here, $r_0$ characterizes the bare collective
restoring dynamics, whereas $\Omega_0$ characterizes the intrinsic collective
circulation frequency. These quantities are determined by the projections of the
microscopic dissipative and circulatory operators,
\begin{equation}
\begin{aligned}
r_0
&=
\mathbf{e}_1^TS\mathbf{e}_1
=
\mathbf{e}_2^TS\mathbf{e}_2,
\\
\Omega_0
&=
\mathbf{e}_2^TB\mathbf{e}_1.
\end{aligned}
\end{equation}
In the absence of coupling to the internal modes and neglecting the nonlinear,
driving, and noise contributions, the linear collective dynamics becomes
\begin{equation}
\partial_t\boldsymbol{\phi}
=
-
\begin{pmatrix}
r_0-JA_c & -\Omega_0\\
\Omega_0 & r_0-JA_c
\end{pmatrix}
\boldsymbol{\phi}.
\end{equation}
Using the complex collective field defined in
Eq.~(\ref{eq:complex_collective_field}), this equation reduces to
\begin{equation}
\partial_t\phi
=
-\left(r_0-JA_c+i\Omega_0\right)\phi.
\label{eq:bare_complex_collective_dynamics}
\end{equation}
The corresponding free collective evolution is $\phi(t) =
\phi(0)e^{-(r_0-JA_c)t}e^{-i\Omega_0t}$.

Writing $\phi=Ae^{i\theta}$ and separating the real and imaginary contributions,
we obtain, for $A>0$, the bare collective amplitude and phase dynamics,
\begin{equation}
\partial_t A=-(r_0-JA_c)A,
\qquad
\partial_t\theta=-\Omega_0.
\end{equation}
Thus, in this rotationally invariant reference realization, the collective
interaction controls the bare restoring dynamics of the collective amplitude,
whereas the antisymmetric sector generates collective phase rotation. Coupling
to the internal neural degrees of freedom will subsequently modify both
contributions through the collective memory self-energy.

The complex representation itself does not imply that the full collective
dynamics possesses continuous phase symmetry. Although the collective
interaction potential is invariant under $\phi\rightarrow e^{i\chi}\phi$, the
projected reference operator, the memory feedback, and the nonlinear
contributions may contain anisotropic terms that break this symmetry. For a
general projected operator, the complex linear dynamics can contain both $\phi$
and $\phi^*$,
\begin{equation}
\partial_t\phi
=
-\ell\phi-\widetilde{\ell}\phi^*,
\end{equation}
where $\ell$ and $\widetilde{\ell}$ are complex coefficients determined by the
projected stability operator. A closed complex scalar representation without the
conjugate-field contribution is recovered when the relevant projected operators
respect rotational symmetry. An effective complex amplitude equation may also
emerge through an appropriate reduction near an oscillatory instability.
Otherwise, the full real matrix formulation must be retained.

\subsection{Static and oscillatory collective instabilities}

Static and oscillatory collective instabilities are distinguished by the
analytic structure of the collective response function. In the general
nonreciprocal case, this response is a matrix acting on the two real
collective coordinates.

We first consider the linear reference dynamics in the presence of a
two-component external source $\mathbf{h}(t)$ coupled to the collective
patterns,
\begin{equation}
\partial_t\mathbf{x}
=
-L_0\mathbf{x}
+\sqrt{NA_c}\,E\mathbf{h}(t).
\label{eq:reference_collective_source}
\end{equation}
Introducing the Laplace transform $\mathbf{x}(z) = \int_0^\infty
dt\,e^{-zt}\mathbf{x}(t)$, and considering vanishing initial perturbations, the
microscopic response is given by
\begin{equation}
\mathbf{x}(z)
=
\sqrt{NA_c}
\left(zI+L_0\right)^{-1}E\mathbf{h}(z).
\end{equation}
Following the normalization introduced in the preceding subsection, the real
vector representation of the intensive complex collective order parameter
$m=m_1+im_2$ is given by
\begin{equation}
\mathbf{m}(t)
=
\begin{pmatrix}
m_1(t)\\
m_2(t)
\end{pmatrix}
=
\sqrt{\frac{A_c}{N}}\,\boldsymbol{\phi}(t).
\end{equation}
Its Laplace transform can therefore be expressed directly in terms of the
microscopic neural state as
\begin{equation}
\mathbf{m}(z)
=
\sqrt{\frac{A_c}{N}}\,E^T\mathbf{x}(z).
\end{equation}
The reference collective susceptibility is defined by $\mathbf{m}(z) =
\boldsymbol{\chi}_0(z)\mathbf{h}(z)$, where
\begin{equation}
\boldsymbol{\chi}_0(z)
=
A_cE^T\left(zI+L_0\right)^{-1}E.
\label{eq:reference_matrix_susceptibility}
\end{equation}
This expression relates the microscopic propagator directly to the response of
the complex collective channel.

Using the biorthogonal spectral representation of the full reference operator
$L_0$ introduced in the preceding subsections, we obtain
\begin{equation}
\boldsymbol{\chi}_0(z)
=
\sum_{\alpha=1}^{N}
\frac{\mathsf{A}_{\alpha}}
{z+\lambda_{\alpha}+i\omega_{\alpha}},
\label{eq:matrix_spectral_susceptibility}
\end{equation}
where the matrix-valued collective spectral weights are given by
\begin{equation}
\mathsf{A}_{\alpha}
=
A_cE^T\mathbf{v}_{\alpha}
\mathbf{w}_{\alpha}^{\dagger}E.
\label{eq:matrix_collective_spectral_weight}
\end{equation}
Here, $\lambda_\alpha+i\omega_\alpha$ and the corresponding eigenvectors refer
to the full microscopic reference operator $L_0$, rather than the projected
internal operator $L_{QQ}$. The completeness relation
(\ref{eq:biorthogonal_completeness}) implies the sum rule
\begin{equation}
\sum_{\alpha=1}^{N}\mathsf{A}_{\alpha}
=
A_cI_2.
\label{eq:matrix_spectral_weight_sum_rule}
\end{equation}
Unlike the scalar spectral weights in the reciprocal model of Part I, the
matrix-valued weights in Eq.~(\ref{eq:matrix_collective_spectral_weight}) need
not be real, symmetric, or positive semidefinite. Their structure reflects the
distinct microscopic projections associated with mode excitation and collective
observation. For a real reference operator, the weights associated with
complex-conjugate eigenmodes satisfy
$\mathsf{A}_{\bar{\alpha}}=\mathsf{A}_{\alpha}^{*}$, ensuring the reality of the
collective response in the time domain.

We therefore introduce the collective-channel-weighted joint spectral
distribution
\begin{equation}
\begin{aligned}
\boldsymbol{\rho}_O(\lambda,\omega)
=\sum_{\alpha=1}^{N}\mathsf{A}_{\alpha}
\delta(\lambda-\lambda_{\alpha})
\delta(\omega-\omega_{\alpha}),
\end{aligned}
\label{eq:weighted_complex_spectral_density}
\end{equation}
which satisfies the normalization condition
\begin{equation}
\int d\lambda\,d\omega\,
\boldsymbol{\rho}_O(\lambda,\omega)
=
A_cI_2.
\end{equation}
The complex-conjugate pairing of the microscopic modes further implies
$\boldsymbol{\rho}_O(\lambda,-\omega) =
\boldsymbol{\rho}_O^{*}(\lambda,\omega)$. The collective susceptibility can then
be expressed as
\begin{equation}
\boldsymbol{\chi}_0(z)
=
\int d\lambda\,d\omega\,
\frac{\boldsymbol{\rho}_O(\lambda,\omega)}
{z+\lambda+i\omega}.
\label{eq:complex_spectral_collective_response}
\end{equation}
This expression generalizes the collective-channel-weighted spectral
susceptibility derived in Part I to the nonequilibrium complex spectrum. It also
demonstrates explicitly why the unweighted joint density of states in
Eq.~(\ref{eq:complex_tdos}) is insufficient to determine the collective
response. Both the spectral organization of the microscopic modes and their
matrix-valued collective projections must be taken into account.

We now introduce the collective interaction defined in
Eq.~(\ref{eq:rank_two_collective_interaction}). The microscopic linear dynamics
becomes
\begin{equation}
\partial_t\mathbf{x}
=
-\left(L_0-JA_cP\right)\mathbf{x}
+\sqrt{NA_c}\,E\mathbf{h}(t).
\end{equation}
Using the definition of the intensive collective order parameter, the collective
interaction can be expressed as $JA_cP\mathbf{x} = J\sqrt{NA_c}\,E\mathbf{m}$.
Consequently, the total source acting on the reference system is
$\mathbf{h}_{\rm eff} = \mathbf{h}+J\mathbf{m}$. The collective response
therefore satisfies the self-consistency relation
\begin{equation}
\mathbf{m}(z)
=
\boldsymbol{\chi}_0(z)
\left[\mathbf{h}(z)+J\mathbf{m}(z)\right].
\label{eq:matrix_collective_self_consistency}
\end{equation}
Solving for the collective order parameter gives
$\mathbf{m}(z)=\boldsymbol{\chi}_J(z)\mathbf{h}(z)$, where the dressed
collective susceptibility is
\begin{equation}
\boldsymbol{\chi}_J(z)
=
\left[I_2-J\boldsymbol{\chi}_0(z)\right]^{-1}
\boldsymbol{\chi}_0(z).
\label{eq:matrix_collective_resummation}
\end{equation}
Where the relevant inverses exist, the collective response can equivalently be
written as
\begin{equation}
\boldsymbol{\chi}_J^{-1}(z)
=
\boldsymbol{\chi}_0^{-1}(z)-JI_2.
\label{eq:matrix_inverse_collective_response}
\end{equation}
This result constitutes the matrix generalization of the collective
susceptibility obtained in Part I. It is exact for the linear microscopic model
with the rank-two collective interaction and does not require the reference
stability operator to be symmetric or normal.

The collective instabilities are determined by the poles of the dressed
collective susceptibility. For a stable reference system, a collective
instability occurs when a pole reaches the imaginary axis of the complex $z$
plane. The corresponding pole condition is
\begin{equation}
\det\left[I_2-J\boldsymbol{\chi}_0(z)\right]
=
0.
\label{eq:general_collective_instability}
\end{equation}
The relation between this collective condition and the microscopic stability
spectrum follows directly from the matrix determinant lemma,
\begin{align}
\det(zI+L_J)
=\det(zI+L_0)
\det\left[I_2-J\boldsymbol{\chi}_0(z)\right].
\label{eq:collective_characteristic_determinant}
\end{align}
Equation~(\ref{eq:collective_characteristic_determinant}) is understood wherever
the reference resolvent exists, with continuation to the full characteristic
polynomial. Since the reference system is assumed to be linearly stable, its
resolvent is regular on the imaginary axis. Thus, the collective instability
condition follows directly from the microscopic stability operator rather than
from an independently postulated macroscopic criterion.

\paragraph{Static collective instability.}

A static collective instability occurs when a collective pole reaches the origin
of the complex $z$ plane. The corresponding instability condition is
\begin{equation}
\det\left[
I_2-J_c^{(0)}\boldsymbol{\chi}_0(0)
\right]
=
0.
\label{eq:static_collective_instability}
\end{equation}
For a positive real eigenvalue $\xi_a(0)$ of the reference susceptibility
matrix, a candidate static instability occurs at $J_{c,a}^{(0)} =
\frac{1}{\xi_a(0)}$. Although the zero-frequency susceptibility matrix is real,
it need not be symmetric and may possess complex eigenvalues. Only its positive
real eigenvalues can satisfy the static instability condition for a positive
real collective coupling.

The actual first instability is determined by the complete pole structure as the
collective coupling is increased. In particular, a finite-frequency instability
may occur before any collective pole reaches the origin. In the single-channel
reciprocal limit, the static instability condition reduces to
$J_c=\frac{1}{\chi_0(0)}$, which is precisely the collective instability
condition established in Part I.

\paragraph{Oscillatory collective instability.}

In a nonreciprocal neural system, the collective instability need not occur at
zero frequency. A complex-conjugate pair of collective poles may instead
approach the imaginary axis at a finite frequency, $z_c=\pm i\Omega_c, \;
\Omega_c>0$. The corresponding instability condition is
\begin{equation}
\det\left[
I_2-J_c^{(\mathrm{osc})}
\boldsymbol{\chi}_0(-i\Omega_c)
\right]
=
0.
\label{eq:oscillatory_collective_instability}
\end{equation}
Because the microscopic stability operator is real, the condition at
$z=-i\Omega_c$ implies the corresponding conjugate condition at $z=+i\Omega_c$.

Introducing the retarded susceptibility through the analytic continuation
$\boldsymbol{\chi}_0^R(\Omega) = \boldsymbol{\chi}_0(-i\Omega+0^+)$, the
finite-frequency instability condition can be expressed as
\begin{equation}
\det\left[
I_2-J_c^{(\mathrm{osc})}
\boldsymbol{\chi}_0^R(\Omega_c)
\right]
=
0.
\label{eq:retarded_oscillatory_instability}
\end{equation}
This condition provides candidate values of both the critical collective
coupling and the characteristic frequency of the oscillatory instability. Since
the collective coupling is real and positive, the relevant eigenvalue of the
frequency-dependent susceptibility must satisfy the corresponding magnitude and
phase conditions simultaneously.

In particular, if $\xi_a^R(\Omega)$ denotes an eigenvalue of the retarded
reference susceptibility, the instability requires
\begin{equation}
\begin{aligned}
\operatorname{Im}\xi_a^R(\Omega_c)&=0,
\\
J_c^{(\mathrm{osc})}
\operatorname{Re}\xi_a^R(\Omega_c)&=1.
\end{aligned}
\end{equation}
Thus, the finite-frequency collective instability requires not only a
sufficiently strong collective response but also an appropriate phase relation
between the collective excitation and its dynamical feedback.

For a generic Hopf bifurcation from a stable reference state, the critical
complex-conjugate pole pair must be simple, all other modes must remain stable,
and the pole pair must cross the imaginary axis transversely as the control
parameter is varied,
\begin{equation}
\left.
\frac{d}{dJ}\operatorname{Re}z_{\pm}(J)
\right|_{J=J_c^{(\mathrm{osc})}}
\neq0.
\label{eq:hopf_transversality}
\end{equation}
A nondegenerate Hopf bifurcation further requires the corresponding nonlinear
nondegeneracy condition, conventionally expressed through a nonvanishing first
Lyapunov coefficient. The existence, amplitude, and stability of the resulting
periodic state are determined by the nonlinear dynamics. In particular, a
finite-frequency linear instability does not by itself establish the emergence
of a stable self-sustained collective oscillation.

\paragraph{Minimal microscopic realization.}

To illustrate the distinction between static and oscillatory collective
instabilities, consider the minimal rotationally invariant collective system
defined by Eq.~(\ref{eq:rotational_collective_block}), in the absence of
dynamical coupling to the internal neural activity $\boldsymbol{\mathcal X}$.
The projected reference operator is $L_{PP} = r_0I_2+\Omega_0\mathsf{J}_2$. For
$r_0>0$, the reference collective susceptibility is
\begin{equation}
\boldsymbol{\chi}_0(z)
=
\frac{A_c}{(z+r_0)^2+\Omega_0^2}
\begin{pmatrix}
z+r_0 & \Omega_0\\
-\Omega_0 & z+r_0
\end{pmatrix}.
\end{equation}
In the presence of the collective interaction, the dressed susceptibility
becomes
\begin{equation}
\boldsymbol{\chi}_J(z)
=
A_c
\left[
(z+r_0-JA_c)I_2+\Omega_0\mathsf{J}_2
\right]^{-1}.
\end{equation}
Its poles are therefore located at
\begin{equation}
z_{\pm}
=
JA_c-r_0\pm i\Omega_0.
\label{eq:minimal_collective_poles}
\end{equation}
For $JA_c<r_0$, the collective dynamics is stable and exhibits damped
oscillations when $\Omega_0\neq0$. The collective relaxation rate vanishes at
$J_c=\frac{r_0}{A_c}$. When $\Omega_0=0$, the collective poles reach the origin,
corresponding to a zero-frequency instability. When $\Omega_0\neq0$, the poles
reach the imaginary axis at finite frequency, corresponding to an oscillatory
instability. The transversality condition is satisfied directly, since
$\frac{d}{dJ}\operatorname{Re}z_{\pm}(J) = A_c>0$.

To describe the nonlinear saturation of the collective amplitude, we introduce
the minimal rotationally symmetric nonlinear term
\begin{equation}
\mathbf{F}_P
=
-u\left(\boldsymbol{\phi}^T\boldsymbol{\phi}\right)
\boldsymbol{\phi},
\qquad u>0.
\end{equation}
This term represents a minimal effective nonlinear restoring contribution
consistent with the rotational symmetry of the collective channel. The resulting
complex collective dynamics becomes
\begin{equation}
\partial_t\phi
=
\left(JA_c-r_0-i\Omega_0\right)\phi
-u|\phi|^2\phi.
\label{eq:minimal_nonlinear_complex_field}
\end{equation}
Writing the complex collective field as $\phi=Ae^{i\theta}$ and separating the
real and imaginary contributions, we obtain
\begin{equation}
\begin{aligned}
\partial_t A
&=
(JA_c-r_0)A-uA^3,
\\
\partial_t\theta
&=
-\Omega_0,
\end{aligned}
\end{equation}
where the phase equation is defined for $A>0$. The collective interaction
controls the formation of a nonvanishing collective amplitude, whereas the
antisymmetric microscopic sector generates the continuous rotation of the
collective phase.

For $J>J_c$, the stationary collective amplitude is given by
\begin{equation}
A_0^2
=
\frac{A_c(J-J_c)}{u}.
\label{eq:oscillatory_collective_amplitude}
\end{equation}
To examine the stability of this finite-amplitude state, we introduce a small
radial fluctuation $A(t)=A_0+\delta A(t)$. Linearizing the amplitude equation
about $A_0$ yields
\begin{equation}
\partial_t\delta A
=
-2uA_0^2\delta A
+\mathcal{O}(\delta A^2).
\end{equation}
The corresponding linear amplitude relaxation rate is therefore
\begin{equation}
\kappa_A
=
2uA_0^2
=
2A_c(J-J_c)>0.
\end{equation}
The finite collective amplitude is thus dynamically stable against small radial
perturbations, while a uniform phase displacement remains neutral in the
rotationally symmetric model.

The corresponding collective solution is
\begin{equation}
\phi(t)
=
A_0e^{-i\Omega_0t+i\theta_0}.
\label{eq:self_sustained_collective_oscillation}
\end{equation}
For $\Omega_0\neq0$, this solution constitutes an orbitally stable periodic
state with period $T=2\pi/|\Omega_0|$. The minimal nonlinear model therefore
exhibits a supercritical Hopf bifurcation in the collective sector. The
amplitude is stabilized by the nonlinear restoring term, whereas the phase
undergoes continuous rotation.

Using the microscopic reconstruction established in the preceding subsection,
the corresponding collective contribution to the real neural activity is
\begin{equation}
\begin{aligned}
P\mathbf{x}(t)
=
A_0\big[
\mathbf{e}_1\cos(\theta_0-\Omega_0t)
+
\mathbf{e}_2\sin(\theta_0-\Omega_0t)
\big].
\end{aligned}
\end{equation}
The self-sustained collective oscillation therefore corresponds to a periodic
reorganization of the real microscopic neural activity within the collective
subspace, rather than to complex microscopic neural variables.

In the limit $\Omega_0=0$, the same rotationally symmetric model instead
possesses a continuous manifold of stationary ordered states with $|\phi|=A_0$.
Restriction to a single real collective component recovers the scalar nonlinear
collective dynamics considered in Part I. Static collective order and
oscillatory collective organization can thus be understood within a common
microscopic framework, distinguished by the presence or absence of collective
phase rotation.

In a general neural system, however, the collective subspace remains dynamically
coupled to the internal neural activity $\boldsymbol{\mathcal X}$, which
contains a broad spectrum of internal relaxation and circulation modes. The
excitation and feedback of these modes modify both the collective restoring
dynamics and the oscillation frequency through retarded interactions.

\begin{figure}[t]
\centering
\paperfigure[scale=0.55, trim=0cm 0.8cm 0cm 0cm]{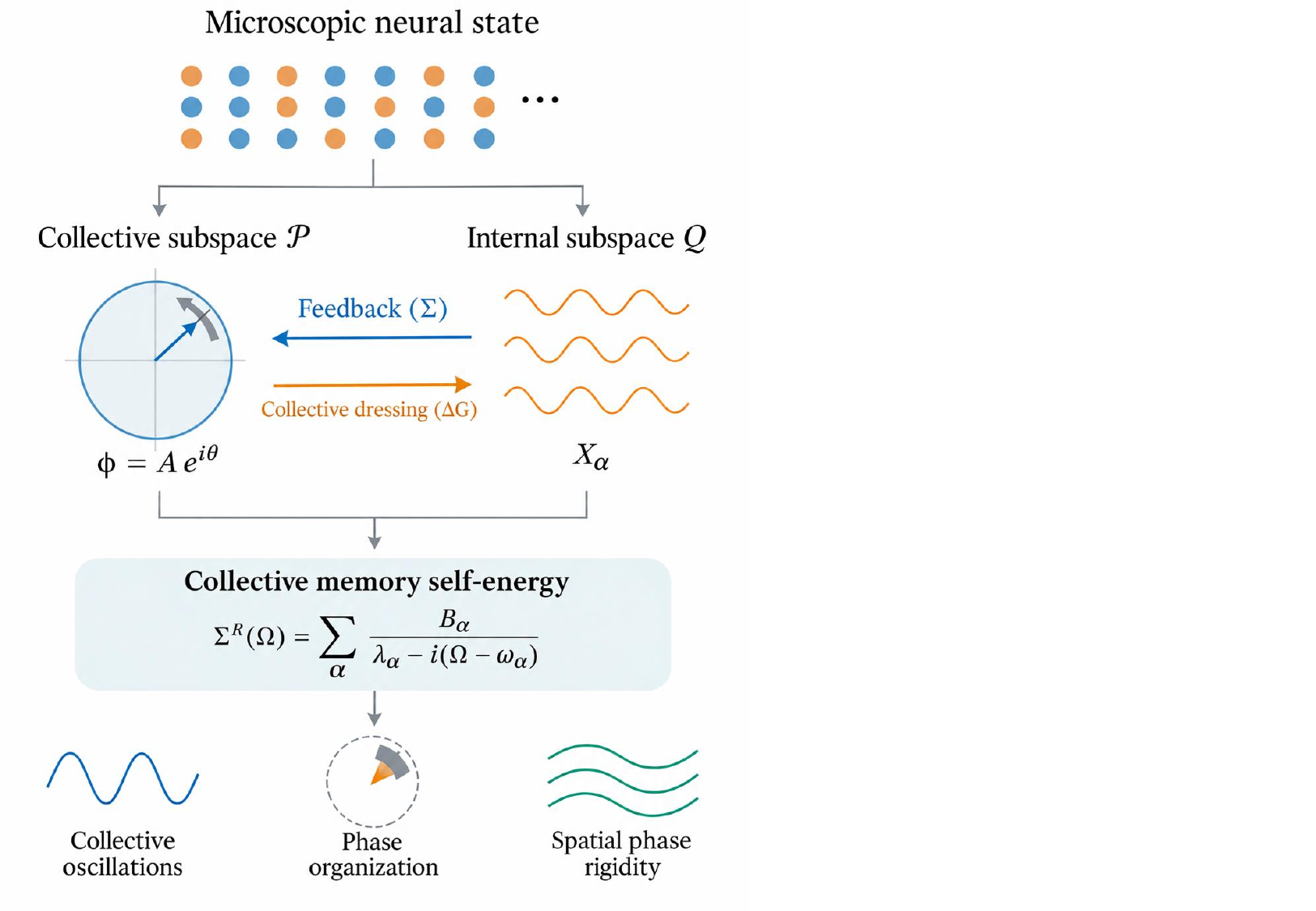}
\caption{Emergence of memory-dressed complex collective dynamics.
The microscopic neural state is decomposed into a collective
subspace $\mathcal P$, represented by the complex collective field
$\phi=Ae^{i\theta}$, and a complementary internal subspace
$\mathcal Q$, containing relaxation and circulation modes.
The internal modes generate a frequency-dependent memory
self-energy $\Sigma^R(\Omega)$, which is generally matrix-valued,
while the collective field modifies the internal dynamical
response through collective-mediated dressing $\Delta G$.
This recursive collective--internal dynamics provides a
microscopic basis for investigating collective oscillations,
internal phase organization, and spatial phase rigidity.
The dynamical configurations are schematic.}
\label{fig:memory_dressed_complex_dynamics}
\end{figure}

%==============================================
\section{Memory-Dressed Complex Collective Field Theory}
%==============================================

We derive an effective field theory for the complex collective
field by systematically eliminating the complementary microscopic
degrees of freedom, thereby incorporating retarded memory feedback
and effective nonequilibrium fluctuations.
Figure~\ref{fig:memory_dressed_complex_dynamics} illustrates the
underlying recursive collective--internal dynamics.

\subsection{Mori--Zwanzig projection of nonequilibrium neural dynamics}

Using the collective and complementary projections of Sec.~II, we write the
microscopic state as
$\mathbf{x}(t)=E\boldsymbol{\phi}(t)+\boldsymbol{\mathcal X}(t)$, where
$\boldsymbol{\phi}=E^T\mathbf{x}$ and $\boldsymbol{\mathcal X}=Q\mathbf{x}$.
Equivalently, $\mathbf{x}(t)=\operatorname{Re}[\mathbf{e}_c\phi(t)]
+\boldsymbol{\mathcal X}(t)$ for $\phi=\phi_1+i\phi_2$; both contributions to
the microscopic state are real. For the linear reference dynamics, the
coupled equations derived in the preceding section can be written as
\begin{align}
\partial_t\boldsymbol{\phi}(t) ={}& -\mathsf{R}_P\boldsymbol{\phi}(t)
-L_{PQ}\boldsymbol{\mathcal X}(t) \nonumber\\
&+ \mathbf{I}_P(t) + \boldsymbol{\eta}_P(t),
\label{eq:linear_collective_sector}
\\
\partial_t\boldsymbol{\mathcal X}(t) ={}& -L_{QQ}\boldsymbol{\mathcal X}(t)
-L_{QP}\boldsymbol{\phi}(t) \nonumber\\
&+ \mathbf{I}_Q(t) + \boldsymbol{\eta}_Q(t),
\label{eq:linear_internal_sector}
\end{align}
where
\begin{equation}
\mathsf{R}_P = L_{PP}-JA_cI_2
\label{eq:bare_collective_restoring_matrix}
\end{equation}
denotes the bare collective restoring matrix, prior to dynamical
renormalization by the complementary internal modes.

Unlike the reciprocal model of Part I, $L_{PQ}\neq L_{QP}^T$ in general.
Excitation of the internal modes and their feedback onto the collective field
are therefore distinct processes, with intrinsic internal relaxation and
circulation governed by $L_{QQ}$.

The formal solution of Eq.~(\ref{eq:linear_internal_sector}) is
\begin{align}
\boldsymbol{\mathcal X}(t) ={}& e^{-L_{QQ}t}\boldsymbol{\mathcal X}(0)
- \int_0^t ds\, e^{-L_{QQ}(t-s)} L_{QP}\boldsymbol{\phi}(s) \nonumber\\
&+ \int_0^t ds\, e^{-L_{QQ}(t-s)} \left[ \mathbf{I}_Q(s) +
\boldsymbol{\eta}_Q(s) \right].
\label{eq:formal_internal_solution}
\end{align}
The three terms describe the initial internal activity, the
collective-field-induced activity, and the response to internal driving and
fluctuations, respectively.

Substituting Eq.~(\ref{eq:formal_internal_solution}) into
Eq.~(\ref{eq:linear_collective_sector}), we obtain the exact projected
collective dynamics,
\begin{align}
\partial_t\boldsymbol{\phi}(t) ={}& -\mathsf{R}_P\boldsymbol{\phi}(t)
+ \int_0^t ds\, \mathsf{K}_{\Sigma}(t-s) \boldsymbol{\phi}(s) \nonumber\\
&+ \mathbf{I}_{\rm eff}(t) + \boldsymbol{\eta}_{\rm eff}(t),
\label{eq:matrix_generalized_langevin_equation}
\end{align}
where the retarded matrix-valued memory kernel is given by
\begin{equation}
\mathsf{K}_{\Sigma}(t) = \Theta(t) L_{PQ}e^{-L_{QQ}t}L_{QP}.
\label{eq:matrix_memory_kernel}
\end{equation}
The effective driving field and fluctuating force are given by
\begin{align}
\mathbf{I}_{\rm eff}(t) ={}& \mathbf{I}_P(t)
- L_{PQ} \int_0^t ds\, e^{-L_{QQ}(t-s)} \mathbf{I}_Q(s),
\label{eq:effective_collective_input}
\end{align}
and
\begin{align}
\boldsymbol{\eta}_{\rm eff}(t) ={}& \boldsymbol{\eta}_P(t) -
L_{PQ}e^{-L_{QQ}t} \boldsymbol{\mathcal X}(0) \nonumber\\
&- L_{PQ} \int_0^t ds\, e^{-L_{QQ}(t-s)} \boldsymbol{\eta}_Q(s).
\label{eq:effective_collective_noise}
\end{align}

The initial-condition contribution in
Eq.~(\ref{eq:effective_collective_noise}) is included in the effective
fluctuating force for notational convenience. Its statistical properties
depend on the preparation of the microscopic system and need not be
independent of the initial collective state. For a prescribed initial
internal neural structure, this contribution may instead be regarded as a
deterministic transient driving field.
Equation~(\ref{eq:matrix_generalized_langevin_equation}) is the matrix
generalization of the collective generalized Langevin equation of Part I
\cite{cft_part1}, within the Mori--Zwanzig projection
framework \cite{zwanzig1961,mori1965}. 
The memory kernel combines excitation through $-L_{QP}$, internal propagation
through $e^{-L_{QQ}t}$, and feedback through $-L_{PQ}$. Its diagonal elements
describe retarded feedback within each collective component, while the
off-diagonal elements couple the two components and generally satisfy
$K_{12}(t)\neq K_{21}(t)$. Non-Markovian relaxation and phase rotation thus
arise from the elimination of internal degrees of freedom in an underlying
Markovian system.

The input-transfer kernel $\mathsf{T}_{PQ}(t)=-\Theta(t)L_{PQ}e^{-L_{QQ}t}$
describes a different process from intrinsic recursive memory. In terms of
this kernel, Eq.~(\ref{eq:effective_collective_input}) reads
\begin{equation}
\mathbf{I}_{\rm eff}(t) = \mathbf{I}_P(t) + \int_0^t ds\,
\mathsf{T}_{PQ}(t-s)\mathbf{I}_Q(s).
\end{equation}
Both kernels originate from the same internal propagator, but driving
confined to the complementary sector can excite the collective field through
$\mathsf{T}_{PQ}$ even without direct collective driving.

The derivation is exact for the linear microscopic reference dynamics.
Nonlinear interactions in the complementary sector generally generate
additional nonlinear, state-dependent, and history-dependent contributions to
the collective equation. For the stationary spectral formulation, we assume
that $L_{QQ}$ is asymptotically stable, with
$\operatorname{Re}\mu_{\alpha}^{(Q)}>0$ for every complementary eigenvalue.
This assumption is separate from stability of the full nonreciprocal operator
$L_0$. The finite-time projection remains exact without it, but complementary
stability ensures asymptotic decay of the internal propagator and memory
kernel. For a one-dimensional collective subspace and symmetric microscopic
reference operator, $L_{PQ}=L_{QP}^T$ and $L_{QQ}=L_{QQ}^T$, recovering the
scalar relaxation memory kernel of Part I.

\subsection{Complex memory kernel and retarded self-energy}

For a diagonalizable complementary operator $L_{QQ}$, the right and left
eigenvectors satisfy
\begin{equation}
\begin{aligned}
L_{QQ}\mathbf{u}_{\alpha}
&= \mu_{\alpha}^{(Q)}\mathbf{u}_{\alpha},\\
\mathbf{w}_{\alpha}^{(Q)\dagger}L_{QQ}
&= \mu_{\alpha}^{(Q)} \mathbf{w}_{\alpha}^{(Q)\dagger},
\end{aligned}
\end{equation}
with biorthogonality
$\mathbf{w}_{\alpha}^{(Q)\dagger}\mathbf{u}_{\beta}=\delta_{\alpha\beta}$ and
completeness
\begin{equation}
\sum_{\alpha=1}^{N-2} \mathbf{u}_{\alpha} \mathbf{w}_{\alpha}^{(Q)\dagger} =
Q.
\end{equation}
The eigenvalues are $\mu_{\alpha}^{(Q)}=\lambda_{\alpha}+i\omega_{\alpha}$,
where $\lambda_{\alpha}>0$ and $\omega_{\alpha}$ denote relaxation rates and
circulation frequencies. Unless otherwise stated, the spectral variables here
refer to $L_{QQ}$ rather than $L_0$. The complementary propagator is
therefore given by
\begin{equation}
e^{-L_{QQ}t} = \sum_{\alpha=1}^{N-2} e^{-(\lambda_{\alpha}+i\omega_{\alpha})t}
\mathbf{u}_{\alpha} \mathbf{w}_{\alpha}^{(Q)\dagger},
\end{equation}
where the propagator is understood as an operator acting within the
complementary subspace.

The internal neural activity has the expansion
\begin{equation}
\boldsymbol{\mathcal X}(t) = \sum_{\alpha=1}^{N-2}
\mathbf{u}_{\alpha}X_{\alpha}(t),
\end{equation}
with mode amplitudes
$X_{\alpha}(t)=\mathbf{w}_{\alpha}^{(Q)\dagger}\boldsymbol{\mathcal X}(t)$.
The internal field remains real because the complex eigenmodes occur in
conjugate pairs. We define the outgoing and incoming coupling vectors by
\begin{equation}
\begin{aligned}
\mathbf{g}_{\alpha}^{\rm out}
&= -\mathbf{w}_{\alpha}^{(Q)\dagger}L_{QP},\\
\mathbf{g}_{\alpha}^{\rm in}
&= -L_{PQ}\mathbf{u}_{\alpha}.
\end{aligned}
\end{equation}
Here the outgoing and incoming directions are defined with respect to the
collective field. The outgoing coupling $\mathbf{g}_{\alpha}^{\rm out}$ is a
two-component row vector describing the excitation of the internal mode by
the collective field, whereas the incoming coupling $\mathbf{g}_{\alpha}^{\rm
in}$ is a two-component column vector describing the feedback of the internal
mode onto the collective field. In contrast to the reciprocal dynamics
considered in Parts I and II, these two coupling processes are generally
independent.

Projecting the complementary equation of motion onto the left eigenvector
$\mathbf{w}_{\alpha}^{(Q)\dagger}$, we obtain
\begin{equation}
\begin{aligned}
\partial_t X_{\alpha}(t) ={}& -(\lambda_{\alpha}+i\omega_{\alpha})
X_{\alpha}(t) \\
&+ \mathbf{g}_{\alpha}^{\rm out} \boldsymbol{\phi}(t) + I_{\alpha}(t) +
\eta_{\alpha}(t),
\end{aligned}
\end{equation}
where $I_{\alpha}=\mathbf{w}_{\alpha}^{(Q)\dagger}\mathbf{I}_Q$ and
$\eta_{\alpha}=\mathbf{w}_{\alpha}^{(Q)\dagger}\boldsymbol{\eta}_Q$. The
collective equation can correspondingly be expressed as
\begin{equation}
\begin{aligned}
\partial_t\boldsymbol{\phi}(t) ={}& -\mathsf{R}_P\boldsymbol{\phi}(t) +
\sum_{\alpha} \mathbf{g}_{\alpha}^{\rm in} X_{\alpha}(t) \\
&+ \mathbf{I}_P(t) + \boldsymbol{\eta}_P(t).
\end{aligned}
\end{equation}

Substitution of the complementary spectral propagator into
Eq.~(\ref{eq:matrix_memory_kernel}) yields
\begin{equation}
\mathsf{K}_{\Sigma}(t) = \Theta(t) \sum_{\alpha} \mathsf{B}_{\alpha}
e^{-(\lambda_{\alpha}+i\omega_{\alpha})t}.
\label{eq:complex_spectral_memory_kernel}
\end{equation}
with recursive coupling weights
\begin{equation}
\begin{aligned}
\mathsf{B}_{\alpha}
= \mathbf{g}_{\alpha}^{\rm in} \mathbf{g}_{\alpha}^{\rm out}
= L_{PQ}\mathbf{u}_{\alpha} \mathbf{w}_{\alpha}^{(Q)\dagger}L_{QP},
\end{aligned}
\end{equation}
The memory weight $\mathsf{B}_{\alpha}$ represents the complete recursive
feedback pathway associated with the internal mode $\alpha$, combining its
excitation by the collective field and its subsequent feedback onto the
collective field. In the reciprocal scalar limit, these weights reduce to the
nonnegative quantities $g_{\alpha}^{2}$ obtained in Part I. In the general
nonreciprocal case, however, the memory weights need not be real, symmetric,
or positive semidefinite. Different internal modes may therefore contribute
constructively or destructively to the collective memory feedback.

Since the stability operator is real,
$\mu_{\bar{\alpha}}^{(Q)}=\mu_{\alpha}^{(Q)*}$ and
$\mathsf{B}_{\bar{\alpha}}=\mathsf{B}_{\alpha}^*$ for consistently chosen
conjugate eigenvectors. The contribution of each conjugate pair is
\begin{equation}
\begin{aligned}
\mathsf{K}_{\Sigma,\alpha\bar{\alpha}}(t) ={}&
2\Theta(t)e^{-\lambda_{\alpha}t}
\big[ \operatorname{Re}\mathsf{B}_{\alpha} \cos(\omega_{\alpha}t) \\
&\qquad+ \operatorname{Im}\mathsf{B}_{\alpha} \sin(\omega_{\alpha}t) \big].
\end{aligned}
\end{equation}
Thus the complete matrix memory kernel is real, although individual
contributions are complex.

We now introduce the coupling-weighted joint memory spectrum,
\begin{equation}
\begin{aligned}
\boldsymbol{\rho}_{\Sigma}(\lambda,\omega) = \sum_{\alpha}
\mathsf{B}_{\alpha} \delta(\lambda-\lambda_{\alpha})
\delta(\omega-\omega_{\alpha}).
\end{aligned}
\label{eq:joint_memory_spectrum}
\end{equation}
The corresponding memory kernel becomes
\begin{equation}
\begin{aligned}
\mathsf{K}_{\Sigma}(t) ={}& \Theta(t) \int d\lambda\,d\omega\,
\boldsymbol{\rho}_{\Sigma}(\lambda,\omega)
e^{-\lambda t-i\omega t}.
\end{aligned}
\label{eq:joint_spectral_memory_kernel}
\end{equation}
The memory kernel is therefore determined by a joint Laplace--Fourier
transform of the coupling-weighted relaxation and circulation spectrum. The
relaxation rates control the temporal persistence of the individual memory
contributions, whereas the circulation frequencies determine their temporal
phase evolution. Consequently, the long-time collective memory depends on
both the organization of slow relaxation modes and the phase structure of
their recursive feedback.

Completeness gives the exact sum rule for the memory weights,
\begin{equation}
\int d\lambda\,d\omega\, \boldsymbol{\rho}_{\Sigma}(\lambda,\omega) =
L_{PQ}L_{QP}.
\label{eq:complex_memory_sum_rule}
\end{equation}
which follows from $\sum_{\alpha}\mathsf{B}_{\alpha}=L_{PQ}QL_{QP}$ and fixes
$\mathsf{K}_{\Sigma}(0^+)=L_{PQ}L_{QP}$.

The Laplace transform $\boldsymbol{\Sigma}(z)=\int_0^\infty
dt\,e^{-zt}\mathsf{K}_{\Sigma}(t)$ defines the collective self-energy. In its
domain of convergence, the time integral of the complementary propagator
gives
\begin{equation}
\boldsymbol{\Sigma}(z) = L_{PQ} (zI_Q+L_{QQ})^{-1} L_{QP}.
\label{eq:complex_memory_self_energy}
\end{equation}
where $I_Q$ denotes the identity in the complementary subspace. Its spectral
representation is
\begin{equation}
\boldsymbol{\Sigma}(z) = \sum_{\alpha} \frac{\mathsf{B}_{\alpha}}
{z+\lambda_{\alpha}+i\omega_{\alpha}},
\label{eq:complex_spectral_self_energy}
\end{equation}
or equivalently,
\begin{equation}
\boldsymbol{\Sigma}(z) = \int d\lambda\,d\omega\, \frac{
\boldsymbol{\rho}_{\Sigma}(\lambda,\omega) }{ z+\lambda+i\omega }.
\end{equation}
Analytic continuation
$\boldsymbol{\Sigma}^R(\Omega)=\boldsymbol{\Sigma}(-i\Omega+0^+)$ gives
\begin{equation}
\boldsymbol{\Sigma}^{R}(\Omega) = \int d\lambda\,d\omega\, \frac{
\boldsymbol{\rho}_{\Sigma}(\lambda,\omega) }{ \lambda+0^{+}-i(\Omega-\omega)
}.
\label{eq:complex_retarded_self_energy}
\end{equation}

The denominator in Eq.~(\ref{eq:complex_retarded_self_energy}) demonstrates
that the collective memory feedback is controlled not only by the internal
relaxation rates but also by the frequency mismatch between the collective
response and the internal circulation modes. For a single spectral
contribution, the frequency-dependent factor can be written as
\begin{equation}
\frac{1} {\lambda_{\alpha}-i(\Omega-\omega_{\alpha})} = \frac{
\lambda_{\alpha}+i(\Omega-\omega_{\alpha}) }{ \lambda_{\alpha}^{2} +
(\Omega-\omega_{\alpha})^{2} }.
\end{equation}
Its magnitude is given by
\begin{equation}
\left| \frac{1} {\lambda_{\alpha}-i(\Omega-\omega_{\alpha})} \right| =
\frac{1} {\sqrt{ \lambda_{\alpha}^{2} + (\Omega-\omega_{\alpha})^{2} }}.
\end{equation}
Consequently, slowly relaxing modes can contribute strongly when their
circulation frequencies approach the collective response frequency. At exact
matching, $\Omega=\omega_{\alpha}$, the contribution becomes
\begin{equation}
\boldsymbol{\Sigma}_{\alpha}^{R} (\omega_{\alpha}) =
\frac{\mathsf{B}_{\alpha}}{\lambda_{\alpha}},
\end{equation}
for $\lambda_{\alpha}>0$, after taking the retarded regulator to zero.

The enhancement originates from the coherent temporal accumulation of the
recursive memory contributions. When the internal circulation frequency
matches the collective response frequency, the relative phase between the
memory contribution and the collective oscillation remains constant. In
contrast, a finite frequency mismatch produces a temporal phase rotation,
leading to partial cancellation of the accumulated memory feedback. The
actual magnitude and phase of the resulting feedback, however, depend on the
matrix weights $\mathsf{B}_{\alpha}$. Nonreciprocal spectral weights may
produce cancellations, sign changes, or dynamical mixing between the
collective components. An accumulation of resonant internal modes does not,
by itself, guarantee an enhancement of the collective susceptibility.

It is important to distinguish the joint memory spectrum introduced above
from the unweighted microscopic mode density and the
collective-channel-weighted response spectrum. The unweighted microscopic
spectrum,
\begin{equation}
\begin{aligned}
\rho_{\rm mode}(\lambda,\omega) = \frac{1}{N} \sum_{\nu=1}^{N}
\delta(\lambda-\lambda_{\nu}^{(0)})
\delta(\omega-\omega_{\nu}^{(0)}),
\end{aligned}
\end{equation}
characterizes the full reference operator $L_0$, with eigenvalues
$\mu_{\nu}^{(0)}=\lambda_{\nu}^{(0)}+i\omega_{\nu}^{(0)}$.

The corresponding collective-channel-weighted response spectrum can be
expressed as
\begin{equation}
\begin{aligned}
\boldsymbol{\rho}_{O}(\lambda,\omega) = \sum_{\nu=1}^{N} \mathsf{A}_{\nu}
\delta(\lambda-\lambda_{\nu}^{(0)})
\delta(\omega-\omega_{\nu}^{(0)}),
\end{aligned}
\end{equation}
where
\begin{equation}
\mathsf{A}_{\nu} = A_c E^T\mathbf{v}_{\nu} \mathbf{w}_{\nu}^{\dagger}E.
\end{equation}
This spectrum determines the collective-channel-projected response of the
reference microscopic dynamics,
\begin{equation}
\begin{aligned}
\boldsymbol{\chi}_0(z)
&= A_c E^T(zI+L_0)^{-1}E \\
&= \int d\lambda\,d\omega\, \frac{ \boldsymbol{\rho}_{O}(\lambda,\omega) }{
z+\lambda+i\omega }.
\end{aligned}
\end{equation}

In contrast, the irreducible memory spectrum
$\boldsymbol{\rho}_{\Sigma}(\lambda,\omega)$ is constructed from the
eigenmodes of the complementary operator $L_{QQ}$ and the recursive coupling
weights $\mathsf{B}_{\alpha}$. It therefore characterizes the internal
dynamical feedback that dresses the collective propagator, rather than the
direct projection of the full microscopic response onto the collective
channel. These three spectral quantities describe distinct aspects of the
microscopic and collective dynamics. In particular, the unweighted
accumulation of slowly relaxing modes does not uniquely determine the
collective memory feedback, which also depends on the nonreciprocal coupling
structure and the frequency organization of the internal modes. In the
reciprocal scalar limit,
$\boldsymbol{\rho}_{\Sigma}(\lambda,\omega)
\to\rho_{\Sigma}(\lambda)\delta(\omega)$,
and
\begin{equation}
\Sigma^{R}(\Omega) = \int d\lambda\, \frac{\rho_{\Sigma}(\lambda)}
{\lambda+0^{+}-i\Omega}.
\end{equation}

\subsection{Collective susceptibility and infrared organization}

Taking the Laplace transform of
Eq.~(\ref{eq:matrix_generalized_langevin_equation}) and considering vanishing
initial collective perturbations, we obtain
\begin{align}
\left[zI_2+\mathsf{R}_P-\boldsymbol{\Sigma}(z)\right]
\boldsymbol{\phi}(z) =\mathbf{I}_{\rm eff}(z)+\boldsymbol{\eta}_{\rm eff}(z).
\end{align}
The projected collective propagator is therefore defined as
\begin{equation}
\begin{aligned}
\mathsf{G}_{P,J}(z)=\big[
zI_2+L_{PP}-JA_cI_2-\boldsymbol{\Sigma}(z) \big]^{-1}.
\end{aligned}
\label{eq:memory_dressed_collective_propagator}
\end{equation}
For a source coupled directly to the collective patterns, the intensive
collective susceptibility introduced in Sec.~II becomes
\begin{equation}
\begin{aligned}
\boldsymbol{\chi}_J(z)=A_c\big[
zI_2+L_{PP}-JA_cI_2-\boldsymbol{\Sigma}(z) \big]^{-1}.
\end{aligned}
\label{eq:memory_dressed_matrix_susceptibility}
\end{equation}
At $J=0$, Eq.~(\ref{eq:memory_dressed_matrix_susceptibility}) gives the
reference susceptibility. Its inverse obeys
$\boldsymbol{\chi}_J^{-1}(z)=\boldsymbol{\chi}_0^{-1}(z)-JI_2$, in agreement
with the rank-two resummation of Sec.~II. The projection explicitly
identifies the internal feedback underlying the same microscopic response.

With the retarded prescription $z=-i\Omega+0^+$, the collective
susceptibility becomes
\begin{equation}
\begin{aligned}
\boldsymbol{\chi}_J^R(\Omega)=A_c\big[
-i\Omega I_2+L_{PP}-JA_cI_2-\boldsymbol{\Sigma}^R(\Omega) \big]^{-1},
\end{aligned}
\label{eq:retarded_memory_dressed_susceptibility}
\end{equation}
where the infinitesimal positive real part is understood. The matrix
self-energy modifies both the dissipative and circulatory components of the
collective dynamics. In the general case, these effects are coupled through
the matrix structure of the inverse response.

To make this distinction explicit, we consider a rotationally invariant
collective sector. Introducing the rotation generator
\begin{equation}
\mathsf{J}_2=
\begin{pmatrix}
0 & -1\\
1 & 0
\end{pmatrix},
\qquad \mathsf{J}_2^2=-I_2,
\end{equation}
we assume $L_{PP}=r_0I_2+\Omega_0\mathsf{J}_2$ and a memory kernel with the
same rotational symmetry,
\begin{equation}
\mathsf{K}_{\Sigma}(t)=K_d(t)I_2+K_c(t)\mathsf{J}_2.
\label{eq:rotational_memory_decomposition}
\end{equation}
Here $K_d(t)$ and $K_c(t)$ are real functions describing the in-phase and
quadrature components of the memory feedback relative to the past collective
configuration. Since the action of $\mathsf{J}_2$ on the two-component
collective field corresponds to multiplication of the complex field
$\phi=\phi_1+i\phi_2$ by the imaginary unit, the matrix memory kernel admits
the exact complex scalar representation
\begin{equation}
K_{\Sigma}(t)=K_d(t)+iK_c(t).
\label{eq:scalar_complex_memory_kernel}
\end{equation}
Its Laplace transform is correspondingly given by
$\Sigma(z)=\Sigma_d(z)+i\Sigma_c(z)$ where $\Sigma_d(z)$ and $\Sigma_c(z)$
denote the Laplace transforms of $K_d(t)$ and $K_c(t)$, respectively.

Under these rotational symmetry conditions, the complex collective propagator
takes the scalar form
\begin{equation}
G_{\phi,J}(z)= \frac{1}{z+r_0-JA_c+i\Omega_0-\Sigma(z)}.
\label{eq:scalar_complex_collective_propagator}
\end{equation}
Writing $\Sigma^R(\Omega)=\Sigma'(\Omega)+i\Sigma''(\Omega)$, the retarded
susceptibility becomes
\begin{equation}
\chi_{\phi,J}^R(\Omega)= \frac{A_c}{
r_0-JA_c-\Sigma'(\Omega)-i[\Omega-\Omega_0+\Sigma''(\Omega)]
}.
\label{eq:complex_renormalized_response}
\end{equation}
The real and imaginary parts of the scalar complex self-energy therefore
renormalize the collective restoring dynamics and frequency condition,
respectively. It should be noted that $\Sigma'(\Omega)$ and
$\Sigma''(\Omega)$ are the real and imaginary parts of the full retarded
self-energy (not frequency derivatives) and should not be identified directly
with the transforms of the in-phase and quadrature memory components, since
the latter are themselves generally complex at finite frequency.

At a finite-frequency collective instability, the inverse response vanishes
at $\Omega=\Omega_c$. Separating its real and imaginary parts, we obtain the
instability conditions
\begin{align}
r_0-J_cA_c-\Sigma'(\Omega_c)&=0,
\label{eq:memory_dressed_hopf_amplitude_condition}\\
\Omega_c&=\Omega_0-\Sigma''(\Omega_c).
\label{eq:memory_dressed_hopf_frequency_condition}
\end{align}
These equations demonstrate that the internal neural dynamics can
simultaneously renormalize the threshold of collective oscillatory
instability and its characteristic frequency. The first condition generalizes
the static collective instability criterion derived in Part I, whereas the
second expresses the self-consistent frequency renormalization generated by
recursive memory feedback. The collective oscillation frequency is therefore
not determined solely by the bare circulation frequency but also by the
dynamical organization of the complementary neural modes. These conditions
identify a candidate finite-frequency linear instability. As discussed in
Sec.~II, the occurrence of a Hopf bifurcation additionally requires an
appropriate crossing of the imaginary axis by a conjugate pair of poles and
the corresponding nonlinear nondegeneracy conditions. Away from the
instability threshold, the actual collective decay rates and oscillation
frequencies must be determined from the complex poles of the full
frequency-dependent response. The real part of the inverse response evaluated
at a real frequency should therefore not be identified directly with the
slowest collective decay rate.

\paragraph{Finite-frequency infrared organization.}

In the reciprocal relaxational theory developed in Part I, the infrared
behavior of the collective response is controlled by the organization of
slowly relaxing modes near $\lambda=0$. In the present nonequilibrium theory,
an additional spectral coordinate is introduced by the internal circulation
frequencies. Consequently, the infrared organization relevant to collective
oscillatory dynamics depends not only on the relaxation rates of the internal
modes but also on their frequency detunings relative to the collective
oscillation. Near a characteristic frequency $\Omega_c$, write
$\Omega=\Omega_c+\delta\Omega$ and $\delta\omega=\omega-\Omega_c$. The
retarded self-energy becomes
\begin{align}
&\boldsymbol{\Sigma}^R(\Omega_c+\delta\Omega) \nonumber\\
&\qquad= \int d\lambda\,d\delta\omega\, \frac{\boldsymbol{\rho}_{\Sigma}
(\lambda,\Omega_c+\delta\omega)} {\lambda+0^+-i(\delta\Omega-\delta\omega)}.
\label{eq:finite_frequency_infrared_self_energy}
\end{align}
The potentially singular spectral region is therefore characterized by
\begin{equation}
\lambda\rightarrow0^+,\qquad \delta\omega\rightarrow0.
\label{eq:resonant_infrared_sector}
\end{equation}
This region constitutes a resonant infrared sector centered at the collective
oscillation frequency rather than at zero laboratory-frame frequency. Its
contribution to the collective response is determined by the
coupling-weighted joint spectral density, rather than by the unweighted
accumulation of slow microscopic modes alone.

The physical meaning of this sector becomes particularly transparent in a
rotating representation. For a complex collective component, we introduce
\begin{equation}
\phi(t)=e^{-i\Omega_ct}\psi(t),
\label{eq:rotating_collective_frame}
\end{equation}
where $\psi(t)$ describes the slowly varying collective envelope. The memory
contribution transforms according to
\begin{align}
&\int_0^t ds\,K_{\Sigma}(t-s)\phi(s) \nonumber\\
&\qquad=e^{-i\Omega_ct} \int_0^t ds\,K_{\Sigma,c}(t-s)\psi(s),
\end{align}
with the rotating-frame memory kernel
\begin{equation}
K_{\Sigma,c}(t)=e^{i\Omega_ct}K_{\Sigma}(t).
\label{eq:rotating_frame_memory_kernel}
\end{equation}
For the scalar complex spectral representation, this kernel becomes
\begin{align}
K_{\Sigma,c}(t)={}& \Theta(t)\int d\lambda\,d\delta\omega\,
\rho_{\Sigma}^{(+)}(\lambda,\Omega_c+\delta\omega) \nonumber\\
&\times e^{-\lambda t-i\delta\omega t},
\label{eq:rotating_frame_spectral_kernel}
\end{align}
where $\rho_{\Sigma}^{(+)}$ denotes the spectral weight in the selected
complex collective channel. The corresponding self-energy satisfies
$\Sigma_{\rm rot}(z)=\Sigma(z-i\Omega_c)$, or $\Sigma_{\rm
rot}^R(\delta\Omega)=\Sigma^R(\Omega_c+\delta\Omega)$. The finite-frequency
infrared problem in the laboratory frame is thus transformed into a
low-frequency envelope problem in the rotating frame. In this representation,
the persistence of collective memory is governed by the interplay between
intrinsic relaxation and relative phase accumulation among the internal
modes.

\paragraph{Relaxation, frequency dispersion, and temporal persistence.}

To illustrate the influence of resonant spectral organization, we first
consider a controlled spectral model in which the memory weight near
$\Omega_c$ approximately factorizes,
\begin{equation}
\rho_{\Sigma}^{(+)}(\lambda,\Omega_c+\delta\omega)
\simeq w(\lambda)p(\delta\omega),
\end{equation}
where $w(\lambda)$ denotes the coupling-weighted relaxation spectrum and
$p(\delta\omega)$ is a normalized detuning distribution. This factorization
is introduced as a simplifying spectral assumption and is not required by the
general microscopic projection framework. The rotating-frame memory kernel
then factorizes as $K_{\Sigma,c}(t)\simeq K_{\rm rel}(t)F_{\rm det}(t)$, with
\begin{equation}
\begin{aligned}
K_{\rm rel}(t)&=\int d\lambda\,w(\lambda)e^{-\lambda t},\\
F_{\rm det}(t)&=\int d\delta\omega\, p(\delta\omega)e^{-i\delta\omega t}.
\end{aligned}
\end{equation}
The first factor describes the temporal persistence associated with intrinsic
relaxation, whereas the second describes the loss of coherent memory feedback
through the accumulation of relative phases.

If the relaxation weight exhibits the infrared scaling
\begin{equation}
w(\lambda)\sim C\lambda^{\beta},\qquad \beta>-1,
\end{equation}
then, in the gapless continuum limit,
\begin{equation}
K_{\rm rel}(t)\sim C\Gamma(1+\beta)t^{-(1+\beta)}.
\end{equation}
The long-time collective memory is nevertheless modified by the detuning
factor $F_{\rm det}(t)$. For example, a Gaussian detuning distribution,
\begin{equation}
p(\delta\omega)=\frac{1}{\sqrt{2\pi}\sigma_{\omega}}
\exp\left[-\frac{\delta\omega^2}{2\sigma_{\omega}^2}\right],
\end{equation}
gives
\begin{equation}
F_{\rm det}(t)=e^{-\sigma_{\omega}^2t^2/2}.
\end{equation}
Consequently,
\begin{equation}
K_{\Sigma,c}(t)\sim C\Gamma(1+\beta)t^{-(1+\beta)}
e^{-\sigma_{\omega}^2t^2/2}.
\label{eq:gaussian_detuning_memory_decay}
\end{equation}
This example demonstrates that slow relaxation alone does not guarantee
persistent oscillatory memory. A broad distribution of internal circulation
frequencies can suppress the collective memory through dephasing even when
the relaxation sector possesses an infrared accumulation of slow modes. The
temporal persistence of the collective memory therefore depends on the joint
spectral organization of relaxation and circulation.

A different regime arises when the frequency dispersion itself decreases
toward the relaxation infrared sector. To characterize this possibility, we
consider the conditional spectral distribution
\begin{equation}
\rho_{\Sigma}^{(+)}(\lambda,\Omega_c+\delta\omega)
\simeq \frac{C\lambda^{\beta}}{\sigma(\lambda)}
p_0\left(\frac{\delta\omega}{\sigma(\lambda)}\right).
\label{eq:correlated_resonant_spectral_density}
\end{equation}
Here $p_0$ is normalized and $\sigma(\lambda)=c_{\omega}\lambda^{\nu}$ with
$\nu>0$ and $c_{\omega}>0$. In this spectral model, the circulation
frequencies of increasingly slow modes become concentrated near the
collective oscillation frequency. The exponent $\nu$ characterizes the
relative scaling of the frequency dispersion and the intrinsic relaxation
rate. The rotating-frame memory kernel is then
\begin{align}
K_{\Sigma,c}(t)\simeq{}& C\int_0^{\Lambda}d\lambda\,
\lambda^{\beta}e^{-\lambda t}
\widehat{p}_0(c_{\omega}\lambda^{\nu}t),
\label{eq:correlated_resonant_memory_kernel}
\end{align}
where $\widehat{p}_0(k)=\int_{-\infty}^{\infty}dy\,p_0(y)e^{-iky}$.

Introducing the scaling variable $x=\lambda t$, we obtain
\begin{align}
K_{\Sigma,c}(t)\simeq{}& Ct^{-(1+\beta)}\int_0^{\Lambda t}dx\, x^{\beta}e^{-x}
\nonumber\\
&\times\widehat{p}_0(c_{\omega}x^{\nu}t^{1-\nu}).
\label{eq:resonant_memory_scaling}
\end{align}
The long-time behavior is controlled by $t^{1-\nu}$. The relaxation and
dephasing timescales are $\tau_{\rm rel}=1/\lambda$ and $\tau_{\rm det}\sim
1/(c_{\omega}\lambda^{\nu})$, respectively. Their ratio,
\begin{equation}
\frac{\tau_{\rm det}(\lambda)} {\tau_{\rm rel}(\lambda)}
\sim\frac{1}{c_{\omega}}\lambda^{1-\nu}.
\end{equation}
The exponent $\nu$ thus determines whether intrinsic relaxation or frequency
dispersion dominates the long-time memory dynamics.

For $\nu>1$, the frequency dispersion becomes asymptotically negligible on
the relaxation timescale. Since $\widehat{p}_0(0)=1$, the original
relaxational power law is recovered,
\begin{equation}
K_{\Sigma,c}(t)\sim C\Gamma(1+\beta)t^{-(1+\beta)}.
\end{equation}

For $\nu=1$, relaxation and frequency dispersion scale together, and the
memory kernel behaves as
\begin{equation}
K_{\Sigma,c}(t)\sim C\mathcal{A}_{\beta}(c_{\omega})t^{-(1+\beta)},
\end{equation}
where
\begin{equation}
\mathcal{A}_{\beta}(c_{\omega})= \int_0^{\infty}dx\,x^{\beta}e^{-x}
\widehat{p}_0(c_{\omega}x).
\end{equation}
The original temporal exponent is therefore retained, provided that the
resulting scaling integral is finite and nonzero, while its amplitude is
modified by the detuning distribution.

For $0<\nu<1$, the characteristic dephasing timescale becomes shorter than
the intrinsic relaxation timescale in the infrared limit. Frequency
dispersion can consequently introduce additional temporal suppression. For a
Gaussian conditional detuning distribution, for which
$\widehat{p}_0(k)=e^{-k^2/2}$, the memory kernel takes the form
\begin{align}
K_{\Sigma,c}(t)\simeq C\int_0^{\Lambda}d\lambda\,\lambda^{\beta}
\exp\left[-\lambda t -\frac{c_{\omega}^2}{2}\lambda^{2\nu}t^2\right].
\end{align}
Introducing the scaling variable $y=\lambda t^{1/\nu}$, we obtain
\begin{align}
K_{\Sigma,c}(t)\simeq{}& Ct^{-(1+\beta)/\nu}
\int_0^{\Lambda t^{1/\nu}}dy\,y^{\beta} \nonumber\\
&\times\exp\left[-yt^{1-1/\nu} -\frac{c_{\omega}^2}{2}y^{2\nu}\right].
\end{align}
Since $1-1/\nu<0$ in this regime, the intrinsic relaxation factor approaches
unity in the dominant scaling region at long times. Evaluating the remaining
integral gives
\begin{equation}
\begin{aligned}
K_{\Sigma,c}(t)\sim \frac{C}{2\nu}
\left(\frac{2}{c_{\omega}^{2}}\right)^{\frac{1+\beta}{2\nu}}
\Gamma\left(\frac{1+\beta}{2\nu}\right) t^{-\frac{1+\beta}{\nu}}.
\end{aligned}
\label{eq:detuning_dominated_power_law}
\end{equation}

For the Gaussian conditional model, the memory decay $K_{\Sigma,c}(t)\sim
t^{-\alpha_{\Sigma}}$ is summarized by
\begin{equation}
\alpha_{\Sigma}=
\begin{cases}
1+\beta, & \nu\geq1,\\[4pt] \dfrac{1+\beta}{\nu}, & 0<\nu<1.
\end{cases}
\end{equation}
For $\nu\geq1$, the narrowing of the frequency distribution is sufficiently
rapid to preserve the original relaxational power law. For $0<\nu<1$, the
frequency distribution still narrows toward the infrared sector, but not
sufficiently rapidly relative to the relaxation rate, resulting in a faster
algebraic decay of the collective memory.

These asymptotic results are obtained in the gapless continuum limit under
the specified coupling-weighted spectral assumptions. In finite microscopic
systems, or in systems possessing a positive minimum relaxation rate, the
corresponding power laws may instead describe an intermediate temporal
scaling regime. Moreover, the detuning-dominated exponent derived above is
specific to the Gaussian conditional model and need not hold for arbitrary
frequency distributions or general complex spectral weights. These controlled
spectral examples demonstrate that the persistence of oscillatory collective
memory is determined by the joint infrared organization of relaxation rates
and frequency detunings. In particular, the simultaneous accumulation of slow
relaxation modes and the narrowing of their frequency distribution may
preserve long-time oscillatory memory in the rotating frame. This mechanism
concerns the spectral organization of the linear memory response and should
be distinguished from nonlinear phase synchronization among dynamically
interacting neural modes.

\subsection{MSRJD formulation of the complex collective field}

We consider the microscopic stochastic dynamics
\begin{equation}
\begin{aligned}
\partial_t\mathbf{x}(t)=-L_J\mathbf{x}(t)
+\mathbf{F}_{\rm nl}(\mathbf{x})
+\mathbf{I}(t)+\boldsymbol{\eta}(t),
\end{aligned}
\label{eq:microscopic_stochastic_field_dynamics}
\end{equation}
with $L_J=L_0-JA_cP$. The Martin--Siggia--Rose--Janssen--de Dominicis (MSRJD)
representation provides a unified description of its response and
fluctuations \cite{tauber2014}. We assume additive zero-mean Gaussian white noise with
covariance
\begin{equation}
\left\langle \boldsymbol{\eta}(t)\boldsymbol{\eta}^T(t') \right\rangle
=2\mathsf{D}\delta(t-t'),
\label{eq:microscopic_noise_covariance}
\end{equation}
where $\mathsf{D}$ is a real symmetric positive semidefinite noise matrix.
Although the microscopic noise is temporally white, its spatial covariance
may contain correlations between different neural degrees of freedom.
Introducing the response field $\widetilde{\mathbf{x}}$ and integrating over
the Gaussian microscopic noise, we obtain the microscopic MSRJD action
\begin{align}
S_{\rm MSRJD}={}& \int dt\,\widetilde{\mathbf{x}}^{\,T}(t)
\left[\partial_t\mathbf{x}(t)+L_J\mathbf{x}(t) \right. \nonumber\\
&\left.\qquad -\mathbf{F}_{\rm nl}(\mathbf{x}(t))
-\mathbf{I}(t)\right] \nonumber\\
&-\int dt\,\widetilde{\mathbf{x}}^{\,T}(t)
\mathsf{D}\widetilde{\mathbf{x}}(t).
\label{eq:microscopic_msrjd_action}
\end{align}
We use the conventional response-field representation with the corresponding
imaginary integration contour and the statistical weight $\exp(-S_{\rm
MSRJD})$. The stochastic dynamics is interpreted in the It\^{o} convention,
for which the dynamical Jacobian is field independent. For additive noise,
the distinction between the It\^{o} and Stratonovich prescriptions does not
modify the drift equation.

The response field generates the dynamical response to an external
perturbation. In particular, the microscopic retarded propagator is given by
\begin{equation}
\begin{aligned}
G_{ij}^R(t,t')
=\frac{\delta\langle x_i(t)\rangle} {\delta I_j(t')}
=\left\langle x_i(t)\widetilde{x}_j(t') \right\rangle_c,
\end{aligned}
\end{equation}
where the subscript $c$ denotes a connected correlation function. The
physical fluctuation correlation is instead given by
\begin{equation}
C_{ij}(t,t') =\left\langle x_i(t)x_j(t')\right\rangle_c.
\end{equation}
The response and fluctuation functions therefore arise as distinct two-point
functions within the MSRJD formulation.

We decompose the microscopic field as in Sec.~III.A and the response field as
$\widetilde{\mathbf{x}}=E\widetilde{\boldsymbol{\phi}}+
\widetilde{\boldsymbol{\mathcal X}}$, with
$\widetilde{\boldsymbol{\phi}}=E^T\widetilde{\mathbf{x}}$ and
$\widetilde{\boldsymbol{\mathcal X}}=Q\widetilde{\mathbf{x}}$. Both
complementary fields are orthogonal to $E$. The projected noise covariance
matrices are defined by
\begin{align}
\mathsf{D}_{PP}&=E^T\mathsf{D}E,
& \mathsf{D}_{PQ}&=E^T\mathsf{D}Q, \\
\mathsf{D}_{QP}&=Q\mathsf{D}E,
& \mathsf{D}_{QQ}&=Q\mathsf{D}Q.
\end{align}
These matrices describe the direct collective fluctuations, the complementary
neural fluctuations, and their mutual cross-correlations. The geometric
orthogonality of the projected subspaces does not generally imply statistical
independence of their noise components.

For the linear reference dynamics, the projected MSRJD action becomes
\begin{align}
S_0={}& \int dt\,\widetilde{\boldsymbol{\phi}}^{\,T}
\left[(\partial_t+\mathsf{R}_P)\boldsymbol{\phi}
+L_{PQ}\boldsymbol{\mathcal X} -\mathbf{I}_P\right] \nonumber\\
&+\int dt\,\widetilde{\boldsymbol{\mathcal X}}^{\,T}
\left[(\partial_t+L_{QQ})\boldsymbol{\mathcal X}
+L_{QP}\boldsymbol{\phi} -\mathbf{I}_Q\right] \nonumber\\
&-\int dt\,\left[ \widetilde{\boldsymbol{\phi}}^{\,T}
\mathsf{D}_{PP}\widetilde{\boldsymbol{\phi}} \right.
+ \widetilde{\boldsymbol{\phi}}^{\,T}
\mathsf{D}_{PQ}\widetilde{\boldsymbol{\mathcal X}} \nonumber\\
&\qquad+ \widetilde{\boldsymbol{\mathcal X}}^{\,T}
\mathsf{D}_{QP}\widetilde{\boldsymbol{\phi}} \left.+
\widetilde{\boldsymbol{\mathcal X}}^{\,T}
\mathsf{D}_{QQ}\widetilde{\boldsymbol{\mathcal X}} \right],
\label{eq:projected_msrjd_action}
\end{align}
Here $\mathsf{R}_P$ is defined in
Eq.~(\ref{eq:bare_collective_restoring_matrix}).

Since the complementary reference dynamics is Gaussian, the internal fields
$\boldsymbol{\mathcal X}$ and $\widetilde{\boldsymbol{\mathcal X}}$ can be
integrated out exactly. The resulting Gaussian collective action is defined,
up to a field-independent normalization, by
\begin{equation}
\begin{aligned}
e^{-S_{\rm eff}^{(2)} [\boldsymbol{\phi},\widetilde{\boldsymbol{\phi}}]}
\propto \int\mathcal{D}\boldsymbol{\mathcal X}\,
\mathcal{D}\widetilde{\boldsymbol{\mathcal X}}\, e^{-S_0},
\end{aligned}
\end{equation}
where the functional integration is restricted to the complementary subspace.
For stable complementary dynamics, we take the initial time to the remote
past so that the homogeneous internal transients have decayed. Including the
effective nonlinear vertices separately, the resulting collective action may
be written as
\begin{align}
S_{\rm eff}={}& \int dt\,dt'\, \widetilde{\boldsymbol{\phi}}^{\,T}(t)
\boldsymbol{\Gamma}^R(t-t') \boldsymbol{\phi}(t') \nonumber\\
&-\int dt\,\widetilde{\boldsymbol{\phi}}^{\,T}(t)
\mathbf{I}_{\rm eff}(t) \nonumber\\
&-\frac{1}{2}\int dt\,dt'\, \widetilde{\boldsymbol{\phi}}^{\,T}(t)
\mathsf{N}_{\rm eff}(t-t') \widetilde{\boldsymbol{\phi}}(t') +S_{\rm nl},
\label{eq:effective_collective_msrjd_action}
\end{align}
where the retarded inverse collective propagator is
\begin{equation}
\begin{aligned}
\boldsymbol{\Gamma}^R(t-t')= \left[I_2\partial_t+\mathsf{R}_P\right]
\delta(t-t')-\mathsf{K}_{\Sigma}(t-t').
\end{aligned}
\label{eq:retarded_collective_vertex}
\end{equation}
The memory kernel $\mathsf{K}_{\Sigma}$ and the effective input
$\mathbf{I}_{\rm eff}$ are identical to those obtained from the microscopic
projection in Sec.~III.A.

The effective noise kernel is $\mathsf{N}_{\rm
eff}(t,t')=\langle\boldsymbol{\eta}_{\rm eff}(t)\boldsymbol{\eta}_{\rm
eff}^{T}(t')\rangle$. For the stationary preparation it depends only on the
time difference. At finite initial time, boundary contributions and possible
correlations with the initial collective state must be retained. The
nonlinear contribution $S_{\rm nl}$ vanishes in the Gaussian reference
theory. When nonlinear microscopic interactions are present, it represents
the additional effective collective vertices generated by the nonlinear
dynamics. These may include temporally nonlocal interactions, nonlinear
memory terms, and state-dependent or non-Gaussian effective fluctuations. The
quadratic response and noise kernels are exact for the linear reference
dynamics.

\paragraph{Effective noise generated by internal dynamics.}

With the Fourier convention $f(\Omega)=\int_{-\infty}^{\infty}dt\,e^{i\Omega
t}f(t)$, the retarded complementary propagator is
\begin{equation}
\mathsf{G}_Q^R(\Omega) =\left[-i\Omega I_Q+L_{QQ}\right]^{-1},
\label{eq:retarded_complementary_propagator}
\end{equation}
where the retarded prescription is understood. In the stationary limit, the
complementary neural field satisfies
\begin{align}
\boldsymbol{\mathcal X}(\Omega) =\mathsf{G}_Q^R(\Omega)\big[
-L_{QP}\boldsymbol{\phi}(\Omega) +\mathbf{I}_Q(\Omega)
+\boldsymbol{\eta}_Q(\Omega)\big].
\end{align}
Substitution into the collective equation gives the memory-dressed response
together with the effective input and noise. In particular, the effective
collective noise is given by
\begin{equation}
\begin{aligned}
\boldsymbol{\eta}_{\rm eff}(\Omega)= \boldsymbol{\eta}_P(\Omega)
-L_{PQ}\mathsf{G}_Q^R(\Omega) \boldsymbol{\eta}_Q(\Omega).
\end{aligned}
\label{eq:frequency_effective_noise}
\end{equation}
Define the noise-transfer operator
$\mathsf{H}(\Omega)=L_{PQ}\mathsf{G}_Q^R(\Omega)$.

The projected microscopic noise correlations in frequency space satisfy
\begin{equation}
\begin{aligned}
\left\langle \boldsymbol{\eta}_a(\Omega) \boldsymbol{\eta}_b^\dagger(\Omega')
\right\rangle
= 2\pi\delta(\Omega-\Omega')\,2\mathsf{D}_{ab},
\end{aligned}
\end{equation}
where $a,b\in\{P,Q\}$. Defining the effective noise spectrum through
\begin{equation}
\begin{aligned}
\left\langle \boldsymbol{\eta}_{\rm eff}(\Omega)
\boldsymbol{\eta}_{\rm eff}^\dagger(\Omega') \right\rangle
= 2\pi\delta(\Omega-\Omega') \mathsf{N}_{\rm eff}(\Omega),
\end{aligned}
\end{equation}
we obtain
\begin{equation}
\begin{aligned}
\mathsf{N}_{\rm eff}(\Omega)=2\big[
&\mathsf{D}_{PP} +\mathsf{H}(\Omega)\mathsf{D}_{QQ}
\mathsf{H}^{\dagger}(\Omega)\\
&-\mathsf{D}_{PQ}\mathsf{H}^{\dagger}(\Omega)
-\mathsf{H}(\Omega)\mathsf{D}_{QP} \big].
\end{aligned}
\label{eq:effective_noise_spectrum}
\end{equation}
The first term describes direct collective fluctuations, whereas the second
term represents fluctuations transmitted through the complementary neural
dynamics. The remaining terms originate from cross-correlations between the
microscopic noise components in the collective and complementary sectors.

The covariance positivity of the effective noise becomes explicit by
introducing the projected covariance matrix
\begin{equation}
\mathsf{D}_{\rm proj}=
\begin{pmatrix}
\mathsf{D}_{PP}&\mathsf{D}_{PQ}\\
\mathsf{D}_{QP}&\mathsf{D}_{QQ}
\end{pmatrix},
\end{equation}
and $\mathsf{T}_{\eta}(\Omega)=(I_2,\,-\mathsf{H}(\Omega))$.
Equation~(\ref{eq:effective_noise_spectrum}) can then be expressed in the
compact form
\begin{equation}
\mathsf{N}_{\rm eff}(\Omega) =2\mathsf{T}_{\eta}(\Omega) \mathsf{D}_{\rm proj}
\mathsf{T}_{\eta}^{\dagger}(\Omega).
\label{eq:effective_noise_covariance_positivity}
\end{equation}
Since $\mathsf{D}_{\rm proj}$ is positive semidefinite, the effective noise
spectrum is Hermitian and positive semidefinite at every frequency. Reality
implies $\mathsf{N}_{\rm eff}(-\Omega)=\mathsf{N}_{\rm eff}(\Omega)^*$. For
statistically independent projected noise components,
$\mathsf{D}_{PQ}=\mathsf{D}_{QP}=0$, and
\begin{align}
\mathsf{N}_{\rm eff}(\Omega)={}& 2\mathsf{D}_{PP} \nonumber\\
&+2L_{PQ}\mathsf{G}_Q^R(\Omega) \mathsf{D}_{QQ}
\mathsf{G}_Q^A(\Omega)L_{PQ}^T,
\label{eq:independent_effective_noise_spectrum}
\end{align}
where $\mathsf{G}_Q^A=(\mathsf{G}_Q^R)^\dagger$.

Even when the microscopic noise is temporally white, the effective collective
noise is generally colored because it is filtered through the internal
relaxation and circulation modes. Consequently, the spectral organization of
the complementary neural dynamics is reflected not only in the collective
memory kernel but also in the temporal correlations of the effective
collective fluctuations.

\paragraph{Gaussian collective response and fluctuations.}

The retarded inverse collective propagator in frequency space is
\begin{equation}
\boldsymbol{\Gamma}^R(\Omega) =-i\Omega I_2+\mathsf{R}_P
-\boldsymbol{\Sigma}^R(\Omega).
\label{eq:frequency_collective_vertex}
\end{equation}
In the absence of external driving, the Gaussian collective action therefore
becomes
\begin{align}
S_{\rm eff}^{(2)}={}& \int\frac{d\Omega}{2\pi}\,
\widetilde{\boldsymbol{\phi}}^{\,T}(-\Omega) \boldsymbol{\Gamma}^R(\Omega)
\boldsymbol{\phi}(\Omega) \nonumber\\
&-\frac{1}{2}\int\frac{d\Omega}{2\pi}\,
\widetilde{\boldsymbol{\phi}}^{\,T}(-\Omega) \mathsf{N}_{\rm eff}(\Omega)
\widetilde{\boldsymbol{\phi}}(\Omega).
\label{eq:gaussian_collective_action}
\end{align}

Introducing
$\boldsymbol{\Phi}=(\boldsymbol{\phi}^{T},
\widetilde{\boldsymbol{\phi}}^{T})^T$,
the quadratic action may be expressed as
\begin{equation}
S_{\rm eff}^{(2)} =\frac{1}{2}\int\frac{d\Omega}{2\pi}\,
\boldsymbol{\Phi}^{T}(-\Omega) \boldsymbol{\mathcal M}(\Omega)
\boldsymbol{\Phi}(\Omega),
\end{equation}
where the Gaussian two-point vertex is
\begin{equation}
\boldsymbol{\mathcal M}(\Omega)=
\begin{pmatrix}
0&\boldsymbol{\Gamma}^A(\Omega)\\
\boldsymbol{\Gamma}^R(\Omega)& -\mathsf{N}_{\rm eff}(\Omega)
\end{pmatrix}.
\label{eq:gaussian_collective_vertex_matrix}
\end{equation}
Here $\boldsymbol{\Gamma}^A=(\boldsymbol{\Gamma}^R)^\dagger$ and
$\mathsf{G}_{P,J}^{R,A}=[\boldsymbol{\Gamma}^{R,A}]^{-1}$. The inverse of the
Gaussian vertex matrix gives the collective two-point functions,
\begin{equation}
\boldsymbol{\mathcal M}^{-1}(\Omega)=
\begin{pmatrix}
\mathsf{G}_{P,J}^R \mathsf{N}_{\rm eff}\mathsf{G}_{P,J}^A
&\mathsf{G}_{P,J}^R\\
\mathsf{G}_{P,J}^A&0
\end{pmatrix},
\label{eq:gaussian_collective_correlation_matrix}
\end{equation}
where the common frequency argument has been suppressed. The off-diagonal
components describe the retarded and advanced responses, whereas the
upper-left component describes the physical collective fluctuations.

For stable stationary Gaussian dynamics, the collective fluctuation spectrum
is defined by
\begin{equation}
\begin{aligned}
\left\langle \delta\boldsymbol{\phi}(\Omega)
\delta\boldsymbol{\phi}^{\dagger}(\Omega') \right\rangle
= 2\pi\delta(\Omega-\Omega') \mathsf{C}_{\phi}(\Omega).
\end{aligned}
\end{equation}
It follows from the Gaussian correlation matrix that
\begin{equation}
\mathsf{C}_{\phi}(\Omega) =\mathsf{G}_{P,J}^R(\Omega)
\mathsf{N}_{\rm eff}(\Omega) \mathsf{G}_{P,J}^A(\Omega).
\label{eq:collective_fluctuation_spectrum}
\end{equation}
The same result follows directly from
$\delta\boldsymbol{\phi}=\mathsf{G}_{P,J}^R\boldsymbol{\eta}_{\rm eff}$. The
intensive order parameter $\mathbf{m}=\sqrt{A_c/N}\,\boldsymbol{\phi}$ has
spectrum $\mathsf{C}_m=(A_c/N)\mathsf{C}_{\phi}$. Using the collective
susceptibility $\boldsymbol{\chi}_J^R=A_c\mathsf{G}_{P,J}^R$, we obtain
\begin{equation}
\mathsf{C}_m(\Omega) =\frac{1}{NA_c} \boldsymbol{\chi}_J^R(\Omega)
\mathsf{N}_{\rm eff}(\Omega) \boldsymbol{\chi}_J^A(\Omega),
\label{eq:nonequilibrium_collective_fluctuations}
\end{equation}
where $\boldsymbol{\chi}_J^A=(\boldsymbol{\chi}_J^R)^\dagger$. The collective
fluctuation spectrum is thus determined jointly by the memory-dressed
susceptibility and the effective noise generated by the microscopic neural
dynamics.

\paragraph{Nonequilibrium response and fluctuations.}

In the reciprocal equilibrium formulation of Part I, the collective response
and fluctuations were related through the fluctuation--dissipation theorem.
Such a relation cannot generally be assumed for nonreciprocal neural
dynamics. In particular, $\boldsymbol{\Sigma}^R=L_{PQ}\mathsf{G}_Q^R L_{QP}$
depends on recursive excitation and feedback, whereas $\mathsf{N}_{\rm eff}$
also depends on the microscopic noise covariance. In a unidirectional system
with $L_{QP}=0$ and $L_{PQ}\neq0$, the collective field does not excite the
complementary modes, so $\boldsymbol{\Sigma}^R=0$. Nevertheless, the
internally transmitted noise component
\begin{equation}
\begin{aligned}
\mathsf{N}_{\rm int}(\Omega) =2L_{PQ}\mathsf{G}_Q^R(\Omega)
\mathsf{D}_{QQ}\mathsf{G}_Q^A(\Omega)L_{PQ}^T
\end{aligned}
\end{equation}
may remain nonzero. Temporally correlated collective fluctuations may
therefore be generated by the internal neural dynamics even in the absence of
recursive memory feedback.

Conversely, a nonvanishing memory self-energy may exist in the absence of
microscopic fluctuations in the complementary sector. The response and noise
kernels must therefore be treated as distinct components of the general
nonequilibrium effective theory, subject to causality, reality, and
covariance positivity. Although both kernels originate from the same
underlying microscopic dynamics, no universal equilibrium relation between
them is imposed in the present formulation.

\paragraph{Recovery of the equilibrium fluctuation--dissipation relation.}

Consider the equilibrium limit with unit mobility, $L_0=L_0^T$ and
$\mathsf{D}=TI_N$, where $k_B=1$ and $L_J$ is positive definite. Then
$L_{QP}=L_{PQ}^T$, and the projected noise covariances are
\begin{align}
\mathsf{D}_{PP}&=TI_2,
& \mathsf{D}_{QQ}&=TI_Q, \\
\mathsf{D}_{PQ}&=0,
& \mathsf{D}_{QP}&=0.
\end{align}
The effective noise spectrum becomes
\begin{equation}
\begin{aligned}
\mathsf{N}_{\rm eff}(\Omega) =2T\big[
I_2+L_{PQ}\mathsf{G}_Q^R(\Omega)
\mathsf{G}_Q^A(\Omega)L_{QP} \big].
\end{aligned}
\end{equation}

For the symmetric complementary operator $L_{QQ}$, the retarded and advanced
propagators satisfy
\begin{equation}
\frac{\mathsf{G}_Q^R(\Omega) -\mathsf{G}_Q^A(\Omega)}{2i}
=\Omega\mathsf{G}_Q^R(\Omega) \mathsf{G}_Q^A(\Omega).
\end{equation}
Consequently,
\begin{equation}
\begin{aligned}
\operatorname{Im}\boldsymbol{\Sigma}^R(\Omega)
=\Omega L_{PQ}\mathsf{G}_Q^R(\Omega)
\mathsf{G}_Q^A(\Omega)L_{QP},
\end{aligned}
\end{equation}
where $\operatorname{Im}\mathsf{A}=(\mathsf{A}-\mathsf{A}^{\dagger})/(2i)$
denotes the Hermitian imaginary part. The equilibrium effective noise
spectrum therefore satisfies
\begin{equation}
\mathsf{N}_{\rm eff}(\Omega) =2T\left[ I_2+ \frac{\operatorname{Im}
\boldsymbol{\Sigma}^R(\Omega)}{\Omega} \right].
\label{eq:equilibrium_effective_noise_fdt}
\end{equation}
Equivalently, in terms of the inverse collective propagator,
\begin{equation}
\mathsf{N}_{\rm eff}(\Omega) =-\frac{2T}{\Omega}
\operatorname{Im}\boldsymbol{\Gamma}^R(\Omega).
\end{equation}

Using the matrix identity
\begin{equation}
\begin{aligned}
\operatorname{Im}\mathsf{G}_{P,J}^R =-\mathsf{G}_{P,J}^R
\left(\operatorname{Im}\boldsymbol{\Gamma}^R\right) \mathsf{G}_{P,J}^A,
\end{aligned}
\end{equation}
Eq.~(\ref{eq:collective_fluctuation_spectrum}) reduces to
\begin{equation}
\mathsf{C}_{\phi}(\Omega) =\frac{2T}{\Omega}
\operatorname{Im}\mathsf{G}_{P,J}^R(\Omega).
\label{eq:equilibrium_collective_fdt}
\end{equation}
For the intensive collective order parameter and its thermodynamically
conjugate source, this relation becomes
\begin{equation}
N\mathsf{C}_m(\Omega) =\frac{2T}{\Omega}
\operatorname{Im}\boldsymbol{\chi}_J^R(\Omega).
\label{eq:intensive_collective_fdt}
\end{equation}
The zero-frequency expressions are understood through their corresponding
continuous limits.

\paragraph{Collective fluctuation spectra and oscillatory order.}

Equation~(\ref{eq:collective_fluctuation_spectrum}) provides a connection
between the memory-dressed collective response and physically observable
fluctuation spectra. In particular, peaks in the collective power spectrum
may originate from weakly damped collective poles, resonant internal
feedback, or frequency-dependent effective noise. These mechanisms need not
be accompanied by the formation of a self-sustained collective oscillation.
Even when all collective poles remain in the stable half-plane, the effective
noise can continuously excite weakly damped oscillatory modes and thereby
generate pronounced spectral peaks. The observation of a spectral peak alone
is therefore insufficient to establish nonlinear oscillatory order. The
distinction between noise-driven oscillatory fluctuations and self-sustained
collective oscillations requires an analysis of the collective stability,
nonlinear amplitude saturation, and phase dynamics.

\subsection{Nonlinear memory-dressed complex field equation}

For the complex collective field $\phi=\phi_1+i\phi_2$, a closed scalar
description requires rotational symmetry or a justified complex amplitude
reduction near a generic Hopf instability. For a general nonreciprocal
microscopic system, the effective collective dynamics may also contain terms
coupling $\phi$ and $\phi^*$. Such terms are absent in the rotationally
invariant model considered below, or may be eliminated to leading order
through an appropriate normal-form reduction.

We first consider a controlled microscopic model in which the complementary
dynamics remains linear while the leading nonlinear interaction acts
exclusively within the collective subspace. The rotationally invariant cubic
nonlinearity is taken as
\begin{align}
\mathbf{F}_P(\boldsymbol{\phi}) =
-u(\boldsymbol{\phi}^{T}\boldsymbol{\phi}) \boldsymbol{\phi}
-v(\boldsymbol{\phi}^{T}\boldsymbol{\phi}) \mathsf{J}_2\boldsymbol{\phi},
\label{eq:complex_collective_cubic_nonlinearity}
\end{align}
where $u>0$ and $v$ are real. In complex notation, $F_{\rm
nl}(\phi)=-(u+iv)|\phi|^2\phi$. The real coefficient $u$ provides radial
saturation, while $v$ gives an amplitude-dependent frequency shift. Since
$\boldsymbol{\phi}^{T}\mathsf{J}_2\boldsymbol{\phi}=0$, the nonlinear
contribution to the squared collective amplitude satisfies
\begin{equation}
\left. \frac{1}{2}\partial_t|\phi|^2 \right|_{\rm nl} = -u|\phi|^4.
\end{equation}
The reactive nonlinear term therefore changes the instantaneous phase
rotation without directly changing the collective amplitude.

When the nonlinearity is restricted to the collective sector,
Eq.~(\ref{eq:linear_internal_sector}) remains valid and the complementary
field can still be eliminated exactly, without changing the memory kernel.
Under the rotational symmetry conditions established above, the resulting
nonlinear collective equation is
\begin{equation}
\begin{aligned}
\partial_t\phi(t) ={}& (a-i\Omega_0)\phi(t)
-(u+iv)|\phi(t)|^2\phi(t) \\
&+\int_0^t ds\, K_{\Sigma}(t-s)\phi(s) \\
&+I_{\rm eff}(t)+\eta_{\rm eff}(t),
\end{aligned}
\label{eq:nonlinear_memory_dressed_complex_field}
\end{equation}
where $a=JA_c-r_0$ is the bare collective growth parameter. The complex
memory term retains the microscopic relaxation and circulation spectra and
their recursive coupling weights rather than introducing an independent
phenomenological delay. For a general nonlinear microscopic neural system,
the elimination of the complementary degrees of freedom generates additional
nonlinear memory terms and effective stochastic vertices.
Equation~(\ref{eq:nonlinear_memory_dressed_complex_field}) should then be
understood as a leading effective description retaining the linear memory
kernel and the local cubic collective nonlinearity. The validity of this
truncation depends on the microscopic nonlinearities and the dynamical regime
under consideration.

\paragraph{Spatially distributed collective dynamics.}

To investigate spatial phase organization, we extend the complex
collective field to a spatially resolved description
$\phi(\mathbf{r},t)$, allowing spatial variations in its amplitude
and phase. This extension requires a spatially resolved
coarse-graining of the microscopic neural dynamics and cannot be
obtained from the projection onto a single global two-dimensional
collective subspace alone.

For a homogeneous isotropic reference system admitting a regular
long-wavelength expansion, the leading instantaneous spatial
coupling is $(D_R+iD_I)\nabla^2\phi$, or
$-(D_R+iD_I)q^2\phi_{\mathbf{q}}$ for a spatial Fourier component.
For $D_R>0$, the dissipative coupling suppresses spatial variations
of the collective field, whereas the reactive coupling generates
a wave-vector-dependent phase rotation.

More generally, the elimination of spatially distributed internal neural
modes produces a spatiotemporal memory kernel. For a translationally
invariant reference system, the resulting memory contribution can be written
as
\begin{align}
\mathcal{M}_{\Sigma}(\mathbf{r},t) = \int_0^t ds\int d^dr'\,
K_{\Sigma}(\mathbf{r}-\mathbf{r}',t-s)
\phi(\mathbf{r}',s).
\label{eq:spatiotemporal_collective_memory}
\end{align}
This contribution describes the feedback of past collective configurations at
different spatial locations through the internal neural dynamics. The memory
kernel therefore encodes not only temporal persistence but also internally
mediated interactions between spatially separated collective channels.

The nonlinear spatial collective equation takes the form
\begin{align}
\partial_t\phi(\mathbf{r},t) ={}& (a-i\Omega_0)\phi -(u+iv)|\phi|^2\phi
\nonumber\\
&+(D_R+iD_I)\nabla^2\phi
+\mathcal{M}_{\Sigma}(\mathbf{r},t) \nonumber\\
&+I_{\rm eff}(\mathbf{r},t) +\eta_{\rm eff}(\mathbf{r},t).
\label{eq:spatiotemporal_complex_collective_field}
\end{align}
In the spatially local approximation
$K_{\Sigma}(\mathbf{r},t)\simeq\delta^{(d)}(\mathbf{r})K_{\Sigma}(t)$, this
reduces to
\begin{equation}
\begin{aligned}
\partial_t\phi ={}& (a-i\Omega_0)\phi -(u+iv)|\phi|^2\phi \\
&+(D_R+iD_I)\nabla^2\phi
+\int_0^t ds\, K_{\Sigma}(t-s)\phi(\mathbf{r},s) \\
&+I_{\rm eff}+\eta_{\rm eff}.
\end{aligned}
\label{eq:memory_dressed_complex_ginzburg_landau}
\end{equation}
Equation~(\ref{eq:memory_dressed_complex_ginzburg_landau}) constitutes a
memory-dressed complex Ginzburg--Landau-type equation for the collective
neural field. In the absence of the memory kernel, its deterministic part
reduces to the conventional local complex amplitude equation. The present
formulation retains the explicit temporal feedback generated by the internal
neural degrees of freedom.

The spatiotemporal formulation in
Eq.~(\ref{eq:spatiotemporal_complex_collective_field}) is more general.
Spatially local memory can modify the temporal phase response, whereas
spatially nonlocal memory can additionally contribute through the wave-vector
dependence of the collective self-energy. This distinction is important when
separating memory-induced temporal persistence from the renormalization of
spatial phase stiffness.

\paragraph{Amplitude and phase representation.}

Writing $\phi(\mathbf r,t)=A(\mathbf r,t)e^{i\theta(\mathbf r,t)}$ with
$A\geq0$, the temporal derivative is $\partial_t\phi=e^{i\theta}(\partial_t
A+iA\partial_t\theta)$ and the Laplacian is
\begin{align}
\nabla^2\phi ={}& e^{i\theta} \big[ \nabla^2A-A(\nabla\theta)^2 \nonumber\\
&\qquad +i\left( 2\nabla A\cdot\nabla\theta +A\nabla^2\theta \right) \big].
\end{align}
For the complex memory kernel of Eq.~(\ref{eq:scalar_complex_memory_kernel}),
define the temporal phase difference $\Delta\theta(t,s)=\theta(\mathbf
r,s)-\theta(\mathbf r,t)$. The memory contribution in the instantaneous phase
frame becomes
\begin{align}
&e^{-i\theta(\mathbf{r},t)} \int_0^t ds\, K_{\Sigma}(t-s)\phi(\mathbf{r},s)
\nonumber\\
&\qquad= \int_0^t ds\,A(\mathbf{r},s)
\left[ K_d(t-s)+iK_c(t-s) \right] \nonumber\\
&\qquad\quad\times e^{i\Delta\theta(t,s)}.
\label{eq:memory_in_instantaneous_phase_frame}
\end{align}

Separating the real and imaginary parts, we obtain the collective amplitude
equation
\begin{equation}
\begin{aligned}
\partial_tA ={}& aA-uA^3
+D_R \left[ \nabla^2A-A(\nabla\theta)^2 \right] \\
&-D_I \left[ 2\nabla A\cdot\nabla\theta +A\nabla^2\theta \right]
+\mathcal{M}_A+I_A+\eta_A,
\end{aligned}
\label{eq:memory_dressed_amplitude_equation}
\end{equation}
and the collective phase equation
\begin{equation}
\begin{aligned}
A\partial_t\theta ={}& -\Omega_0A-vA^3
+D_I \left[ \nabla^2A-A(\nabla\theta)^2 \right] \\
&+D_R \left[ 2\nabla A\cdot\nabla\theta +A\nabla^2\theta \right] \\
&+\mathcal{M}_{\theta} +I_{\theta}+\eta_{\theta}.
\end{aligned}
\label{eq:memory_dressed_phase_equation}
\end{equation}
The amplitude memory contribution is
\begin{align}
\mathcal{M}_A(\mathbf{r},t) ={}& \int_0^t ds\,A(\mathbf{r},s) \nonumber\\
&\times \big[ K_d(t-s)\cos\Delta\theta(t,s) \nonumber\\
&\qquad -K_c(t-s)\sin\Delta\theta(t,s) \big],
\label{eq:amplitude_memory_contribution}
\end{align}
whereas the phase memory contribution is
\begin{align}
\mathcal{M}_{\theta}(\mathbf{r},t) ={}& \int_0^t ds\,A(\mathbf{r},s)
\nonumber\\
&\times \big[ K_d(t-s)\sin\Delta\theta(t,s) \nonumber\\
&\qquad +K_c(t-s)\cos\Delta\theta(t,s) \big].
\label{eq:phase_memory_contribution}
\end{align}

The projected driving and noise satisfy $I_A+iI_{\theta}=e^{-i\theta}I_{\rm
eff}$ and $\eta_A+i\eta_{\theta}=e^{-i\theta}\eta_{\rm eff}$. The
amplitude--phase equations above describe the deterministic drift and are
directly applicable to sufficiently regular forcing or to a Stratonovich
representation. When temporally white noise is retained in an It\^{o}
stochastic equation, the transformation to polar coordinates generates
additional noise-induced drift terms. The phase representation is also
restricted to regions where $A>0$.

The spatial term $-D_RA(\nabla\theta)^2$ suppresses the amplitude in regions
with phase gradients when $D_R>0$. Conversely, the frequency shift $-vA^2$
converts amplitude variations into phase variations. The internal memory
introduces an additional and intrinsically history-dependent coupling between
amplitude and phase. Equations~(\ref{eq:amplitude_memory_contribution}) and
(\ref{eq:phase_memory_contribution}) demonstrate that the collective memory
depends explicitly on the relative phase between the present and past
collective configurations.

In particular, even a purely real memory kernel contributes to the phase
dynamics through the sine of the temporal phase difference. Conversely, the
imaginary component of the memory kernel contributes to both the amplitude
and phase sectors. For a positive real memory contribution, past collective
configurations aligned with the instantaneous collective phase enhance the
amplitude, whereas oppositely aligned configurations suppress it.
Configurations in quadrature with the instantaneous collective field
contribute instead to its phase rotation. The net feedback is determined by
the integration over the complete weighted collective history. The memory
feedback therefore cannot generally be separated into independent amplitude
and phase corrections.

\paragraph{Self-consistent collective oscillatory state.}

We now consider a spatially homogeneous deterministic collective state in the
absence of external driving. Assuming that the memory integral admits a
finite stationary oscillatory limit, we seek a solution of the form
\begin{equation}
\phi_0(t) = A_0e^{-i\Omega_ct+i\theta_0},
\label{eq:memory_dressed_oscillatory_state}
\end{equation}
where $A_0>0$ and $\Omega_c$ denote the collective oscillation amplitude and
frequency, respectively. The stationary oscillatory description corresponds
to a collective state with an established memory history, or to the long-time
limit after the initial transients have decayed. For spatially nonlocal
memory the homogeneous state selects $K_{\Sigma}(\mathbf q=0,t)=\int
d^dr\,K_{\Sigma}(\mathbf r,t)$, denoted below simply by $K_{\Sigma}(t)$.

For the stationary oscillatory solution, the memory contribution becomes
\begin{align}
&\int_0^{\infty}d\tau\, K_{\Sigma}(\tau)\phi_0(t-\tau) \nonumber\\
&\qquad= \phi_0(t) \int_0^{\infty}d\tau\, K_{\Sigma}(\tau)e^{i\Omega_c\tau}
\nonumber\\
&\qquad= \Sigma^R(\Omega_c)\phi_0(t).
\end{align}
Here, the retarded self-energy is assumed to possess a finite value at the
collective oscillation frequency. Substitution into
Eq.~(\ref{eq:nonlinear_memory_dressed_complex_field}) gives
\begin{align}
-i\Omega_c ={}& a-i\Omega_0 -(u+iv)A_0^2 +\Sigma^R(\Omega_c).
\label{eq:nonlinear_oscillation_self_consistency}
\end{align}
Separating real and imaginary parts of $\Sigma^R(\Omega_c)$ gives
\begin{align}
uA_0^2
&= a+\Sigma'(\Omega_c),
\label{eq:memory_dressed_oscillation_amplitude}\\
\Omega_c
&= \Omega_0+vA_0^2-\Sigma''(\Omega_c).
\label{eq:nonlinear_memory_dressed_frequency}
\end{align}
These conditions determine a candidate oscillatory state: the amplitude
saturates the memory-renormalized growth, while the intrinsic, nonlinear, and
memory-induced frequency shifts must be determined self-consistently.

Eliminating the collective amplitude gives the equivalent frequency condition
\begin{align}
\Omega_c ={}& \Omega_0 +\frac{v}{u} \left[ a+\Sigma'(\Omega_c) \right]
-\Sigma''(\Omega_c),
\label{eq:self_consistent_collective_frequency}
\end{align}
subject to $a+\Sigma'(\Omega_c)>0$. Through the spectral representation of
the self-energy derived in Sec.~III.B, the relaxation and circulation spectra
of the internal neural modes therefore enter directly into the nonlinear
collective oscillation conditions. In particular, the weighted internal modes
near the collective oscillation frequency can contribute strongly to both
collective amplitude formation and frequency renormalization. The static
ordering condition of Part I thus generalizes to a condition involving the
self-consistently evaluated finite-frequency self-energy.

The existence of a positive solution for $A_0^2$ does not by itself guarantee
the stability of the oscillatory state. Multiple self-consistent oscillation
frequencies may also exist because of the frequency dependence of the
self-energy. The stability of each solution must be established by analyzing
amplitude and phase perturbations around the corresponding collective state,
including the full frequency dependence of the memory kernel. Without memory,
$A_0^2=a/u$ and $\Omega_c=\Omega_0+va/u$ for $a>0$, recovering the
Stuart--Landau solution when $\Omega_c\neq0$. The limit $A_0\to0$ recovers
Eqs.~(\ref{eq:memory_dressed_hopf_amplitude_condition}) and
(\ref{eq:memory_dressed_hopf_frequency_condition}). A continuous onset of
stable collective oscillations additionally requires the appropriate
eigenvalue crossing and nonlinear stability conditions.

\paragraph{Collective phase dynamics in the rotating frame.}

Using the rotating-frame transformation of
Eq.~(\ref{eq:rotating_collective_frame}), now with spatial dependence, the
spatially local equation becomes
\begin{align}
\partial_t\psi ={}& \left[ a+i(\Omega_c-\Omega_0) \right]\psi
-(u+iv)|\psi|^2\psi \nonumber\\
&+(D_R+iD_I)\nabla^2\psi
+\int_0^t ds\, K_{\Sigma,c}(t-s)\psi(\mathbf{r},s) \nonumber\\
&+I_c+\eta_c,
\label{eq:rotating_frame_complex_collective_equation}
\end{align}
where $I_c=e^{i\Omega_ct}I_{\rm eff}$ and $\eta_c=e^{i\Omega_ct}\eta_{\rm
eff}$. For a spatially nonlocal kernel the same transformation gives
$K_{\Sigma,c}(\mathbf r,t)=e^{i\Omega_ct}K_{\Sigma}(\mathbf r,t)$ without
changing its spatial structure. As in Sec.~III.C, $\Sigma_{\rm
rot}(z)=\Sigma(z-i\Omega_c)$, so the resonant infrared sector controls slow
envelope dynamics when its coupling weights remain appreciable.

With stationary memory history, the homogeneous state
$\psi_0=A_0e^{i\theta_0}$ satisfies
\begin{equation}
b-(u+iv)A_0^2+\Sigma_{\rm rot}(0)=0,
\label{eq:rotating_frame_stationary_condition}
\end{equation}
where $b=a+i(\Omega_c-\Omega_0)$ and the self-energy is evaluated in the
homogeneous collective channel. Without explicit phase-symmetry-breaking
terms or external driving, the deterministic equation is invariant under
$\psi\to e^{i\vartheta}\psi$. The stochastic theory has the same symmetry if
its effective noise statistics are rotation invariant. The arbitrary phase
$\theta_0$ therefore labels a continuous family of equivalent rotating-frame
configurations. This continuous degeneracy implies the existence of a neutral
collective phase direction.

Consider a uniform infinitesimal phase deformation
$\delta\psi=i\psi_0\delta\theta$, with $\delta\theta$ independent of space
and time. The linear variation of the cubic nonlinear term is
\begin{equation}
\delta(|\psi|^2\psi) = 2A_0^2\delta\psi+\psi_0^2\delta\psi^*.
\end{equation}
For the pure phase deformation this reduces to
$\delta(|\psi|^2\psi)=A_0^2\delta\psi$. Consequently, the linearized
deterministic equation for a uniform phase deformation with the corresponding
stationary memory history becomes
\begin{align}
\partial_t\delta\psi = \big[ b-(u+iv)A_0^2
+\Sigma_{\rm rot}(0) \big]\delta\psi =0,
\label{eq:neutral_collective_phase_mode}
\end{align}
where the last equality follows directly from
Eq.~(\ref{eq:rotating_frame_stationary_condition}). The neutral phase mode is
therefore a direct consequence of the continuous phase symmetry and the
self-consistent collective oscillatory state, rather than an independently
introduced dynamical degree of freedom.

More generally, expanding $\psi(\mathbf r,t)=[A_0+\delta A(\mathbf
r,t)]e^{i[\theta_0+\delta\theta(\mathbf r,t)]}$ to linear order gives
\begin{equation}
\delta\psi(\mathbf r,t) = e^{i\theta_0} \left[ \delta A(\mathbf r,t)
+iA_0\delta\theta(\mathbf r,t) \right].
\label{eq:collective_amplitude_phase_fluctuations}
\end{equation}
For a stable collective oscillatory state, amplitude perturbations are
restored, whereas a uniform global phase deformation remains neutral in the
absence of explicit symmetry breaking. The existence of this neutral phase
direction does not, however, establish the stability of spatially nonuniform
phase fluctuations or the existence of a positive spatial phase stiffness.
The temporal and spatial dynamics of the collective phase mode are modified
by the internal memory feedback and by its coupling to collective amplitude
fluctuations. Their determination requires the frequency- and
wave-vector-dependent response around the self-consistent oscillatory state.

\begin{figure}[t]
\centering
\paperfigure[scale=0.56, trim=0.4cm 1.0cm 0cm 0cm]{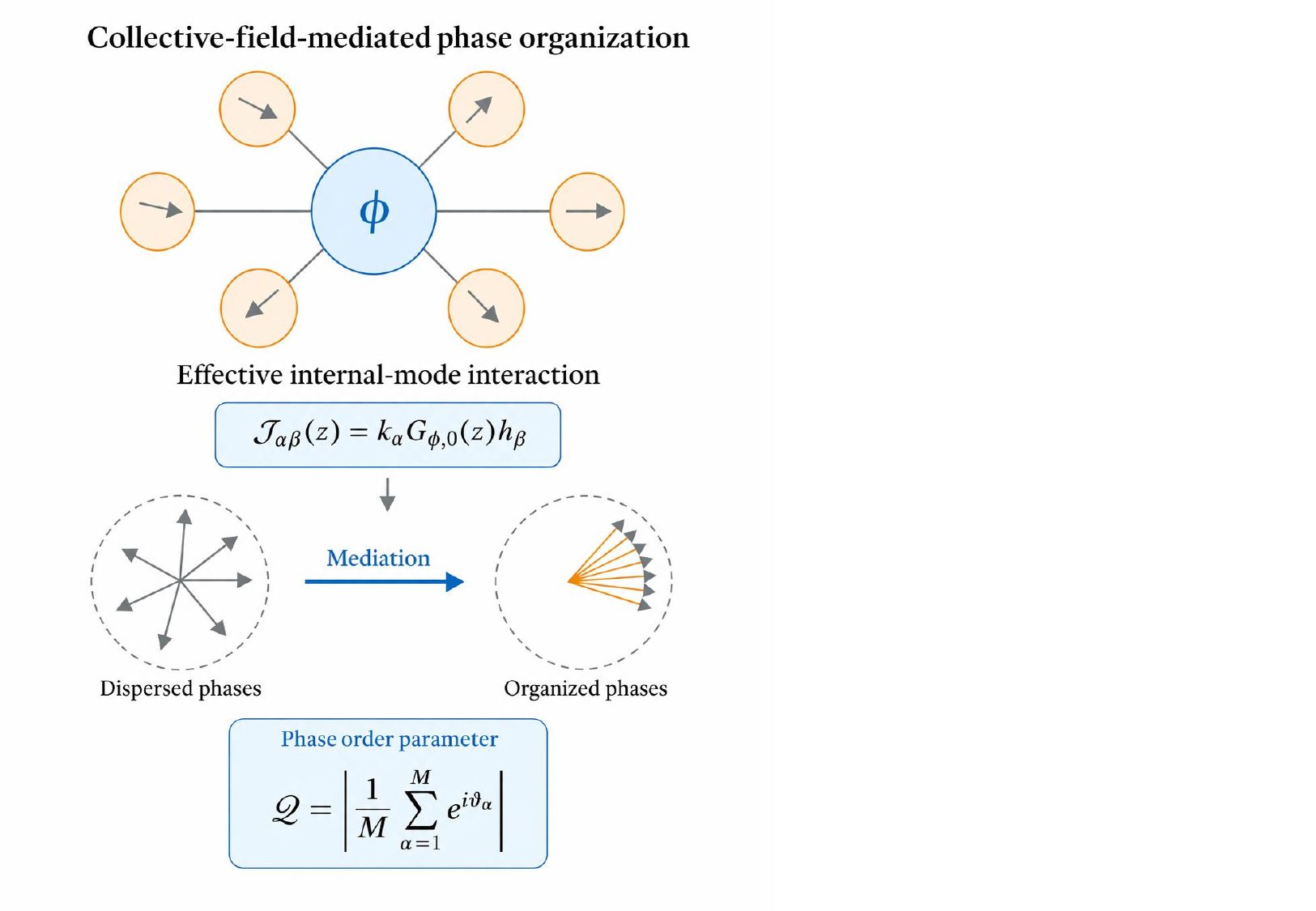}
\caption{Collective-field-mediated phase organization.
Internal oscillatory modes are dynamically coupled through
the complex collective field $\phi$, which generates
frequency-dependent effective interactions
$\mathcal{J}_{\alpha\beta}(z)$ among the internal modes.
These interactions depend on the excitation and feedback
coefficients and the collective propagator.
Under appropriate dynamical conditions, the mediated
interactions organize initially dispersed internal phases
into a coherent phase configuration.
The illustrated phase configurations are schematic.}
\label{fig:collective_phase_organization}
\end{figure}

%==============================================
\section{Collective Field-Mediated Phase Organization}
%==============================================

We investigate how collective field-mediated interactions
organize the phases of internal neural modes and give rise
to coherent oscillatory dynamics, as schematically
illustrated in Fig.~\ref{fig:collective_phase_organization}.

\subsection{Coupled amplitude and phase dynamics}

In the complex-linear channel representation of Sec.~III, retaining the
internal modes explicitly gives the coupled dynamical equations
\begin{align}
\partial_t\phi(t)
={}&(a-i\Omega_0)\phi(t)-(u+iv)|\phi(t)|^2\phi(t)
\nonumber\\
&+\sum_{\alpha}h_{\alpha}X_{\alpha}(t)+F_{\phi}(t),
\label{eq:retained_collective_dynamics}
\\
\partial_tX_{\alpha}(t)
={}&-(\lambda_{\alpha}+i\omega_{\alpha})X_{\alpha}(t)
+k_{\alpha}\phi(t)+F_{\alpha}(t),
\label{eq:retained_internal_dynamics}
\end{align}
where $h_{\alpha}$ and $k_{\alpha}$ denote the complex feedback and
excitation coefficients, respectively. The terms $F_{\phi}$ and $F_{\alpha}$
represent external driving and fluctuations acting on the collective and
internal degrees of freedom. The internal modes are represented by
independent complex coordinates, without separately counting their conjugate
partners in the underlying real microscopic representation. The coefficients
$h_{\alpha}$ and $k_{\alpha}$ correspond to the scalar complex-channel
representation of the incoming and outgoing coupling operators introduced in
Sec.~III. In a general nonreciprocal system, these coefficients need not be
equal or related by complex conjugation. The present complex-linear
formulation assumes that conjugate-mixing terms are absent by symmetry or can
be neglected within an appropriate resonant-channel approximation.

Eliminating the internal modes gives the memory kernel of Sec.~III,
\begin{equation}
K_{\Sigma}(t) = \Theta(t)\sum_{\alpha}h_{\alpha}k_{\alpha}
e^{-(\lambda_{\alpha}+i\omega_{\alpha})t},
\end{equation}
with initial-condition and driving contributions included in the effective
collective forcing. Retaining the same internal modes explicitly requires no
additional memory convolution.

We introduce the amplitude--phase representation
\begin{equation}
\phi(t)=A(t)e^{i\theta(t)},\qquad
X_{\alpha}(t)=A_{\alpha}(t)e^{i\vartheta_{\alpha}(t)}.
\label{eq:collective_internal_polar_representation}
\end{equation}
Here $A$ and $\theta$ describe the collective amplitude and phase, while
$A_{\alpha}$ and $\vartheta_{\alpha}$ describe the internal mode. The polar
representation requires nonzero amplitudes and a consistent modal phase
convention. We use $\nu_{\alpha}=-\omega_{\alpha}$, consistent with
$X_{\alpha}(t)\propto e^{-(\lambda_{\alpha}+i\omega_{\alpha})t}$, and write
$h_{\alpha}=|h_{\alpha}|e^{i\gamma_{\alpha}}$ and
$k_{\alpha}=|k_{\alpha}|e^{i\zeta_{\alpha}}$, where $\gamma_{\alpha}$ and
$\zeta_{\alpha}$ denote the phase shifts associated with the feedback and
excitation processes, respectively. Substituting these representations into
Eqs.~(\ref{eq:retained_collective_dynamics}) and
(\ref{eq:retained_internal_dynamics}), and separating the real and imaginary
components, we obtain the collective amplitude and phase equations,
\begin{align}
\partial_tA ={}&aA-uA^3 \nonumber\\
&+\sum_{\alpha}|h_{\alpha}|A_{\alpha}
\cos(\vartheta_{\alpha}-\theta+\gamma_{\alpha}) +F_A,
\label{eq:coupled_collective_amplitude}
\\
A\partial_t\theta ={}&-\Omega_0A-vA^3 \nonumber\\
&+\sum_{\alpha}|h_{\alpha}|A_{\alpha}
\sin(\vartheta_{\alpha}-\theta+\gamma_{\alpha}) +F_{\theta},
\label{eq:coupled_collective_phase}
\end{align}
where $F_A+iF_{\theta}=e^{-i\theta}F_{\phi}$.

The corresponding internal amplitude and phase equations are
\begin{align}
\partial_tA_{\alpha} ={}&-\lambda_{\alpha}A_{\alpha}
+|k_{\alpha}|A \cos(\theta-\vartheta_{\alpha}+\zeta_{\alpha}) \nonumber\\
&+F_{\alpha,A},
\label{eq:coupled_internal_amplitude}
\end{align}
and
\begin{equation}
\begin{aligned}
\partial_t\vartheta_{\alpha} ={}&\nu_{\alpha}
+\frac{|k_{\alpha}|A}{A_{\alpha}}
\sin(\theta-\vartheta_{\alpha}+\zeta_{\alpha}) \\
&+\frac{F_{\alpha,\theta}}{A_{\alpha}}.
\end{aligned}
\label{eq:coupled_internal_phase}
\end{equation}
The internal driving components satisfy
$F_{\alpha,A}+iF_{\alpha,\theta}=e^{-i\vartheta_{\alpha}}F_{\alpha}$. These
amplitude--phase equations are understood for deterministic or temporally
regular stochastic driving. For ideal white-noise forcing, the polar
transformation is interpreted in the Stratonovich convention, or the
corresponding noise-induced drift terms must be included in the It\^{o}
representation.

The cosine terms govern radial growth or suppression, whereas the sine terms
modify angular velocities. The collective amplitude and phase respond to the
entire internal mode population through
Eqs.~(\ref{eq:coupled_collective_amplitude}) and
(\ref{eq:coupled_collective_phase}). In the nonreciprocal case, the
excitation and feedback phase shifts need not coincide; the complete
recursive coupling structure determines the collective and internal dynamics.

\paragraph{Reciprocal real-coupling limit.}

Consider $h_{\alpha}=k_{\alpha}=g_{\alpha}\in\mathbb{R}$. Reciprocity here
refers only to collective--internal coupling: intrinsic circulation
frequencies may remain nonzero, and detailed balance need not hold.
Neglecting external driving and fluctuations, the coupled amplitude equations
reduce to
\begin{align}
\partial_tA ={}&aA-uA^3
+\sum_{\alpha}g_{\alpha}A_{\alpha} \cos(\vartheta_{\alpha}-\theta),
\label{eq:real_coupling_collective_amplitude}
\\
\partial_tA_{\alpha} ={}&-\lambda_{\alpha}A_{\alpha}
+g_{\alpha}A\cos(\theta-\vartheta_{\alpha}).
\label{eq:real_coupling_internal_amplitude}
\end{align}
The corresponding phase equations become
\begin{align}
\partial_t\theta ={}&-\Omega_0-vA^2
+\frac{1}{A}\sum_{\alpha}g_{\alpha}A_{\alpha}
\sin(\vartheta_{\alpha}-\theta),
\label{eq:real_coupling_collective_phase}
\\
\partial_t\vartheta_{\alpha} ={}&\nu_{\alpha}
+g_{\alpha}\frac{A}{A_{\alpha}} \sin(\theta-\vartheta_{\alpha}).
\label{eq:real_coupling_internal_phase}
\end{align}

For $\Delta_{\alpha}=\vartheta_{\alpha}-\theta$, we obtain
\begin{equation}
\partial_t\Delta_{\alpha} = \nu_{\alpha}-\partial_t\theta
-g_{\alpha}\frac{A}{A_{\alpha}}\sin\Delta_{\alpha}.
\label{eq:relative_phase_dynamics}
\end{equation}
Substituting the collective phase equation into this expression gives the
self-consistent relative phase dynamics,
\begin{equation}
\begin{aligned}
\partial_t\Delta_{\alpha} ={}&\nu_{\alpha}+\Omega_0+vA^2
-g_{\alpha}\frac{A}{A_{\alpha}}\sin\Delta_{\alpha} \\
&-\frac{1}{A}\sum_{\beta} g_{\beta}A_{\beta}\sin\Delta_{\beta}.
\end{aligned}
\label{eq:self_consistent_relative_phase_dynamics}
\end{equation}
The sum over $\beta$ couples each relative phase to the entire mode
population through the dynamical collective phase, rather than an externally
imposed reference.

\paragraph{Elementary phase-locking mechanism.}

To isolate the elementary phase-locking mechanism, we consider a prescribed
collective oscillation with constant angular velocity
$\nu_c=\partial_t\theta$ and approximately constant amplitudes. The relative
phase equation then reduces to
\begin{equation}
\partial_t\Delta_{\alpha} = \nu_{\alpha}-\nu_c
-\kappa_{\alpha}\sin\Delta_{\alpha},
\end{equation}
with $\kappa_{\alpha}=g_{\alpha}A/A_{\alpha}$. A stationary phase satisfies
$\nu_{\alpha}-\nu_c=\kappa_{\alpha}\sin\Delta_{\alpha}^{*}$. For nonzero
$\kappa_{\alpha}$, such a stationary solution exists when
\begin{equation}
|\nu_{\alpha}-\nu_c|\leq|\kappa_{\alpha}|.
\label{eq:single_mode_phase_locking_condition}
\end{equation}
Linearizing around the stationary phase gives
\begin{equation}
\partial_t\delta\Delta_{\alpha} = -\kappa_{\alpha}\cos\Delta_{\alpha}^{*}
\,\delta\Delta_{\alpha}.
\end{equation}
The stationary phase is stable within the fixed-amplitude approximation if
$\kappa_{\alpha}\cos\Delta_{\alpha}^{*}>0$. For $\kappa_{\alpha}>0$, the
stable branch satisfies $\cos\Delta_{\alpha}^{*}>0$, whereas the linear
phase-restoring rate vanishes at the locking boundary.

This condition describes the elementary phase-locking mechanism in the
fixed-amplitude approximation. In the full coupled dynamics, however, the
amplitudes and the collective frequency are themselves determined by the
recursive interaction among the collective field and the internal modes. In
particular, the stable internal modes are not assumed to be autonomous
limit-cycle oscillators. Their amplitudes may instead be sustained by
collective feedback or neural driving, and the effective phase-coupling
coefficient $\kappa_{\alpha}$ is generally time dependent. The locking
condition must therefore be supplemented by amplitude self-consistency and
stability, and should not be interpreted as a universal synchronization
threshold for the full coupled system.

\subsection{Non-Markovian phase interaction mediated by the collective field}

Eliminating the collective field rather than the internal modes generalizes
the field-mediated structural interaction of Part II to complex dynamics. We
first consider the linear collective reference dynamics,
\begin{equation}
\partial_t\phi(t) = -(r+i\Omega_0)\phi(t) +\sum_{\beta}h_{\beta}X_{\beta}(t)
+F_{\phi}(t),
\label{eq:linear_collective_mediator}
\end{equation}
where $r=r_0-JA_c=-a$. Since all internal modes are retained explicitly,
their recursive feedback is not included as an additional memory term in the
collective equation. The bare collective propagator, before dressing by the
internal degrees of freedom, is defined by
\begin{equation}
G_{\phi,0}(z) = \frac{1}{z+r+i\Omega_0}.
\label{eq:bare_collective_mediator_propagator}
\end{equation}

The Laplace transform of Eq.~(\ref{eq:linear_collective_mediator}) gives
\begin{equation}
\phi(z) = G_{\phi,0}(z) \left[ \sum_{\beta}h_{\beta}X_{\beta}(z)
+F_{\phi}(z)+\phi(0) \right].
\label{eq:collective_mediator_solution}
\end{equation}
Substituting Eq.~(\ref{eq:collective_mediator_solution}) into the
Laplace-transformed internal equation yields
\begin{align}
&(z+\lambda_{\alpha}+i\omega_{\alpha})X_{\alpha}(z) \nonumber\\
&\qquad= \sum_{\beta} \mathcal{J}_{\alpha\beta}(z)X_{\beta}(z)
+F_{\alpha}^{\rm eff}(z),
\label{eq:effective_complex_internal_response}
\end{align}
where
\begin{equation}
\mathcal{J}_{\alpha\beta}(z) = k_{\alpha}G_{\phi,0}(z)h_{\beta} =
\frac{k_{\alpha}h_{\beta}} {z+r+i\Omega_0}
\label{eq:complex_field_mediated_interaction}
\end{equation}
is the collective field-mediated interaction between internal modes, and the
effective driving term is given by
\begin{align}
F_{\alpha}^{\rm eff}(z) ={}&X_{\alpha}(0)+F_{\alpha}(z) \nonumber\\
&+k_{\alpha}G_{\phi,0}(z) \left[F_{\phi}(z)+\phi(0)\right].
\end{align}
An internal mode $\beta$ excites the collective channel through $h_{\beta}$,
and the propagated excitation acts on mode $\alpha$ through $k_{\alpha}$.
This process requires no additional direct coupling between the reference
eigenmodes.

For a stable bare collective mediator, $r>0$, the retarded interaction is
obtained through the analytic continuation $z\rightarrow 0^+-i\Omega$,
\begin{equation}
\mathcal{J}_{\alpha\beta}^{R}(\Omega) =
k_{\alpha}G_{\phi,0}^{R}(\Omega)h_{\beta},
\label{eq:retarded_field_mediated_phase_interaction}
\end{equation}
where $G_{\phi,0}^{R}(\Omega)=[r-i(\Omega-\Omega_0)]^{-1}$. For real
reciprocal couplings, the real and imaginary parts of
$\mathcal{J}_{\alpha\beta}^{R}=g_{\alpha}g_{\beta}/[r-i(\Omega-\Omega_0)]$
are
\begin{align}
\operatorname{Re}\mathcal{J}_{\alpha\beta}^{R}(\Omega)
&= \frac{g_{\alpha}g_{\beta}r} {r^2+(\Omega-\Omega_0)^2}, \\
\operatorname{Im}\mathcal{J}_{\alpha\beta}^{R}(\Omega)
&= \frac{g_{\alpha}g_{\beta}(\Omega-\Omega_0)} {r^2+(\Omega-\Omega_0)^2}.
\end{align}
Consequently, even purely real reciprocal coupling coefficients generate a
complex, frequency-dependent effective interaction through the dynamical
propagation of the collective field. Complex coupling coefficients are
therefore not required for the emergence of retarded phase interactions. With
the intensive susceptibility normalization $\chi_{\phi,0}^R=A_cG_{\phi,0}^R$,
the interaction is
$\mathcal{J}_{\alpha\beta}^R=k_{\alpha}h_{\beta}\chi_{\phi,0}^R/A_c$.

\paragraph{Collective dressing of the internal response.}

The diagonal bare internal propagator has elements
$[\mathsf{G}_0(z)]_{\alpha\beta}=
\delta_{\alpha\beta}/(z+\lambda_{\alpha}+i\omega_{\alpha})$. The effective
internal equation becomes
\begin{equation}
\left[ \mathsf{G}_0^{-1}(z) -\boldsymbol{\mathcal{J}}(z) \right]\mathbf{X}(z)
= \mathbf{F}_{\rm eff}(z).
\end{equation}
The dressed internal propagator is therefore
\begin{equation}
\mathsf{G}(z) = \left[ \mathsf{G}_0^{-1}(z) -\boldsymbol{\mathcal{J}}(z)
\right]^{-1},
\label{eq:phase_sector_dressed_internal_propagator}
\end{equation}
Here $\boldsymbol{\mathcal{J}}=\mathbf{k}G_{\phi,0}\mathbf{h}^{T}$, with
$\mathbf{k}$ and $\mathbf{h}$ collecting the excitation and feedback
coefficients. Its rank is at most one at each frequency in the single
complex-channel representation, irrespective of the number of modes.

Applying the Woodbury matrix identity to
Eq.~(\ref{eq:phase_sector_dressed_internal_propagator}), we obtain
\begin{align}
\mathsf{G}(z) ={}&\mathsf{G}_0(z) +\mathsf{G}_0(z)\mathbf{k} \nonumber\\
&\times \left[ G_{\phi,0}^{-1}(z) -\mathbf{h}^{T}\mathsf{G}_0(z)\mathbf{k}
\right]^{-1}\times\mathbf{h}^{T}\mathsf{G}_0(z).
\end{align}
The recursive feedback of the internal modes generates the collective
self-energy
\begin{equation}
\begin{aligned}
\Sigma(z)
= \mathbf{h}^{T}\mathsf{G}_0(z)\mathbf{k}
= \sum_{\alpha} \frac{h_{\alpha}k_{\alpha}}
{z+\lambda_{\alpha}+i\omega_{\alpha}},
\end{aligned}
\label{eq:collective_self_energy_from_internal_response}
\end{equation}
so that the fully dressed collective propagator becomes
\begin{equation}
\begin{aligned}
G_{\phi,J}(z)
&= \left[G_{\phi,0}^{-1}(z)-\Sigma(z)\right]^{-1} \\
&= \frac{1}{z+r+i\Omega_0-\Sigma(z)}.
\end{aligned}
\label{eq:full_collective_response_from_partial}
\end{equation}

This is precisely the memory-dressed collective propagator derived in
Sec.~III by eliminating the internal degrees of freedom. The dressed internal
propagator can consequently be expressed as
\begin{equation}
\begin{aligned}
\mathsf{G}(z) ={}&\mathsf{G}_0(z)
+\mathsf{G}_0(z)\mathbf{k} G_{\phi,J}(z) \mathbf{h}^{T}\mathsf{G}_0(z).
\end{aligned}
\label{eq:complex_collective_structural_dressing}
\end{equation}
For real reciprocal coupling, $\mathbf{k}=\mathbf{h}=\mathbf{g}$.
Equation~(\ref{eq:complex_collective_structural_dressing}) generalizes the
structural dressing relation of Part II. The correction
$\Delta\mathsf{G}_{\rm
coll}=\mathsf{G}_0\mathbf{k}G_{\phi,J}\mathbf{h}^T\mathsf{G}_0$ has elements
\begin{equation}
[\Delta\mathsf{G}_{\rm coll}(z)]_{\alpha\beta} =
\frac{k_{\alpha}G_{\phi,J}(z)h_{\beta}} {(z+\lambda_{\alpha}+i\omega_{\alpha})
(z+\lambda_{\beta}+i\omega_{\beta})}.
\end{equation}

It is important to distinguish the irreducible field-mediated interaction in
Eq.~(\ref{eq:complex_field_mediated_interaction}) from the fully resummed
response correction in Eq.~(\ref{eq:complex_collective_structural_dressing}).
The former contains the bare collective propagator $G_{\phi,0}$, whereas the
latter contains the fully dressed collective propagator $G_{\phi,J}$. Using
the fully dressed propagator as the irreducible interaction while retaining
the same internal modes explicitly would count their recursive feedback more
than once.

\paragraph{Non-Markovian phase interaction.}

Transforming the bare collective propagator back to the time domain gives
$G_{\phi,0}(t)=\Theta(t)e^{-(r+i\Omega_0)t}$. The corresponding
field-mediated interaction kernel is
\begin{equation}
\begin{aligned}
\mathcal{J}_{\alpha\beta}(t)
= k_{\alpha}G_{\phi,0}(t)h_{\beta}
= \Theta(t)k_{\alpha}h_{\beta} e^{-(r+i\Omega_0)t}.
\end{aligned}
\label{eq:time_domain_field_mediated_interaction}
\end{equation}
The effective internal mode equation in the time domain becomes
\begin{align}
\partial_tX_{\alpha}(t) ={}&-(\lambda_{\alpha}+i\omega_{\alpha})X_{\alpha}(t)
\nonumber\\
&+\sum_{\beta}\int_0^t ds\, \mathcal{J}_{\alpha\beta}(t-s)X_{\beta}(s)
+\mathcal{F}_{\alpha}(t),
\label{eq:nonmarkovian_internal_interaction}
\end{align}
where
\begin{align}
\mathcal{F}_{\alpha}(t) ={}&F_{\alpha}(t) +k_{\alpha}G_{\phi,0}(t)\phi(0)
\nonumber\\
&+k_{\alpha}\int_0^t ds\, G_{\phi,0}(t-s)F_{\phi}(s).
\end{align}
The initial condition of each internal mode is imposed separately through
$X_{\alpha}(0)$. Elimination of the collective field thus transforms the
original coupled dynamics into a non-Markovian interaction among the internal
degrees of freedom, in which the present state of each internal mode depends
on the past states of all modes coupled to the collective field.

Substituting the amplitude--phase representation
$X_{\alpha}(t)=A_{\alpha}(t)e^{i\vartheta_{\alpha}(t)}$ into
Eq.~(\ref{eq:nonmarkovian_internal_interaction}) and multiplying by
$e^{-i\vartheta_{\alpha}(t)}$, we obtain
\begin{align}
&\partial_tA_{\alpha}(t) +iA_{\alpha}(t)\partial_t\vartheta_{\alpha}(t)
\nonumber\\
&=-(\lambda_{\alpha}+i\omega_{\alpha})A_{\alpha}(t)
+\sum_{\beta}\int_0^t ds\,A_{\beta}(s) \mathcal{J}_{\alpha\beta}(t-s)
\nonumber\\
&\qquad\quad\times e^{i[\vartheta_{\beta}(s)-\vartheta_{\alpha}(t)]}
+e^{-i\vartheta_{\alpha}(t)} \mathcal{F}_{\alpha}(t).
\end{align}
Separating the real and imaginary parts yields the internal amplitude
equation
\begin{align}
\partial_tA_{\alpha}(t) ={}&-\lambda_{\alpha}A_{\alpha}(t)
+\sum_{\beta}\int_0^t ds\,A_{\beta}(s) \nonumber\\
&\quad\times\operatorname{Re}\Big[ \mathcal{J}_{\alpha\beta}(t-s)
e^{i[\vartheta_{\beta}(s)-\vartheta_{\alpha}(t)]} \Big]
\nonumber\\
&\quad+\mathcal{F}_{\alpha,A}(t),
\label{eq:nonmarkovian_internal_amplitude}
\end{align}
and the corresponding phase equation
\begin{equation}
\begin{aligned}
\partial_t\vartheta_{\alpha}(t) ={}&\nu_{\alpha}
+\frac{\mathcal{F}_{\alpha,\theta}(t)} {A_{\alpha}(t)}
+\sum_{\beta}\int_0^t ds\, \frac{A_{\beta}(s)}{A_{\alpha}(t)} \\
&\quad\times\operatorname{Im}\Big[ \mathcal{J}_{\alpha\beta}(t-s)
e^{i[\vartheta_{\beta}(s)-\vartheta_{\alpha}(t)]} \Big].
\end{aligned}
\label{eq:nonmarkovian_field_mediated_phase_equation}
\end{equation}
Here $\nu_{\alpha}=-\omega_{\alpha}$ and
$\mathcal{F}_{\alpha,A}+i\mathcal{F}_{\alpha,\theta}=
e^{-i\vartheta_{\alpha}}\mathcal{F}_{\alpha}$.

These polar equations apply for nonzero mode amplitudes and regular forcing,
or for stochastic dynamics interpreted in the Stratonovich sense. For It\^{o}
white-noise dynamics, the corresponding noise-induced drift terms must also
be included.

Writing the interaction kernel in polar form,
$\mathcal{J}_{\alpha\beta}(\tau) =|\mathcal{J}_{\alpha\beta}(\tau)|
e^{i\delta_{\alpha\beta}(\tau)}$, the phase equation becomes
\begin{align}
\partial_t\vartheta_{\alpha}(t) ={}&\nu_{\alpha}
+\frac{\mathcal{F}_{\alpha,\theta}(t)} {A_{\alpha}(t)} \nonumber\\
&+\sum_{\beta}\int_0^t ds\, \frac{A_{\beta}(s)}{A_{\alpha}(t)}
|\mathcal{J}_{\alpha\beta}(t-s)| \nonumber\\
&\quad\times\sin\big[ \vartheta_{\beta}(s)-\vartheta_{\alpha}(t)
+\delta_{\alpha\beta}(t-s) \big].
\label{eq:retarded_phase_lag_equation}
\end{align}
The present angular velocity therefore depends on past amplitudes and phases
through the retarded collective propagator.

In the real reciprocal coupling limit, the interaction kernel becomes
$\mathcal{J}_{\alpha\beta}(\tau)
=\Theta(\tau)g_{\alpha}g_{\beta}e^{-r\tau}e^{-i\Omega_0\tau}$. In the absence
of effective driving, the corresponding non-Markovian amplitude and phase
equations reduce to
\begin{align}
\partial_tA_{\alpha}(t) ={}&-\lambda_{\alpha}A_{\alpha}(t) \nonumber\\
&+\sum_{\beta}g_{\alpha}g_{\beta} \int_0^t ds\,e^{-r(t-s)}A_{\beta}(s)
\nonumber\\
&\quad\times\cos\big[ \vartheta_{\beta}(s)-\vartheta_{\alpha}(t)
-\Omega_0(t-s) \big],
\label{eq:real_coupling_nonmarkovian_amplitude}
\end{align}
and
\begin{equation}
\begin{aligned}
\partial_t\vartheta_{\alpha}(t) ={}&\nu_{\alpha}
+\sum_{\beta}g_{\alpha}g_{\beta} \int_0^t ds\,e^{-r(t-s)}
\frac{A_{\beta}(s)}{A_{\alpha}(t)} \\
&\quad\times\sin\big[ \vartheta_{\beta}(s)-\vartheta_{\alpha}(t)
-\Omega_0(t-s) \big].
\end{aligned}
\label{eq:real_coupling_nonmarkovian_phase}
\end{equation}
The absence of effective driving assumes vanishing external forcing and
either a vanishing initial collective field or the decay of its transient
contribution. These equations demonstrate that real reciprocal coupling
coefficients are sufficient to generate non-Markovian amplitude and phase
interactions. In particular, the intrinsic circulation of the collective
field generates the additional dynamical phase shift $-\Omega_0(t-s)$. For
$\Omega_0=0$ and $r>0$, the interaction kernel reduces to
$\mathcal{J}_{\alpha\beta}(t) =\Theta(t)g_{\alpha}g_{\beta}e^{-rt}$,
recovering the linear field-mediated phase interaction derived in our earlier
formulation of Cognitive Field Theory \cite{cft_chae}.

Although the irreducible interaction kernel has an exponential temporal form
in the present linear reference model, the fully resummed internal response
contains the entire spectrum of collective memory feedback through
$G_{\phi,J}$. The temporal structure of the full response is therefore not
restricted to a single relaxation time. This distinction is essential for
understanding how a common collective channel can mediate temporally extended
interactions among a broad population of internal modes.

\paragraph{Field-mediated interaction in the nonlinear ordered state.}

In a nonlinear oscillatory ordered state, collective amplitude and phase
fluctuations generally mix. Consider the self-consistent state
$\phi_0(t)=A_0e^{-i\Omega_ct}$ of Sec.~III. With $\psi=e^{i\Omega_ct}\phi$
and $Y_{\alpha}=e^{i\Omega_ct}X_{\alpha}$, the coupled dynamics becomes
\begin{align}
\partial_t\psi ={}&b\psi-c|\psi|^2\psi +\sum_{\beta}h_{\beta}Y_{\beta}
+F_{\psi}, \\
\partial_tY_{\alpha} ={}&-\left[\lambda_{\alpha}
+i(\omega_{\alpha}-\Omega_c)\right]Y_{\alpha}
+k_{\alpha}\psi+F_{Y,\alpha},
\end{align}
where $b=a+i(\Omega_c-\Omega_0)$ and $c=u+iv$. The rotating-frame driving
terms are $F_{\psi}=e^{i\Omega_ct}F_{\phi}$ and
$F_{Y,\alpha}=e^{i\Omega_ct}F_{\alpha}$. In the absence of driving, the
stationary internal configurations associated with the collective state
$\psi_0$ are
\begin{equation}
Y_{\alpha,0} = \frac{k_{\alpha}\psi_0}
{\lambda_{\alpha}+i(\omega_{\alpha}-\Omega_c)}.
\end{equation}

We now expand around the stationary configuration, $\psi=\psi_0+\delta\psi$
and $Y_{\alpha}=Y_{\alpha,0}+\delta Y_{\alpha}$. The cubic nonlinear term
generates the linear variation
\begin{equation}
\delta\left(|\psi|^2\psi\right) = 2|\psi_0|^2\delta\psi +\psi_0^2\delta\psi^*.
\end{equation}
The linearized collective equation is therefore
\begin{align}
\partial_t\delta\psi ={}& \left(b-2c|\psi_0|^2\right)\delta\psi
-c\psi_0^2\delta\psi^* \nonumber\\
&+\sum_{\beta}h_{\beta}\delta Y_{\beta} +\delta F_{\psi}.
\end{align}
The appearance of $\delta\psi^*$ demonstrates that the collective fluctuation
dynamics is generally not closed in a single complex component. We therefore
introduce the doubled fluctuation variables
\begin{equation}
\delta\boldsymbol{\Psi} =
\begin{pmatrix}
\delta\psi\\
\delta\psi^*
\end{pmatrix},
\qquad \delta\mathbf{Y}_{\alpha} =
\begin{pmatrix}
\delta Y_{\alpha}\\
\delta Y_{\alpha}^*
\end{pmatrix}.
\end{equation}
The bare inverse collective fluctuation propagator in the ordered state is
given by
\begin{equation}
\mathsf{G}_{\phi,0,\rm ord}^{-1}(z) =
\begin{pmatrix}
z-b+2c|\psi_0|^2 & c\psi_0^2\\
c^*(\psi_0^*)^2 & z-b^*+2c^*|\psi_0|^2
\end{pmatrix}.
\label{eq:bare_ordered_collective_matrix_propagator}
\end{equation}
Here the term \textit{bare} refers to the response before resummation of the
internal fluctuation feedback, whereas the reference configuration $\psi_0$
itself is the self-consistent memory-dressed collective state.

The excitation and feedback matrices in the doubled fluctuation basis are
\begin{equation}
\mathsf{C}_{\alpha} =
\begin{pmatrix}
k_{\alpha}&0\\
0&k_{\alpha}^*
\end{pmatrix},
\qquad \mathsf{H}_{\beta} =
\begin{pmatrix}
h_{\beta}&0\\
0&h_{\beta}^*
\end{pmatrix}.
\end{equation}
Eliminating the collective fluctuation field generates the ordered-state
interaction between internal fluctuation modes,
\begin{equation}
\boldsymbol{\mathcal{J}}_{\alpha\beta,\rm ord}(z) = \mathsf{C}_{\alpha}
\mathsf{G}_{\phi,0,\rm ord}(z) \mathsf{H}_{\beta}.
\label{eq:ordered_phase_mediated_interaction}
\end{equation}
For real reciprocal coupling, $\mathsf{C}_{\alpha}=g_{\alpha}I_2$ and
$\mathsf{H}_{\beta}=g_{\beta}I_2$, giving
$\boldsymbol{\mathcal{J}}_{\alpha\beta,\rm
ord}=g_{\alpha}g_{\beta}\mathsf{G}_{\phi,0,\rm ord}$.

The bare internal fluctuation propagator in the rotating frame is
\begin{equation}
\mathsf{D}_{\alpha}(z) =
\begin{pmatrix}
d_{\alpha}^{+}(z)&0\\
0&d_{\alpha}^{-}(z)
\end{pmatrix},
\end{equation}
where $d_{\alpha}^{\pm}(z)=[z+\lambda_{\alpha}\pm
i(\omega_{\alpha}-\Omega_c)]^{-1}$. The internal fluctuation feedback
generates the matrix self-energy
\begin{equation}
\boldsymbol{\Sigma}_{\rm ord}(z) = \sum_{\alpha} \mathsf{H}_{\alpha}
\mathsf{D}_{\alpha}(z) \mathsf{C}_{\alpha},
\end{equation}
so that the fully dressed collective fluctuation propagator becomes
\begin{equation}
\mathsf{G}_{\phi,J,\rm ord}(z) = \left[ \mathsf{G}_{\phi,0,\rm ord}^{-1}(z)
-\boldsymbol{\Sigma}_{\rm ord}(z) \right]^{-1}.
\label{eq:full_ordered_collective_matrix_propagator}
\end{equation}

The corresponding dressed internal fluctuation response is
\begin{equation}
\begin{aligned}
\mathsf{G}_{\alpha\beta,\rm ord}(z) ={}&
\delta_{\alpha\beta}\mathsf{D}_{\alpha}(z)
+\mathsf{D}_{\alpha}(z) \mathsf{C}_{\alpha} \mathsf{G}_{\phi,J,\rm ord}(z) \\
&\quad\times \mathsf{H}_{\beta} \mathsf{D}_{\beta}(z).
\end{aligned}
\label{eq:ordered_complex_structural_dressing}
\end{equation}
Writing the stationary internal configuration as
$Y_{\alpha,0}=A_{\alpha,0}e^{i\varphi_{\alpha,0}}$, the linear amplitude and
phase fluctuations satisfy
\begin{equation}
\delta Y_{\alpha} = e^{i\varphi_{\alpha,0}} \left( \delta A_{\alpha}
+iA_{\alpha,0}\delta\varphi_{\alpha} \right).
\end{equation}
For $A_{\alpha,0}>0$, the corresponding angular fluctuation is
\begin{equation}
\delta\varphi_{\alpha} = \frac{1}{A_{\alpha,0}} \operatorname{Im} \left[
e^{-i\varphi_{\alpha,0}}\delta Y_{\alpha} \right].
\end{equation}

The phase response in the ordered state is thus obtained by projecting the
matrix fluctuation response onto the angular directions of the internal
modes. In general, this response remains coupled to amplitude fluctuations.
The scalar non-Markovian phase equation provides the exact linear-mediator
result and a starting point for controlled phase reduction, whereas the
matrix formulation describes the linear fluctuation dynamics around a
nonlinear collective oscillatory state.

\subsection{Emergence of Kuramoto--Sakaguchi dynamics}

For the scalar linear mediator with all internal modes retained, a local
phase model follows from the retarded interaction under a slow-envelope
approximation. At a characteristic rotation frequency $\Omega_c$, define
\begin{equation}
\vartheta_{\alpha}(t) = -\Omega_ct+\varphi_{\alpha}(t),
\label{eq:internal_rotating_phase}
\end{equation}
The delayed phase difference is
$\vartheta_{\beta}(t-\tau)-\vartheta_{\alpha}(t)=
\Omega_c\tau+\varphi_{\beta}(t-\tau)-\varphi_{\alpha}(t)$. Introducing
\begin{equation}
\mathcal{J}_{\alpha\beta,c}(\tau) =
e^{i\Omega_c\tau}\mathcal{J}_{\alpha\beta}(\tau),
\label{eq:rotating_frame_phase_interaction}
\end{equation}
the non-Markovian phase equation becomes
\begin{align}
\partial_t\varphi_{\alpha}(t) ={}&\Delta\nu_{\alpha}
+\sum_{\beta}\int_0^t d\tau\, \frac{A_{\beta}(t-\tau)}{A_{\alpha}(t)}
\nonumber\\
&\quad\times\operatorname{Im}\Big[ \mathcal{J}_{\alpha\beta,c}(\tau)
e^{i[\varphi_{\beta}(t-\tau)-\varphi_{\alpha}(t)]} \Big]
\nonumber\\
&+\xi_{\alpha,\theta}(t),
\label{eq:rotating_frame_nonmarkovian_phase}
\end{align}
where $\Delta\nu_{\alpha}=\nu_{\alpha}+\Omega_c =\Omega_c-\omega_{\alpha}$ is
the intrinsic frequency detuning in the rotating frame, and
$\xi_{\alpha,\theta}(t) =\mathcal{F}_{\alpha,\theta}(t)/A_{\alpha}(t)$
denotes the effective angular driving. The rotating-frame representation
separates the reference collective oscillation from the relative phase
dynamics without introducing an approximation. The slow variation of the
rotating-frame amplitudes and phases is an additional dynamical condition
required for the local phase reduction developed below.

\paragraph{Local phase reduction.}

For envelopes varying slowly over the interaction duration,
$A_{\beta}(t-\tau)\simeq A_{\beta}(t)$ and
$\varphi_{\beta}(t-\tau)\simeq\varphi_{\beta}(t)$ to leading order. For a
stable bare collective mediator, $r>0$, the rotating-frame interaction kernel
is absolutely integrable, and the upper integration limit may be extended to
infinity after the initial transient has decayed. The effective interaction
coefficient is then
\begin{align}
\mathcal{C}_{\alpha\beta}(\Omega_c)
= \int_0^{\infty}d\tau\, \mathcal{J}_{\alpha\beta,c}(\tau)
=\mathcal{J}_{\alpha\beta}^{R}(\Omega_c).
\label{eq:integrated_rotating_phase_interaction}
\end{align}

Writing the amplitude-weighted complex interaction in polar form,
\begin{equation}
J_{\alpha\beta}e^{i\delta_{\alpha\beta}} = \frac{A_{\beta}}{A_{\alpha}}
\mathcal{J}_{\alpha\beta}^{R}(\Omega_c),
\label{eq:effective_phase_coupling_coefficient}
\end{equation}
with $J_{\alpha\beta}\geq0$, we obtain
\begin{equation}
\begin{aligned}
\partial_t\varphi_{\alpha} ={}&\Delta\nu_{\alpha}
+\sum_{\beta}J_{\alpha\beta} \sin(\varphi_{\beta}-\varphi_{\alpha}
+\delta_{\alpha\beta})+\xi_{\alpha,\theta}.
\end{aligned}
\label{eq:emergent_kuramoto_sakaguchi_equation}
\end{equation}
Equation~(\ref{eq:emergent_kuramoto_sakaguchi_equation}) constitutes a
generalized Kuramoto--Sakaguchi-type phase equation
\cite{sakaguchi1986}, obtained as the leading local
approximation to the microscopic collective
field-mediated interaction.

When the amplitudes remain approximately constant, the coupling coefficients
$J_{\alpha\beta}$ may be treated as time-independent. Otherwise, the phase
equation remains coupled to the internal amplitude dynamics. In the special
case of real attractive interactions with negligible phase lag, the
conventional Kuramoto-type phase dynamics is recovered
\cite{kuramoto1984,acebron2005}. The diagonal contributions with
$\alpha=\beta$ produce local frequency shifts proportional to
$J_{\alpha\alpha}\sin\delta_{\alpha\alpha}$, which may be absorbed into the
effective intrinsic frequencies when the coupling coefficients are
stationary. The local approximation also yields the corresponding amplitude
equation,
\begin{align}
\partial_t A_{\alpha} \simeq{}&-\lambda_{\alpha}A_{\alpha}
+A_{\alpha}\sum_{\beta}J_{\alpha\beta} \cos(\varphi_{\beta}-\varphi_{\alpha}
+\delta_{\alpha\beta}) \nonumber\\
&+\mathcal{F}_{\alpha,A}.
\label{eq:local_internal_amplitude_dynamics}
\end{align}
Thus, the sine and cosine interactions originate from the same complex
collective field-mediated response and govern the angular and radial
components of the internal dynamics, respectively. A closed phase-only
description requires that the amplitude dynamics can be consistently
neglected or adiabatically eliminated.

\paragraph{Microscopic origin of the phase lag.}

Since all internal modes are retained explicitly, the irreducible
field-mediated interaction is determined by the bare collective propagator
rather than the fully dressed collective response. The effective
phase-coupling coefficient is therefore given by
\begin{equation}
\begin{aligned}
J_{\alpha\beta}e^{i\delta_{\alpha\beta}}
= \frac{A_{\beta}}{A_{\alpha}} k_{\alpha}G_{\phi,0}^{R}(\Omega_c)h_{\beta}
= \frac{A_{\beta}}{A_{\alpha}} \frac{k_{\alpha}h_{\beta}}
{r-i(\Omega_c-\Omega_0)}.
\end{aligned}
\label{eq:microscopic_phase_lag}
\end{equation}
The magnitude and phase of the bare collective response are
\begin{equation}
|G_{\phi,0}^{R}(\Omega)| = \frac{1}{ \sqrt{r^2+(\Omega-\Omega_0)^2}},
\label{eq:mediator_response_magnitude}
\end{equation}
and
\begin{equation}
\delta_{\phi,0}(\Omega) = \operatorname{atan2}(\Omega-\Omega_0,r),
\label{eq:mediator_response_phase}
\end{equation}
respectively. Consequently, the magnitude of the effective phase coupling
becomes
\begin{equation}
J_{\alpha\beta} = \frac{A_{\beta}}{A_{\alpha}} \frac{|k_{\alpha}h_{\beta}|}
{\sqrt{r^2+(\Omega_c-\Omega_0)^2}},
\label{eq:microscopic_phase_coupling_magnitude}
\end{equation}
whereas its phase lag, for nonzero coupling coefficients, is
\begin{align}
\delta_{\alpha\beta} =\arg k_{\alpha}+\arg h_{\beta}
+\delta_{\phi,0}(\Omega_c) \quad (\mathrm{mod}\ 2\pi).
\label{eq:microscopic_phase_coupling_angle}
\end{align}
The phase lag therefore originates from the phases of the microscopic
excitation and feedback coefficients, together with the dynamical phase shift
generated by the collective propagator.

For positive real reciprocal coupling coefficients, these expressions become
\begin{align}
J_{\alpha\beta}
&= \frac{A_{\beta}}{A_{\alpha}} \frac{g_{\alpha}g_{\beta}}
{\sqrt{r^2+(\Omega_c-\Omega_0)^2}}, \\
\delta_{\alpha\beta}
&= \operatorname{atan2}(\Omega_c-\Omega_0,r).
\label{eq:real_coupling_sakaguchi_phase_lag}
\end{align}
For a negative product $g_{\alpha}g_{\beta}$, an additional phase shift of
$\pi$ must be included. These relations demonstrate that complex microscopic
coupling coefficients are not required for the emergence of a Sakaguchi-type
phase lag. Even purely real reciprocal couplings generate a finite phase
shift through the dynamical propagation of the collective field. In
particular, the phase lag vanishes for positive real couplings at
$\Omega_c=\Omega_0$.

Near an aligned configuration, expansion in small relative phase differences
separates the phase-restoring and frequency-shifting components,
\begin{align}
&J_{\alpha\beta} \sin(\varphi_{\beta}-\varphi_{\alpha} +\delta_{\alpha\beta})
\nonumber\\
&\quad\simeq J_{\alpha\beta}\sin\delta_{\alpha\beta}
+ J_{\alpha\beta}\cos\delta_{\alpha\beta}
(\varphi_{\beta}-\varphi_{\alpha}).
\end{align}
The first term generates a local frequency shift, whereas the second
determines the linear response to small relative phase displacements. In the
real reciprocal coupling limit, these two components are given by
\begin{equation}
\begin{aligned}
J_{\alpha\beta}\cos\delta_{\alpha\beta}
&= \frac{A_{\beta}}{A_{\alpha}} \frac{g_{\alpha}g_{\beta}r}
{r^2+(\Omega_c-\Omega_0)^2}, \\
J_{\alpha\beta}\sin\delta_{\alpha\beta}
&= \frac{A_{\beta}}{A_{\alpha}} \frac{g_{\alpha}g_{\beta}(\Omega_c-\Omega_0)}
{r^2+(\Omega_c-\Omega_0)^2}.
\end{aligned}
\label{eq:attractive_phase_interaction}
\end{equation}
Thus, the real and imaginary parts of the collective propagator determine the
linear phase-restoring and frequency-shifting components of the interaction
near an aligned configuration. For positive real couplings and a stable bare
mediator, $r>0$, the linear phase-restoring component is positive. More
general complex or signed coupling coefficients may generate repulsive
interactions or frustrated phase configurations.

A large magnitude of the collective response does not necessarily imply a
correspondingly strong attractive phase interaction, since the response phase
determines how the interaction is distributed between its restoring and
frequency-shifting components. Moreover, a positive pairwise restoring
coefficient does not by itself establish the stability of a collective
phase-organized state, which depends on the full coupled amplitude--phase
dynamics. The full collective response in
Eq.~(\ref{eq:full_collective_response_from_partial}) modifies the
self-consistently selected frequency and phase configuration through its
memory self-energy. It is not the irreducible interaction kernel when the
same internal modes are retained explicitly.

\paragraph{Validity of the instantaneous phase approximation.}

The local phase equation requires more than the existence of the integrated
interaction coefficient. To quantify the leading retardation correction, we
introduce the rotating-frame internal coordinate
$Y_{\beta}(t)=A_{\beta}(t)e^{i\varphi_{\beta}(t)}$. For a sufficiently smooth
and slowly varying envelope, its delayed value may be expanded as
\begin{equation}
Y_{\beta}(t-\tau) = Y_{\beta}(t)-\tau\partial_tY_{\beta}(t)
+\frac{\tau^2}{2}\partial_t^2Y_{\beta}(t) +\cdots.
\end{equation}
After the initial transient has decayed, the retarded interaction can
consequently be expressed as
\begin{align}
&\int_0^{\infty}d\tau\, \mathcal{J}_{\alpha\beta,c}(\tau) Y_{\beta}(t-\tau)
\nonumber\\
&\qquad\simeq \mathcal{C}_{\alpha\beta}^{(0)}Y_{\beta}(t)
-\mathcal{C}_{\alpha\beta}^{(1)} \partial_tY_{\beta}(t) +\cdots,
\label{eq:retardation_gradient_expansion}
\end{align}
where the temporal moments of the interaction kernel are defined by
\begin{equation}
\mathcal{C}_{\alpha\beta}^{(n)} = \int_0^{\infty}d\tau\,
\tau^n\mathcal{J}_{\alpha\beta,c}(\tau).
\end{equation}
The first two moments satisfy
\begin{align}
\mathcal{C}_{\alpha\beta}^{(0)}
&=\mathcal{J}_{\alpha\beta}^{R}(\Omega_c), \\
\mathcal{C}_{\alpha\beta}^{(1)}
&=-i\left. \partial_{\Omega} \mathcal{J}_{\alpha\beta}^{R}(\Omega)
\right|_{\Omega=\Omega_c},
\end{align}
provided that the corresponding integrals exist. The local
Kuramoto--Sakaguchi-type equation retains only the zeroth-order term, whereas
the higher temporal moments describe corrections arising from the finite
duration of the collective interaction.

For the linear mediator, $\mathcal{J}_{\alpha\beta,c}(\tau)=
\Theta(\tau)k_{\alpha}h_{\beta}e^{-[r-i(\Omega_c-\Omega_0)]\tau}$. For $r>0$,
all temporal moments are finite and can be evaluated analytically,
\begin{equation}
\mathcal{C}_{\alpha\beta}^{(n)} = \frac{n!\,k_{\alpha}h_{\beta}}
{[r-i(\Omega_c-\Omega_0)]^{n+1}}.
\label{eq:exponential_interaction_temporal_moments}
\end{equation}
For nonzero amplitudes and couplings, the relative first-order correction is
$\epsilon_{\beta,\rm
ret}=|\mathcal{C}_{\alpha\beta}^{(1)}\partial_tY_{\beta}|/
|\mathcal{C}_{\alpha\beta}^{(0)}Y_{\beta}|$. Using
$\partial_tY_{\beta}/Y_{\beta} =\partial_tA_{\beta}/A_{\beta}
+i\partial_t\varphi_{\beta}$, we obtain
\begin{equation}
\epsilon_{\beta,\rm ret} = \frac{ \sqrt{ (\partial_tA_{\beta}/A_{\beta})^2
+(\partial_t\varphi_{\beta})^2 } }{ \sqrt{r^2+(\Omega_c-\Omega_0)^2} }.
\label{eq:local_phase_reduction_validity}
\end{equation}
The condition $\epsilon_{\beta,\rm ret}\ll1$ ensures that the first
derivative correction is small relative to the leading local contribution for
the corresponding mode. A controlled derivative expansion additionally
requires sufficiently small higher-order temporal derivatives.

A more conservative sufficient condition follows from the absolute temporal
decay of the interaction kernel. For nonzero coupling coefficients, its
absolute memory duration is
\begin{equation}
\tau_{\mathcal{J}} = \frac{ \int_0^{\infty}d\tau\,\tau
|\mathcal{J}_{\alpha\beta,c}(\tau)| }{ \int_0^{\infty}d\tau\,
|\mathcal{J}_{\alpha\beta,c}(\tau)| } = \frac{1}{r}.
\end{equation}
The local approximation is therefore controlled when the rotating-frame
envelopes vary uniformly slowly over this duration. In particular, near
resonance, $\Omega_c\simeq\Omega_0$, the reduction becomes increasingly
restrictive as the bare collective relaxation rate $r$ decreases.

More generally, if additional dynamical degrees of freedom are consistently
eliminated, the resulting effective interaction kernel need not retain the
exponential form of the present bare mediator. For an effective kernel
exhibiting a nonoscillatory algebraic tail in the rotating frame,
\begin{equation}
\mathcal{J}_{\alpha\beta,c}^{\rm eff}(\tau) \sim C_{\alpha\beta}\tau^{-p},
\qquad C_{\alpha\beta}\neq0,
\end{equation}
the zeroth temporal moment converges at long times for $p>1$, whereas the
first moment converges only for $p>2$. Thus, even when a finite integrated
phase-coupling coefficient exists, the leading retardation correction may
remain singular. For $1<p\leq2$, a conventional derivative expansion in
integer time derivatives is generally insufficient. This situation is
relevant to the infrared memory of Sec.~III. Here all internal modes are
retained, so their algebraic memory, if present, enters the fully dressed
response, not the exponential irreducible interaction. Further elimination
must avoid double counting.

The Kuramoto--Sakaguchi-type dynamics should therefore be regarded as a
controlled local limit of the more fundamental retarded collective
field-mediated interaction, rather than as a general replacement for the
microscopic memory-dressed dynamics. For damped internal modes without
autonomous limit cycles, a closed phase-only description additionally
requires a controlled approximation for the amplitude dynamics. The scalar
reduction also presupposes a linear collective mediator. In a nonlinear
collective oscillatory ordered state, the corresponding fluctuation response
is governed by the matrix propagator derived in the preceding subsection. A
phase-only reduction in that regime requires an additional projection onto
the angular fluctuation sector and a consistent treatment of the coupled
amplitude fluctuations. The emergence of a sine-coupling structure alone does
not establish the existence of a conventional synchronization transition or
the stability of a nonlinear phase-organized state.

\subsection{Collective phase locking and synchronization}

\paragraph{Collective phase order parameters.}

For a population of $M$ internal modes with nonzero amplitudes, we define the
collective phase order parameter as
\begin{equation}
\mathcal{Q}(t)e^{i\Theta(t)} = \frac{1}{M} \sum_{\alpha=1}^{M}
e^{i\vartheta_{\alpha}(t)}.
\label{eq:collective_phase_order_parameter}
\end{equation}
Here $\mathcal{Q}\in[0,1]$ measures the degree of phase alignment, whereas
$\Theta$ denotes the mean phase of the population whenever $\mathcal{Q}>0$.
The notation $\mathcal{Q}$ is used to distinguish the phase order parameter
from the complementary projection operator $Q$ introduced in Sec.~II. In the
limit of a large population with independently and uniformly distributed
phases, $\mathcal{Q}$ approaches zero, whereas $\mathcal{Q}=1$ corresponds to
complete phase alignment in the chosen modal phase convention.

For a finite population of independently and uniformly distributed phases,
the mean-square phase order parameter is
\begin{align}
\left\langle\mathcal{Q}^2\right\rangle
&= \frac{1}{M^2} \sum_{\alpha,\beta} \left\langle
e^{i(\vartheta_{\alpha}-\vartheta_{\beta})} \right\rangle
=\frac{1}{M}.
\label{eq:finite_size_phase_order}
\end{align}
The corresponding root-mean-square value is $\mathcal{Q}_{\rm rms}=M^{-1/2}$.
A nonzero phase order parameter in a finite population may therefore arise
from finite-size fluctuations and does not by itself establish spontaneous
collective phase ordering.

Since the internal amplitudes may differ substantially, an amplitude-weighted
phase order parameter may also be introduced,
\begin{equation}
\mathcal{Q}_A(t)e^{i\Theta_A(t)} = \frac{
\sum_{\alpha}A_{\alpha}(t)e^{i\vartheta_{\alpha}(t)} }{
\sum_{\alpha}A_{\alpha}(t) }.
\label{eq:amplitude_weighted_phase_order}
\end{equation}
This quantity characterizes the phase alignment of the internal activity
weighted by its dynamical amplitude. The phases of complex spectral
coordinates, however, depend on the phase convention chosen for the
microscopic eigenvectors. The modal order parameters above therefore require
a fixed and physically specified modal basis.

A complementary measure directly related to the collective dynamics can be
constructed from the internal feedback contributions. Since the internal
modes act on the collective field through
$\sum_{\alpha}h_{\alpha}X_{\alpha}(t)$, we define the feedback-weighted phase
order parameter as
\begin{equation}
\mathcal{Q}_{\rm fb}(t) = \frac{
\left|\sum_{\alpha}h_{\alpha}X_{\alpha}(t)\right| }{
\sum_{\alpha}|h_{\alpha}X_{\alpha}(t)| }.
\label{eq:feedback_weighted_phase_order}
\end{equation}
This quantity is defined whenever the denominator is nonzero and satisfies
$0\leq\mathcal{Q}_{\rm fb}\leq1$. It measures the degree of constructive
phase organization among the internal contributions to the collective field.
Under modal rephasing $X_{\alpha}\to e^{i\chi_{\alpha}}X_{\alpha}$ and
$h_{\alpha}\to e^{-i\chi_{\alpha}}h_{\alpha}$, each feedback contribution
$h_{\alpha}X_{\alpha}$ remains invariant. Consequently, unlike the unweighted
modal phase order parameter, $\mathcal{Q}_{\rm fb}$ is invariant under such
modal rephasing. The collective amplitude $A$, the modal phase order
$\mathcal{Q}$, and the feedback coherence $\mathcal{Q}_{\rm fb}$ characterize
different aspects of the collective dynamics and need not vary in the same
manner. In particular, $\mathcal{Q}_{\rm fb}$ measures the relative coherence
of the feedback contributions rather than their absolute magnitude.

\paragraph{Self-consistent oscillatory states and phase locking.}

We first consider a deterministic collective oscillatory state of the form
\begin{equation}
\phi_0(t) = A_0e^{-i\Omega_ct+i\theta_0}, \qquad A_0>0,
\label{eq:phase_locked_collective_state}
\end{equation}
The amplitude and frequency must satisfy the nonlinear collective
self-consistency conditions. After transient decay, the internal response has
the form $X_{\alpha,0}(t)=B_{\alpha}e^{-i\Omega_ct+i\theta_0}$. Substitution
into Eq.~(\ref{eq:retained_internal_dynamics}) at zero forcing gives
$[\lambda_{\alpha}+i(\omega_{\alpha}-\Omega_c)]B_{\alpha}=k_{\alpha}A_0$,
hence
\begin{equation}
X_{\alpha,0}(t) = \frac{k_{\alpha}}
{\lambda_{\alpha}+i(\omega_{\alpha}-\Omega_c)} \phi_0(t).
\label{eq:exact_phase_locked_internal_response}
\end{equation}
This result is exact for the linear internal dynamics driven by the
prescribed collective oscillation and does not require the instantaneous
phase approximation developed in the preceding subsection.

Writing $k_{\alpha}=|k_{\alpha}|e^{i\zeta_{\alpha}}$ and introducing the
frequency detuning $\delta\omega_{\alpha} =\omega_{\alpha}-\Omega_c$, the
stationary internal amplitude becomes
\begin{equation}
A_{\alpha,0} = \frac{|k_{\alpha}|A_0}
{\sqrt{\lambda_{\alpha}^2+\delta\omega_{\alpha}^2}}.
\label{eq:stationary_internal_oscillation_amplitude}
\end{equation}
For $\lambda_{\alpha}>0$ and $k_{\alpha}\neq0$, the corresponding relative
phase $\Delta_{\alpha,0}=\vartheta_{\alpha,0}(t)-\theta(t)$ is
\begin{equation}
\Delta_{\alpha,0} = \zeta_{\alpha} -\tan^{-1} \left(
\frac{\delta\omega_{\alpha}}{\lambda_{\alpha}} \right)
\quad (\mathrm{mod}\ 2\pi).
\label{eq:stationary_internal_phase_lag}
\end{equation}

These relations demonstrate that the internal amplitude and relative phase
are jointly determined by the intrinsic relaxation rate, frequency detuning,
and microscopic excitation coefficient. For positive real excitation
coefficients,
$\Delta_{\alpha,0}=-\tan^{-1}(\delta\omega_{\alpha}/\lambda_{\alpha})$. For
positive real excitation coefficients, modes satisfying
$|\omega_{\alpha}-\Omega_c|\ll\lambda_{\alpha}$ exhibit small relative phase
differences with respect to the collective field, whereas modes with large
frequency detuning relative to their relaxation rates exhibit substantial
phase shifts. The same resonant denominator that governs the collective
memory self-energy therefore also determines the amplitude and relative phase
of the driven internal modes.

Substituting Eq.~(\ref{eq:exact_phase_locked_internal_response}) into the
nonlinear collective equation gives
\begin{align}
-i\Omega_c ={}&a-i\Omega_0-(u+iv)A_0^2 \nonumber\\
&+\sum_{\alpha} \frac{h_{\alpha}k_{\alpha}}
{\lambda_{\alpha}+i(\omega_{\alpha}-\Omega_c)}.
\label{eq:phase_locked_collective_self_consistency}
\end{align}
The sum is $\Sigma^R(\Omega_c)$ of
Eq.~(\ref{eq:collective_self_energy_from_internal_response}) after retarded
continuation. Separating the real and imaginary parts recovers the nonlinear
amplitude and frequency conditions of Sec.~III,
Eqs.~(\ref{eq:memory_dressed_oscillation_amplitude}) and
(\ref{eq:nonlinear_memory_dressed_frequency}). The collective oscillation and
the internal phase organization are therefore determined by the same
recursive dynamical structure. These relations require a positive stationary
amplitude and a well-defined internal spectral response at the collective
frequency.

The stationary feedback is
$\sum_{\alpha}h_{\alpha}X_{\alpha,0}=\Sigma^R(\Omega_c)\phi_0$. The
feedback-weighted order parameter becomes
\begin{equation}
\mathcal{Q}_{\rm fb,0} = \frac{ |\Sigma^{R}(\Omega_c)| }{ \displaystyle
\sum_{\alpha} \frac{|h_{\alpha}k_{\alpha}|}
{\sqrt{\lambda_{\alpha}^2+\delta\omega_{\alpha}^2}} }.
\label{eq:stationary_feedback_phase_order}
\end{equation}
Equation~(\ref{eq:stationary_feedback_phase_order}) establishes a direct
relation between the collective memory self-energy and the phase coherence of
the internal feedback contributions. The numerator represents the magnitude
of their coherent sum, whereas the denominator represents the sum of their
individual magnitudes. Thus, internal modes with substantial individual
feedback amplitudes may generate a comparatively weak net collective
self-energy when their complex contributions interfere destructively.

For a prescribed nonzero collective oscillation, the full solution of the
internal mode equation is
\begin{align}
X_{\alpha}(t) ={}&X_{\alpha,0}(t) \nonumber\\
&+e^{-(\lambda_{\alpha}+i\omega_{\alpha})t}
\left[X_{\alpha}(0)-X_{\alpha,0}(0)\right].
\end{align}
The second term decays for $\lambda_{\alpha}>0$, leaving the collectively
driven oscillatory response. Every stable linear internal mode with nonzero
excitation coefficient therefore asymptotically oscillates at the collective
frequency. This frequency entrainment does not, however, necessarily imply
complete phase alignment, since different modes may maintain different
stationary phase lags.

For a population of $M$ modes with nonzero stationary amplitudes, the
stationary modal phase order parameter is
\begin{equation}
\mathcal{Q}_0 = \left| \frac{1}{M} \sum_{\alpha=1}^{M} e^{i\Delta_{\alpha,0}}
\right|.
\label{eq:stationary_phase_order}
\end{equation}
For positive real excitation coefficients, this expression becomes
\begin{equation}
\mathcal{Q}_0 = \left| \frac{1}{M}\sum_{\alpha=1}^{M} \frac{
\lambda_{\alpha}-i\delta\omega_{\alpha} }{
\sqrt{\lambda_{\alpha}^2+\delta\omega_{\alpha}^2} } \right|.
\label{eq:spectral_phase_order_parameter}
\end{equation}
The stationary phase order parameter is thus determined by the joint
distribution of the relaxation rates and frequency detunings in the specified
modal basis.

For general complex excitation coefficients, the phase shift $\zeta_{\alpha}$
can be removed from the relative phase by defining
$\widetilde{\Delta}_{\alpha,0} =\Delta_{\alpha,0}-\arg k_{\alpha}$. The
corresponding phase difference is invariant under individual modal rephasing
accompanied by the transformation of the excitation coefficients. The
spectral expression in Eq.~(\ref{eq:spectral_phase_order_parameter}) then
also describes the alignment of these coupling-referenced phases.
Importantly, the collective amplitude $A_0$ cancels from the relative phase
of the linear stationary response. At fixed collective frequency and fixed
microscopic parameters, increasing the collective amplitude increases the
amplitude of the driven internal activity without necessarily increasing its
phase alignment. In the self-consistent nonlinear system, however, the
collective frequency may itself depend on $A_0$, providing an indirect
mechanism through which the collective amplitude modifies the internal phase
distribution.

\paragraph{Resonant infrared organization of internal phases.}

For the resonant infrared organization of Sec.~III, assume
$|\delta\omega_{\alpha}|\sim c_{\omega}\lambda_{\alpha}^{\nu}$, with
$c_{\omega}>0$ and $\nu>0$. Then
$|\delta\omega_{\alpha}|/\lambda_{\alpha}\sim
c_{\omega}\lambda_{\alpha}^{\nu-1}$. The characteristic coupling-referenced
phase lag is
\begin{equation}
|\widetilde{\Delta}_{\alpha,0}| \sim \tan^{-1}
\left(c_{\omega}\lambda_{\alpha}^{\nu-1}\right).
\label{eq:infrared_phase_alignment_scaling}
\end{equation}
Three limiting regimes are obtained,
\begin{equation}
\begin{aligned}
\nu>1:\quad& |\widetilde{\Delta}_{\alpha,0}|\rightarrow0, \\
\nu=1:\quad& |\widetilde{\Delta}_{\alpha,0}| \sim\tan^{-1}(c_{\omega}), \\
0<\nu<1:\quad& |\widetilde{\Delta}_{\alpha,0}| \rightarrow\frac{\pi}{2},
\end{aligned}
\label{eq:infrared_phase_alignment_regimes}
\end{equation}
for $\lambda_{\alpha}\rightarrow0$. These regimes distinguish alignment
with the collective excitation, finite stationary lags, and lags approaching
$\pm\pi/2$ according to the detuning sign, respectively.

In the latter regime, modes on opposite sides of the collective frequency may
produce substantial cancellation in the global phase order parameter. Modes
with detunings of the same sign, however, may remain mutually phase aligned
while exhibiting a finite phase shift relative to the collective excitation.
The infrared scaling therefore characterizes the relative phase of individual
modes or the typical phase distribution in the infrared sector, rather than
uniquely determining the global phase order parameter. These scaling
relations demonstrate that the accumulation of slow relaxation modes alone is
insufficient to establish collective phase alignment. Temporal persistence is
strongly influenced by the relaxation spectrum, whereas phase organization
additionally depends on the joint organization of relaxation rates and
frequency detunings. The resulting global coherence is determined by the
complete joint spectral distribution and, for feedback coherence, by the
corresponding coupling weights.

Consider modes with a common relaxation rate $\lambda>0$
and a uniform detuning distribution of half-width
$\Delta_\omega>0$, with
$p(\delta\omega)=1/(2\Delta_\omega)$ for
$-\Delta_\omega\leq\delta\omega\leq\Delta_\omega$,
vanishing outside this interval.
For positive real excitation coefficients, the continuum
phase order parameter is
\begin{align}
\mathcal{Q}_0
&= \left|
\int_{-\Delta_\omega}^{\Delta_\omega}
d\delta\omega\,p(\delta\omega)
\frac{\lambda-i\delta\omega}
{\sqrt{\lambda^2+\delta\omega^2}}
\right|
\nonumber\\
&= \frac{1}{2\Delta_\omega}
\int_{-\Delta_\omega}^{\Delta_\omega}
d\delta\omega\,
\frac{\lambda}{\sqrt{\lambda^2+\delta\omega^2}},
\end{align}
where the imaginary contribution vanishes because the
detuning distribution is symmetric.
Evaluating the integral gives
\begin{equation}
\mathcal{Q}_0
= \frac{\lambda}{\Delta_\omega}
\operatorname{arsinh}
\left(\frac{\Delta_\omega}{\lambda}\right).
\label{eq:uniform_detuning_phase_order}
\end{equation}
The narrow- and broad-distribution limits, respectively, are
\begin{equation}
\begin{aligned}
\mathcal{Q}_0
&\simeq 1-\frac{1}{6}
\left(\frac{\Delta_\omega}{\lambda}\right)^2,
&&\Delta_\omega/\lambda\ll1,\\
\mathcal{Q}_0
&\simeq \frac{\lambda}{\Delta_\omega}
\ln\left(\frac{2\Delta_\omega}{\lambda}\right),
&&\Delta_\omega/\lambda\gg1.
\end{aligned}
\end{equation}
The collective phase alignment therefore decreases continuously as the
frequency dispersion increases relative to the relaxation rate, even though
the internal modes remain frequency entrained by the same prescribed
collective oscillation. This controlled example illustrates the distinction
between frequency entrainment and phase alignment without introducing an
independent phenomenological synchronization interaction. The continuous
variation of $\mathcal{Q}_0$ in this example does not represent a
synchronization phase transition.

\paragraph{Collective synchronization and stability.}

The self-consistent oscillatory solution establishes a candidate state of
collective temporal organization. Its existence, however, does not establish
its dynamical stability. In particular, the driven linear internal modes
considered above must be distinguished from autonomous nonlinear oscillators
possessing stable individual limit cycles. For the latter systems, a
phase-only synchronization transition may occur when the attractive
interaction becomes sufficiently strong relative to the intrinsic frequency
dispersion and phase fluctuations. For the damped internal modes considered
here, the emergence of a self-sustained collective oscillation is instead
determined by the instability and nonlinear saturation of the full coupled
collective system.

The stability of the resulting temporal organization requires an analysis of
perturbations of both the collective field and the internal modes, including
their coupled amplitude and phase fluctuations. In the absence of explicit
phase-symmetry breaking, a uniform phase displacement of the entire
stationary oscillatory configuration generates an equivalent solution.
Stability must therefore be understood modulo this neutral global phase
direction, with the remaining fluctuation modes required to decay.
Furthermore, spatially distributed collective oscillations may possess a
nonzero local phase order while exhibiting long-wavelength phase deformations
or spatial phase instabilities. The resistance to such spatial phase
deformations cannot be inferred solely from the global phase order parameter
or the coherence of the internal feedback contributions. It must instead be
determined from the dynamical phase response and its long-wavelength
behavior.

\begin{figure}[t]
\centering
\paperfigure[scale=0.5, trim=0cm 1.7cm 0cm 0cm]{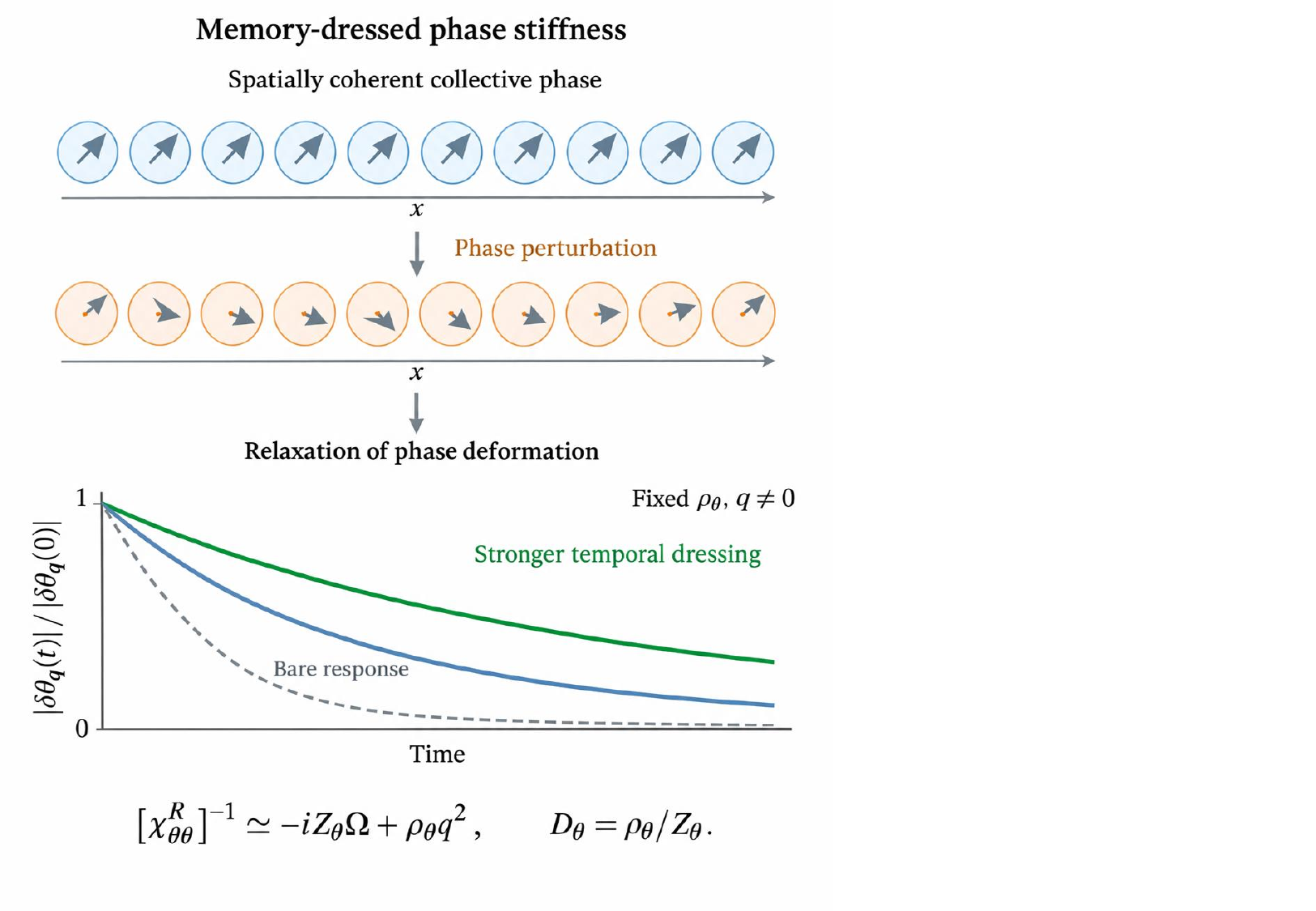}
\caption{Memory-dressed phase stiffness and infrared
phase dynamics. A spatially coherent collective field
is subjected to a spatially nonuniform phase perturbation.
In the regular infrared regime, the relaxation of a
long-wavelength phase deformation is governed by the
dynamical phase stiffness $\rho_\theta$ and the temporal
renormalization coefficient $Z_\theta$, yielding the
phase diffusion coefficient $D_\theta=\rho_\theta/Z_\theta$.
At fixed positive phase stiffness and nonzero wave vector,
an increase in $Z_\theta$ slows the diffusive relaxation
of the phase deformation and enhances its temporal
persistence. The relaxation curves are schematic.}
\label{fig:memory_dressed_phase_stiffness}
\end{figure}

%=====================================
\section{Phase Stiffness and Infrared Phase Dynamics}
%=====================================

We develop a fluctuation theory of the ordered collective
state and investigate how microscopic memory renormalizes
its spatial phase stiffness and infrared temporal dynamics,
as schematically illustrated in
Fig.~\ref{fig:memory_dressed_phase_stiffness}.

\subsection{Amplitude and phase fluctuations around the ordered state}

Collective amplitude formation, alignment of internal phases, and resistance
to spatial phase deformations are distinct properties. The latter requires a
spatially resolved fluctuation response.

\paragraph{Spatially extended collective dynamics.}

For the spatially resolved complex collective field introduced in
Sec.~III, we assume translation invariance and isotropy at the
coarse-grained level and consider the memory-dressed field equation
\begin{align}
\partial_t\phi(\mathbf{r},t)
={}&(a-i\Omega_0)\phi -(u+iv)|\phi|^2\phi
\nonumber\\
&+(D_R+iD_I)\nabla^2\phi
\nonumber\\
&+\int_0^t ds\int d^dr'\,
K_{\Sigma}(\mathbf{r}-\mathbf{r}',t-s)
\nonumber\\
&\qquad\times\phi(\mathbf{r}',s)+F(\mathbf{r},t),
\label{eq:spatial_memory_dressed_complex_field}
\end{align}
where $D_R$ and $D_I$ denote the effective dissipative and reactive
spatial coupling coefficients, respectively. The spatial memory
kernel represents the retarded feedback generated by the
complementary microscopic degrees of freedom, while $F$ includes
external driving and effective fluctuations.

We first consider a homogeneous deterministic oscillatory state,
\begin{equation}
\phi_0(t) = A_0e^{-i\Omega_ct+i\theta_0}, \qquad A_0>0,
\label{eq:homogeneous_collective_oscillation}
\end{equation}
where $A_0$ is the stationary collective amplitude and $\Omega_c$ is the
self-consistent collective oscillation frequency. We assume a stationary
oscillatory history, or equivalently the long-time regime in which the initial
memory transient has decayed and the stationary memory integral exists.

Introducing the spatial and temporal Fourier representation of the memory
self-energy,
\begin{align}
\Sigma^R(\mathbf{q},\Omega) ={}&\int_0^{\infty}d\tau\int d^dr\,
K_{\Sigma}(\mathbf{r},\tau) \nonumber\\
&\times e^{-i\mathbf{q}\cdot\mathbf{r}+i\Omega\tau},
\label{eq:spatial_retarded_self_energy}
\end{align}
the stationary memory term is $\Sigma^R(\mathbf{0},\Omega_c)\phi_0(t)$.
Substitution into Eq.~(\ref{eq:spatial_memory_dressed_complex_field}) and
separation of real and imaginary parts yields
\begin{align}
uA_0^2
&= a+\operatorname{Re} \Sigma^R(\mathbf{0},\Omega_c),
\label{eq:spatial_collective_amplitude_condition}
\\
\Omega_c
&= \Omega_0+vA_0^2 -\operatorname{Im} \Sigma^R(\mathbf{0},\Omega_c).
\label{eq:spatial_collective_frequency_condition}
\end{align}
These are the homogeneous self-consistency conditions of Sec.~III; they
determine a candidate state, not its stability.

\paragraph{Rotating-frame representation.}

In the rotating frame,
\begin{equation}
\psi(\mathbf{r},t) = e^{i\Omega_ct-i\theta_0}\phi(\mathbf{r},t).
\label{eq:phase_stiffness_rotating_field}
\end{equation}
The homogeneous oscillatory state then corresponds to the stationary
configuration $\psi_0=A_0$. We parameterize the fluctuating field in terms of
its amplitude and phase deviations,
\begin{equation}
\psi(\mathbf{r},t) = [A_0+\delta A(\mathbf{r},t)]
e^{i\delta\theta(\mathbf{r},t)}.
\label{eq:ordered_amplitude_phase_fluctuations}
\end{equation}
To linear order in the fluctuations, $\delta\psi=\delta A+iA_0\delta\theta$.
Introducing the dimensionless amplitude fluctuation $p(\mathbf{r},t)=\delta
A(\mathbf{r},t)/A_0$, we obtain
\begin{equation}
\delta\psi = A_0(p+i\delta\theta).
\label{eq:normalized_amplitude_phase_fluctuations}
\end{equation}

The rotating-frame memory kernel is
\begin{equation}
K_c(\mathbf{r},\tau) = e^{i\Omega_c\tau}K_{\Sigma}(\mathbf{r},\tau).
\label{eq:phase_rotating_memory_kernel}
\end{equation}
Its Fourier--Laplace transform satisfies $\Sigma_c(\mathbf q,z)=\Sigma(\mathbf
q,z-i\Omega_c)$, so that the retarded self-energy obeys
\begin{equation}
\Sigma_c^R(\mathbf{q},\Omega) = \Sigma^R(\mathbf{q},\Omega_c+\Omega).
\label{eq:rotating_self_energy_frequency_shift}
\end{equation}
Thus, the low-frequency fluctuations in the rotating frame probe the resonant
infrared sector around the collective oscillation frequency in the original
frame.

In the rotating frame, the collective field equation takes the form
\begin{align}
\partial_t\psi ={}&b\psi-(u+iv)|\psi|^2\psi \nonumber\\
&+(D_R+iD_I)\nabla^2\psi +\mathcal{M}_c[\psi]+F_c,
\label{eq:spatial_rotating_collective_dynamics}
\end{align}
where $b=a+i(\Omega_c-\Omega_0)$, $F_c=e^{i\Omega_ct-i\theta_0}F$, and
$\mathcal{M}_c$ denotes convolution with the rotating-frame memory kernel. The
homogeneous stationary condition becomes
\begin{equation}
b-(u+iv)A_0^2+\Sigma_c(\mathbf{0},0)=0.
\label{eq:rotating_homogeneous_stationary_condition}
\end{equation}
The stationary value of the memory self-energy is consequently absorbed into
the reference amplitude and frequency.

\paragraph{Local amplitude and phase restoring coefficients.}

Expanding $\psi=A_0+\delta\psi$ gives
$\delta(|\psi|^2\psi)=2A_0^2\delta\psi+A_0^2\delta\psi^*$. Using
Eq.~(\ref{eq:rotating_homogeneous_stationary_condition}), the linearized
equation becomes
\begin{equation}
\begin{aligned}
\partial_t\delta\psi ={}&-(u+iv)A_0^2 (\delta\psi+\delta\psi^*) \\
&+(D_R+iD_I)\nabla^2\delta\psi \\
&+\mathcal{M}_c[\delta\psi] -\Sigma_c(\mathbf{0},0)\delta\psi+\delta F_c.
\end{aligned}
\label{eq:linearized_ordered_complex_field}
\end{equation}
The memory operator therefore contains the difference $\Sigma_c(\mathbf
q,z)-\Sigma_c(\mathbf{0},0)$; its stationary part is already included in the
reference state.

Using $\delta\psi+\delta\psi^*=2A_0p$, the local restoring term divided by
$A_0$ is $-(m_A+ib_A)p$, where
\begin{equation}
m_A=2uA_0^2, \qquad b_A=2vA_0^2.
\label{eq:amplitude_restoring_phase_mixing}
\end{equation}
The local contributions are $(\partial_t p)_{\rm loc}=-m_Ap$ and
$(\partial_t\delta\theta)_{\rm loc}=-b_Ap$. Here $m_A$ characterizes the local
amplitude restoring coefficient, whereas $b_A$ describes the conversion of
amplitude fluctuations into phase fluctuations through the nonlinear frequency
shift. These expressions represent the local nonlinear contributions rather
than the complete fluctuation dynamics, since temporal memory generally
remains active even for spatially uniform perturbations.

In the memoryless ordered state, $A_0^2=a/u$ for $a>0$, hence $m_A=2a$. This
is also the uniform amplitude relaxation rate in the memoryless model. With
memory, the actual amplitude relaxation spectrum must be determined from the
frequency-dependent fluctuation propagator.

A global phase rotation must act on the entire stationary memory history. A
uniform, static infinitesimal displacement gives
$\delta\psi=iA_0\delta\theta$, $\delta\psi+\delta\psi^*=0$, and $\mathcal
M_c[\delta\psi]=\Sigma_c(\mathbf{0},0)\delta\psi$. All deterministic
contributions in Eq.~(\ref{eq:linearized_ordered_complex_field}) then vanish,
so the static phase restoring coefficient is
\begin{equation}
m_{\theta}=0.
\label{eq:neutral_collective_phase_restoring_coefficient}
\end{equation}

This neutral direction is the dynamical counterpart of the Goldstone-like
phase mode associated with continuous collective symmetry breaking. For an
autonomous oscillatory state, a neutral temporal phase direction also follows
from time-translation invariance. The identification of this direction with a
global complex phase rotation is explicit in the rotationally invariant
amplitude model considered here. Neutrality of the uniform phase does not
establish the restoring response for nonuniform phase deformations or the
stability of the homogeneous oscillatory state.

\subsection{Spatial organization and phase stiffness}

\paragraph{Phase stiffness in the potential limit.}

We first consider a purely dissipative, memoryless reference limit in which
the spatial organization of the collective field can be described by an
effective potential functional,
\begin{align}
\mathcal{F}[\psi] = \int d^dr\, \bigg[
&-\frac{a}{2}|\psi|^2 +\frac{u}{4}|\psi|^4 
+\frac{c}{2}|\nabla\psi|^2 \bigg],
\label{eq:collective_spatial_potential_functional}
\end{align}
where $c>0$ is the gradient coefficient. For $a,u>0$, the local minima have
$|\psi|=A_0=\sqrt{a/u}$. Writing $\psi=Ae^{i\theta}$ gives
$\nabla\psi=e^{i\theta}(\nabla A+iA\nabla\theta)$, and hence
\begin{equation}
|\nabla\psi|^2 = (\nabla A)^2+A^2(\nabla\theta)^2.
\label{eq:amplitude_phase_gradient_decomposition}
\end{equation}

For weak amplitude fluctuations, setting $A\simeq A_0$ in the leading
phase-gradient term yields
\begin{equation}
\mathcal{F}_{\theta} = \frac{\rho_s}{2}\int d^dr\, (\nabla\theta)^2,
\label{eq:effective_phase_gradient_functional}
\end{equation}
where
\begin{equation}
\rho_s=cA_0^2
\label{eq:potential_phase_stiffness}
\end{equation}
is the potential-based phase stiffness. A uniform rotation leaves the
functional unchanged; a weak uniform twist $\theta=\theta_0+\mathbf
q\cdot\mathbf r$ costs $\Delta\mathcal F_{\theta}/V=\rho_s q^2/2$, where $V$
is the volume. The phase stiffness therefore measures the resistance of the
ordered state to spatial variations of its phase. This structure is familiar
from the theory of superconducting and superfluid collective order. The
analogy concerns the spatial organization of a complex collective field and
does not require the microscopic neural dynamics to possess the
quantum-mechanical structure of these systems.

\paragraph{Discrete representation of spatial phase stiffness.}

We discretize the spatial collective field at positions
$\mathbf{r}_i$ $(i=1,\ldots,N_c)$ and write
$\psi_i=\psi(\mathbf{r}_i)=A_i e^{i\theta_i}$.
With symmetric nonnegative effective spatial couplings
$C_{ij}=C_{ji}$, the discrete gradient functional is
\begin{equation}
\mathcal{F}_{\rm sp}
= \frac{1}{4}\sum_{ij}C_{ij}|\psi_i-\psi_j|^2.
\label{eq:network_collective_gradient_functional}
\end{equation}
For $A_i\simeq A_0$, the potential reduces to
$(A_0^2/2)\sum_{ij}C_{ij}[1-\cos(\theta_i-\theta_j)]$.
Expanding near alignment gives
\begin{equation}
\mathcal{F}_{\rm sp}
\simeq \frac{A_0^2}{4}\sum_{ij}
C_{ij}(\theta_i-\theta_j)^2.
\end{equation}

Introducing the graph Laplacian
$(\mathsf L_{\rm sp})_{ij}
=\delta_{ij}\sum_k C_{ik}-C_{ij}$, we obtain
\begin{equation}
\mathcal{F}_{\rm sp}
\simeq \frac{A_0^2}{2}
\boldsymbol{\theta}^{T}
\mathsf L_{\rm sp}\boldsymbol{\theta}.
\label{eq:graph_phase_stiffness}
\end{equation}
The quadratic phase stiffness matrix is
$\mathsf K_{\theta}=A_0^2\mathsf L_{\rm sp}$.
For a connected spatial graph, the uniform eigenvector of
$\mathsf L_{\rm sp}$ represents the neutral global phase
direction, whereas the remaining eigenvectors describe spatially
nonuniform phase modes with positive restoring coefficients.
For spatially local and approximately isotropic couplings,
the continuum limit of the graph Laplacian is proportional
to $-\nabla^2$, with appropriate spatial scaling and normalization.

\paragraph{Dynamical phase stiffness beyond the potential limit.}

The potential formulation above provides a useful reference case. General
nonreciprocal neural dynamics, however, need not admit a scalar potential
functional. In particular, reactive spatial coupling, nonlinear frequency
shifts, nonreciprocal interactions, and retarded microscopic feedback may
modify the phase dynamics in ways that cannot be represented by a static
gradient functional. We therefore characterize the dynamical phase stiffness
through the response of the collective phase to spatially dependent
perturbations. This definition does not require equilibrium, detailed balance,
or a fluctuation--dissipation relation. The potential-based stiffness $\rho_s$
and the dynamical stiffness are related only when an appropriate potential
dynamics and source normalization can be established.

For example, in the overdamped potential limit, the phase dynamics may be
written as
\begin{equation}
\partial_t\theta = -\Gamma_{\theta}
\frac{\delta\mathcal{F}_{\theta}}{\delta\theta} +f_{\theta} =
\Gamma_{\theta}\rho_s\nabla^2\theta+f_{\theta},
\end{equation}
where $\Gamma_{\theta}>0$ denotes the phase mobility and $f_{\theta}$ is a
source acting directly on the phase rate. With this source normalization,
$\rho_{\theta}=\Gamma_{\theta}\rho_s$. For unit-mobility dynamics of the real
and imaginary components of the complex field, $\Gamma_{\theta}=A_0^{-2}$ at
fixed amplitude, giving $\rho_{\theta}=c$. In general memory-dressed
nonequilibrium dynamics, however, the dynamical phase stiffness must be
determined from the full fluctuation response.

Furthermore, the dynamical phase stiffness must be distinguished
from the phase order parameter $\mathcal{Q}$ introduced in
Sec.~IV. The latter measures phase alignment among internal
oscillatory modes, whereas the former characterizes the restoring
response of the collective field against spatial phase
deformations. A spatially phase-aligned configuration may possess
a weak dynamical phase stiffness, while a locally stable phase
field may exhibit weak global alignment due to large-scale phase
variations.

\subsection{Dynamical phase susceptibility}

Reactive spatial coupling, nonlinear frequency shifts, and complex memory
couple the amplitude and phase fluctuations. A phase-only response must
therefore account for the amplitude sector.

\paragraph{Amplitude--phase response matrix.}

Write $K_c=K_{c,R}+iK_{c,I}$, with Fourier--Laplace transforms
$\Sigma_{c,R}(\mathbf q,z)$ and $\Sigma_{c,I}(\mathbf q,z)$, so
$\Sigma_c=\Sigma_{c,R}+i\Sigma_{c,I}$. These quantities are the transforms of
the real and imaginary time-domain kernels, rather than the real and imaginary
parts of the transformed complex self-energy. In particular, both
$\Sigma_{c,R}$ and $\Sigma_{c,I}$ are generally complex-valued functions of
the Laplace frequency $z$.

Combining the spatial coupling terms with the stationary self-energy
subtraction derived in the preceding subsection, we introduce the
memory-dressed dynamical coefficients
\begin{align}
\mathcal{R}(\mathbf{q},z) ={}&D_Rq^2 +\Sigma_{c,R}(\mathbf{0},0)
-\Sigma_{c,R}(\mathbf{q},z),
\label{eq:amplitude_phase_real_dynamical_kernel}
\\
\mathcal{I}(\mathbf{q},z) ={}&D_Iq^2 +\Sigma_{c,I}(\mathbf{0},0) 
-\Sigma_{c,I}(\mathbf{q},z).
\label{eq:amplitude_phase_imaginary_dynamical_kernel}
\end{align}
By construction,
\begin{equation}
\mathcal{R}(\mathbf{0},0) = \mathcal{I}(\mathbf{0},0) = 0.
\label{eq:phase_symmetry_kernel_subtraction}
\end{equation}
This subtraction structure follows from the self-consistency conditions of the
homogeneous collective state and preserves the neutrality of the uniform phase
direction.

Using the normalized amplitude fluctuation $p$ introduced in
Eq.~(\ref{eq:normalized_amplitude_phase_fluctuations}), we separate the
linearized collective field equation into its amplitude and phase components.
For the retarded response, we take vanishing initial perturbations relative to
the stationary collective history. The resulting equations in the spatial
Fourier and temporal Laplace representation are
\begin{align}
[z+m_A+\mathcal{R}]p -\mathcal{I}\delta\theta
&=f_A, \\
[b_A+\mathcal{I}]p +[z+\mathcal{R}]\delta\theta
&=f_{\theta},
\end{align}

The arguments $(\mathbf q,z)$ are suppressed. The sources are the transforms
of $f_A=\operatorname{Re}\delta F_c/A_0$ and
$f_{\theta}=\operatorname{Im}\delta F_c/A_0$; an angular source acts directly
on the phase rate. The equations can be written as
\begin{equation}
\boldsymbol{\Gamma}(\mathbf{q},z)
\begin{pmatrix}
p\\
\delta\theta
\end{pmatrix}
=
\begin{pmatrix}
f_A\\
f_{\theta}
\end{pmatrix},
\end{equation}
where the inverse amplitude--phase response matrix is
\begin{equation}
\boldsymbol{\Gamma} =
\begin{pmatrix}
z+m_A+\mathcal{R}&-\mathcal{I}\\
b_A+\mathcal{I}&z+\mathcal{R}
\end{pmatrix}.
\label{eq:amplitude_phase_inverse_response_matrix}
\end{equation}
The diagonal components describe the direct amplitude and phase responses,
whereas the off-diagonal components represent their dynamical mixing through
the reactive spatial interaction, the nonlinear frequency shift, and the
microscopic memory feedback.

The retarded amplitude--phase response matrix is obtained by analytic
continuation,
\begin{equation}
\boldsymbol{\chi}^R(\mathbf{q},\Omega) = \left[ \boldsymbol{\Gamma}
(\mathbf{q},0^+-i\Omega) \right]^{-1}.
\label{eq:amplitude_phase_retarded_response_matrix}
\end{equation}
For a stable stationary state, this response is analytic in the upper half of
the complex frequency plane. At zero wave vector and zero frequency, the
inverse response matrix reduces to
\begin{equation}
\boldsymbol{\Gamma}(\mathbf{0},0) =
\begin{pmatrix}
m_A&0\\
b_A&0
\end{pmatrix}.
\end{equation}
The vanishing second column expresses the neutrality of the uniform phase
direction, consistently with the continuous global phase symmetry of the
collective field.

\paragraph{Elimination of amplitude fluctuations.}

To obtain the effective phase dynamics, we eliminate the amplitude fluctuation
from the coupled response equations. Whenever the amplitude block is
invertible, the amplitude fluctuation can be expressed in terms of the phase
fluctuation and the radial source as
\begin{equation}
p = \frac{\mathcal{I}\delta\theta+f_A} {z+m_A+\mathcal{R}}.
\label{eq:amplitude_fluctuation_elimination}
\end{equation}
Substitution into the phase equation gives $\Gamma_{\theta,\rm
eff}\delta\theta=f_{\theta}^{\rm eff}$, with
\begin{equation}
f_{\theta}^{\rm eff} = f_{\theta} - \frac{b_A+\mathcal{I}}
{z+m_A+\mathcal{R}}f_A.
\label{eq:effective_phase_source}
\end{equation}
The resulting effective inverse phase response is
\begin{equation}
\begin{aligned}
\Gamma_{\theta,\rm eff}(\mathbf{q},z) ={}&z+\mathcal{R}(\mathbf{q},z) \\
&+ \frac{ \mathcal{I}(\mathbf{q},z) [b_A+\mathcal{I}(\mathbf{q},z)] }{
z+m_A+\mathcal{R}(\mathbf{q},z) }.
\end{aligned}
\label{eq:exact_effective_phase_inverse_response}
\end{equation}

This expression is exact within the linearized spatial complex-field model
whenever the amplitude block is invertible. The effective phase dynamics
contains both the direct memory contribution through $\mathcal{R}$ and the
indirect contribution mediated by collective amplitude fluctuations. More
generally, writing the amplitude--phase inverse response in block form, the
effective inverse phase response is given by the Schur complement,
\begin{equation}
\Gamma_{\theta,\rm eff} = \Gamma_{\theta\theta} - \Gamma_{\theta A}
\Gamma_{AA}^{-1} \Gamma_{A\theta}.
\label{eq:general_phase_schur_complement}
\end{equation}

This is a second projection, now eliminating collective amplitude fluctuations
rather than complementary microscopic degrees of freedom. With $f_A=0$, the
response to a directly applied angular source is
\begin{equation}
\chi_{\theta\theta}^R(\mathbf{q},\Omega) = \frac{1}{ \Gamma_{\theta,\rm eff}
(\mathbf{q},0^+-i\Omega) }.
\label{eq:memory_dressed_phase_susceptibility}
\end{equation}
Equivalently, the phase susceptibility can be obtained directly from the
phase--phase component of the full response matrix,
\begin{equation}
\chi_{\theta\theta}(\mathbf{q},z) = \frac{z+m_A+\mathcal{R}} {
(z+m_A+\mathcal{R})(z+\mathcal{R}) +\mathcal{I}(b_A+\mathcal{I}) }.
\label{eq:full_matrix_phase_susceptibility}
\end{equation}
The retarded susceptibility follows from the same analytic continuation as
above. This representation also allows the phase response to be examined
without separately inverting the amplitude block.

\paragraph{Long-wavelength phase dynamics.}

We now consider the low-frequency and long-wavelength limit of the effective
phase response. Provided that the amplitude block remains invertible near
$\mathbf{q}=0$ and $z=0$, and that the memory-dressed inverse response admits
a regular expansion, spatial isotropy allows us to write
\begin{equation}
\Gamma_{\theta,\rm eff}(\mathbf{q},z) = m_{\theta}+Z_{\theta}z
+\rho_{\theta}q^2+\cdots.
\label{eq:low_energy_phase_inverse_response}
\end{equation}
The corresponding infrared coefficients are defined by
\begin{align}
m_{\theta}
&= \Gamma_{\theta,\rm eff}(\mathbf{0},0), \\
Z_{\theta}
&= \left. \frac{\partial\Gamma_{\theta,\rm eff}} {\partial z}
\right|_{\mathbf{q}=0,z=0}, \\
\rho_{\theta}
&= \left. \frac{\partial\Gamma_{\theta,\rm eff}} {\partial q^2}
\right|_{\mathbf{q}=0,z=0}.
\label{eq:dynamical_phase_stiffness_definition}
\end{align}
Here $m_{\theta}$ denotes the static phase restoring coefficient, $Z_{\theta}$
characterizes the temporal renormalization of the phase response, and
$\rho_{\theta}$ defines the dynamical phase stiffness for the angular-source
normalization adopted above. Unlike the potential-based stiffness introduced
in the preceding subsection, $\rho_{\theta}$ is defined directly through the
inverse dynamical response.

In the absence of explicit phase pinning, the subtraction in
Eq.~(\ref{eq:phase_symmetry_kernel_subtraction}) and finite $m_A$ imply
$m_{\theta}=0$. The retarded response becomes
\begin{equation}
[\chi_{\theta\theta}^R(\mathbf{q},\Omega)]^{-1} \simeq
-iZ_{\theta}\Omega+\rho_{\theta}q^2.
\label{eq:infrared_phase_susceptibility}
\end{equation}
For the real, spatially isotropic amplitude--phase dynamics considered here,
the coefficients $Z_{\theta}$ and $\rho_{\theta}$ are real whenever the
corresponding derivatives exist. For a simple neutral phase pole with finite
nonzero $Z_{\theta}$, $z_{\theta}(\mathbf q)\simeq-D_{\theta}q^2$, where
\begin{equation}
D_{\theta} = \frac{\rho_{\theta}}{Z_{\theta}}
\label{eq:collective_phase_diffusion_coefficient}
\end{equation}
is the phase diffusion coefficient. The leading deterministic phase equation
is $Z_{\theta}\partial_t\delta\theta\simeq\rho_{\theta}\nabla^2\delta\theta$.

A positive $D_{\theta}$ corresponds to the decay of sufficiently
long-wavelength phase perturbations, whereas a negative $D_{\theta}$ indicates
a long-wavelength phase instability. The dynamical phase stiffness and the
phase diffusion coefficient are generally distinct because microscopic memory
feedback can renormalize both the spatial and temporal components of the
inverse phase response. This condition concerns only the infrared phase
branch. The stability of the complete collective state additionally requires
the stability of the amplitude and remaining microscopic fluctuation modes. In
particular, a finite local amplitude restoring coefficient does not by itself
guarantee the stability of the memory-dressed amplitude sector. The regular
phase diffusion description may fail when the amplitude sector becomes
critical, when the neutral phase mode ceases to be simple, or when the memory
self-energy develops nonanalytic infrared frequency or wave-vector dependence.
In such regimes, the full frequency-dependent phase susceptibility must be
retained.

\subsection{Memory renormalization of phase stiffness}

\paragraph{Infrared expansion of the memory self-energy.}

Assuming that the rotating-frame memory self-energy is regular near
$\mathbf{q}=0$ and $z=0$, we expand
\begin{align}
\Sigma_{c,R}(\mathbf{q},z) \simeq{}& \Sigma_{c,R}(\mathbf{0},0) +s_Rz+c_Rq^2,
\\
\Sigma_{c,I}(\mathbf{q},z) \simeq{}& \Sigma_{c,I}(\mathbf{0},0) +s_Iz+c_Iq^2,
\end{align}
where
\begin{align}
s_R
&= \left. \partial_z\Sigma_{c,R}(\mathbf{q},z) \right|_{\mathbf{q}=0,z=0}, \\
s_I
&= \left. \partial_z\Sigma_{c,I}(\mathbf{q},z) \right|_{\mathbf{q}=0,z=0}, \\
c_R
&= \left. \partial_{q^2}\Sigma_{c,R}(\mathbf{q},z) \right|_{\mathbf{q}=0,z=0},
\\
c_I
&= \left. \partial_{q^2}\Sigma_{c,I}(\mathbf{q},z) \right|_{\mathbf{q}=0,z=0}.
\label{eq:memory_gradient_expansion_coefficients}
\end{align}
The coefficients $s_R$ and $s_I$ characterize the temporal dependence of the
microscopic memory feedback, whereas $c_R$ and $c_I$ characterize its leading
spatial dispersion. The dynamical coefficients introduced in
Eqs.~(\ref{eq:amplitude_phase_real_dynamical_kernel}) and
(\ref{eq:amplitude_phase_imaginary_dynamical_kernel}) then become
\begin{align}
\mathcal{R}(\mathbf{q},z)
&\simeq -s_Rz+(D_R-c_R)q^2, \\
\mathcal{I}(\mathbf{q},z)
&\simeq -s_Iz+(D_I-c_I)q^2.
\end{align}

Provided that the amplitude restoring coefficient remains finite, $m_A>0$, and
that the infrared regime satisfies $|z+\mathcal{R}|\ll m_A$, the
amplitude-mediated contribution to the inverse phase response satisfies
\begin{equation}
\frac{ \mathcal{I}(b_A+\mathcal{I}) }{ z+m_A+\mathcal{R} } \simeq
\frac{b_A}{m_A}\mathcal{I}
\end{equation}
to leading order in $z$ and $q^2$. The remaining contributions are of higher
order because $\mathcal{I}$ vanishes at $\mathbf{q}=0$ and $z=0$. Using
$b_A/m_A=v/u$, the effective inverse phase response becomes
\begin{align}
\Gamma_{\theta,\rm eff}(\mathbf{q},z) \simeq{}& \left( 1-s_R-\frac{v}{u}s_I
\right)z \nonumber\\
&+ \left[ D_R-c_R +\frac{v}{u}(D_I-c_I) \right]q^2.
\label{eq:memory_renormalized_phase_inverse_response}
\end{align}

We therefore obtain the temporal phase renormalization coefficient
\begin{equation}
Z_{\theta} = 1-s_R-\frac{v}{u}s_I
\label{eq:memory_renormalized_phase_temporal_coefficient}
\end{equation}
and the memory-renormalized dynamical phase stiffness
\begin{equation}
\rho_{\theta} = D_R-c_R+\frac{v}{u}(D_I-c_I).
\label{eq:memory_renormalized_dynamical_phase_stiffness}
\end{equation}
For a simple neutral phase mode with finite nonzero $Z_{\theta}$, the
resulting collective phase diffusion coefficient is
\begin{equation}
D_{\theta} = \frac{ D_R-c_R+(v/u)(D_I-c_I) }{ 1-s_R-(v/u)s_I }.
\label{eq:memory_renormalized_phase_diffusion}
\end{equation}
These relations constitute the leading infrared renormalization of the phase
dynamics generated by the microscopic memory self-energy. The real time-domain
component of the memory kernel contributes directly to the temporal and
spatial phase response, whereas its imaginary component contributes at leading
order through amplitude--phase mixing. Microscopic memory can therefore modify
both the spatial restoring response and the temporal evolution of the
collective phase.

\paragraph{Memoryless reference dynamics.}

Without microscopic memory, $s_R=s_I=c_R=c_I=0$ and $Z_{\theta,0}=1$. The
phase stiffness and diffusion coefficient reduce to
\begin{equation}
\rho_{\theta,0} = D_{\theta,0} = D_R+\frac{v}{u}D_I.
\label{eq:memoryless_complex_phase_diffusion}
\end{equation}
This expression recovers the standard long-wavelength phase diffusion
coefficient of the local complex Ginzburg--Landau dynamics. Even in the
absence of microscopic memory, the phase diffusion coefficient is not
determined solely by the dissipative spatial coupling $D_R$. The reactive
spatial coupling $D_I$ generates amplitude fluctuations, which are
subsequently converted into phase fluctuations through the nonlinear frequency
shift $v$. This indirect process produces the additional contribution
$(v/u)D_I$.

For $D_R>0$, the long-wavelength phase stability condition is
$1+(D_I/D_R)(v/u)>0$. This is the Benjamin--Feir-type phase stability
condition for the homogeneous collective state in the present sign convention.
In the purely dissipative potential limit, $D_I=v=0$ and $D_R=c$, we recover
$\rho_{\theta,0}=D_{\theta,0}=c$, consistently with the potential-based
formulation developed above.

\paragraph{Effective phase self-energy.}

To express the memory correction in a form analogous to the collective
self-energy developed in Part~I, we define
\begin{equation}
\Gamma_{\theta,\rm eff}(\mathbf{q},z) = \Gamma_{\theta,0}(\mathbf{q},z)
-\Sigma_{\theta}(\mathbf{q},z),
\label{eq:effective_phase_self_energy_definition}
\end{equation}
where $\Gamma_{\theta,0}$ denotes the memoryless amplitude-eliminated inverse
phase response evaluated at the same reference amplitude and local
coefficients. This definition separates the memory dressing of the fluctuation
response from possible memory-induced changes in the homogeneous reference
state. Explicitly,
\begin{align}
\Gamma_{\theta,0}(\mathbf{q},z) =z+D_Rq^2 
+ \frac{ D_Iq^2(b_A+D_Iq^2) }{ z+m_A+D_Rq^2 }.
\end{align}

The effective phase self-energy includes both the direct microscopic memory
contribution and the memory-induced modification of amplitude--phase mixing.
Within the regular infrared expansion, it takes the form
\begin{align}
\Sigma_{\theta}(\mathbf{q},z) \simeq \left(s_R+\frac{v}{u}s_I\right)z
+ \left(c_R+\frac{v}{u}c_I\right)q^2.
\label{eq:infrared_effective_phase_self_energy}
\end{align}
The phase stiffness can consequently be expressed as
\begin{equation}
\rho_{\theta} = \rho_{\theta,0} - \left.
\frac{\partial\Sigma_{\theta}(\mathbf{q},0)} {\partial q^2}
\right|_{\mathbf{q}=0}.
\label{eq:phase_stiffness_self_energy_relation}
\end{equation}
Similarly, the temporal phase coefficient satisfies
\begin{equation}
Z_{\theta} = 1- \left. \frac{\partial\Sigma_{\theta}(\mathbf{0},z)}
{\partial z} \right|_{z=0}.
\label{eq:phase_temporal_self_energy_relation}
\end{equation}

These relations express the macroscopic phase renormalization directly in
terms of the spatial and temporal derivatives of the effective phase
self-energy. Both reference and memory-dressed responses preserve global phase
symmetry, so $\Sigma_{\theta}(\mathbf{0},0)=0$. Memory renormalizes spatial
and temporal phase dynamics without producing a uniform static phase restoring
force.

\paragraph{Microscopic spectral representation.}

The microscopic origin of the spatial and temporal renormalization
coefficients can be clarified using the projected internal relaxation
operator. For a spatially translation-invariant linear complementary sector,
the collective self-energy takes the matrix form
\begin{equation}
\boldsymbol{\Sigma}(\mathbf{q},z) = L_{PQ}(\mathbf{q})
[zI+L_{QQ}(\mathbf{q})]^{-1} L_{QP}(\mathbf{q}).
\label{eq:spatial_microscopic_self_energy}
\end{equation}
When the projected dynamics admits the scalar complex-channel representation
introduced above, the rotating-frame self-energy becomes
\begin{equation}
\Sigma_c(\mathbf{q},z) = \sum_{\alpha} \frac{ B_{\alpha}(\mathbf{q}) }{
z+\lambda_{\alpha}(\mathbf{q}) +i\delta\omega_{\alpha}(\mathbf{q}) },
\label{eq:rotating_microscopic_spectral_self_energy}
\end{equation}
where $\delta\omega_{\alpha}(\mathbf q)=\omega_{\alpha}(\mathbf q)-\Omega_c$
and $B_{\alpha}$ is the scalar-channel biorthogonal coupling weight. Defining
$\mu_{\alpha,c}=\lambda_{\alpha}+i\delta\omega_{\alpha}$, we obtain the
temporal derivative
\begin{equation}
\left. \partial_z\Sigma_c(\mathbf{0},z) \right|_{z=0} = -\sum_{\alpha} \frac{
B_{\alpha}(\mathbf{0}) }{ \mu_{\alpha,c}^2(\mathbf{0}) }.
\label{eq:microscopic_temporal_phase_renormalization}
\end{equation}
This expression assumes that the relevant denominators are nonzero and that
the spectral sum can be differentiated. In a continuous spectral limit, the
corresponding interchange of differentiation and spectral integration requires
appropriate convergence conditions.

Assuming differentiable isotropic spectral branches and coupling weights, the
spatial derivative is
\begin{equation}
\begin{aligned}
\left. \partial_{q^2}\Sigma_c(\mathbf{q},0) \right|_{q=0} = \sum_{\alpha}
\frac{B_{\alpha}'} {\mu_{\alpha,c}}
- \sum_{\alpha} \frac{ B_{\alpha}\mu_{\alpha,c}' }{ \mu_{\alpha,c}^2 },
\end{aligned}
\label{eq:microscopic_spatial_phase_renormalization}
\end{equation}
where all quantities on the right-hand side are evaluated at $\mathbf{q}=0$,
and the prime denotes differentiation with respect to $q^2$ at fixed
collective frequency $\Omega_c$. The first contribution originates from the
spatial variation of the microscopic coupling weights, whereas the second
originates from the spatial dispersion of the internal complex relaxation
modes. At the expansion point, the temporal and spatial derivatives determine
the coefficients introduced above through
\begin{align}
s_R+is_I
&= \left. \partial_z\Sigma_c(\mathbf{0},z) \right|_{z=0}, \\
c_R+ic_I
&= \left. \partial_{q^2}\Sigma_c(\mathbf{q},0) \right|_{q=0}.
\end{align}
For real $z$ and the spatially isotropic kernels considered here, the real and
imaginary parts of these derivatives coincide with the derivatives of the
transformed real and imaginary time-domain kernels.

Modes near $\lambda_{\alpha}=0$ and $\omega_{\alpha}=\Omega_c$ may contribute
strongly to the derivatives if their coupling weights and spatial dispersion
remain appreciable. The phase response is therefore sensitive to the resonant
infrared organization of the microscopic complex relaxation spectrum. However,
neither the magnitude nor the sign of the renormalization is determined by the
density of slow modes alone. Both depend on the complex coupling weights and
the spatial dispersion of the participating modes. Consequently, the
accumulation of slow internal modes does not by itself guarantee an
enhancement of the dynamical phase stiffness or the stability of the
collective phase.

\paragraph{Controlled example of memory-induced phase renormalization.}

To illustrate the elementary mechanism, we consider a single internal
relaxation channel with
\begin{equation}
\Sigma_c(\mathbf{q},z) = \frac{g^2}{ z+\lambda+dq^2 },
\label{eq:single_mode_spatial_memory_self_energy}
\end{equation}
where $\lambda>0$, $d\geq0$, and $g$ is a real reciprocal coupling
coefficient. The internal mode is assumed to be resonant with the collective
oscillation frequency. Such a self-energy can be generated by a diffusive
internal complex mode $Y$ in the rotating frame,
\begin{equation}
\partial_tY = -\lambda Y+d\nabla^2Y+g\psi,
\end{equation}
with a reciprocal feedback contribution $gY$ to the collective field equation.
Eliminating this internal mode produces the self-energy in
Eq.~(\ref{eq:single_mode_spatial_memory_self_energy}).

The corresponding infrared derivatives are
\begin{align}
s_R&=-\frac{g^2}{\lambda^2},
& s_I&=0, \\
c_R&=-\frac{g^2d}{\lambda^2},
& c_I&=0.
\end{align}
Thus $Z_{\theta}=1+g^2/\lambda^2$ and
$\rho_{\theta}=\rho_{\theta,0}+g^2d/\lambda^2$. Consequently,
\begin{equation}
D_{\theta} = \frac{ \rho_{\theta,0}+g^2d/\lambda^2 }{ 1+g^2/\lambda^2 }.
\label{eq:single_mode_memory_phase_diffusion}
\end{equation}

For this particular reciprocal resonant channel, the spatial memory
contribution increases the dynamical phase stiffness when $d>0$. Nevertheless,
the resulting phase diffusion coefficient need not increase, because the
temporal coefficient is simultaneously enhanced. Introducing
$w=g^2/\lambda^2$, we can write $D_{\theta}=(\rho_{\theta,0}+wd)/(1+w)$. It
therefore interpolates between the bare collective phase diffusion coefficient
and the spatial relaxation coefficient of the internal mode. For a stable
reference phase dynamics with $\rho_{\theta,0}>0$, memory slows the phase
diffusion when $d<\rho_{\theta,0}$ and enhances it when $d>\rho_{\theta,0}$.

In the spatially local memory limit, $d=0$, we obtain
\begin{equation}
D_{\theta} = \frac{\rho_{\theta,0}}{1+g^2/\lambda^2}.
\label{eq:local_memory_suppressed_phase_diffusion}
\end{equation}
For a stable nonzero wave vector, the diffusive relaxation time
$\tau_{\theta}(q)=1/(D_{\theta}q^2)$ increases relative to the memoryless
reference as
\begin{equation}
\frac{\tau_{\theta}(q)} {\tau_{\theta,0}(q)} = 1+\frac{g^2}{\lambda^2}.
\label{eq:local_memory_phase_persistence_enhancement}
\end{equation}
This result explicitly demonstrates that microscopic memory can enhance the
temporal persistence of collective phase deformations without increasing the
leading dynamical phase stiffness.

The expansion requires $|z|\ll\lambda$, $dq^2\ll\lambda$, and $|z+\mathcal
R|\ll m_A$. The example therefore illustrates the distinction between phase
stiffness and phase persistence within a controlled finite-gap regime. As the
internal relaxation gap approaches zero, the domain of validity of the regular
expansion shrinks, and the full frequency-dependent memory response must be
retained.

\paragraph{Nonanalytic infrared phase dynamics.}

The regular expansion employed above requires the existence of the
corresponding temporal and spatial derivatives of the memory self-energy. For
example, the temporal derivative is related to the first moment of the
rotating-frame kernel,
\begin{equation}
\left. \partial_z\Sigma_c(\mathbf{0},z) \right|_{z=0} = -\int_0^{\infty}dt\,
tK_c(\mathbf{0},t),
\end{equation}
whenever this moment exists. Here $K_c(\mathbf{0},t)$ denotes the spatial
Fourier component at zero wave vector, rather than the real-space kernel
evaluated at the spatial origin.

The stationary self-energy may remain finite even when this temporal moment
diverges. Consider a nonoscillatory rotating-frame memory tail of the form
\begin{equation}
K_c(\mathbf{0},t) \sim C t^{-1-\beta}, \qquad 0<\beta<1,
\end{equation}
where $C$ is generally a complex coefficient. The stationary memory integral
converges at long times, whereas its first temporal moment diverges for
nonzero $C$. The corresponding low-frequency self-energy difference can be
written as
\begin{align}
\Sigma_c(\mathbf{0},0)-\Sigma_c(\mathbf{0},z) 
= \int_0^{\infty}dt\, K_c(\mathbf{0},t)(1-e^{-zt}).
\end{align}
The leading nonanalytic contribution generated by the long-time memory tail is
\begin{equation}
\Sigma_c(\mathbf{0},0) -\Sigma_c(\mathbf{0},z) \sim -C\Gamma(-\beta)z^{\beta},
\label{eq:nonanalytic_phase_memory_self_energy}
\end{equation}
where $\Gamma$ denotes the gamma function and the fractional power is defined
by analytic continuation from positive real $z$ into the causal Laplace
domain. Since $0<\beta<1$, the nonanalytic contribution dominates the regular
linear term in $z$ as $z\rightarrow0$.

For a noncritical amplitude sector, $\Gamma_{\theta,\rm eff}\simeq z+\mathcal
R+(v/u)\mathcal I$. Writing $C=C_R+iC_I$, the leading fractional temporal
coefficient is therefore
\begin{equation}
Z_{\beta} = -\Gamma(-\beta) \left( C_R+\frac{v}{u}C_I \right).
\label{eq:fractional_phase_temporal_coefficient}
\end{equation}
This expression explicitly connects the fractional temporal response to both
the direct microscopic memory feedback and the indirect contribution generated
by collective amplitude--phase mixing.

If the leading projected memory contribution does not cancel and the spatial
dependence remains regular and separable at leading order, the effective phase
response takes the infrared form
\begin{equation}
\Gamma_{\theta,\rm eff}(\mathbf{q},z) \simeq Z_{\beta}z^{\beta}
+\rho_{\theta}q^2.
\label{eq:fractional_infrared_phase_response}
\end{equation}
Here $\rho_{\theta}$ denotes the finite leading spatial coefficient, even
though the conventional temporal derivative defining $Z_{\theta}$ no longer
exists. The corresponding phase susceptibility becomes
\begin{equation}
\chi_{\theta\theta}(\mathbf{q},z) \simeq \frac{1}{
Z_{\beta}z^{\beta}+\rho_{\theta}q^2 }.
\label{eq:fractional_infrared_phase_susceptibility}
\end{equation}

For positive real $Z_{\beta}$ and $\rho_{\theta}$, the corresponding causal
phase dynamics exhibits a fractional relaxation structure. Balancing the
temporal and spatial contributions to the inverse phase response gives the
characteristic crossover time scale
\begin{equation}
\tau_{\theta}(q) \sim \left( \frac{Z_{\beta}} {\rho_{\theta}q^2}
\right)^{1/\beta}.
\label{eq:anomalous_phase_relaxation_timescale}
\end{equation}
Thus $\tau_{\theta}(q)\sim q^{-z_{\rm dyn}}$ with $z_{\rm dyn}=2/\beta$,
exceeding the ordinary diffusive exponent $2$. Unlike ordinary phase
diffusion, the fractional phase response does not generally correspond to a
single exponential relaxation. The time scale $\tau_{\theta}(q)$ characterizes
the crossover between the temporal memory contribution and the spatial
restoring response, rather than a unique exponential decay time or an
integrated correlation time. In this nonanalytic regime, a conventional phase
diffusion coefficient is not defined when the projected first temporal
derivative diverges. The full frequency-dependent response is required.

\subsection{Phase fluctuations, coherence length, and collective stability}

\paragraph{Effective phase fluctuations.}

For stationary stochastic driving, let
$\boldsymbol{\xi}=(\xi_A,\xi_{\theta})^T$ denote the normalized radial and
angular noise sources in the rotating frame, including noise transmitted
through the eliminated microscopic modes. Eliminating the radial fluctuation
from the coupled response equations gives
\begin{equation}
\Gamma_{\theta,\rm eff}^R\delta\theta = \xi_{\theta,\rm eff},
\label{eq:effective_stochastic_phase_response}
\end{equation}
where the effective phase noise is
\begin{equation}
\xi_{\theta,\rm eff} = \xi_{\theta} - \Gamma_{\theta A}^R
(\Gamma_{AA}^R)^{-1}\xi_A.
\label{eq:amplitude_dressed_phase_noise}
\end{equation}
Here $\Gamma_{\theta A}^R(\Gamma_{AA}^R)^{-1}=(b_A+\mathcal I)/(z+m_A+\mathcal
R)$ at $z=0^+-i\Omega$. Direct angular fluctuations and radial-to-angular
conversion therefore both contribute.

The spectral matrix of the effective noise is defined by
\begin{align}
&\langle \boldsymbol{\xi}(\mathbf{q},\Omega)
\boldsymbol{\xi}^{\dagger}(\mathbf{q}',\Omega') \rangle \nonumber\\
&\quad= (2\pi)^{d+1} \delta^{(d)}(\mathbf{q}-\mathbf{q}')
\delta(\Omega-\Omega') \mathsf{N}(\mathbf{q},\Omega),
\end{align}
where spatial homogeneity and temporal stationarity have been assumed. The
noise spectral matrix takes the form
\begin{equation}
\mathsf{N}(\mathbf{q},\Omega) =
\begin{pmatrix}
N_{AA}&N_{A\theta}\\
N_{\theta A}&N_{\theta\theta}
\end{pmatrix}.
\end{equation}
It is Hermitian and positive semidefinite, with $N_{\theta A}=N_{A\theta}^*$.

With $H_{\theta}=\Gamma_{\theta A}^R(\Gamma_{AA}^R)^{-1}$ and $\mathbf
T_{\theta}=(-H_{\theta},1)$, the effective phase noise spectrum is
\begin{equation}
N_{\theta,\rm eff} = \mathbf{T}_{\theta} \mathsf{N}
\mathbf{T}_{\theta}^{\dagger}.
\label{eq:effective_phase_noise_spectrum}
\end{equation}
Explicitly,
\begin{align}
N_{\theta,\rm eff} =N_{\theta\theta} +|H_{\theta}|^2N_{AA} 
-2\operatorname{Re} [H_{\theta}N_{A\theta}].
\end{align}
The effective phase noise thus contains the direct angular noise, the
amplitude-mediated contribution, and the cross-correlation between the radial
and angular noise sources.

At zero wave vector and frequency, $H_{\theta}(\mathbf{0},0)=b_A/m_A=v/u$. If
the noise spectrum has a finite limit,
\begin{equation}
\begin{aligned}
N_{\theta,\rm eff}(\mathbf{0},0) =N_{\theta\theta}
+\left(\frac{v}{u}\right)^2N_{AA} 
-2\frac{v}{u} \operatorname{Re}N_{A\theta},
\end{aligned}
\label{eq:infrared_effective_phase_noise}
\end{equation}
where the noise spectra on the right-hand side are evaluated at $\mathbf{q}=0$
and $\Omega=0$. This relation demonstrates that the nonlinear frequency shift
provides a mechanism through which radial fluctuations contribute to the
long-time collective phase fluctuations.

For stationary fluctuations of stable phase modes, the phase fluctuation
spectrum is therefore
\begin{equation}
S_{\theta}(\mathbf{q},\Omega) = |\chi_{\theta\theta}^R(\mathbf{q},\Omega)|^2
N_{\theta,\rm eff}(\mathbf{q},\Omega).
\label{eq:nonequilibrium_phase_fluctuation_spectrum}
\end{equation}
In the regular infrared regime, allowing for a possible weak explicit phase
restoring term, this becomes
\begin{equation}
S_{\theta}(\mathbf{q},\Omega) \simeq \frac{
N_{\theta,\rm eff}(\mathbf{q},\Omega) }{ Z_{\theta}^2\Omega^2
+(m_{\theta}+\rho_{\theta}q^2)^2 }.
\label{eq:infrared_phase_fluctuation_spectrum}
\end{equation}
The phase fluctuation spectrum is determined jointly by the collective
response and the effective noise generated by the microscopic dynamics. In a
general nonequilibrium neural system, these quantities are not constrained by
an equilibrium fluctuation--dissipation relation. Consequently, the
observation of a large phase fluctuation spectrum does not by itself determine
the magnitude of the phase stiffness.

\paragraph{Spatial phase correlations.}

To characterize the spatial and temporal organization of the collective phase,
we introduce the phase correlation function
\begin{equation}
C_{\theta}(\mathbf{r},t) = \left\langle
e^{i[\theta(\mathbf{r},t)-\theta(\mathbf{0},0)]} \right\rangle.
\label{eq:collective_phase_correlation_function}
\end{equation}
Here and below, $\theta$ denotes the slowly varying phase in the rotating
frame, corresponding to the phase fluctuation $\delta\theta$ introduced above.
For small radial fluctuations, $\psi\simeq A_0e^{i\theta}$ and
$\langle\psi(\mathbf r,t)\psi^*(\mathbf{0},0)\rangle\simeq
A_0^2C_{\theta}(\mathbf r,t)$. In the laboratory frame,
\begin{equation}
\begin{aligned}
\langle \phi(\mathbf{r},t)\phi^*(\mathbf{0},0) \rangle
\simeq A_0^2e^{-i\Omega_ct}C_{\theta}(\mathbf{r},t).
\end{aligned}
\label{eq:phase_dominated_collective_correlation}
\end{equation}
The collective oscillation frequency thus determines the oscillatory factor,
whereas the slowly varying phase correlation determines the spatial and
temporal coherence of the collective oscillation.

For Gaussian phase fluctuations with zero mean phase difference, the cumulant
expansion gives
\begin{equation}
C_{\theta}(\mathbf{r},t) = \exp\left[ -\frac{1}{2}W_{\theta}(\mathbf{r},t)
\right],
\label{eq:gaussian_collective_phase_correlation}
\end{equation}
where $W_{\theta}=\langle[\theta(\mathbf r,t)-\theta(\mathbf{0},0)]^2\rangle$.
For spatially homogeneous and stationary phase fluctuations, the phase
difference variance can be expressed as
\begin{align}
W_{\theta}(\mathbf{r},t) ={}&2\int\frac{d^dq}{(2\pi)^d}
\int\frac{d\Omega}{2\pi} S_{\theta}(\mathbf{q},\Omega) \nonumber\\
&\times [1-\cos(\mathbf{q}\cdot\mathbf{r}-\Omega t)].
\label{eq:phase_variance_spectral_representation}
\end{align}
The spatial and temporal phase correlations are therefore controlled by the
complete infrared structure of the phase response and the effective noise
spectrum.

The neutral global phase mode requires separate treatment in a finite unpinned
system because its phase may undergo stochastic diffusion rather than
stationary fluctuations. The spectral representation above is understood for
stationary nonuniform modes or for a system with an appropriate infrared
regularization. When the absolute phase variance diverges in the thermodynamic
limit, the phase difference variance is evaluated in the regularized system
before taking the corresponding limit.

\paragraph{Controlled white-noise phase model.}

To clarify the elementary dependence of phase fluctuations on the dynamical
stiffness, we consider the local phase equation in the regular infrared
regime,
\begin{equation}
Z_{\theta}\partial_t\theta = \rho_{\theta}\nabla^2\theta
-m_{\theta}\theta+\xi_{\theta,\rm eff},
\label{eq:local_stochastic_phase_equation}
\end{equation}
with $Z_{\theta}>0$, $\rho_{\theta}>0$, and $m_{\theta}\geq0$. The phase
restoring coefficient vanishes in the absence of explicit phase pinning. We
assume a zero-mean Gaussian effective phase noise that is spatially and
temporally white,
\begin{align}
\langle \xi_{\theta,\rm eff}(\mathbf{r},t)
\xi_{\theta,\rm eff}(\mathbf{r}',t') \rangle 
= 2\mathcal{D}_{\theta} \delta^{(d)}(\mathbf{r}-\mathbf{r}')
\delta(t-t'),
\end{align}
where $\mathcal D_{\theta}>0$ is an independent nonequilibrium noise
intensity, giving $N_{\theta,\rm eff}=2\mathcal D_{\theta}$.
Equation~(\ref{eq:infrared_phase_fluctuation_spectrum}) then determines the
frequency spectrum.

Integrating $S_{\theta}(\mathbf q,\Omega)$ over $d\Omega/(2\pi)$ for stable
modes with $m_{\theta}+\rho_{\theta}q^2>0$ gives
\begin{equation}
S_{\theta}(\mathbf{q}) = \frac{\mathcal{D}_{\theta}}{
Z_{\theta}(m_{\theta}+\rho_{\theta}q^2) }.
\label{eq:equal_time_phase_fluctuation_spectrum}
\end{equation}
The result is exact within the specified local Gaussian white-noise model. In
the unpinned limit, $m_{\theta}=0$, the long-wavelength phase fluctuations
exhibit the infrared form
\begin{equation}
S_{\theta}(\mathbf{q}) \sim \frac{\mathcal{D}_{\theta}}{
Z_{\theta}\rho_{\theta}q^2 }.
\label{eq:infrared_equal_time_phase_fluctuations}
\end{equation}
The strength of the phase fluctuations is thus controlled by the dynamical
stiffness, the temporal renormalization coefficient, and the effective noise
intensity.

For the spatially local resonant memory channel, $Z_{\theta}=1+g^2/\lambda^2$
and $\rho_{\theta}=\rho_{\theta,0}$. At fixed noise intensity,
$S_{\theta}(\mathbf q)=\mathcal
D_{\theta}/[(1+g^2/\lambda^2)\rho_{\theta,0}q^2]$. At fixed $\rho_{\theta}$
and $\mathcal D_{\theta}$, increasing the temporal coefficient yields
$\tau_{\theta}(q)\propto Z_{\theta}$ but $S_{\theta}(\mathbf q)\propto
Z_{\theta}^{-1}$. This example demonstrates that slower phase relaxation does
not necessarily imply stronger phase fluctuations. In a general microscopic
system, however, the elimination of internal degrees of freedom also modifies
the effective noise spectrum. Microscopic memory may therefore influence phase
coherence through all three quantities, $Z_{\theta}$, $\rho_{\theta}$, and
$\mathcal{D}_{\theta}$. A change in the memory self-energy alone is not
sufficient to determine the resulting fluctuation amplitude.

\paragraph{Phase response length.}

For weak explicit pinning $m_{\theta}>0$, the regular static response is
$\chi_{\theta\theta}^R(\mathbf q,0)\simeq (m_{\theta}+\rho_{\theta}q^2)^{-1}$.
For positive stiffness the associated response length is
\begin{equation}
\xi_{\theta} = \sqrt{\frac{\rho_{\theta}}{m_{\theta}}}.
\label{eq:collective_phase_response_length}
\end{equation}
This length characterizes the spatial range of the linear phase response to a
localized static perturbation. For example, in the one-dimensional continuum
phase model, the corresponding real-space static response is
\begin{align}
\chi_{\theta\theta}^R(r,0)
= \int_{-\infty}^{\infty} \frac{dq}{2\pi}
\frac{e^{iqr}}{m_{\theta}+\rho_{\theta}q^2} 
= \frac{1}{2\sqrt{m_{\theta}\rho_{\theta}}} e^{-|r|/\xi_{\theta}}.
\end{align}
The spatial decay of the response is therefore governed by the length
$\xi_{\theta}$.

For $m_{\theta}\to0^+$, $\xi_{\theta}\to\infty$ if the stiffness remains
finite and positive. Such a divergence does not necessarily imply perfect
phase coherence throughout the system. The actual phase correlations remain
dependent on fluctuations, spatial dimensionality, finite system size, and
possible nonlinear phase configurations. The response length defined above
should therefore be distinguished from a correlation length extracted directly
from the decay of $C_{\theta}(\mathbf{r},0)$. The former characterizes the
spatial restoring response, whereas the latter characterizes the spatial
coherence of the fluctuating collective phase.

\paragraph{Infrared phase fluctuations in different spatial dimensions.}

For the unpinned Gaussian white-noise model, the equal-time phase difference
variance follows from Eq.~(\ref{eq:phase_variance_spectral_representation}) as
\begin{align}
W_{\theta}(\mathbf{r},0) = \frac{2\mathcal{D}_{\theta}}
{Z_{\theta}\rho_{\theta}} \int\frac{d^dq}{(2\pi)^d} 
\frac{1-\cos(\mathbf{q}\cdot\mathbf{r})}{q^2}.
\label{eq:dimensional_phase_fluctuation_integral}
\end{align}
The integral is understood with an appropriate microscopic ultraviolet cutoff
and, when necessary, a finite-size infrared regularization. We consider the
long-distance behavior in the thermodynamic limit.

In one spatial dimension, the integral becomes
\begin{equation}
W_{\theta}(r,0) = \frac{2\mathcal{D}_{\theta}} {\pi Z_{\theta}\rho_{\theta}}
\int_0^{\Lambda}dq\, \frac{1-\cos(qr)}{q^2},
\end{equation}
where $\Lambda$ is the microscopic cutoff. Using $\int_0^{\infty}dx\,(1-\cos
x)/x^2=\pi/2$, the leading long-distance variance is
\begin{equation}
W_{\theta}(r,0) \simeq \frac{\mathcal{D}_{\theta}}
{Z_{\theta}\rho_{\theta}}|r|.
\end{equation}
The correlation decays as $C_{\theta}(r,0)\sim e^{-|r|/\ell_{\theta}}$, with
\begin{equation}
\ell_{\theta} = \frac{2Z_{\theta}\rho_{\theta}} {\mathcal{D}_{\theta}}.
\label{eq:one_dimensional_phase_correlation_length}
\end{equation}
Thus, even in the absence of explicit phase pinning, the spatial phase
correlation length remains finite for nonzero noise intensity and finite
positive $Z_{\theta}\rho_{\theta}$. This result explicitly distinguishes the
fluctuation-controlled correlation length $\ell_{\theta}$ from the divergent
static response length $\xi_{\theta}$.

In two spatial dimensions, angular integration gives
\begin{equation}
W_{\theta}(r,0) = \frac{\mathcal{D}_{\theta}} {\pi Z_{\theta}\rho_{\theta}}
\int_0^{\Lambda}\frac{dq}{q} [1-J_0(qr)],
\end{equation}
where $J_0$ denotes the zeroth-order Bessel function of the first kind. At
distances large compared with the microscopic length scale, the integral grows
logarithmically,
\begin{equation}
W_{\theta}(r,0) \simeq \frac{\mathcal{D}_{\theta}}
{\pi Z_{\theta}\rho_{\theta}} \ln\left(\frac{r}{\ell_0}\right),
\end{equation}
where $\ell_0$ is a microscopic length scale associated with the ultraviolet
regularization. The Gaussian correlation decays as
$C_{\theta}(r,0)\sim(r/\ell_0)^{-\eta_{\theta}}$, with
\begin{equation}
\eta_{\theta} = \frac{\mathcal{D}_{\theta}} {2\pi Z_{\theta}\rho_{\theta}}.
\label{eq:two_dimensional_phase_correlation_exponent}
\end{equation}
The temporal memory renormalization and the dynamical phase stiffness
therefore jointly determine the spatial decay of phase coherence within this
Gaussian white-noise description.

For general spatial dimension $d$, the long-wavelength contribution to the
equal-time phase variance scales as
\begin{equation}
\langle\theta^2\rangle_{\rm IR} \propto \int_0^{\Lambda}dq\,q^{d-3}.
\end{equation}
For $d>2$ this integral is infrared convergent, allowing a nonzero
large-distance limit of $C_{\theta}(r,0)$ within the Gaussian approximation.
These results illustrate that a finite local phase stiffness does not
necessarily guarantee macroscopic phase coherence. For the same positive
stiffness, the long-distance phase correlations may exhibit exponential decay,
algebraic decay, or long-range coherence, depending on spatial dimensionality
and the effective fluctuation strength.

The dimensional scaling relations derived above are restricted to the regular
infrared regime and the linear Gaussian white-noise phase model. They do not
directly apply to the nonanalytic fractional memory regime discussed in the
preceding subsection. Nonlinear phase-gradient terms, topological defects,
phase slips, and nonequilibrium fluctuation effects may also modify the
asymptotic behavior. In particular, the two-dimensional algebraic correlation
derived here does not by itself establish a Berezinskii--Kosterlitz--Thouless
transition \cite{kosterlitz1973}.

\paragraph{Collective phase stability.}

The linear stability of the homogeneous oscillatory state within the projected
collective sector is determined by the analytic structure of the full
amplitude--phase response matrix. In a regime where the collective response is
characterized by isolated poles, the corresponding characteristic equation is
\begin{equation}
\det\boldsymbol{\Gamma}(\mathbf{q},z)=0.
\label{eq:collective_phase_stability_condition}
\end{equation}
Using the amplitude--phase inverse response matrix derived above, we obtain
\begin{align}
\det\boldsymbol{\Gamma} = (z+m_A+\mathcal{R})(z+\mathcal{R}) 
+ \mathcal{I}(b_A+\mathcal{I}).
\end{align}
For an invertible amplitude block, $\det\boldsymbol{\Gamma}=(z+m_A+\mathcal
R)\Gamma_{\theta,\rm eff}$. The phase branch is determined by the effective
inverse phase response.

For an unpinned system with a simple neutral phase mode and finite nonzero
$Z_{\theta}$, Sec.~V.C gives $z_{\theta}(\mathbf q)\simeq-D_{\theta}q^2$.
Positive $D_{\theta}$ ensures decay at sufficiently small nonzero wave
vectors, whereas negative $D_{\theta}$ gives growth. The regular infrared
stability criterion is
\begin{equation}
D_{\theta} = \frac{ D_R-c_R+(v/u)(D_I-c_I) }{ 1-s_R-(v/u)s_I } >0.
\label{eq:memory_renormalized_phase_stability}
\end{equation}
The microscopic memory self-energy may therefore stabilize or destabilize the
collective phase configuration through its renormalization of both the spatial
and temporal response coefficients. This criterion concerns the
long-wavelength phase branch and does not establish the stability of the
complete microscopic system. The latter additionally requires the stability of
the amplitude branch, finite-wave-vector collective modes, and any internal
modes that are not represented in the projected collective response.

When the leading phase diffusion coefficient vanishes, higher-order spatial
derivatives and possible nonanalytic memory contributions must be retained. If
the memory self-energy develops a nonanalytic infrared structure, the
stability analysis must account for the full analytic structure of the
retarded response, including possible branch-cut contributions rather than
isolated poles alone. A phase instability may lead to spatially modulated
oscillatory states, propagating phase structures, or more complicated
collective dynamics, depending on the nonlinear and microscopic coupling
structure. The present analysis establishes the linear response criterion for
such instabilities, rather than specifying their nonlinear final states.

\paragraph{Collective phase rigidity and temporal organization.}

Spatial phase rigidity, temporal persistence, and fluctuation-controlled
coherence are physically distinct: $\rho_{\theta}$ governs the static spatial
response, $Z_{\theta}$ contributes to the phase relaxation timescale, and the
effective noise determines fluctuations jointly with the response. A nonzero
collective amplitude or high modal phase alignment alone establishes none of
these properties.

\begin{figure}[t]
\centering
\paperfigure[scale=0.52, trim=0.5cm 0.7cm 0cm 0cm]{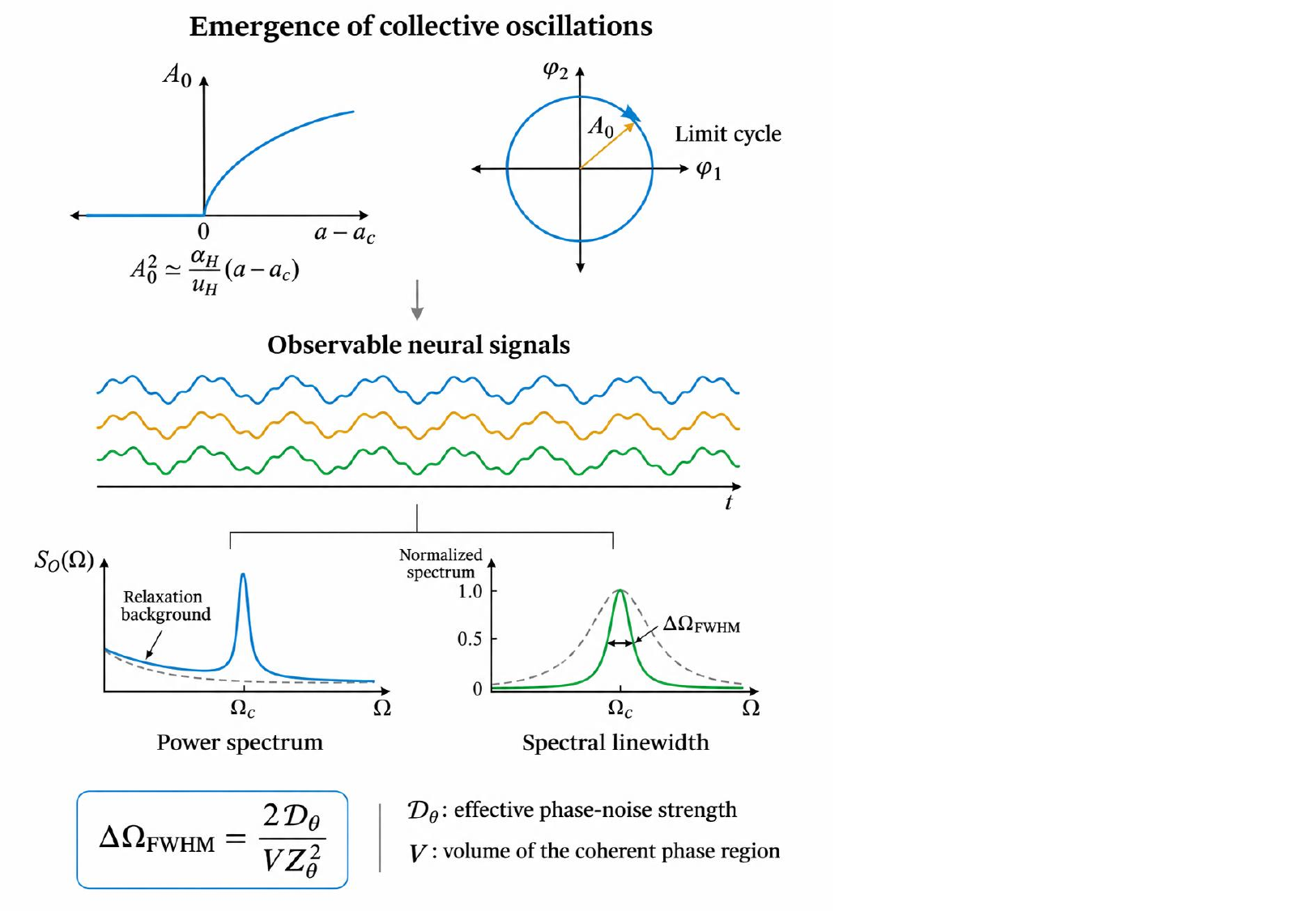}
\caption{Emergence of collective oscillations and observable
neural dynamics. Near a supercritical Hopf bifurcation, the
complex collective field develops a finite oscillation
amplitude $A_0$ and a stable limit cycle. The collective
oscillation contributes to observable neural signals, whose
power spectra may contain an oscillatory peak superimposed
on a broad relaxation background. In the regular phase
diffusion regime, memory-induced temporal renormalization
modifies the spectral linewidth of the collective oscillation.
At fixed effective phase-noise strength and coherent volume,
enhanced temporal dressing suppresses global phase diffusion
and narrows the oscillatory spectral peak. The presence of
a spectral peak alone does not establish autonomous
collective order. All configurations and spectra are schematic.}
\label{fig:collective_oscillations_observables}
\end{figure}

%=======================================
\section{Neural Oscillations, Dynamical Bifurcations,
and Observable Signatures}
%=======================================

Neural recordings, including electroencephalography (EEG),
magnetoencephalography (MEG), and local field potentials
(LFPs), provide indirect access to distributed neural
dynamics. We distinguish microscopic circulation frequencies,
memory-dressed collective resonances, and self-sustained
collective oscillations through their dynamical response,
spectral properties, and phase organization.
Figure~\ref{fig:collective_oscillations_observables} illustrates
the connection between collective oscillations and their
observable spectral signatures.

\subsection{Emergence of collective oscillations}

\paragraph{Memoryless collective oscillatory dynamics.}

As a reference, we first consider the spatially homogeneous complex collective
field in the absence of microscopic memory and external driving,
\begin{equation}
\partial_t\phi = (a-i\Omega_0)\phi -(u+iv)|\phi|^2\phi,
\label{eq:local_collective_hopf_equation}
\end{equation}
where $a=JA_c-r_0$ is the collective control parameter, $u>0$ determines
nonlinear amplitude saturation, and $v$ characterizes the amplitude-dependent
frequency shift. Using the amplitude--phase representation introduced in
Sec.\~IV, $\phi=Ae^{i\theta}$, the corresponding local amplitude and phase
dynamics are
\begin{align}
\partial_t A
&=aA-uA^3,
\label{eq:local_hopf_amplitude_equation}
\\
\partial_t\theta
&=-\Omega_0-vA^2,
\label{eq:local_hopf_phase_equation}
\end{align}
where the phase equation is defined for nonzero amplitude.

For $a<0$, the zero-amplitude state is linearly stable. Small perturbations
decay toward zero and exhibit damped oscillations when $\Omega_0\neq0$. At
$a=0$, the linear amplitude restoring coefficient vanishes, while the cubic
term produces nonlinear amplitude relaxation. For $a>0$, the zero-amplitude
state becomes unstable and a stable finite-amplitude branch emerges. The
attracting stationary amplitude is
\begin{equation}
A_0=
\begin{cases}
0, & a\leq0,\\[2pt] \sqrt{a/u}, & a>0.
\end{cases}
\label{eq:local_hopf_stationary_amplitude}
\end{equation}

On the finite-amplitude branch ($a>0$), the collective state is
$\phi_0(t)=A_0e^{-i\Omega_ct+i\theta_0}$, with the amplitude-dependent
oscillation frequency
\begin{equation}
\Omega_c=\Omega_0+\frac{v}{u}a.
\label{eq:local_hopf_oscillation_frequency}
\end{equation}
For a nonzero onset frequency, $\Omega_0\neq0$, the transition at $a=0$
corresponds to a supercritical Hopf bifurcation 
\cite{stuart1958,cross1993,aranson2002}.
The collective oscillation
amplitude grows continuously according to $A_0\sim a^{1/2}, \quad
a\rightarrow0^+$. The radial restoring coefficient is $m_A=2a$, whereas the
uniform phase direction remains neutral, consistently with the
amplitude--phase fluctuation analysis in Sec.\~V.

\paragraph{Memory-dressed oscillatory instability.}

We now restore the microscopic memory contribution derived in Sec.\~III. In the
absence of external driving, the spatially homogeneous collective equation
becomes
\begin{align}
\partial_t\phi(t) ={}& (a-i\Omega_0)\phi(t) -(u+iv)|\phi(t)|^2\phi(t)
\nonumber\\
&+ \int_0^t ds\,K_{\Sigma}(t-s)\phi(s).
\label{eq:memory_dressed_hopf_dynamics}
\end{align}
Linearization about the zero-amplitude state gives the response of Sec.\~III,
\begin{equation}
G_{\phi}(z) = \frac{1}{ z-a+i\Omega_0-\Sigma(z) },
\label{eq:collective_hopf_linear_propagator}
\end{equation}
where $\Sigma(z)$ is the microscopic memory self-energy. The corresponding
characteristic equation is
\begin{equation}
z-a+i\Omega_0-\Sigma(z)=0.
\label{eq:memory_dressed_characteristic_equation}
\end{equation}

An oscillatory instability occurs when a complex-conjugate pair of eigenvalues
of the underlying real dynamical system reaches the imaginary axis at a
nonzero frequency. Writing the critical pole as $z_c=-i\Omega_H, \quad
\Omega_H\neq0$, and using the retarded self-energy
$\Sigma^R(\Omega_H)=\Sigma(0^+-i\Omega_H)$, the critical conditions are
\begin{align}
a_c
&=-\operatorname{Re}\Sigma^R(\Omega_H),
\label{eq:memory_hopf_critical_parameter}
\\
\Omega_H
&=\Omega_0-\operatorname{Im}\Sigma^R(\Omega_H).
\label{eq:memory_hopf_critical_frequency}
\end{align}
Since $a=JA_c-r_0$, the corresponding critical collective coupling is
\begin{equation}
J_H = \frac{ r_0-\operatorname{Re}\Sigma^R(\Omega_H) }{A_c}.
\label{eq:memory_dressed_hopf_critical_coupling}
\end{equation}
These conditions determine the candidate bifurcation point: the real
self-energy shifts the threshold and its imaginary part shifts the onset
frequency.

The microscopic spectral representation of the self-energy shows that internal
modes close to resonance with $\Omega_H$ can contribute strongly to the
instability condition. In particular, a slowly relaxing resonant mode with a
positive real coupling weight can lower the collective coupling required for
oscillation onset. For general complex coupling weights, however, the
contribution need not have a definite sign. The critical conditions identify
candidate oscillatory instabilities rather than establishing a Hopf
bifurcation by themselves. A regular Hopf bifurcation additionally requires an
isolated simple critical eigenvalue pair, a nonzero crossing velocity, and the
stability of the remaining dynamical modes. We examine the crossing condition
and the nonlinear saturation below.

\paragraph{Transversality of the oscillatory instability.}

To determine the crossing velocity of the critical collective pole, we
differentiate Eq.\~(\ref{eq:memory_dressed_characteristic_equation}) with
respect to the control parameter $a$. We assume that $a$ is varied through the
collective coupling $J$, while the reference microscopic relaxation operator
and the associated memory self-energy remain fixed. Implicit differentiation
gives
\begin{equation}
\left[1-\partial_z\Sigma(z)\right] \frac{dz}{da}=1.
\end{equation}
Consequently, for a simple critical pole,
\begin{equation}
\left.\frac{dz}{da}\right|_{a=a_c} = \frac{1}{1-\partial_z\Sigma(z_c)}.
\label{eq:memory_hopf_pole_crossing_velocity}
\end{equation}

We introduce the complex dynamical renormalization coefficient
\begin{equation}
Z_H=1-\partial_z\Sigma(z_c).
\label{eq:hopf_dynamical_renormalization}
\end{equation}
The coefficient $Z_H$ is the inverse pole residue. Using the microscopic
spectral representation of Sec.\~III yields
\begin{equation}
Z_H = 1+ \sum_{\alpha} \frac{B_{\alpha}}{ [\lambda_{\alpha}
+i(\omega_{\alpha}-\Omega_H)]^2 }.
\label{eq:microscopic_hopf_renormalization}
\end{equation}
Here $B_{\alpha}$ denotes the complex coupling weight of the corresponding
internal relaxation mode. The expression assumes that the spectral derivative
exists and that the critical pole is separated from singularities of the
complementary-sector response.

Defining $Z_H^{-1}=\alpha_H+i\beta_H$, the critical pole near the instability
takes the form
\begin{equation}
z(a) \simeq -i\Omega_H +(\alpha_H+i\beta_H)(a-a_c).
\end{equation}
The corresponding growth rate and linear oscillation frequency are therefore
\begin{align}
\operatorname{Re}z(a)
&\simeq\alpha_H(a-a_c), \\
-\operatorname{Im}z(a)
&\simeq\Omega_H-\beta_H(a-a_c).
\end{align}
The transversality condition for a regular Hopf bifurcation is
$\operatorname{Re}(Z_H^{-1})\neq0$. For an instability induced by increasing
$a$, the crossing condition becomes
\begin{equation}
\alpha_H=\operatorname{Re}(Z_H^{-1})>0.
\label{eq:memory_hopf_transversality_condition}
\end{equation}
The real part of $Z_H^{-1}$ controls growth or decay near the critical point,
whereas its imaginary part controls the frequency shift.

The spectral expression for $Z_H$ demonstrates that the crossing dynamics is
particularly sensitive to slowly relaxing internal modes near resonance with
the critical collective frequency. For a broad resonant infrared spectrum, the
derivative of the self-energy may become large or divergent. If the
self-energy becomes nonanalytic at the critical frequency, a finite local
coefficient $Z_H$ may no longer exist, and the conventional Hopf reduction
need not remain valid.

\paragraph{Memory-renormalized nonlinear amplitude dynamics.}

Near a regular oscillatory instability, write $\delta a=a-a_c$ and
$\phi(t)=e^{-i\Omega_H t}\Psi(t)$, where $\Psi$ is a slowly varying complex
envelope. In the rotating frame, the collective equation becomes
\begin{align}
\partial_t\Psi ={}& [a+i(\Omega_H-\Omega_0)]\Psi \nonumber\\
&-(u+iv)|\Psi|^2\Psi +\mathcal{M}_H[\Psi],
\end{align}
where
\begin{equation}
\mathcal{M}_H[\Psi](t) = \int_0^{\infty}d\tau\,
K_{\Sigma}(\tau)e^{i\Omega_H\tau} \Psi(t-\tau).
\end{equation}
The stationary-history representation is used after the initial microscopic
transients have decayed.

Following the rotating-frame memory expansion developed in Secs.\~IV and V, we
retain the leading temporal derivative of the slowly varying envelope,
\begin{equation}
\mathcal{M}_H[\Psi] \simeq \Sigma(z_c)\Psi
+\partial_z\Sigma(z_c)\partial_t\Psi.
\end{equation}
This reduction requires a sufficiently regular memory kernel and a separation
between the slow envelope dynamics and the relevant internal relaxation time
scales. Using the critical condition $a_c+i(\Omega_H-\Omega_0)+\Sigma(z_c)=0$,
the leading nonlinear envelope equation becomes
\begin{equation}
Z_H\partial_t\Psi = \delta a\,\Psi -(u+iv)|\Psi|^2\Psi.
\label{eq:memory_renormalized_hopf_envelope}
\end{equation}

Using $Z_H^{-1}=\alpha_H+i\beta_H$, the envelope equation can be written in
the conventional local form
\begin{equation}
\partial_t\Psi = (\alpha_H+i\beta_H)\delta a\,\Psi -(u_H+iv_H)|\Psi|^2\Psi,
\end{equation}
where the effective nonlinear coefficient satisfies
$u_H+iv_H=\frac{u+iv}{Z_H}$. Separating its real and imaginary components
gives
\begin{equation}
\begin{aligned}
u_H&=\alpha_Hu-\beta_Hv,\\
v_H&=\alpha_Hv+\beta_Hu.
\end{aligned}
\label{eq:memory_renormalized_hopf_nonlinearity}
\end{equation}
These relations demonstrate that even a linear microscopic memory contribution
can renormalize the effective nonlinear amplitude dynamics. The complex
temporal renormalization mixes the dissipative nonlinear saturation
coefficient $u$ with the reactive nonlinear frequency coefficient $v$.

Writing the envelope as $\Psi=Ae^{i\vartheta}$, we obtain
\begin{align}
\partial_t A
&=\alpha_H\delta a\,A-u_HA^3, \\
\partial_t\vartheta
&=\beta_H\delta a-v_HA^2.
\end{align}
For $\alpha_H>0$ and $u_H>0$, the collective oscillatory state emerges through
a supercritical Hopf bifurcation. On the unstable side of the transition,
$\delta a>0$, the leading stationary amplitude is
\begin{equation}
A_0^2 \simeq \frac{\alpha_H}{u_H}\delta a.
\label{eq:memory_hopf_amplitude_scaling}
\end{equation}
The corresponding collective oscillation frequency is
\begin{equation}
\Omega_c \simeq \Omega_H-\beta_H\delta a+v_HA_0^2.
\label{eq:memory_hopf_nonlinear_frequency_shift}
\end{equation}
The conventional square-root amplitude scaling is therefore retained in the
regular supercritical regime, while its coefficient and the nonlinear
frequency shift are renormalized by microscopic memory.

The leading radial relaxation rate around the stable finite-amplitude envelope
is
\begin{equation}
\gamma_{A,H} = 2u_HA_0^2 \simeq 2\alpha_H\delta a.
\label{eq:memory_hopf_amplitude_relaxation}
\end{equation}
This rate characterizes the slow radial branch near the bifurcation, rather
than the local amplitude restoring coefficient $m_A=2uA_0^2$ introduced in
Sec.\~V. The latter is a coefficient of the uneliminated amplitude--phase
response matrix, whereas $\gamma_{A,H}$ includes the temporal memory
renormalization.

Importantly, the sign of the effective nonlinear coefficient $u_H$ need not
coincide with the sign of the bare coefficient $u$. Even for $u>0$, the
reactive memory renormalization may produce $u_H=\alpha_Hu-\beta_Hv<0$. For
$\alpha_H>0$, this corresponds to a locally subcritical Hopf bifurcation. The
cubic envelope equation then possesses an unstable small-amplitude oscillatory
branch on the linearly stable side, $\delta a<0$, rather than a stable
small-amplitude branch on the unstable side. Higher-order nonlinear
contributions are required to determine whether stable finite-amplitude
oscillatory states, bistability, or hysteresis occur. The degenerate case
$u_H=0$ likewise requires a higher-order amplitude expansion.

These results are obtained within the controlled model with a linear
complementary sector and a local collective cubic nonlinearity. More general
microscopic nonlinearities may generate additional nonlinear memory
contributions to the effective Hopf coefficients.

\paragraph{Nonlinear oscillation self-consistency.}

The local envelope equation describes the collective oscillatory dynamics near
a regular Hopf instability. Beyond this approximation, the stationary
oscillation amplitude and frequency are determined by the full nonlinear
self-consistency conditions established in Secs.\~III and V,
\begin{align}
uA_0^2
&=a+\operatorname{Re}\Sigma^R(\Omega_c), \nonumber\\
\Omega_c
&=\Omega_0+vA_0^2 -\operatorname{Im}\Sigma^R(\Omega_c).
\label{eq:nonlinear_oscillatory_self_consistency}
\end{align}
These relations retain the complete frequency dependence of the microscopic
memory self-energy. Eliminating the stationary amplitude gives the nonlinear
frequency self-consistency equation
\begin{equation}
\begin{aligned}
\Omega_c =\Omega_0 +\frac{v}{u} [a+\operatorname{Re}\Sigma^R(\Omega_c)]
-\operatorname{Im}\Sigma^R(\Omega_c).
\end{aligned}
\label{eq:collective_frequency_self_consistency}
\end{equation}
A nonzero-amplitude solution additionally requires
$a+\operatorname{Re}\Sigma^R(\Omega_c)>0$.

The consistency between the full nonlinear stationary conditions and the local
Hopf reduction can be verified by expanding around the critical point. Writing
$a=a_c+\delta a, \quad \Omega_c=\Omega_H+\delta\Omega$, the self-energy near
the critical frequency becomes
\begin{equation}
\Sigma^R(\Omega_c) \simeq \Sigma^R(\Omega_H)
-i\delta\Omega\,\partial_z\Sigma(z_c).
\end{equation}
Subtracting the critical condition from the full stationary oscillation
equation gives
\begin{equation}
-iZ_H\delta\Omega \simeq \delta a-(u+iv)A_0^2.
\label{eq:nonlinear_hopf_self_consistency}
\end{equation}
Multiplication by $Z_H^{-1}$ and separation into real and imaginary components
recover Eqs.\~(\ref{eq:memory_hopf_amplitude_scaling}) and
(\ref{eq:memory_hopf_nonlinear_frequency_shift}). The memory-renormalized Hopf
envelope is therefore consistent with the full nonlinear oscillation
conditions to leading order near the critical point.

Away from the critical regime, a structured microscopic memory spectrum may
produce multiple solutions of the nonlinear frequency self-consistency
equation. The stability of each candidate oscillatory state must be determined
from the full amplitude--phase fluctuation response developed in Sec.\~V,
together with the stability of the complementary microscopic sector. The
existence of multiple self-consistent frequencies identifies alternative
candidate oscillatory states of the same collective field; it does not
establish their stability or simultaneous excitation.

\subsection{Neural power spectra and nonequilibrium fluctuations}

\paragraph{Microscopic neural fluctuation spectrum.}

We first consider the linearized microscopic dynamics around a stable
stationary reference state,
\begin{equation}
\partial_t\delta\mathbf{x} = -L_{\rm eff}\delta\mathbf{x}+\boldsymbol{\eta},
\label{eq:observable_linear_neural_dynamics}
\end{equation}
where $L_{\rm eff}$ denotes the linearized microscopic relaxation operator.
The operator may be non-Hermitian and may possess both relaxational and
oscillatory eigenmodes. Using the Fourier convention
\begin{equation}
\delta\mathbf{x}(\Omega) = \int_{-\infty}^{\infty}dt\,
e^{i\Omega t}\delta\mathbf{x}(t),
\end{equation}
the microscopic retarded propagator is
\begin{equation}
\mathsf{G}_x^R(\Omega) = [-i\Omega I+L_{\rm eff}]^{-1}.
\label{eq:microscopic_neural_retarded_propagator}
\end{equation}

The stationary noise spectral matrix is defined by
\begin{align}
\left\langle \boldsymbol{\eta}(\Omega) \boldsymbol{\eta}^{\dagger}(\Omega')
\right\rangle 
= 2\pi\delta(\Omega-\Omega')\mathsf{N}_x(\Omega).
\end{align}
Similarly, the microscopic fluctuation spectrum is defined through
\begin{align}
\left\langle \delta\mathbf{x}(\Omega) \delta\mathbf{x}^{\dagger}(\Omega')
\right\rangle 
= 2\pi\delta(\Omega-\Omega')\mathsf{S}_x(\Omega).
\end{align}
Following the nonequilibrium response formulation developed in Sec.\~III, the
microscopic neural fluctuation spectrum is
\begin{equation}
\mathsf{S}_x(\Omega) = \mathsf{G}_x^R(\Omega) \mathsf{N}_x(\Omega)
\mathsf{G}_x^A(\Omega),
\label{eq:microscopic_neural_power_spectrum}
\end{equation}
where $\mathsf{G}_x^A(\Omega)=[\mathsf{G}_x^R(\Omega)]^{\dagger}$. This
relation is exact for stable linear dynamics with stationary additive
stochastic driving. It remains valid for nonreciprocal and nonnormal
microscopic relaxation operators and does not require an equilibrium
fluctuation--dissipation relation.

\paragraph{Complex microscopic spectral representation.}

To establish the connection between the microscopic complex relaxation
spectrum and the neural fluctuation spectrum, we employ the biorthogonal
spectral representation introduced in Secs.\~II and III. For a diagonalizable
microscopic relaxation operator, let $\mathbf{v}_{\alpha}$ and
$\mathbf{w}_{\alpha}$ denote its right and left eigenvectors, respectively,
with $\mathbf{w}_{\alpha}^{\dagger}\mathbf{v}_{\beta} =\delta_{\alpha\beta}$
and eigenvalues $\mu_{\alpha}=\lambda_{\alpha}+i\omega_{\alpha}$. The retarded
propagator can then be written as
\begin{equation}
\mathsf{G}_x^R(\Omega) = \sum_{\alpha} \frac{
\mathbf{v}_{\alpha}\mathbf{w}_{\alpha}^{\dagger} }{
\lambda_{\alpha}-i(\Omega-\omega_{\alpha}) }.
\label{eq:observable_biorthogonal_propagator}
\end{equation}

Introducing the modal inverse response $d_{\alpha}(\Omega) =
\lambda_{\alpha}-i(\Omega-\omega_{\alpha})$, and substituting the spectral
representation into Eq.\~(\ref{eq:microscopic_neural_power_spectrum}), we
obtain
\begin{equation}
\mathsf{S}_x(\Omega) = \sum_{\alpha\beta} \frac{ \mathbf{v}_{\alpha}
\mathcal{N}_{\alpha\beta}(\Omega) \mathbf{v}_{\beta}^{\dagger} }{
d_{\alpha}(\Omega)d_{\beta}^{*}(\Omega) }.
\label{eq:biorthogonal_neural_fluctuation_spectrum}
\end{equation}
Here $\mathcal{N}_{\alpha\beta}(\Omega) = \mathbf{w}_{\alpha}^{\dagger}
\mathsf{N}_x(\Omega)\mathbf{w}_{\beta}$ denotes the stochastic driving
spectral matrix in the biorthogonal microscopic mode basis. The fluctuation
spectrum depends on eigenvectors and modal noise correlations as well as
eigenvalues.

In particular, even for isotropic microscopic white noise,
$\mathsf{N}_x(\Omega)=2DI$, the modal noise matrix becomes
\begin{equation}
\mathcal{N}_{\alpha\beta} = 2D\mathbf{w}_{\alpha}^{\dagger}\mathbf{w}_{\beta}.
\label{eq:nonnormal_modal_noise_correlations}
\end{equation}
For nonnormal microscopic dynamics, this matrix is generally not diagonal.
Independent stochastic driving in the original microscopic coordinates may
consequently generate correlated fluctuations in the biorthogonal mode basis.
Consequently, a microscopic eigenvalue density alone cannot determine the
fluctuation spectrum.

\paragraph{Memory-dressed collective fluctuation spectrum.}

Eliminating the complementary microscopic degrees of freedom generates
both a retarded memory self-energy and a frequency-dependent effective
noise spectrum. For the two real components of the collective field,
the projected response derived in Sec.\~III gives
\begin{equation}
\mathsf{S}_{P}(\Omega) = \mathsf{G}_{P,J}^R(\Omega)
\mathsf{N}_{\rm eff}(\Omega)\mathsf{G}_{P,J}^A(\Omega),
\label{eq:observable_collective_fluctuation_spectrum}
\end{equation}
where $\mathsf{N}_{\rm eff}$ is the effective noise spectral matrix.

When the scalar complex representation is closed, the spectrum about
a stable zero-amplitude state is $S_{\phi}=|G_{\phi}^R|^2N_{\rm eff}$,
with $N_{\rm eff}$ the corresponding scalar noise spectrum. Writing
$\Sigma^R=\Sigma'+i\Sigma''$, the collective response gives
\begin{equation}
S_{\phi}(\Omega) = \frac{N_{\rm eff}(\Omega)} {
[a+\Sigma'(\Omega)]^2
+[\Omega-\Omega_0+\Sigma''(\Omega)]^2}.
\label{eq:memory_dressed_collective_power_spectrum}
\end{equation}
The real component of the self-energy modifies the frequency-dependent
dissipative part of the inverse response, whereas the imaginary component
modifies its reactive part. The effective noise determines how strongly the
corresponding collective fluctuations are excited.

A spectral maximum need not coincide exactly with the zero of the reactive
part of the inverse response because both the dissipative part and the
effective noise may vary with frequency. The collective pole frequency, the
response resonance, and the maximum of the fluctuation spectrum are therefore
distinct quantities in general. The frequency dependence of the memory
self-energy can also generate several poles or resonant features in the
response of a single collective field. Their visibility in the spectrum
depends on their response weights and stochastic excitation. For a
finite-amplitude ordered state, the zero-amplitude response must instead
be replaced by the coupled amplitude--phase response of Sec.\~V.

\paragraph{Noise-driven damped collective oscillations.}

Consider a stable collective mode associated with an isolated simple pole,
$z_p=-\gamma-i\Omega_p, \quad \gamma>0$. When the contribution of this pole
dominates the collective response near its characteristic frequency, the
retarded propagator can be approximated by
\begin{equation}
G_{\phi}^R(\Omega) \simeq \frac{\mathcal{Z}}{\gamma-i(\Omega-\Omega_p)},
\label{eq:damped_collective_resonance}
\end{equation}
where $\gamma$ denotes the collective damping rate and $\mathcal{Z}$ is the
pole residue. For the scalar memory-dressed collective response, the residue
is $\mathcal{Z} = [1-\partial_z\Sigma(z_p)]^{-1}$, provided that the
self-energy is analytic near the simple pole. This is the stable-state
counterpart of the critical dynamical renormalization introduced in the Hopf
analysis.

For an approximately white effective noise over the resonance frequency range,
$N_{\rm eff}(\Omega)\simeq2D_{\rm eff}$, the collective power spectrum becomes
\begin{equation}
S_{\phi}(\Omega) \simeq \frac{2D_{\rm eff}|\mathcal{Z}|^2}
{\gamma^2+(\Omega-\Omega_p)^2}.
\label{eq:noise_driven_collective_lorentzian}
\end{equation}
The Lorentzian peak is centered at $\Omega_p$, with peak height and full width
at half maximum
\begin{align}
S_{\phi}(\Omega_p)
&\simeq\frac{2D_{\rm eff}|\mathcal{Z}|^2}{\gamma^2}, \\
\Delta\Omega_{\rm FWHM}
&=2\gamma.
\end{align}
The corresponding quality factor may be defined as $Q_{\rm
osc}=\frac{|\Omega_p|}{2\gamma}$.

Integrating the Lorentzian contribution gives
\begin{equation}
P_{\rm res} = \int_{-\infty}^{\infty}\frac{d\Omega}{2\pi}
S_{\phi}^{\rm Lor}(\Omega) = \frac{D_{\rm eff}|\mathcal{Z}|^2}{\gamma}.
\label{eq:damped_collective_integrated_power}
\end{equation}
This expression approximates the total fluctuation power when the isolated
resonance dominates the full spectrum. Introducing the collective relaxation
time $\tau_{\rm coll}=\gamma^{-1}$, the resonance height and integrated
resonance power scale as
\begin{equation}
S_{\phi}(\Omega_p)\propto\tau_{\rm coll}^2, \qquad
P_{\rm res}\propto\tau_{\rm coll},
\end{equation}
provided that the effective noise intensity and pole residue remain
approximately constant.

A weakly damped collective mode can therefore produce a pronounced oscillatory
spectral peak without undergoing a nonlinear oscillatory instability. As the
damping rate approaches zero, the linear fluctuation power may increase
substantially. Sufficiently close to the instability, nonlinear saturation
must be retained and the linear Gaussian description ceases to be adequate.

\paragraph{Infrared relaxation spectrum and aperiodic neural fluctuations.}

To examine a broad aperiodic background, consider independent real
relaxational modes obeying $\partial_t
X_{\alpha}=-\lambda_{\alpha}X_{\alpha}+\eta_{\alpha}$ with
$\lambda_{\alpha}>0$ and white noise
$\langle\eta_{\alpha}(t)\eta_{\beta}(t')\rangle =2D_{\alpha}
\delta_{\alpha\beta}\delta(t-t')$. The spectrum of
$O(t)=\sum_{\alpha}h_{\alpha}X_{\alpha}(t)$ is
\begin{equation}
S_O(\Omega) = \sum_{\alpha} \frac{2D_{\alpha}|h_{\alpha}|^2}
{\lambda_{\alpha}^2+\Omega^2}.
\end{equation}
Introducing the noise- and observation-weighted relaxation spectrum
\begin{equation}
W_O(\lambda) = \sum_{\alpha} 2D_{\alpha}|h_{\alpha}|^2
\delta(\lambda-\lambda_{\alpha}),
\label{eq:observable_weighted_relaxation_spectrum}
\end{equation}
we obtain the spectral representation
\begin{equation}
S_O(\Omega) = \int_0^{\Lambda}d\lambda\,
\frac{W_O(\lambda)}{\lambda^2+\Omega^2}.
\label{eq:observable_relaxation_spectral_integral}
\end{equation}

Suppose that the weighted spectrum exhibits the infrared scaling
$W_O(\lambda)\simeq C_O\lambda^{\beta_O}, \quad -1<\beta_O<1$. Introducing the
scaling variable $x=\lambda/|\Omega|$ gives
\begin{equation}
S_O(\Omega) \simeq C_O|\Omega|^{\beta_O-1} \int_0^{\Lambda/|\Omega|}dx\,
\frac{x^{\beta_O}}{1+x^2}.
\end{equation}
In the infrared regime, the integral approaches
\begin{equation}
\int_0^{\infty}dx\, \frac{x^{\beta_O}}{1+x^2} =
\frac{\pi}{2\cos(\pi\beta_O/2)}.
\end{equation}
Consequently,
\begin{equation}
S_O(\Omega) \sim \frac{\pi C_O}{2\cos(\pi\beta_O/2)} |\Omega|^{\beta_O-1}.
\label{eq:aperiodic_neural_spectral_scaling}
\end{equation}

Defining the aperiodic spectral exponent by
$S_O(\Omega)\sim|\Omega|^{-\alpha_O}$, we obtain
\begin{equation}
\alpha_O=1-\beta_O.
\label{eq:observable_aperiodic_spectral_exponent}
\end{equation}
A particularly important case is an approximately flat weighted infrared
relaxation spectrum, $W_O(\lambda\rightarrow0)\simeq C_O$, for which
\begin{equation}
S_O(\Omega)\sim\frac{\pi C_O}{2|\Omega|}.
\label{eq:weighted_flat_spectrum_one_over_f}
\end{equation}
Since $\Omega=2\pi f$, this corresponds to an approximately $1/f$ fluctuation
spectrum \cite{dutta1981}.

Importantly, the weighted relaxation spectrum $W_O(\lambda)$ is distinct from
both the unweighted microscopic time-scale density of states and the
irreducible spectral density entering the collective memory self-energy. To
make this distinction explicit, define the microscopic relaxation-mode
counting density $\rho_{\rm count}(\lambda) =
\sum_{\alpha}\delta(\lambda-\lambda_{\alpha})$. The observable-weighted
spectrum can then be expressed as
\begin{equation}
W_O(\lambda) = \rho_{\rm count}(\lambda) \overline{2D|h|^2}_{\lambda},
\label{eq:tdos_observable_weight_relation}
\end{equation}
where $\overline{2D|h|^2}_{\lambda}$ denotes the conditional average of the
stochastic driving and observation weights at a given relaxation rate. If the
TDOS is normalized to unity rather than defined as a mode-counting density,
the corresponding total number of modes must be included in this relation.

Suppose that the microscopic TDOS and the conditional observable weight
exhibit the infrared scalings
\begin{equation}
\rho_{\rm count}(\lambda)\sim\lambda^{\beta}, \qquad
\overline{2D|h|^2}_{\lambda}\sim\lambda^{\kappa}.
\end{equation}
The weighted spectral exponent is then $\beta_O=\beta+\kappa$, giving
\begin{equation}
\alpha_O=1-\beta-\kappa, \qquad -1<\beta+\kappa<1.
\label{eq:tdos_aperiodic_exponent_relation}
\end{equation}
A flat microscopic TDOS therefore produces a $1/f$ observable spectrum only
when the corresponding stochastic driving and observation weights remain
approximately independent of the relaxation rate in the relevant infrared
regime. The microscopic mode density, the irreducible memory spectral density,
and the observable fluctuation spectral density characterize different aspects
of the same underlying dynamical organization and need not exhibit identical
infrared exponents.

For a finite infrared cutoff $\lambda_{\rm IR}$, the power-law behavior is
restricted to the intermediate frequency range $\lambda_{\rm
IR}\ll|\Omega|\ll\Lambda$. In particular, for a flat weighted spectrum
supported on $\lambda_{\rm IR}\leq\lambda\leq\Lambda$, the spectral integral
can be evaluated explicitly,
\begin{equation}
\begin{aligned}
S_O(\Omega) =\frac{C_O}{|\Omega|} \bigg[
\tan^{-1}\left(\frac{\Lambda}{|\Omega|}\right)
-\tan^{-1}\left(\frac{\lambda_{\rm IR}}{|\Omega|}\right) \bigg].
\end{aligned}
\label{eq:finite_gap_flat_relaxation_spectrum}
\end{equation}
The resulting asymptotic frequency dependence is
\begin{equation}
S_O(\Omega)\simeq
\begin{cases}
C_O\left( \displaystyle\frac{1}{\lambda_{\rm IR}}
-\displaystyle\frac{1}{\Lambda} \right),
& |\Omega|\ll\lambda_{\rm IR}, \\[8pt] \displaystyle\frac{\pi C_O}{2|\Omega|},
& \lambda_{\rm IR}\ll|\Omega|\ll\Lambda, \\[8pt]
\displaystyle\frac{C_O(\Lambda-\lambda_{\rm IR})}{\Omega^2},
& |\Omega|\gg\Lambda.
\end{cases}
\label{eq:relaxation_spectrum_frequency_regimes}
\end{equation}
A finite infrared relaxation gap therefore regularizes the low-frequency
divergence and produces a saturation of the observable power spectrum. The
cutoff $\lambda_{\rm IR}$ characterizes the slowest contributing relaxation
modes and need not coincide with the memory-dressed collective forgetting gap.

The integrated fluctuation power in this controlled model is
\begin{align}
\langle|O(t)|^2\rangle
= \int_{-\infty}^{\infty}\frac{d\Omega}{2\pi} S_O(\Omega)
= \frac{1}{2} \int_{\lambda_{\rm IR}}^{\Lambda}
d\lambda\,\frac{W_O(\lambda)}{\lambda}.
\label{eq:observable_integrated_relaxation_power}
\end{align}
For the flat weighted spectrum, this becomes
\begin{equation}
\langle|O(t)|^2\rangle = \frac{C_O}{2}
\ln\left(\frac{\Lambda}{\lambda_{\rm IR}}\right).
\label{eq:flat_spectrum_logarithmic_variance}
\end{equation}
Thus the integrated fluctuation power diverges logarithmically in the gapless
limit. More generally, a gapless weighted spectrum proportional to
$\lambda^{\beta_O}$ yields a finite infrared contribution to the stationary
variance only when $\beta_O>0$. A finite infrared cutoff, modified noise
scaling, or nonlinear regulation is therefore required when the infrared
spectral weight would otherwise produce a divergent stationary variance.

These results provide a controlled mechanism through which a broad
distribution of weakly damped relaxation modes can generate aperiodic neural
fluctuations, without identifying the observed spectral exponent directly with
the unweighted microscopic TDOS.

\paragraph{Oscillatory and aperiodic spectral contributions.}

For independent complex relaxation modes, the preceding spectral
representation generalizes to
\begin{equation}
S_O(\Omega) = \int d\lambda\,d\omega\, \frac{W_O(\lambda,\omega)}
{\lambda^2+(\Omega-\omega)^2}.
\label{eq:joint_complex_observable_spectrum}
\end{equation}
The weighted joint distribution $W_O(\lambda,\omega)$ describes the observable
contributions of modes with relaxation rate $\lambda$ and circulation
frequency $\omega$. For independent complex modes with white stochastic
driving, this distribution takes the form
\begin{align}
W_O(\lambda,\omega) ={}& \sum_{\alpha}2D_{\alpha}|h_{\alpha}|^2
\delta(\lambda-\lambda_{\alpha}) \delta(\omega-\omega_{\alpha}).
\end{align}
For real observables, the corresponding conjugate frequency contributions must
be included so that the scalar power spectrum is symmetric under
$\Omega\rightarrow-\Omega$.

Broadly distributed relaxational modes with sufficiently small circulation
frequencies may generate aperiodic spectral components, whereas spectral
weight concentrated near particular circulation frequencies may generate
oscillatory spectral peaks. The observed spectral structure therefore depends
on the joint organization of the relaxation rates, circulation frequencies,
stochastic driving, and observation overlaps. For general interacting or
nonnormal systems, however, cross-mode contributions must also be retained, as
in Eq.\~(\ref{eq:biorthogonal_neural_fluctuation_spectrum}). The separation
between oscillatory peaks and aperiodic backgrounds is consequently an
observable spectral characterization rather than a unique decomposition of the
microscopic dynamics.

\paragraph{Observation operators for neural recordings.}

Macroscopic neural measurements do not generally provide direct access to the
complete microscopic neural state. We introduce a linear observation operator
$\mathsf{H}$ relating the microscopic fluctuations to a set of measured neural
signals,
\begin{equation}
\mathbf{O}(t) = \mathsf{H}\delta\mathbf{x}(t) +\boldsymbol{\epsilon}(t),
\label{eq:neural_observation_operator}
\end{equation}
where $\boldsymbol{\epsilon}$ denotes measurement noise. The observation
operator incorporates the spatial sensitivity and mixing properties of the
measurement modality. For EEG and MEG, it may represent an effective mapping
from the microscopic dynamical variables to the relevant neural current
sources and subsequently to the measured sensor signals through the
corresponding lead-field operator. When the microscopic variables describe
membrane potentials rather than neural current sources directly, the effective
observation operator must also incorporate the appropriate source-generation
relation. More general temporally filtered measurements may require a
frequency-dependent observation operator $\mathsf{H}(\Omega)$.

Using the collective and complementary-sector decomposition introduced in
Sec.\~II, $\delta\mathbf{x} = E\delta\boldsymbol{\phi}
+\delta\boldsymbol{\mathcal X}$, where $\delta\boldsymbol{\phi}$ denotes the
real collective coordinates, the measured signal becomes
\begin{equation}
\mathbf{O} = \mathsf{H}E\delta\boldsymbol{\phi}
+\mathsf{H}\delta\boldsymbol{\mathcal X} +\boldsymbol{\epsilon}.
\label{eq:collective_internal_observation_decomposition}
\end{equation}
Thus the measured neural signal generally contains both collective
fluctuations and complementary microscopic fluctuations. Since these sectors
are dynamically coupled, their cross-correlations may also contribute to the
measured power spectrum.

If the measurement noise is uncorrelated with the microscopic neural
fluctuations at all time lags, the measured spectral matrix is
\begin{equation}
\mathsf{S}_O(\Omega) = \mathsf{H}\mathsf{S}_x(\Omega)\mathsf{H}^{\dagger}
+\mathsf{S}_{\epsilon}(\Omega).
\label{eq:observed_neural_spectral_matrix}
\end{equation}
Substituting the microscopic fluctuation spectrum,
Eq.\~(\ref{eq:microscopic_neural_power_spectrum}), gives the general
observation relation
\begin{equation}
\begin{aligned}
\mathsf{S}_O(\Omega) = \mathsf{H}\mathsf{G}_x^R(\Omega)
\mathsf{N}_x(\Omega) 
\mathsf{G}_x^A(\Omega)\mathsf{H}^{\dagger}
+\mathsf{S}_{\epsilon}(\Omega).
\end{aligned}
\label{eq:general_neural_observable_spectrum}
\end{equation}
In particular, the EEG spectral matrix is obtained as
\begin{align}
\mathsf{S}_{\rm EEG}(\Omega) = \mathsf{H}_{\rm EEG}
\mathsf{G}_x^R(\Omega)\mathsf{N}_x(\Omega)
\mathsf{G}_x^A(\Omega) \mathsf{H}_{\rm EEG}^{\dagger}
+\mathsf{S}_{\epsilon}(\Omega).
\label{eq:eeg_microscopic_spectral_relation}
\end{align}
This expression establishes the connection between the microscopic neural
dynamics and macroscopic spectral measurements within the linear observation
approximation.

The role of the observation operator can be made explicit by introducing the
observed microscopic mode vectors
$\mathbf{h}_{\alpha}=\mathsf{H}\mathbf{v}_{\alpha}$. Using the biorthogonal
spectral representation, the measured spectral matrix becomes
\begin{equation}
\begin{aligned}
\mathsf{S}_O(\Omega) = \sum_{\alpha\beta} \frac{ \mathbf{h}_{\alpha}
\mathcal{N}_{\alpha\beta}(\Omega) \mathbf{h}_{\beta}^{\dagger} }{
d_{\alpha}(\Omega)d_{\beta}^{*}(\Omega) } 
+\mathsf{S}_{\epsilon}(\Omega).
\end{aligned}
\label{eq:observable_biorthogonal_spectral_matrix}
\end{equation}
The observable contribution of a microscopic or collective mode depends on
both its dynamical excitation and its overlap with the observation operator. A
strongly excited collective mode may be weakly visible in a particular
measurement configuration, whereas a strongly observed mode need not dominate
the microscopic dynamics. Moreover, the measured cross-spectral matrix may
contain correlations arising from common microscopic sources and spatial
mixing rather than direct interactions between the observed neural regions.
The inverse reconstruction of the microscopic complex relaxation spectrum from
macroscopic neural recordings is therefore generally nonunique.

\paragraph{Fluctuations around a collective oscillatory state.}

The stationary linear fluctuation formulation above applies directly to stable
stationary reference states. For a nonlinear self-sustained collective
oscillation, the appropriate fluctuation dynamics must instead be constructed
around the oscillatory state. For the rotationally invariant complex
collective model, the rotating-frame transformation introduced in Sec.\~V
converts the homogeneous oscillatory solution into a stationary reference
configuration. Using the coupled amplitude--phase response derived in Sec.\~V,
the corresponding fluctuation spectrum is
\begin{equation}
\mathsf{S}_{A\theta}(\mathbf{q},\Omega) = \boldsymbol{\chi}^R
\mathsf{N}_{A\theta} \boldsymbol{\chi}^A,
\label{eq:ordered_amplitude_phase_spectrum}
\end{equation}
where the response and noise matrices are evaluated at $(\mathbf{q},\Omega)$
in the rotating frame. The amplitude coordinate is the normalized fluctuation
$p=\delta A/A_0$. This stationary spectral representation applies to stable
fluctuation modes with finite stationary variance. The neutral uniform phase
mode requires a separate treatment when it is continuously driven by
stochastic noise.

The collective field fluctuation in the original oscillatory frame is
\begin{align}
\delta\phi(\mathbf{r},t) \simeq A_0e^{-i\Omega_ct+i\theta_0}
[p(\mathbf{r},t)+i\delta\theta(\mathbf{r},t)].
\end{align}
Consequently, its Fourier representation becomes
\begin{align}
\delta\phi(\mathbf{q},\Omega) \simeq A_0e^{i\theta_0} \big[
p(\mathbf{q},\Omega-\Omega_c) 
+i\delta\theta(\mathbf{q},\Omega-\Omega_c) \big].
\label{eq:oscillatory_amplitude_phase_sidebands}
\end{align}
Slow amplitude and phase fluctuations therefore contribute to spectral
sidebands and broadening around the collective carrier frequency.

A particularly important contribution to the spectral linewidth of a
self-sustained oscillation arises from stochastic diffusion of its uniform
collective phase. Consider a finite system with a stable collective amplitude
and sufficiently weak stochastic driving. Neglecting the amplitude
fluctuations to leading order, the collective oscillation may be written as
$\phi(t) \simeq A_0e^{-i\Omega_ct+i\theta_0+i\vartheta(t)}$, where
$\vartheta(t)$ denotes the fluctuating uniform phase. In the regular Markovian
phase-diffusion regime, we assume that the long-time phase increments are
Gaussian and satisfy
\begin{equation}
\left\langle [\vartheta(t)-\vartheta(0)]^2 \right\rangle = 2D_{\rm ph}|t|.
\label{eq:uniform_collective_phase_diffusion}
\end{equation}
Here $D_{\rm ph}$ denotes the temporal diffusion coefficient of the uniform
collective phase, which is distinct from the spatial phase diffusion
coefficient $D_{\theta}$ introduced in Sec.\~V.

For Gaussian phase increments, their characteristic function is $\langle
e^{i[\vartheta(t)-\vartheta(0)]}\rangle=e^{-D_{\rm ph}|t|}$. The stationary
collective field correlation function, with the global phase uniformly
distributed, is therefore
\begin{equation}
C_{\phi}(t) = \langle\phi(t)\phi^{*}(0)\rangle \simeq
A_0^2e^{-i\Omega_ct-D_{\rm ph}|t|}.
\label{eq:phase_diffusing_collective_correlation}
\end{equation}
Although the unwrapped uniform phase itself does not possess a stationary
variance, the complex oscillatory field can have a stationary correlation
function.

Fourier transformation gives
\begin{equation}
S_{\phi}(\Omega) \simeq \frac{2A_0^2D_{\rm ph}}
{D_{\rm ph}^2+(\Omega-\Omega_c)^2}.
\label{eq:phase_diffusion_collective_power_spectrum}
\end{equation}
The corresponding full width at half maximum is
\begin{equation}
\Delta\Omega_{\rm FWHM}=2D_{\rm ph}.
\label{eq:phase_diffusion_collective_linewidth}
\end{equation}
The integrated spectral power is $\int_{-\infty}^{\infty}\frac{d\Omega}{2\pi}
S_{\phi}(\Omega) \simeq A_0^2$. In the limit of vanishing phase diffusion, the
spectrum approaches the coherent spectral line $S_{\phi}(\Omega)
\longrightarrow 2\pi A_0^2\delta(\Omega-\Omega_c)$. The spectral linewidth of
a self-sustained collective oscillation is therefore controlled by phase
diffusion in this approximation, rather than by the linear damping rate of a
stable zero-amplitude collective mode.

For a regular low-frequency phase response in a finite system,
$Z_{\theta}\partial_t\vartheta=\xi_0$, where $\xi_0$ is the effective uniform
angular noise after amplitude elimination. For real, finite, nonzero
$Z_{\theta}$ and white noise with $\langle\xi_0(t)\xi_0(t')\rangle=2\mathcal
D_0\delta(t-t')$, the phase increment variance is $2\mathcal
D_0|t|/Z_{\theta}^2$. Thus
\begin{equation}
D_{\rm ph} = \frac{\mathcal{D}_0}{Z_{\theta}^2}.
\label{eq:memory_renormalized_uniform_phase_diffusion}
\end{equation}
This relation connects the temporal memory renormalization of the collective
phase response to the observable spectral linewidth. For fixed effective
uniform phase-noise intensity, an increase in $|Z_{\theta}|$ suppresses phase
diffusion and narrows the collective spectral line. In general, however,
microscopic memory also modifies the effective noise intensity
$\mathcal{D}_0$. The linewidth cannot therefore be inferred from the temporal
renormalization coefficient alone.

The Lorentzian spectrum in
Eq.\~(\ref{eq:phase_diffusion_collective_power_spectrum}) assumes ordinary
diffusive phase increments and negligible amplitude fluctuations. Nonanalytic
memory, temporally correlated phase noise, or spatial phase fluctuations may
produce non-Lorentzian spectral line shapes.

Importantly, both noise-driven damped collective oscillations and
self-sustained collective oscillations with stochastic phase diffusion may
exhibit Lorentzian spectral peaks, although their underlying physical
mechanisms are different. In the former case, the linewidth is determined by
the collective damping rate $\gamma$, and the oscillation is maintained by
stochastic driving. In the latter case, the finite collective amplitude is
maintained by nonlinear dynamics, while the linewidth is determined by the
loss of phase coherence. The observation of an oscillatory spectral peak alone
is therefore insufficient to establish the existence of self-sustained
collective oscillatory order.

For more general periodic collective states, the linearized coefficients may
remain time-periodic even after a rotating-frame transformation. Such systems
require a Floquet response formulation or an equivalent treatment of frequency
mixing and cyclostationary fluctuations.

\subsection{Phase coherence and cross-frequency organization}

\paragraph{Phase extraction from neural signals.}

For a real neural signal $O_j(t)$, the analytic signal is
$Z_j(t)=O_j(t)+i\mathcal H[O_j](t)$, where $\mathcal H$ denotes the Hilbert
transform. Its polar representation is
\begin{equation}
Z_j(t)=A_j^{\rm obs}(t)e^{i\vartheta_j^{\rm obs}(t)}.
\label{eq:observable_analytic_signal}
\end{equation}
The observed amplitude envelope and instantaneous phase are therefore given by
$A_j^{\rm obs}(t)=|Z_j(t)|, \quad \vartheta_j^{\rm obs}(t)=\arg Z_j(t)$. For
multicomponent neural signals, an appropriate frequency-band decomposition is
generally required before assigning a meaningful instantaneous phase to a
particular oscillatory component. The phase also becomes poorly defined when
the corresponding amplitude approaches zero.

The observed phase need not coincide directly with the phase of an individual
microscopic relaxation mode or the collective field. Its relation to the
underlying dynamical phase depends on the observation operator and the
spectral isolation of the collective component. In particular, the
conventional analytic signal of a positive-frequency real oscillation has an
increasing phase, whereas the collective oscillatory solution in the present
formulation is written with the time dependence $e^{-i\Omega_ct}$. The
corresponding phase conventions must therefore be taken into account when
comparing phase lags and circulation directions. The magnitudes of the
phase-locking measures introduced below are invariant under a simultaneous
reversal of the phase convention. For notational simplicity, we subsequently
denote the extracted observable phases by $\vartheta_j(t)$.

\paragraph{Phase-locking value.}

A direct measure of relative phase organization between two oscillatory
signals is the phase-locking value \cite{lachaux1999},
\begin{equation}
{\rm PLV}_{jk} = \left| \left\langle e^{i[\vartheta_j(t)-\vartheta_k(t)]}
\right\rangle_t \right|.
\label{eq:observable_phase_locking_value}
\end{equation}
Here $\langle\cdots\rangle_t$ denotes temporal averaging over an appropriate
observation interval. The PLV satisfies $0\leq{\rm PLV}_{jk}\leq1$. A value
close to unity indicates a concentrated relative-phase distribution, whereas a
small value indicates a broad or mutually canceling distribution of relative
phases. The PLV characterizes relative phase organization without directly
weighting the instantaneous signal amplitudes. In particular, a constant
nonzero phase difference produces a unit PLV and does not require the two
signals to be in phase.

For approximately Gaussian relative-phase fluctuations, we write
$\Delta\vartheta_{jk} = \overline{\Delta\vartheta}_{jk}
+\delta\vartheta_{jk}$, where $\delta\vartheta_{jk}$ denotes a zero-mean
fluctuation around the mean relative phase. Using the Gaussian characteristic
function, we obtain
\begin{equation}
{\rm PLV}_{jk} = \exp\left[ -\frac{1}{2}
\langle(\delta\vartheta_{jk})^2\rangle \right].
\label{eq:gaussian_phase_locking_value}
\end{equation}
Consequently, the relative-phase fluctuation variance can be estimated within
this approximation as
\begin{equation}
\langle(\delta\vartheta_{jk})^2\rangle = -2\ln{\rm PLV}_{jk}.
\label{eq:phase_variance_from_plv}
\end{equation}

For two spatial positions sampling the same collective phase field, with
sufficiently localized observation weights, the PLV may be related to the
equal-time phase correlation function introduced in Sec.\~V. For a homogeneous
collective state with Gaussian phase fluctuations,
\begin{equation}
{\rm PLV}(\mathbf{r}) = \exp\left[-\frac{1}{2}W_{\theta}(\mathbf{r},0)\right].
\label{eq:spatial_collective_phase_locking}
\end{equation}
The spatial decay of phase locking can thus provide information about the
collective phase correlation structure. In particular, the regular Gaussian
white-noise phase model developed in Sec.\~V predicts the asymptotic behavior
\begin{equation}
{\rm PLV}(r)\sim
\begin{cases}
e^{-r/\ell_{\theta}}, & d=1,\\[3pt] (r/\ell_0)^{-\eta_{\theta}}, & d=2,
\end{cases}
\label{eq:spatial_plv_scaling}
\end{equation}
where $\ell_{\theta}$ and $\eta_{\theta}$ are the phase correlation length and
correlation exponent derived in
Eqs.\~(\ref{eq:one_dimensional_phase_correlation_length}) and
(\ref{eq:two_dimensional_phase_correlation_exponent}), respectively.

These scaling relations are restricted to the corresponding Gaussian phase
regime and need not remain valid in the presence of strong nonlinear phase
fluctuations, topological defects, or nonanalytic memory dynamics.
Importantly, the magnitude of the PLV alone does not determine the dynamical
phase stiffness, because the phase variance also depends on the effective
noise and temporal response. Furthermore, finite-sample estimates of the PLV
generally remain nonzero even for statistically independent phases.
Appropriate statistical controls are therefore required when interpreting
experimentally measured phase-locking values.

\paragraph{Collective phase order parameter.}

For a population of $M$ observed oscillatory signals, we introduce the
collective phase order parameter
\begin{equation}
\mathcal{Q}_{\rm obs}(t)e^{i\Theta_{\rm obs}(t)} =
\frac{1}{M}\sum_{j=1}^{M}e^{i\vartheta_j(t)}.
\label{eq:observable_collective_phase_order_parameter}
\end{equation}
This is the observable counterpart of the internal phase order parameter
introduced in Sec.\~IV. The magnitude $\mathcal{Q}_{\rm obs}$ measures the
instantaneous concentration of the observed phase distribution. Its squared
magnitude can be expressed as
\begin{equation}
\mathcal{Q}_{\rm obs}^2(t) = \frac{1}{M} + \frac{2}{M^2} \sum_{j<k}
\cos[\vartheta_j(t)-\vartheta_k(t)].
\end{equation}
Introducing the complex pairwise phase correlation $P_{jk} = \left\langle
e^{i[\vartheta_j(t)-\vartheta_k(t)]} \right\rangle_t$, we obtain the relation
\begin{equation}
\langle\mathcal{Q}_{\rm obs}^2\rangle_t = \frac{1}{M} + \frac{2}{M^2}
\sum_{j<k}\operatorname{Re}P_{jk}.
\label{eq:collective_order_pairwise_phase_relation}
\end{equation}

While the pairwise phase-locking value is determined by the magnitude ${\rm
PLV}_{jk}=|P_{jk}|$, the global phase order parameter depends on the
collective sum of the real components of the pairwise phase correlations. For
example, equally spaced phases $\vartheta_j(t)=\Omega t+2\pi j/M$ with $M>1$
give $\mathrm{PLV}_{jk}=1$ but $\mathcal Q_{\rm obs}=0$. Thus a population may
exhibit perfectly stable relative phases without producing a nonzero global
phase order parameter. Spatially organized traveling phase patterns provide a
possible physical realization of such a configuration. For independent
uniformly distributed phases, the finite-population baseline is instead
$\langle\mathcal{Q}_{\rm obs}^2\rangle=\frac{1}{M}$. The observable phase
order parameter should therefore be distinguished from pairwise phase locking,
the collective field amplitude $A_0$, and the dynamical phase stiffness
$\rho_{\theta}$. These quantities characterize different aspects of collective
oscillatory organization.

\paragraph{Cross-spectral coherence.}

Frequency-resolved linear coordination between two measured neural signals is
characterized by the cross-spectrum $S_{jk}(\Omega) =
[\mathsf{S}_O(\Omega)]_{jk}$, where $\mathsf{S}_O$ denotes the observable
spectral matrix defined in
Eq.\~(\ref{eq:observed_neural_spectral_matrix}). The magnitude-squared
coherence is defined by
\begin{equation}
C_{jk}(\Omega) = \frac{|S_{jk}(\Omega)|^2} {S_{jj}(\Omega)S_{kk}(\Omega)}.
\label{eq:observable_cross_spectral_coherence}
\end{equation}
For nonzero auto-spectral densities, the positive semidefinite property of the
spectral matrix implies $0\leq C_{jk}(\Omega)\leq1$. The corresponding
cross-spectral phase is given by $\varphi_{jk}(\Omega)=\arg S_{jk}(\Omega)$,
whenever the cross-spectrum is nonzero. Through
Eq.\~(\ref{eq:general_neural_observable_spectrum}), the coherence depends
jointly on memory-dressed response, stochastic driving, and observation
weights.

To illustrate the contribution of a common collective mode, consider two
observed signals whose Fourier components near a particular resonance are
approximated by
\begin{equation}
\begin{aligned}
O_j(\Omega)&=h_j(\Omega)\phi(\Omega)+\epsilon_j(\Omega),\\
O_k(\Omega)&=h_k(\Omega)\phi(\Omega)+\epsilon_k(\Omega).
\end{aligned}
\end{equation}
Here $h_j$ and $h_k$ denote the observation overlaps with the dominant
collective mode. Assuming mutually uncorrelated measurement noise that is also
uncorrelated with the collective field, we obtain
\begin{align}
S_{jk}&=h_jh_k^*S_{\phi}, \qquad j\neq k, \\
S_{jj}&=|h_j|^2S_{\phi}+N_j, \\
S_{kk}&=|h_k|^2S_{\phi}+N_k,
\end{align}
where $N_j$ and $N_k$ denote the corresponding measurement-noise spectral
densities. The frequency arguments are suppressed for notational simplicity.
The magnitude-squared coherence becomes
\begin{equation}
C_{jk} = \frac{|h_j|^2|h_k|^2S_{\phi}^2} {(|h_j|^2S_{\phi}+N_j)
(|h_k|^2S_{\phi}+N_k)}.
\label{eq:single_collective_mode_coherence}
\end{equation}

When the collective contribution dominates the measurement noise in both
observed channels, the coherence approaches unity. A common memory-dressed
collective mode can therefore generate strong frequency-resolved coordination
between spatially distributed neural signals. However, common external inputs
and spatial mixing may also generate large measured coherence in the absence
of direct dynamical interactions between the corresponding neural regions \cite{bastos2016,nolte2004}.
Consequently, coherence and phase locking should not be identified directly
with causal microscopic coupling or regarded as sufficient evidence for the
emergence of collective oscillatory order.

\paragraph{Cross-frequency phase locking.}

For two frequency-resolved signal components with characteristic frequencies
$\Omega_j$ and $\Omega_k$, an $n:m$ phase-locking measure can be introduced as
\begin{equation}
{\rm PLV}_{jk}^{(n:m)} = \left| \left\langle
e^{i[n\vartheta_j(t)-m\vartheta_k(t)]} \right\rangle_t \right|,
\label{eq:cross_frequency_phase_locking_value}
\end{equation}
where $n$ and $m$ are positive integers. This quantity measures the temporal
stability of the generalized relative phase $\Delta_{nm}(t) =
n\vartheta_j(t)-m\vartheta_k(t)$. A large value may indicate phase
organization near the frequency relation $n\Omega_j\simeq m\Omega_k$.

For approximately Gaussian fluctuations around a locked relative phase,
Eq.\~(\ref{eq:gaussian_phase_locking_value}) generalizes to
\begin{equation}
{\rm PLV}_{jk}^{(n:m)} = \exp\left[ -\frac{1}{2}
\langle(\delta\Delta_{nm})^2\rangle \right].
\label{eq:gaussian_cross_frequency_phase_locking}
\end{equation}
The generalized relative-phase variance is
\begin{align}
\langle(\delta\Delta_{nm})^2\rangle ={}& n^2\langle\delta\vartheta_j^2\rangle
+ m^2\langle\delta\vartheta_k^2\rangle \nonumber\\
&-2nm \langle\delta\vartheta_j\delta\vartheta_k\rangle.
\label{eq:cross_frequency_relative_phase_variance}
\end{align}
Cross-frequency phase locking is therefore determined not only by the
individual phase fluctuations but also by their mutual correlations. Strongly
correlated phase fluctuations may preserve a generalized relative phase even
when the individual oscillatory phases exhibit substantial temporal
fluctuations.

The observation of cross-frequency phase locking alone, however, does not
uniquely identify the underlying nonlinear interaction. In particular,
harmonics of a single nonsinusoidal oscillation may produce apparent phase
locking between different frequency components. Nonlinear modulation
and common driving can likewise generate cross-frequency correlations.
The statistic alone does not distinguish these mechanisms.

\paragraph{Phase--amplitude coupling.}

Nonlinear dynamics may also generate coordination between the phase
of a slow oscillatory component and the amplitude of a faster component. Let
$\vartheta_l(t)$ denote the phase of a low-frequency component and $A_h(t)$
the amplitude envelope of a higher-frequency component. A normalized
phase--amplitude coupling measure is
\begin{equation}
\mathcal{P}_{lh} = \frac{ \left|
\left\langle A_h(t)e^{i\vartheta_l(t)}\right\rangle_t \right| }{
\langle A_h(t)\rangle_t }.
\label{eq:observable_phase_amplitude_coupling}
\end{equation}
This quantity is defined for a nonzero mean high-frequency amplitude and
satisfies $0\leq\mathcal{P}_{lh}\leq1$.

To illustrate its physical interpretation, consider an amplitude modulation of
the form
\begin{equation}
A_h(t) = \overline{A}_h \left[ 1+\varepsilon \cos(\vartheta_l(t)-\vartheta_*)
\right],
\end{equation}
where $0\leq\varepsilon\leq1$. For uniform sampling of the low-frequency
phase, $\langle A_he^{i\vartheta_l}\rangle_t=(\varepsilon\overline
A_h/2)e^{i\vartheta_*}$, so $\mathcal P_{lh}=\varepsilon/2$, measuring the
first harmonic of the amplitude modulation.

As a controlled example, consider the amplitude of a self-sustained
collective oscillation modulated by a prescribed low-frequency signal,
such as weak external driving or a driven internal mode. In a local
amplitude approximation, a phase-dependent growth coefficient gives
\begin{align}
\partial_t A_h = \left[ \mu_h+\kappa_{lh} \cos(\vartheta_l-\vartheta_*)
\right]A_h -U_{hh}A_h^3.
\label{eq:phase_modulated_collective_growth}
\end{align}
Here $\mu_h$ and $U_{hh}$ denote the effective growth and saturation
coefficients of the collective amplitude, while $\kappa_{lh}$ specifies
the assumed modulation strength. For $\mu_h,U_{hh}>0$, the unmodulated
amplitude satisfies $A_{h,0}^2=\mu_h/U_{hh}$. Linearizing in
$p_h=(A_h-A_{h,0})/A_{h,0}$ for weak modulation gives
\begin{equation}
(\partial_t+m_{A,h})p_h = \kappa_{lh}\cos(\vartheta_l-\vartheta_*),
\label{eq:linear_phase_modulated_amplitude_response}
\end{equation}
where $m_{A,h}=2\mu_h$ is the amplitude restoration rate of the reduced local
model.

For a uniformly rotating low-frequency phase, $\vartheta_l(t)=\Omega_lt$, with
$\Omega_l>0$, the stationary periodic solution is
\begin{equation}
p_h(t) = \frac{\kappa_{lh}} {\sqrt{m_{A,h}^2+\Omega_l^2}}
\cos(\Omega_lt-\vartheta_*-\delta_l),
\end{equation}
where $\delta_l = \tan^{-1}\left(\frac{\Omega_l}{m_{A,h}}\right)$. The
amplitude response therefore exhibits both a frequency-dependent suppression
and a phase lag relative to the slow modulation. For a negative
$\kappa_{lh}$, the sign of the modulation introduces an additional phase shift
of $\pi$. Using the preceding expression for the phase--amplitude coupling
measure, we obtain, to leading order in the modulation strength,
\begin{equation}
\mathcal{P}_{lh} \simeq \frac{|\kappa_{lh}|} {2\sqrt{m_{A,h}^2+\Omega_l^2}}.
\label{eq:local_collective_phase_amplitude_response}
\end{equation}
This result relates the measured phase--amplitude coupling to the
modulation strength and the collective amplitude response.

The same argument can be extended to the memory-dressed amplitude--phase
response developed in Sec.\~V. If the slow modulation acts as a prescribed
weak amplitude source, with no independent angular source, the normalized
amplitude response is $p_h(\Omega)=
\chi_{AA,h}^R(\Omega)f_{A,h}(\Omega)$. Here $\chi_{AA,h}^R$ denotes the
amplitude--amplitude component of the memory-dressed collective response
matrix, including amplitude--phase mixing. For a
harmonic amplitude source of magnitude $|\kappa_{lh}|$ at frequency
$\Omega_l$, the resulting amplitude modulation has magnitude $\varepsilon_h =
|\kappa_{lh}| |\chi_{AA,h}^R(\Omega_l)|$. Consequently, under the same
weak-modulation and uniform-phase sampling conditions,
\begin{equation}
\mathcal{P}_{lh} \simeq \frac{|\kappa_{lh}|}{2} |\chi_{AA,h}^R(\Omega_l)|.
\label{eq:memory_dressed_phase_amplitude_coupling}
\end{equation}
The local result in Eq.\~(\ref{eq:local_collective_phase_amplitude_response})
corresponds to the particular response
$\chi_{AA,h}^R(\Omega)=(m_{A,h}-i\Omega)^{-1}$.

Microscopic memory can therefore modify phase--amplitude coupling through the
frequency-dependent collective amplitude response. The preferred modulation
phase may likewise be shifted by the phase of the retarded amplitude
susceptibility. The relation in
Eq.\~(\ref{eq:memory_dressed_phase_amplitude_coupling}) assumes that the
observation faithfully resolves the amplitude of the faster collective
component and that the slow oscillation provides a weak prescribed modulation.
The modulation coefficient $\kappa_{lh}$ is phenomenological in this
example. Its microscopic determination, including any backreaction on
the modulating internal activity, requires additional nonlinear coupling
terms beyond the linear complementary dynamics of Sec.\~III.

Moreover, the measure in Eq.\~(\ref{eq:observable_phase_amplitude_coupling})
may be nonzero even in the absence of amplitude modulation when the
low-frequency phase is sampled nonuniformly. A centered alternative is
\begin{equation}
\mathcal{P}_{lh}^{\rm cent} = \frac{ \left| \left\langle
(A_h-\langle A_h\rangle_t)e^{i\vartheta_l} \right\rangle_t \right| }{
\langle A_h\rangle_t }.
\label{eq:centered_phase_amplitude_coupling}
\end{equation}
This quantity removes the contribution associated with the product of the mean
amplitude and the mean phase vector, although it is not identical to the
original normalized coupling measure. Nonsinusoidal waveforms, harmonics,
common inputs, inappropriate frequency filtering, and nonstationary transients
may also generate apparent cross-frequency coupling. Appropriate phase
distribution controls and surrogate analyses are therefore required when
interpreting experimentally observed phase--amplitude coupling.

\paragraph{Perturbative measurement of collective phase rigidity.}

The phase stiffness derived in Sec.\~V is defined through the response to
spatially dependent phase perturbations. Unlike spontaneous phase
correlations, a calibrated perturbative measurement can directly probe the
collective restoring response. Introducing a weak angular source
$f_{\theta}(\mathbf{r},t)$, with no independent amplitude source, the linear
collective phase response is $\delta\theta(\mathbf{q},\Omega) =
\chi_{\theta\theta}^R(\mathbf{q},\Omega) f_{\theta}(\mathbf{q},\Omega)$. In
the regular infrared regime, the phase susceptibility derived in Sec.\~V takes
the form
\begin{equation}
\chi_{\theta\theta}^R(\mathbf{q},\Omega) \simeq \frac{1}
{-iZ_{\theta}\Omega+m_{\theta}+\rho_{\theta}q^2}.
\label{eq:observable_phase_response_function}
\end{equation}

A static source $f_{\theta}(\mathbf r)=f_q\cos(\mathbf q\cdot\mathbf r)$
produces $\delta\theta(\mathbf r)=\delta\theta_q\cos(\mathbf q\cdot\mathbf r)$
with $\delta\theta_q\simeq f_q/(m_{\theta}+\rho_{\theta}q^2)$. We consider
stable phase modes with a nonzero static restoring coefficient. In the
unpinned case, this excludes the uniform mode at $q=0$. Consequently,
\begin{equation}
\frac{f_q}{\delta\theta_q} \simeq m_{\theta}+\rho_{\theta}q^2.
\label{eq:static_phase_stiffness_measurement}
\end{equation}
For a calibrated angular source, the dynamical phase stiffness can therefore
be extracted from the wave-vector dependence of the inverse static phase
response. The intercept determines the explicit phase-restoring coefficient
$m_{\theta}$, whereas the slope determines the spatial phase stiffness
$\rho_{\theta}$.

After removing the perturbation, the phase deformation relaxes according to
$\delta\theta_q(t) \simeq \delta\theta_q(0)e^{-\gamma_{\theta}(q)t}$, within
the regular local phase approximation, where
\begin{equation}
\gamma_{\theta}(q) \simeq \frac{m_{\theta}+\rho_{\theta}q^2}{Z_{\theta}}.
\label{eq:observable_phase_relaxation_rate}
\end{equation}
This exponential description assumes that the regular slow phase mode
dominates the relaxation after the faster amplitude and internal memory
transients have decayed. Combining the static and dynamical measurements gives
\begin{equation}
Z_{\theta} \simeq \frac{f_q} {\gamma_{\theta}(q)\delta\theta_q}.
\label{eq:temporal_phase_renormalization_measurement}
\end{equation}

In the absence of explicit phase pinning, the two measurements reduce to
\begin{align}
\frac{f_q}{\delta\theta_q}
&\simeq\rho_{\theta}q^2, \\
\gamma_{\theta}(q)
&\simeq D_{\theta}q^2.
\end{align}
The temporal phase renormalization can thus be independently determined from
the ratio of the two measured slopes,
\begin{equation}
Z_{\theta}=\frac{\rho_{\theta}}{D_{\theta}}.
\label{eq:independent_phase_renormalization_measurement}
\end{equation}
As the local memory example in Sec.\~V shows, temporal persistence can increase
without increasing static phase stiffness. Slow relaxation alone does not
establish enhanced spatial rigidity.

The frequency-dependent phase response also provides a possible means of
identifying nonanalytic memory dynamics. For the fractional infrared phase
response derived in Sec.\~V,
\begin{equation}
\Gamma_{\theta,\rm eff}(q,z) \simeq Z_{\beta}z^{\beta}+\rho_{\theta}q^2,
\qquad 0<\beta<1,
\end{equation}
the relaxation is no longer described by a single exponential. For an unpinned
phase mode with positive $Z_{\beta}$ and $\rho_{\theta}$, the characteristic
crossover time satisfies
\begin{equation}
\tau_{\theta}(q) \sim \left( \frac{Z_{\beta}}{\rho_{\theta}q^2}
\right)^{1/\beta}.
\end{equation}
Consequently, the wave-vector dependence of the characteristic relaxation
scale, $\tau_{\theta}(q)\sim q^{-z_{\rm dyn}}$, distinguishes the two infrared
dynamical regimes,
\begin{equation}
z_{\rm dyn} =
\begin{cases}
2, & \text{regular phase diffusion},\\[3pt]
2/\beta, & \text{nonanalytic memory dynamics}.
\end{cases}
\label{eq:observable_phase_dynamical_exponent}
\end{equation}
Here the characteristic time denotes the frequency--wave-vector crossover
scale rather than an exponential decay time or an integrated correlation time.
In the nonanalytic memory regime, the relaxation following the removal of a
perturbation may also depend on the preceding perturbation history.

Spatially resolved perturbation experiments and frequency-dependent response
measurements may therefore provide complementary means of distinguishing
ordinary phase diffusion from anomalous memory-dominated phase dynamics. In
practice, neural stimulation does not generally couple exclusively to the
angular collective coordinate. The amplitude--phase source projection and the
observation operator must be calibrated before extracting an absolute phase
stiffness or temporal renormalization coefficient.

\subsection{Relation to experimentally observed brain rhythms}

Biological neural systems exhibit oscillatory activity over a broad
range of temporal scales. Macroscopic neural recordings are commonly
characterized by approximate frequency bands, including delta
($0.5$--$4$ Hz), theta ($4$--$8$ Hz), alpha ($8$--$13$ Hz),
beta ($13$--$30$ Hz), and gamma ($30$--$100$ Hz), although their
boundaries and physiological interpretations depend on the
experimental context.

Within the present framework, the observed spectral structures may
reflect intrinsic microscopic circulation, collective resonances,
self-sustained oscillations, and their modulations. The theoretical
objective is to identify the dynamical mechanisms shaping these
spectra rather than to assign a universal microscopic mode to each
conventional frequency band.

\paragraph{Microscopic circulation and collective oscillation frequencies.}

The microscopic complex relaxation spectrum is characterized by eigenvalues
$\mu_{\alpha}=\lambda_{\alpha}+i\omega_{\alpha}$, where $\lambda_{\alpha}$
denotes the relaxation rate and $\omega_{\alpha}$ denotes the intrinsic
circulation frequency. The corresponding microscopic oscillation frequency in
cycles per unit time is $f_{\alpha}=\frac{|\omega_{\alpha}|}{2\pi}$. For a
homogeneous collective oscillation, the selection condition of Sec.\~VI.A is
\begin{equation}
\Omega_c = \Omega_0+vA_0^2 -\operatorname{Im}\Sigma^R(\Omega_c).
\label{eq:neural_collective_frequency_selection}
\end{equation}
The corresponding collective oscillation frequency in cycles per unit time is
\begin{equation}
f_c=\frac{|\Omega_c|}{2\pi}.
\label{eq:observable_collective_oscillation_frequency}
\end{equation}
When the microscopic time variable is expressed in seconds, $f_{\alpha}$ and
$f_c$ are measured in hertz. The collective frequency therefore contains
contributions from the bare circulation of the collective channel, the
nonlinear amplitude-dependent frequency shift, and the reactive component of
the microscopic memory self-energy.

A collective oscillatory state may involve a distributed population of
microscopic modes with different relaxation rates and intrinsic frequencies.
Its oscillation frequency need not coincide with the frequency of any
individual microscopic mode. Moreover, the maximum of an experimentally
measured power spectrum need not coincide exactly with the collective
oscillation frequency, because the observed spectral intensity also depends on
the stochastic driving and the observation weights. Collective frequency
selection and observable spectral peak formation are therefore related but
distinct dynamical properties.

\paragraph{Collective resonances and self-sustained oscillations.}

A stable pole $z_p=-\gamma-i\Omega_p$ with $\gamma>0$ produces a noise-driven
resonance with deterministic decay time $\tau_{\rm damp}=1/\gamma$. By
contrast, the regular supercritical Hopf branch of Sec.\~VI.A has
$A_0^2\simeq\alpha_H(a-a_c)/u_H$ for $a>a_c$, with $\alpha_H,u_H>0$. Using
$a=JA_c-r_0$ gives
\begin{equation}
A_0^2 \simeq \frac{\alpha_H A_c}{u_H}(J-J_H), \qquad J>J_H,
\label{eq:collective_oscillation_coupling_scaling}
\end{equation}
when the remaining microscopic parameters are held fixed. The deterministic
oscillation then persists in the absence of external periodic driving and
stochastic excitation, provided that the nonlinear oscillatory state is
dynamically stable. The existence of a finite-frequency spectral peak alone is
therefore insufficient to distinguish a noise-driven collective resonance from
a self-sustained collective oscillation. Their distinction requires
information about the underlying dynamical response and nonlinear amplitude
stability.

\paragraph{Phase diffusion and spectral linewidth of collective oscillations.}

Ordinary Gaussian diffusion of the global phase produces an angular-frequency
linewidth $\Delta\Omega_{\rm FWHM}=2D_{\rm ph}$
[Eq.\~(\ref{eq:phase_diffusion_collective_linewidth})]. This global diffusion
rate differs from the spatial phase diffusion coefficient $D_{\theta}$, which
determines relaxation of nonuniform deformations. To connect global phase
diffusion to microscopic memory, we use the regular stochastic phase model
developed in Sec.\~V. For an unpinned homogeneous collective state, the
long-wavelength phase dynamics is governed by
\begin{equation}
Z_{\theta}\partial_t\theta(\mathbf{r},t) =
\rho_{\theta}\nabla^2\theta(\mathbf{r},t) +\xi_{\theta,\rm eff}(\mathbf{r},t).
\end{equation}
We consider a finite system of volume $V$, with spatially and temporally local
effective phase noise,
\begin{align}
\langle \xi_{\theta,\rm eff}(\mathbf{r},t)
\xi_{\theta,\rm eff}(\mathbf{r}',t') \rangle 
= 2\mathcal{D}_{\theta} \delta^{(d)}(\mathbf{r}-\mathbf{r}')
\delta(t-t').
\end{align}

The spatially uniform phase coordinate is defined by
\begin{equation}
\overline{\theta}(t) = \frac{1}{V} \int_V d^dr\,\theta(\mathbf{r},t).
\label{eq:spatially_averaged_collective_phase}
\end{equation}
Here the phase is understood as an unwrapped fluctuation in the rotating frame
of the homogeneous oscillatory state. For periodic or no-flux boundary
conditions, the spatial integral of the phase-gradient term vanishes. Spatial
averaging of the phase equation therefore gives
\begin{equation}
Z_{\theta}\partial_t\overline{\theta}(t) = \overline{\xi}_{\theta}(t),
\label{eq:global_collective_phase_dynamics}
\end{equation}
where $\overline{\xi}_{\theta}(t) = \frac{1}{V} \int_V d^dr\,\xi_{\theta,\rm
eff}(\mathbf{r},t)$. The correlation function of the spatially averaged noise
is
\begin{align}
\langle \overline{\xi}_{\theta}(t) \overline{\xi}_{\theta}(t') \rangle
&=\frac{1}{V^2} \int_V d^dr\int_V d^dr'\, \langle
\xi_{\theta,\rm eff}(\mathbf{r},t) \xi_{\theta,\rm eff}(\mathbf{r}',t')
\rangle \nonumber\\
&= \frac{2\mathcal{D}_{\theta}}{V} \delta(t-t').
\label{eq:spatially_averaged_phase_noise}
\end{align}

Consequently, the mean-square displacement of the uniform collective phase
becomes $\left\langle [\overline{\theta}(t)-\overline{\theta}(0)]^2
\right\rangle = \frac{2\mathcal{D}_{\theta}} {VZ_{\theta}^2}|t|$. Identifying
this expression with the global phase diffusion law, we obtain
\begin{equation}
D_{\rm ph} = \frac{\mathcal{D}_{\theta}} {VZ_{\theta}^2}.
\label{eq:global_phase_diffusion_volume_scaling}
\end{equation}
When the observed oscillation is dominated by the coherent uniform collective
mode, the corresponding spectral linewidth is
\begin{equation}
\Delta\Omega_{\rm FWHM} = \frac{2\mathcal{D}_{\theta}} {VZ_{\theta}^2}.
\label{eq:memory_renormalized_collective_linewidth}
\end{equation}
In frequency units of cycles per unit time, this becomes
\begin{equation}
\Delta f_{\rm FWHM} = \frac{\mathcal{D}_{\theta}} {\pi VZ_{\theta}^2}.
\label{eq:collective_linewidth_frequency_units}
\end{equation}
The factor $V^{-1}$ results from averaging spatially independent local noise,
while $Z_{\theta}^{-2}$ reflects the temporal phase response.

For the controlled spatially local memory example introduced in Sec.\~V, the
temporal coefficient is $Z_{\theta}=1+g^2/\lambda^2$. The corresponding
linewidth becomes
\begin{equation}
\Delta\Omega_{\rm FWHM} = \frac{2\mathcal{D}_{\theta}} {V(1+g^2/\lambda^2)^2}.
\label{eq:single_mode_memory_collective_linewidth}
\end{equation}
At fixed effective phase-noise intensity, this result illustrates how
microscopic memory can suppress global phase diffusion and narrow the
collective oscillatory spectrum without necessarily increasing the static
spatial phase stiffness. This conclusion is restricted to the regular infrared
regime, with a finite temporal renormalization coefficient, an unpinned
uniform phase mode, and negligible nonlinear spatial fluctuation corrections.
In particular, the effective phase-noise intensity may itself depend on the
microscopic memory structure. Memory-induced linewidth narrowing is therefore
not a universal consequence of increasing the memory coupling. Spatially
correlated noise, amplitude fluctuations, phase defects, nonanalytic memory,
and nonstationary collective dynamics may also modify the linewidth and its
system-size dependence. Moreover, the volume $V$ represents the domain
supporting the coherent collective phase mode, rather than simply the total
recording volume or the number of measured neural signals.

\paragraph{Observable signatures of collective oscillatory bifurcations.}

Near a regular oscillatory instability, the critical pole satisfies
$z-z_c\simeq Z_H^{-1}(a-a_c)$. Writing $Z_H^{-1}=\alpha_H+i\beta_H$, the
damping rate on the stable side is
\begin{equation}
\gamma\simeq\alpha_H(a_c-a).
\label{eq:observable_hopf_damping_scaling}
\end{equation}
At the same time, the frequency associated with the collective response pole
satisfies
\begin{equation}
\Omega_p \simeq \Omega_H-\beta_H(a-a_c).
\label{eq:observable_hopf_frequency_scaling}
\end{equation}
The complex temporal renormalization therefore contributes to both the
reduction of the collective damping rate and the frequency shift near the
oscillatory instability.

On the oscillatory side of a regular supercritical bifurcation, the emergence
of a finite deterministic amplitude with $A_0^2\propto a-a_c$ provides a
complementary nonlinear signature of collective oscillation formation. In a
stochastic neural system, however, the measured oscillation intensity need not
vanish below the instability. The deterministic amplitude scaling must
therefore be distinguished from the fluctuation intensity generated by
stochastic excitation.

Perturbations of the stable oscillatory state may
reveal distinct amplitude and phase responses. Amplitude perturbations are
restored toward the finite-amplitude state, whereas a uniform phase
displacement remains neutral in the absence of explicit phase pinning.
Spatially nonuniform phase perturbations probe the dynamical phase stiffness
and the associated relaxation spectrum. The perturbative measurements
introduced in Sec.\~VI.C provide a possible means of distinguishing the regular
phase diffusion regime from anomalous memory-dominated phase dynamics. These
signatures characterize complementary aspects of a collective oscillatory
bifurcation. No single spectral or phase statistic is sufficient to establish
the presence of a collective Hopf instability. In particular, apparent
critical slowing, spectral narrowing, enhanced phase coherence, and increased
oscillation intensity may also arise from other dynamical mechanisms. A
convincing identification therefore requires a consistent combination of
response measurements, fluctuation spectra, nonlinear amplitude behavior, and
phase dynamics, together with comparison against alternative dynamical
descriptions.

\paragraph{Relation between memory and neural spectral organization.}

The present theory identifies two related aspects of the microscopic complex
relaxation spectrum. The relaxational sector determines the temporal decay of
the microscopic modes and contributes to the persistence of non-Markovian
memory feedback. The circulation sector determines the intrinsic oscillatory
structure of the microscopic dynamics and contributes to collective frequency
selection and phase organization. These sectors are not generally independent,
since both the relaxation rates and the circulation frequencies enter the same
complex memory self-energy,
\begin{equation}
\Sigma^R(\Omega) = \sum_{\alpha} \frac{B_{\alpha}}
{\lambda_{\alpha}-i(\Omega-\omega_{\alpha})}.
\label{eq:neural_rhythm_complex_self_energy}
\end{equation}
The collective response therefore depends on the joint organization of
relaxation rates, frequency detunings, and microscopic coupling weights.

In the rotating frame of a collective oscillation, the relevant microscopic
relaxation eigenvalues are $\mu_{\alpha,c} = \lambda_{\alpha}
+i(\omega_{\alpha}-\Omega_c)$. Consequently, the resonant infrared sector is
characterized by microscopic modes approaching the joint limit
\begin{equation}
\lambda_{\alpha}\rightarrow0, \qquad \omega_{\alpha}-\Omega_c\rightarrow0.
\label{eq:resonant_neural_infrared_sector}
\end{equation}
A microscopic mode with a finite circulation frequency in the laboratory frame
may therefore behave as a slow internal mode in the rotating frame of the
collective oscillation. The accumulation of weakly damped modes near a
collective resonance may enhance the magnitude of the memory contribution
at the collective frequency, provided that the corresponding coupling
weights remain appreciable and do not cancel. Such resonant memory may modify
the collective instability threshold, oscillation frequency, nonlinear
amplitude dynamics, and collective phase stiffness.

However, the microscopic
coupling weights are generally complex in nonreciprocal neural systems. The
accumulation of resonant slow modes does not necessarily produce positive
feedback, enhanced stability, or increased phase rigidity. The same
microscopic spectral organization may consequently influence both aperiodic
temporal fluctuations and coherent oscillatory activity, although the
corresponding observables probe different weighted combinations of the
underlying modes. Neither a flat relaxation-rate density of states nor a broad
distribution of circulation frequencies alone determines the observable neural
power spectrum. The observation weights, stochastic driving, nonnormal mode
structure, and nonlinear collective dynamics must also be taken into account.

\paragraph{Experimental implications and limitations.}

The present framework suggests that the observable temporal organization of
neural systems should be investigated through a combination of spectral,
phase, and perturbative measurements. Power spectra characterize the
distribution of fluctuation intensity across frequencies, while phase-locking
and cross-spectral coherence characterize the temporal coordination of
distributed neural signals. Cross-frequency measurements provide information
about statistical coordination between distinct oscillatory components and may
help identify candidate nonlinear interaction mechanisms. Perturbative
response measurements provide complementary information about collective
damping, phase stiffness, and memory-induced temporal renormalization. These
observables characterize different aspects of the same underlying collective
dynamics and should not be treated as interchangeable measures of collective
order.

In particular, the reconstruction of microscopic relaxation spectra and
collective memory self-energies from passive neural recordings is generally an
underdetermined inverse problem. As established in Sec.\~VI.B, the observable
fluctuation spectrum depends simultaneously on the dynamical response, the
stochastic driving, and the observation operator. The fluctuation spectrum
alone does not uniquely determine the underlying retarded collective response.
An independent measurement of the collective response may provide additional
constraints on the microscopic memory self-energy. For example, in the linear
disordered regime of a scalar complex collective channel, the memory
self-energy may be expressed as
\begin{equation}
\begin{aligned}
\Sigma^R(\Omega) =-i\Omega+r+i\Omega_0
-[G_{\phi}^R(\Omega)]^{-1},
\end{aligned}
\label{eq:experimental_memory_self_energy_reconstruction}
\end{equation}
where $r=r_0-JA_c$. This relation provides a possible route toward estimating
the collective memory self-energy when the bare collective dynamics and the
source normalization are independently known. Its application to neural
recordings requires calibration of the perturbation coupling and observation
operator, together with sufficient frequency resolution and an appropriate
description of the underlying collective state. For an ordered oscillatory
state, the corresponding reconstruction generally requires the full
amplitude--phase response matrix rather than a single scalar susceptibility.
Even when the collective memory self-energy can be estimated, the
reconstruction of its microscopic spectral decomposition need not be unique.

The present theory does not predict the numerical boundaries of the
conventional neural frequency bands without specifying the relevant
microscopic neural parameters. Rather, it establishes a dynamical framework
within which collective oscillatory resonances, nonlinear bifurcations, phase
organization, and observable neural fluctuation spectra can be investigated
consistently. The central physical connection is that the microscopic
organization of relaxation and circulation modes generates memory feedback,
which in turn modifies the formation, frequency selection, temporal
persistence, and phase rigidity of collective neural oscillations. The
combined analysis of spontaneous fluctuations and calibrated dynamical
responses therefore provides a possible experimental route for investigating
the microscopic origin of collective neural temporal organization.

%=========================================
\section{Numerical Analysis of Collective Oscillations
and Phase Organization}
%=========================================

The preceding sections developed a microscopic nonequilibrium collective
field theory in which complex relaxation spectra generate memory-dressed
collective oscillations, field-mediated phase organization, and
renormalized phase dynamics. We now investigate these theoretical
structures through a sequence of controlled numerical models.

The numerical analysis proceeds from elementary oscillatory
systems to microscopic neural systems possessing broad complex
relaxation spectra and spatially extended collective field
dynamics.
Our objective is to examine the emergence of collective oscillations,
the memory-induced modification of oscillatory bifurcations,
the organization of internal oscillatory modes, and the dynamical
rigidity of the collective phase.

Particular attention is devoted to comparisons between direct
microscopic simulations and the corresponding memory-dressed
collective response formulations derived in the preceding sections.
These comparisons allow the effects of microscopic memory,
collective nonlinearities, and spatial phase organization to be
investigated separately.

Finally, we consider the connection between microscopic collective
dynamics and observable neural signals through fluctuation spectra,
phase correlations, and frequency-dependent coherence. The numerical
models provide controlled reference systems for interpreting these
observables without identifying spectral peaks or phase coherence
alone with the formation of collective oscillatory order.

\begin{figure}[t]
\centering
\paperfigure[scale=0.51, trim=0cm 0.8cm 0cm 0cm]{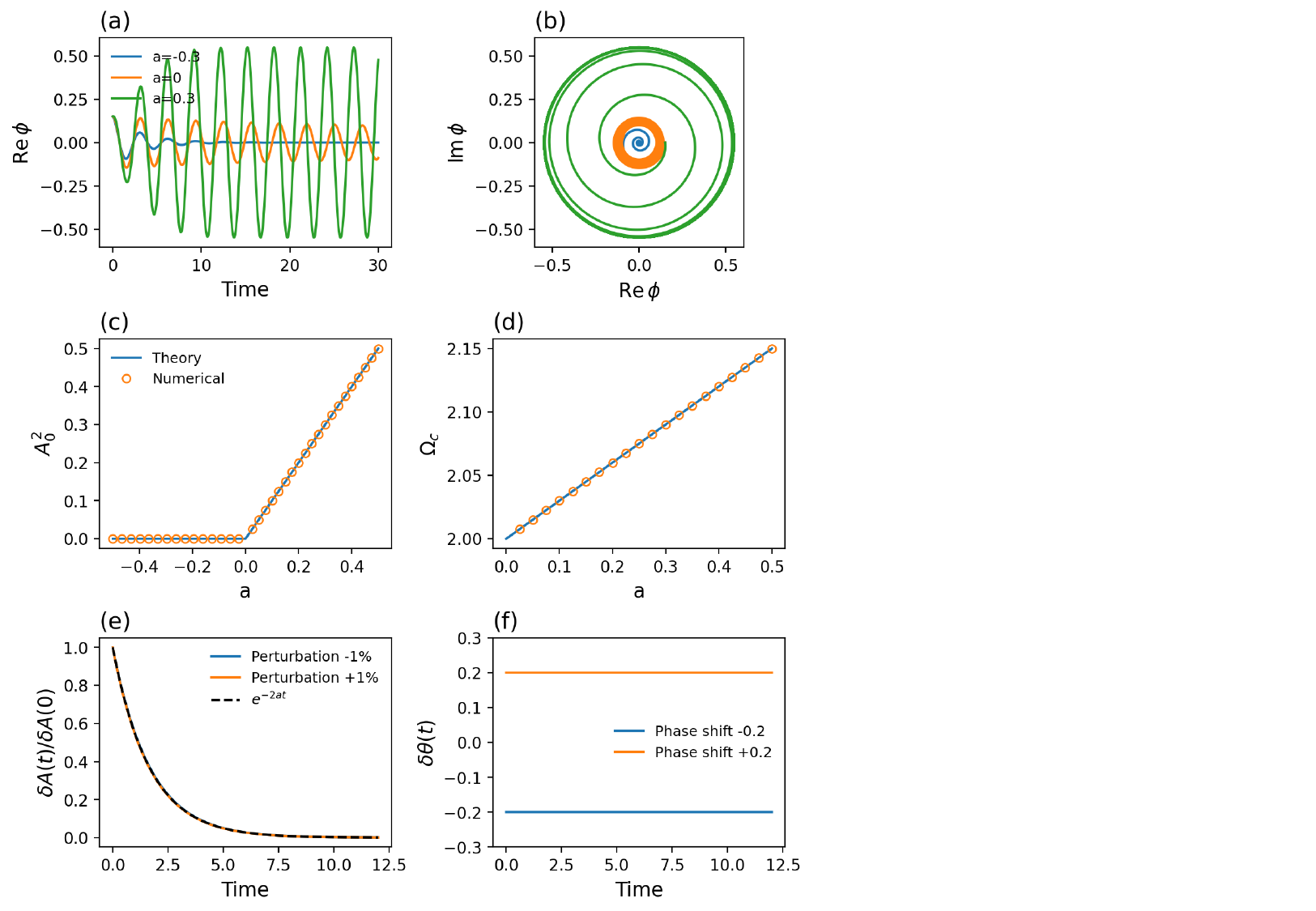}
\caption{
Numerical analysis of the minimal two-component oscillatory
collective model in the absence of microscopic memory.
(a) Temporal evolution of the real component of the collective
field for $a=-0.3$, $0$, and $0.3$, illustrating exponentially
damped, algebraically decaying critical, and self-sustained
oscillations, respectively.
(b) Corresponding trajectories in the complex collective plane,
showing the emergence of a stable limit cycle above the
oscillatory instability.
(c) Stationary squared amplitude $A_0^2$ as a function of the
collective growth parameter $a$.
(d) Nonlinear collective oscillation frequency $\Omega_c$ in
the finite-amplitude regime.
Solid lines and open symbols in (c) and (d) represent analytical
predictions and numerical results, respectively.
(e) Relaxation of the normalized amplitude perturbations
$\delta A(t)/\delta A(0)$ around the stable oscillatory state
at $a=0.3$, with initial perturbations
$\delta A(0)=\pm0.01A_0$.
The dashed line represents the linear prediction $e^{-2at}$.
(f) Temporal evolution of uniform phase perturbations
$\delta\theta_0=\pm0.2$, demonstrating the neutrality of the
uniform phase direction.
The numerical parameters are $u=1$, $v=0.3$, and $\Omega_0=2$.
}
\label{fig:minimal_complex_collective_dynamics}
\end{figure}

\subsection{Minimal two-component oscillatory model}

As a reference for the memory-induced effects investigated below,
we numerically examine the memoryless Stuart--Landau dynamics of
the complex collective field $\phi=\phi_1+i\phi_2$ introduced in
Sec.~VI.A [Eq.~(\ref{eq:local_collective_hopf_equation})]. In the
absence of spatial interactions and stochastic driving, the
dynamical equation is
\begin{equation}
\partial_t\phi
=(a-i\Omega_0)\phi-(u+iv)|\phi|^2\phi,
\label{eq:num_minimal_complex_field}
\end{equation}
where $a=JA_c-r_0$ is the collective growth parameter, $\Omega_0$
is the bare circulation frequency, and $u$ and $v$ determine
amplitude saturation and the nonlinear frequency shift,
respectively. We use the dimensionless parameters $u=1$, $v=0.3$,
and $\Omega_0=2$, and vary $a$ across the supercritical Hopf
bifurcation. In this and the following two subsections, the
coupled complex equations are integrated using the adaptive
eighth-order Runge--Kutta method (DOP853), with relative and
absolute tolerances of $10^{-9}$ and $10^{-11}$, respectively.

Figures~\ref{fig:minimal_complex_collective_dynamics}(a) and (b)
show the temporal evolution of $\operatorname{Re}\phi$ and the
corresponding complex-plane trajectories for $a=-0.3$, $0$, and
$0.3$, starting from $\phi(0)=0.15$. Below threshold, the
oscillatory trajectory spirals toward the disordered state.
At $a=0$, the leading amplitude dynamics is nonlinear,
$\partial_t A=-uA^3$, with the exact relaxation
\begin{equation}
A(t)=\frac{A(0)}{\sqrt{1+2uA^2(0)t}},
\label{eq:num_critical_amplitude_relaxation}
\end{equation}
which exhibits the asymptotic behavior $A(t)\sim t^{-1/2}$.
Above threshold, the initially weak oscillation grows toward a
stable limit cycle without external periodic driving.

The stationary amplitude and frequency,
Eqs.~(\ref{eq:local_hopf_stationary_amplitude}) and
(\ref{eq:local_hopf_oscillation_frequency}), provide the
analytical reference curves in
Figs.~\ref{fig:minimal_complex_collective_dynamics}(c) and (d):
\begin{align}
A_0^2&=
\begin{cases}
0, & a\leq0,\\
a/u, & a>0,
\end{cases}
\label{eq:num_hopf_amplitude}
\\
\Omega_c&=\Omega_0+\frac{v}{u}a,
\qquad a>0.
\label{eq:num_nonlinear_collective_frequency}
\end{align}
The numerical amplitude and the frequency extracted from the
late-time unwrapped collective phase agree with these
predictions. The continuous emergence of the oscillation
amplitude follows $A_0\sim a^{1/2}$, while the finite-amplitude
state exhibits the nonlinear frequency shift $vA_0^2$.

We further examine the response of the finite-amplitude state to
radial and angular perturbations at $a=0.3$. For a small amplitude
displacement, linearization gives $\partial_t\delta A=-2a\delta A$,
whereas a uniform phase displacement at fixed amplitude remains
neutral. The corresponding analytical reference trajectories are
\begin{align}
\frac{\delta A(t)}{\delta A(0)}
&=e^{-2at},
\label{eq:num_amplitude_restoration}
\\
\delta\theta(t)&=\delta\theta_0.
\label{eq:num_neutral_phase_dynamics}
\end{align}
Figure~\ref{fig:minimal_complex_collective_dynamics}(e) shows
that both positive and negative amplitude perturbations,
$\delta A(0)=\pm0.01A_0$, relax toward the stationary amplitude
in agreement with the linear prediction, for which $m_A=2a=0.6$
and $\tau_A=1/m_A\simeq1.67$. By contrast,
Fig.~\ref{fig:minimal_complex_collective_dynamics}(f) shows
that the initial phase displacements $\delta\theta_0=\pm0.2$
persist, consistently with the vanishing uniform phase
restoring coefficient $m_\theta=0$. This distinction between
radial stability and uniform phase neutrality provides the
reference for the subsequent memory-dressed dynamics.

\begin{figure}[t]
\centering
\paperfigure[scale=0.51, trim=0cm 0.8cm 0cm 0cm]{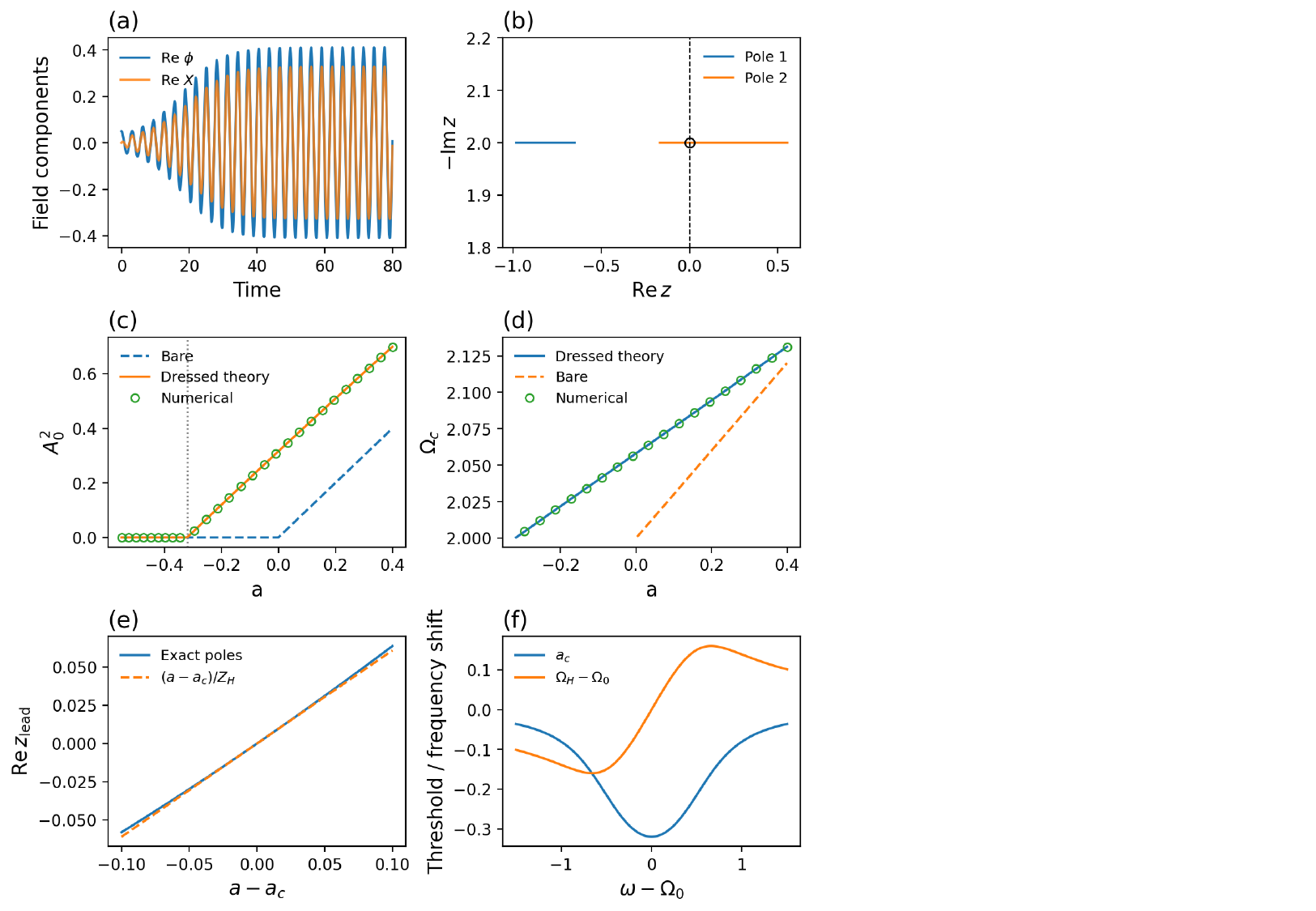}
\caption{
Memory dressing of collective oscillations by a single internal
oscillatory mode.
(a) Temporal evolution of the real components of the collective
field $\phi$ and the internal mode $X$ at $a=-0.15$, illustrating
the emergence of sustained collective oscillations in a regime
where the bare collective field is linearly stable.
(b) Evolution of the two poles of the linear coupled dynamics
in the complex plane as $a$ is varied. The open circle indicates
the memory-dressed Hopf threshold at $a_c=-0.32$.
(c) Stationary squared collective amplitude $A_0^2$ for the
bare and memory-dressed systems.
(d) Corresponding nonlinear collective oscillation frequency
$\Omega_c$. Open symbols in (c) and (d) represent numerical
results from direct integration, solid lines represent the
self-consistent analytical solutions, and dashed lines denote
the corresponding bare collective predictions.
(e) Leading growth rate near the memory-dressed Hopf threshold.
The dashed line represents the analytical approximation
$\operatorname{Re}z_{\rm lead}\simeq(a-a_c)/Z_H$,
with $Z_H=1.64$.
(f) Dependence of the Hopf threshold $a_c$ and the critical
frequency shift $\Omega_H-\Omega_0$ on the frequency detuning
$\omega-\Omega_0$.
The parameters are $u=1$, $v=0.3$, $\Omega_0=2$,
$\lambda=0.5$, and $h=k=g=0.4$.
The resonance condition $\omega=\Omega_0$ is employed in
(a)--(e), while $\omega$ is varied in (f).
}
\label{fig:single_oscillatory_mode_dressing}
\end{figure}

\subsection{Memory dressing of a single oscillatory mode}

We next introduce a single damped internal oscillatory mode to
isolate the effect of recursive memory feedback on the
collective instability and nonlinear oscillation. The coupled
equations integrated numerically are
\begin{align}
\partial_t\phi
&=(a-i\Omega_0)\phi-(u+iv)|\phi|^2\phi+hX,
\label{eq:num_single_mode_collective}
\\
\partial_t X
&=-(\lambda+i\omega)X+k\phi,
\label{eq:num_single_mode_internal}
\end{align}
where $\lambda$ and $\omega$ are the intrinsic relaxation rate
and circulation frequency of the internal mode, while $h$ and
$k$ denote feedback and excitation, respectively. We retain
$u=1$, $v=0.3$, and $\Omega_0=2$, and choose $\lambda=0.5$ and
$h=k=g=0.4$. The resonant condition $\omega=\Omega_0$ is used
except when investigating frequency detuning. The real
reciprocal couplings isolate the effect of memory feedback.

Applying the projection and elimination procedure of Sec.~III
to Eq.~(\ref{eq:num_single_mode_internal}) gives the memory
kernel $K_\Sigma(t)=\Theta(t)hk\,e^{-(\lambda+i\omega)t}$.
The corresponding self-energy and zero-amplitude propagator are
\begin{align}
\Sigma(z)&=\frac{hk}{z+\lambda+i\omega},
\label{eq:num_single_mode_self_energy}
\\
G_\phi(z)&=\frac{1}{z-a+i\Omega_0-\Sigma(z)}.
\label{eq:num_single_mode_collective_response}
\end{align}
Figure~\ref{fig:single_oscillatory_mode_dressing}(a) shows the
real parts of $\phi(t)$ and $X(t)$ for $a=-0.15$, starting from
$\phi(0)=0.05$ and $X(0)=0$. Although the bare collective
dynamics is linearly stable, the coupled system develops a
stable finite-amplitude oscillation, which is sustained by the
recursive interaction with the internal mode.

The poles of the linear response can be calculated directly as
the eigenvalues of the two-mode stability matrix. Equivalently,
they are the solutions of
\begin{equation}
(z-a+i\Omega_0)(z+\lambda+i\omega)-hk=0.
\label{eq:num_single_mode_pole_equation}
\end{equation}
For $\omega=\Omega_0$ and $h=k=g$, the poles are
\begin{equation}
z_\pm=\frac{a-\lambda}{2}-i\Omega_0
\pm\sqrt{\frac{(a+\lambda)^2}{4}+g^2}.
\label{eq:num_single_mode_complex_poles}
\end{equation}
The leading pole crosses the imaginary axis at
\begin{equation}
a_c=-\frac{g^2}{\lambda},
\qquad \Omega_H=\Omega_0,
\label{eq:num_single_mode_hopf_threshold}
\end{equation}
corresponding to $a_c=-0.32$ rather than the bare threshold
$a_c^{(0)}=0$. At the crossing, $z_+=-2i$ and
$z_-=-0.82-2i$. The pole trajectories shown in
Fig.~\ref{fig:single_oscillatory_mode_dressing}(b) reveal the
memory-induced oscillatory regime $-g^2/\lambda<a<0$, in which
the bare collective field remains linearly stable.

For the finite-amplitude regime, the self-consistent rotating
solutions of Sec.~VI.A provide the analytical reference.
Writing $\phi_0(t)=A_0e^{-i\Omega_ct+i\theta_0}$, the internal
mode satisfies $X_0(t)/\phi_0(t)=k/[\lambda+i(\omega-\Omega_c)]$.
With the retarded self-energy
$\Sigma^R(\Omega)=\Sigma(0^+-i\Omega)$,
the coupled stationary conditions
[Eq.~(\ref{eq:nonlinear_oscillatory_self_consistency})] reduce to
\begin{align}
uA_0^2
&=a+\frac{g^2\lambda}
{\lambda^2+(\omega-\Omega_c)^2},
\label{eq:num_single_mode_explicit_amplitude}
\\
\Omega_c
&=\Omega_0+vA_0^2
\nonumber\\
&\quad+\frac{g^2(\omega-\Omega_c)}
{\lambda^2+(\omega-\Omega_c)^2}.
\label{eq:num_single_mode_explicit_frequency}
\end{align}
Figures~\ref{fig:single_oscillatory_mode_dressing}(c) and (d)
compare the self-consistent predictions with the stationary
amplitudes and frequencies obtained from direct integration.
In agreement with the linear instability analysis, the
finite-amplitude branch emerges at $a_c=-0.32$, below the
bare threshold. The frequency shift receives contributions
from both the nonlinear circulation term and the imaginary
part of the memory self-energy. At resonance, writing
$\Delta\Omega=\Omega_c-\Omega_0$, the frequency condition
becomes
\begin{equation}
\left(1+\frac{g^2}{\lambda^2+\Delta\Omega^2}\right)
\Delta\Omega=vA_0^2.
\end{equation}
Consequently, sufficiently close to the threshold,
$\Delta\Omega\simeq vA_0^2/(1+g^2/\lambda^2)$. Memory feedback
thus reduces the nonlinear frequency shift at fixed amplitude,
while its effect on the collective amplitude also influences
the frequency variation with $a$.

The temporal renormalization of the critical mode can be
quantified using the expansion of the inverse propagator
derived in Sec.~VI.A [Eq.~(\ref{eq:hopf_dynamical_renormalization})].
For the resonant single-mode problem,
$z_c=-i\Omega_H$ and $Z_H=1-\partial_z\Sigma(z_c)$, yielding
\begin{align}
Z_H&=1+\frac{g^2}{\lambda^2}=1.64,
\label{eq:num_single_mode_ZH}
\\
\operatorname{Re}z_{\rm lead}
&\simeq\frac{a-a_c}{Z_H}.
\label{eq:num_single_mode_growth_rate}
\end{align}
Figure~\ref{fig:single_oscillatory_mode_dressing}(e) compares
this near-threshold approximation with the exact leading
eigenvalue of the coupled stability matrix. Their agreement
demonstrates that memory feedback modifies both the location
of the instability and the characteristic growth and decay
rates near the critical point.

Finally, for $\omega\neq\Omega_0$, the linear instability
conditions take the explicit form
\begin{align}
a_c
&=-\frac{g^2\lambda}{\lambda^2+(\omega-\Omega_H)^2},
\label{eq:num_single_mode_detuned_threshold}
\\
\Omega_H
&=\Omega_0+\frac{g^2(\omega-\Omega_H)}
{\lambda^2+(\omega-\Omega_H)^2}.
\label{eq:num_single_mode_detuned_frequency}
\end{align}
Figure~\ref{fig:single_oscillatory_mode_dressing}(f) shows
the threshold and onset frequency determined numerically
from the crossing of the leading eigenvalue as the detuning
$\omega-\Omega_0$ is varied. For the parameters considered,
the threshold is lowered most strongly at resonance, while
detuning weakens the memory-induced reduction and shifts the
onset frequency toward that of the internal mode. Together,
these results establish the single-mode reference for the
collective organization of distributed internal oscillatory
responses.

\begin{figure}[t]
\centering
\paperfigure[scale=0.51, trim=0cm 0.8cm 0cm 0cm]{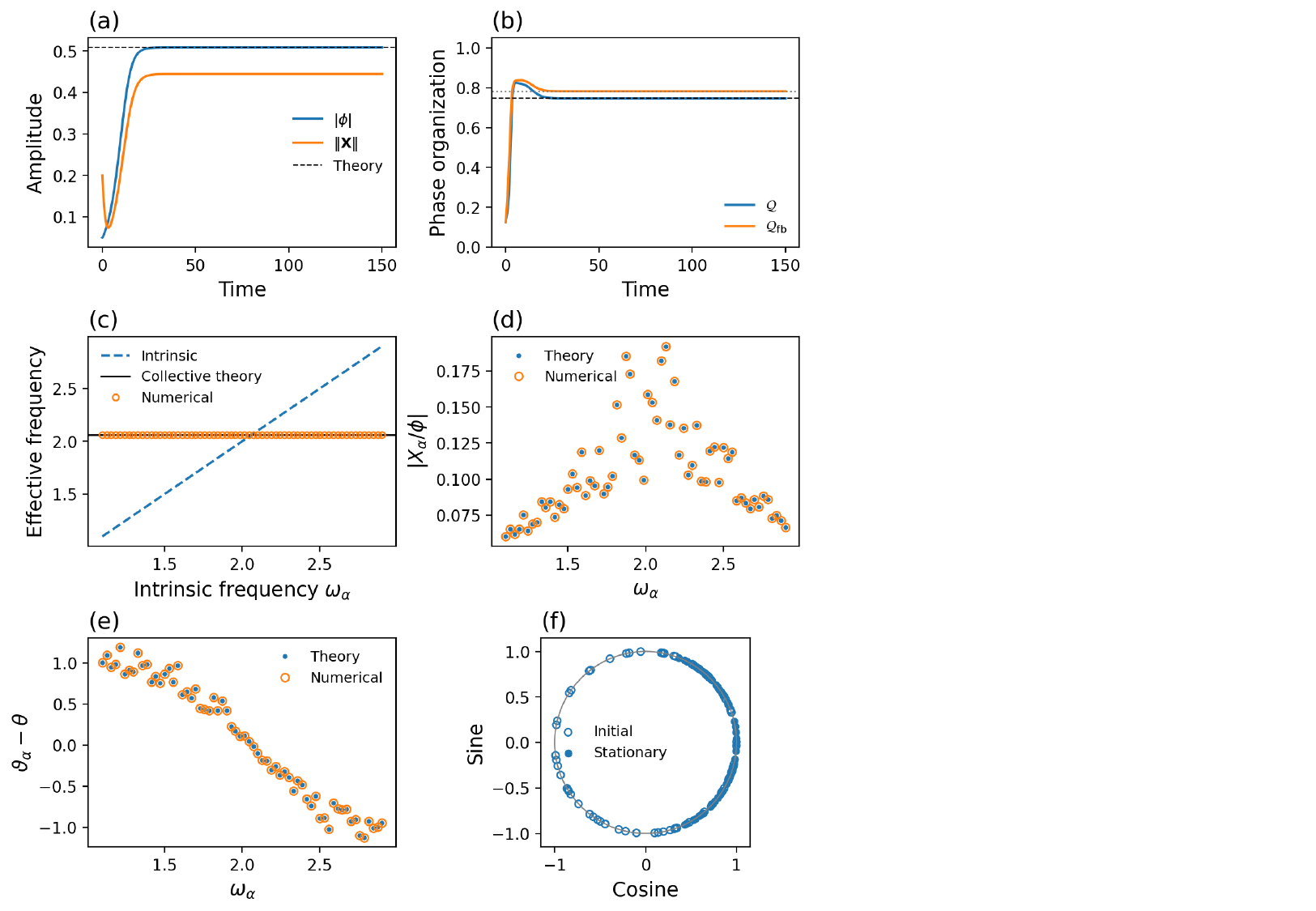}
\caption{
Collective phase organization of distributed internal oscillatory
modes.
(a) Temporal evolution of the collective amplitude $|\phi|$ and
the total internal amplitude $\|\mathbf X\|$. The dashed line
indicates the self-consistent stationary collective amplitude.
(b) Temporal evolution of the internal phase order parameter
$\mathcal Q$ and the feedback-weighted phase order parameter
$\mathcal Q_{\rm fb}$. Horizontal reference lines indicate their
stationary theoretical values.
(c) Effective oscillation frequencies of the internal modes as
functions of their intrinsic circulation frequencies
$\omega_\alpha$. The dashed diagonal line indicates the intrinsic
frequencies, while the horizontal line represents the common
collective frequency $\Omega_c$.
(d) Stationary amplitude ratios $|X_\alpha/\phi|$.
(e) Stationary relative phases $\vartheta_\alpha-\theta$.
Theoretical predictions and numerical results in (d) and (e)
are represented by filled and open symbols, respectively.
(f) Initial and stationary distributions of the internal relative
phases on the unit circle in the collective rotating frame.
Open and filled symbols represent the initial and stationary
phase configurations, respectively.
The system consists of $M=64$ internal modes with relaxation
rates $\lambda_\alpha\in[0.3,0.7]$ and circulation frequencies
$\omega_\alpha\in[1.1,2.9]$.
The collective parameters are $a=-0.1$, $u=1$, $v=0.3$,
$\Omega_0=2$, and $h_\alpha=k_\alpha=0.55/\sqrt{M}$.
}
\label{fig:distributed_phase_organization}
\end{figure}

\subsection{Collective phase organization of distributed oscillatory modes}

We now extend the single-mode problem to a distributed ensemble
of internal modes to investigate how a self-consistently generated
collective oscillation reorganizes their amplitudes, frequencies,
and relative phases. The equations integrated numerically are
\begin{align}
\partial_t\phi
&=(a-i\Omega_0)\phi-(u+iv)|\phi|^2\phi
\nonumber\\
&\quad+\sum_{\alpha=1}^{M}h_\alpha X_\alpha,
\label{eq:num_distributed_collective_field}
\\
\partial_t X_\alpha
&=-(\lambda_\alpha+i\omega_\alpha)X_\alpha
+k_\alpha\phi.
\label{eq:num_distributed_internal_modes}
\end{align}
We take $M=64$, sample the relaxation rates independently
from a uniform distribution over $[0.3,0.7]$, and space the
intrinsic circulation frequencies uniformly over $[1.1,2.9]$.
The collective
parameters are $a=-0.1$, $u=1$, $v=0.3$, and $\Omega_0=2$.
The real positive couplings are
$h_\alpha=k_\alpha=g/\sqrt{M}$ with $g=0.55$, so that the
total coupling weight $\sum_\alpha h_\alpha k_\alpha=g^2$
is independent of $M$. The initial conditions are
$\phi(0)=0.05$ and
$X_\alpha(0)=0.025e^{i\vartheta_{\alpha,0}}$, with phases
sampled independently and uniformly from $[-\pi,\pi]$.
A fixed random seed of 42 is used for reproducibility.

The generalization of Eq.~(\ref{eq:num_single_mode_self_energy})
to the distributed spectrum is
\begin{equation}
\Sigma(z)=\sum_{\alpha=1}^{M}
\frac{h_\alpha k_\alpha}
{z+\lambda_\alpha+i\omega_\alpha}.
\label{eq:num_distributed_mode_self_energy}
\end{equation}
For comparison with the numerical integration, the stationary
conditions in Eq.~(\ref{eq:nonlinear_oscillatory_self_consistency})
are evaluated using this self-energy at $z=0^+-i\Omega_c$:
\begin{align}
uA_0^2&=a+\operatorname{Re}\Sigma^R(\Omega_c),
\label{eq:num_distributed_stationary_amplitude}
\\
\Omega_c&=\Omega_0+vA_0^2
-\operatorname{Im}\Sigma^R(\Omega_c).
\label{eq:num_distributed_stationary_frequency}
\end{align}
For the chosen spectral realization, the solution is
$A_0\simeq0.508651$ and $\Omega_c\simeq2.063880$.
Figure~\ref{fig:distributed_phase_organization}(a) shows the
collective amplitude $|\phi(t)|$ and the total internal
amplitude $\|\mathbf X(t)\|=(\sum_\alpha|X_\alpha(t)|^2)^{1/2}$.
Despite the negative bare growth parameter $a=-0.1$, the
collective field develops a stable finite-amplitude
oscillation consistent with the self-consistent prediction,
while the internal modes develop sustained responses through
their coupling to the collective field.

To quantify the resulting phase organization, we evaluate
the unweighted and feedback-weighted phase order parameters
introduced in Sec.~IV.D,
Eqs.~(\ref{eq:collective_phase_order_parameter}) and
(\ref{eq:feedback_weighted_phase_order}):
\begin{align}
\mathcal Q(t)
&=\left|\frac{1}{M}
\sum_{\alpha=1}^{M}e^{i\vartheta_\alpha(t)}\right|,
\label{eq:num_distributed_phase_order}
\\
\mathcal Q_{\rm fb}(t)
&=\frac{\left|\sum_{\alpha=1}^{M}h_\alpha X_\alpha(t)\right|}
{\sum_{\alpha=1}^{M}|h_\alpha X_\alpha(t)|}.
\label{eq:num_distributed_feedback_phase_order}
\end{align}
Here $\vartheta_\alpha=\arg X_\alpha$. The former measures
the alignment of the internal phases in the chosen modal
basis, while the latter measures the coherence of the actual
feedback contributions. As shown in
Fig.~\ref{fig:distributed_phase_organization}(b), the order
parameters increase from $\mathcal Q\simeq0.1249$ and
$\mathcal Q_{\rm fb}\simeq0.1249$ initially to approximately
$0.7470$ and $0.7823$, respectively, as the collective
oscillation develops. The larger stationary feedback
coherence reflects the weighting of the more strongly
responding modes and is not imposed through a direct
phase-coupling term.

The stationary modal response of
Eq.~(\ref{eq:exact_phase_locked_internal_response}) provides
the analytical reference for the frequency, amplitude, and
relative-phase comparisons. For the rotating collective
solution $\phi_0(t)=A_0e^{-i\Omega_ct+i\theta_0}$, we define
the complex response ratio
\begin{equation}
R_\alpha\equiv\frac{X_{\alpha,0}(t)}{\phi_0(t)}
=\frac{k_\alpha}{\lambda_\alpha+i(\omega_\alpha-\Omega_c)}.
\label{eq:num_complex_internal_mode_dressing}
\end{equation}
The effective frequencies are extracted from the late-time
unwrapped phases by a linear fit, corresponding to
$\Omega_\alpha^{\rm eff}=-\langle\partial_t\vartheta_\alpha
\rangle_t$. Figure~\ref{fig:distributed_phase_organization}(c)
shows that all internal modes reach
$\Omega_\alpha^{\rm eff}\simeq\Omega_c$, although their
intrinsic frequencies $\omega_\alpha$ remain distributed.
The intrinsically damped oscillations thus become entrained
to the self-consistently generated collective oscillation.

The amplitude and relative-phase predictions follow from
the modulus and argument of
Eq.~(\ref{eq:num_complex_internal_mode_dressing}). For the
positive real couplings used here, they are
\begin{align}
\frac{|X_{\alpha,0}|}{|\phi_0|}
&=\frac{k_\alpha}
{\sqrt{\lambda_\alpha^2+(\omega_\alpha-\Omega_c)^2}},
\label{eq:num_internal_amplitude_dressing}
\\
\vartheta_\alpha-\theta
&=-\tan^{-1}\!\left(
\frac{\omega_\alpha-\Omega_c}{\lambda_\alpha}\right).
\label{eq:num_internal_phase_dressing}
\end{align}
Figures~\ref{fig:distributed_phase_organization}(d) and (e)
show the agreement of these predictions with the stationary
ratios obtained from direct integration. Modes close to
resonance generally have larger amplitude responses and
smaller relative phase differences; the spread of the
amplitude ratios also reflects the distribution of
$\lambda_\alpha$. Modes on opposite sides of the collective
frequency acquire opposite relative phases. Thus, frequency
entrainment preserves mode-dependent amplitudes and phase
offsets rather than requiring perfect phase alignment.

The stationary order parameters can be calculated without
further integration by substituting the response ratios
$R_\alpha$ for $X_\alpha$ in
Eqs.~(\ref{eq:num_distributed_phase_order}) and
(\ref{eq:num_distributed_feedback_phase_order}), equivalently
using $R_\alpha/|R_\alpha|$ for the unit phase factors. These
predictions reproduce the stationary reference levels in
Fig.~\ref{fig:distributed_phase_organization}(b).
Figure~\ref{fig:distributed_phase_organization}(f) visualizes
the same organization on the unit circle: the initially
distributed relative phases become concentrated within an
angular region around the collective phase.

The self-consistency of the collective and internal dynamics
is expressed by the stationary feedback relation
\begin{equation}
\sum_{\alpha=1}^{M}h_\alpha X_{\alpha,0}(t)
=\Sigma^R(\Omega_c)\phi_0(t).
\label{eq:num_self_consistent_oscillatory_feedback}
\end{equation}
The same microscopic responses that support the collective
oscillation therefore determine the organization of the
internal modes. Importantly, the present model consists of
damped internal modes, not autonomous limit-cycle oscillators.
The observed entrainment and phase organization arise from
the full coupled amplitude--phase dynamics, rather than an
imposed local phase-only interaction or a conventional
Kuramoto synchronization transition.

\begin{figure}[t]
\centering
\paperfigure[scale=0.51, trim=0cm 0.8cm 0cm 0cm]{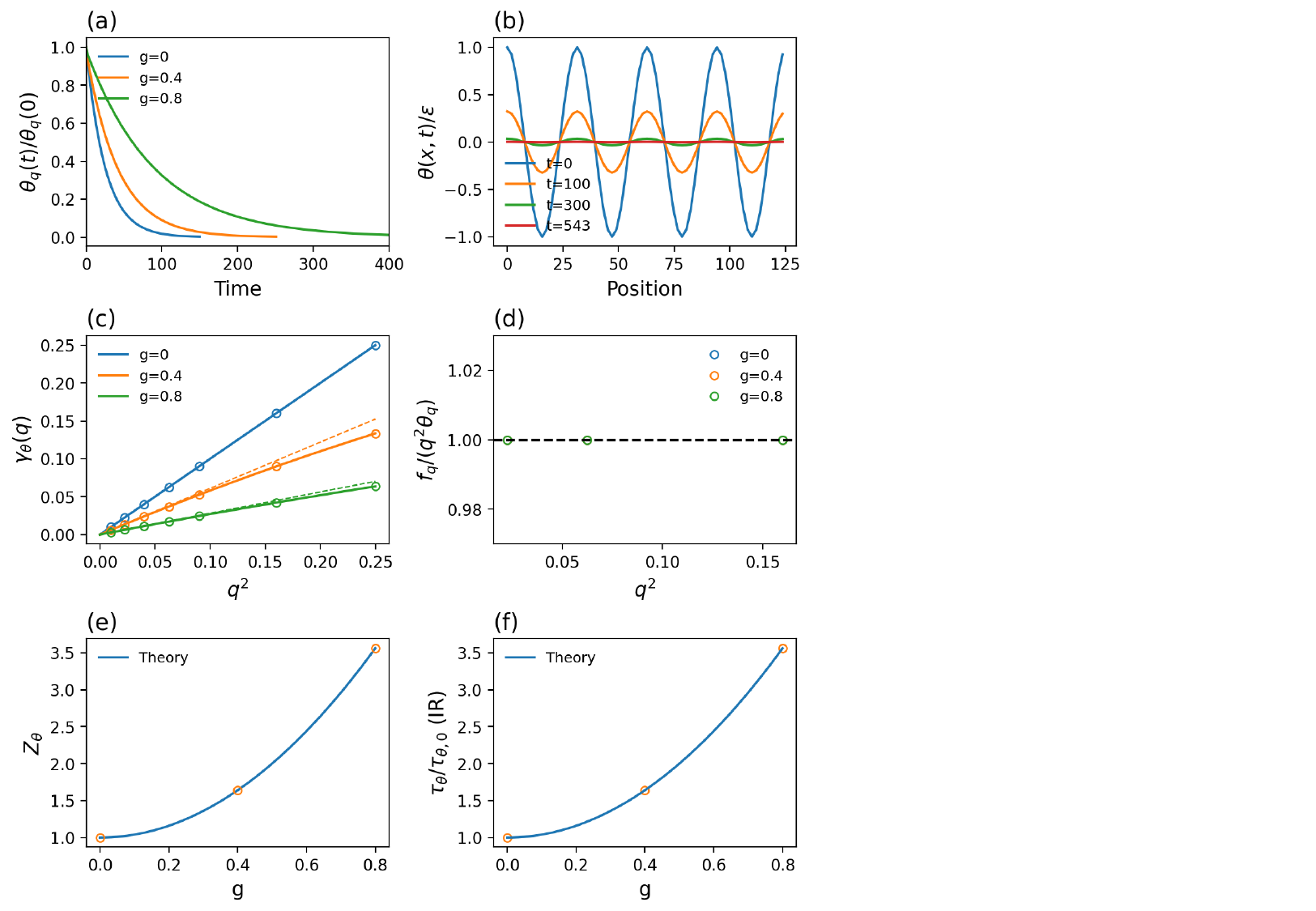}
\caption{
Spatial phase rigidity and memory-renormalized phase dynamics
at fixed collective amplitude.
(a) Temporal relaxation of the normalized spatial phase
deformation $\theta_q(t)/\theta_q(0)$ at $q=0.2$ for
different collective--internal coupling strengths.
(b) Spatial phase profiles $\theta(x,t)/\epsilon$ at
representative times for $g=0.8$.
(c) Dispersion relation of the phase relaxation rate
$\gamma_\theta(q)$. Open symbols represent the rates extracted
from direct numerical integration, solid lines denote the exact
linearized dispersion relations, and dashed lines indicate
the long-wavelength approximations
$\gamma_\theta(q)\simeq D_Rq^2/Z_\theta$.
(d) Spatial phase stiffness extracted independently from the
stationary response to a weak external angular source.
The dashed horizontal line indicates the theoretical value
$\rho_\theta=D_R$.
(e) Temporal renormalization coefficient $Z_\theta$ extracted
from the independently measured spatial phase stiffness and
phase diffusion coefficient.
(f) Enhancement of the phase relaxation time relative to the
bare collective dynamics in the long-wavelength limit.
Solid lines in (e) and (f) represent the theoretical prediction
$1+g^2/\lambda^2$, while open symbols represent numerical
estimates.
Memory feedback slows phase relaxation without increasing the
static spatial stiffness in this spatially local resonant model.
The parameters are $u=1$, $v=0$, $D_R=1$, $\lambda=0.5$,
$\Omega_0=\omega=2$, and $\epsilon=0.01$.
The growth parameter is adjusted to maintain $A_0=0.5$
for all coupling strengths $g=0$, $0.4$, and $0.8$.
The spatial domain contains $N_x=64$ grid points with periodic
boundary conditions and length $L=40\pi$.
}
\label{fig:memory_dressed_phase_dynamics}
\end{figure}

\subsection{Spatial phase rigidity and memory-renormalized phase dynamics}

We investigate the spatial phase dynamics of the collective
field, focusing on the distinction between spatial phase
stiffness and temporal phase persistence established in
Sec.~V. To isolate the temporal
effect of memory feedback, we consider the spatially local, resonant
single-mode limit of Eq.~(\ref{eq:single_mode_spatial_memory_self_energy}).
Specifically, we extend Eqs.~(\ref{eq:num_single_mode_collective}) and
(\ref{eq:num_single_mode_internal}) to one spatial dimension by adding
$D_R\partial_x^2\phi$ to the collective equation and setting $h=k=g$,
$v=0$, and $\omega=\Omega_0$. The internal field has no intrinsic
spatial diffusion. In the rotating frame, defined by
$\psi=e^{i\Omega_0t}\phi$ and $Y=e^{i\Omega_0t}X$, the coupled
equations become
\begin{align}
\partial_t\psi
&=(a-u|\psi|^2)\psi+D_R\partial_x^2\psi+gY,
\label{eq:num_rotating_spatial_collective}
\\
\partial_tY
&=-\lambda Y+g\psi.
\label{eq:num_rotating_spatial_internal}
\end{align}

The numerical system contains $N_x=64$ grid points on a periodic
domain of length $L=40\pi$. We use $u=1$, $D_R=1$, $\lambda=0.5$,
and $\Omega_0=\omega=2$, with coupling strengths $g=0$, $0.4$, and
$0.8$. Spatial derivatives are evaluated using a Fourier spectral
method, and the coupled complex equations are integrated using
the adaptive eighth-order Runge--Kutta method (DOP853), with relative
and absolute tolerances of $2\times10^{-9}$ and $2\times10^{-11}$,
respectively. The homogeneous stationary solution in the rotating
frame is $\psi_0=A_0$ and $Y_0=gA_0/\lambda$, where the arbitrary
global phase is set to zero. To compare the phase dynamics at an
identical collective amplitude, we fix $A_0=0.5$ by adjusting the
growth parameter according to $a=uA_0^2-g^2/\lambda$. This choice
separates the effects of memory feedback from changes in the
stationary collective amplitude.

We first perturb the homogeneous state by imposing the initial
conditions
\begin{equation}
\begin{aligned}
\psi(x,0)&=A_0e^{i\epsilon\cos(qx)},\\
Y(x,0)&=\frac{g}{\lambda}\psi(x,0),
\end{aligned}
\label{eq:num_spatial_phase_initial_condition}
\end{equation}
where $\epsilon=0.01$ and $q=2\pi n/L$. Both fields thus follow
the same initial spatial phase deformation when $g\ne0$. The
subsequent evolution is characterized by the Fourier amplitude
\begin{equation}
\theta_q(t)=\frac{2}{L}\int_0^L dx\,
\theta(x,t)\cos(qx),
\label{eq:num_spatial_phase_fourier_amplitude}
\end{equation}
with $\theta(x,t)=\arg\psi(x,t)$ and $n\geq1$.
Figure~\ref{fig:memory_dressed_phase_dynamics}(a) shows the normalized
phase deformation $\theta_q(t)/\theta_q(0)$ at $q=0.2$. Increasing
the memory coupling progressively slows its relaxation, although
the stationary collective amplitude and the bare spatial diffusion
coefficient remain unchanged. The spatial profiles for $g=0.8$
in Fig.~\ref{fig:memory_dressed_phase_dynamics}(b) show the gradual
restoration of spatial phase coherence around a finite-amplitude
oscillatory state, rather than the decay of the collective field
itself.

For comparison with the direct numerical integration, we linearize
the phase sector by writing $\psi\simeq A_0(1+i\theta)$ and
$Y\simeq gA_0/\lambda+iA_0y$. Here $y$ denotes the normalized
imaginary fluctuation of the internal field; for $g\ne0$, it is
related to the internal phase fluctuation $\vartheta$ through
$y=(g/\lambda)\vartheta$. Since the amplitude and phase sectors
decouple at linear order in the real resonant model, the spatial
Fourier components satisfy
\begin{align}
\partial_t\theta_q
&=-\left(D_Rq^2+\frac{g^2}{\lambda}\right)\theta_q+gy_q,
\label{eq:num_linearized_collective_phase}
\\
\partial_ty_q
&=-\lambda y_q+g\theta_q.
\label{eq:num_linearized_internal_phase}
\end{align}
Eliminating $y_q$ gives the exact linearized inverse phase response
\begin{equation}
\Gamma_\theta(q,z)
=z+D_Rq^2+\frac{g^2}{\lambda}-\frac{g^2}{z+\lambda}.
\label{eq:num_exact_phase_inverse_response}
\end{equation}
This is the explicit realization of the phase response derived in
Sec.~V for $\Sigma_c(z)=g^2/(z+\lambda)$. The cancellation of the
static memory term at $q=z=0$ preserves the neutral uniform phase
direction. The phase relaxation spectrum follows from the pole
condition $\Gamma_\theta(q,z)=0$. For $g\ne0$, the resulting
quadratic equation is $z^2+b_qz+\lambda D_Rq^2=0$, with
$b_q=\lambda+g^2/\lambda+D_Rq^2$. Its slow branch gives
\begin{equation}
\gamma_\theta(q)
=\frac{b_q-\sqrt{b_q^2-4\lambda D_Rq^2}}{2}.
\label{eq:num_exact_phase_relaxation_rate}
\end{equation}
For $g=0$, the collective phase relaxation rate is $D_Rq^2$,
which also follows from the expression above throughout the
sampled wave-number range.

In the long-wavelength limit, the general infrared relations of
Sec.~V.D yield the model-specific predictions
\begin{equation}
\begin{gathered}
\rho_\theta=D_R,\qquad
Z_\theta=1+\frac{g^2}{\lambda^2}, \qquad
D_\theta=\frac{D_R}{Z_\theta}.
\end{gathered}
\label{eq:num_phase_renormalization_coefficients}
\end{equation}
The numerical relaxation rates are extracted by fitting the late-time
exponential decay of $\theta_q(t)$.
Figure~\ref{fig:memory_dressed_phase_dynamics}(c) compares the direct
integration results with Eq.~(\ref{eq:num_exact_phase_relaxation_rate})
and the infrared approximation $\gamma_\theta(q)\simeq D_\theta q^2$,
for $n=2$, $3$, $4$, $5$, $6$, $8$, and $10$. The maximum relative
deviation between the numerical rates and the exact linearized
dispersion is approximately $2.1\times10^{-6}$. Deviations from
the quadratic infrared dispersion at larger wave numbers reflect
the frequency dependence of the memory self-energy.

The measurement of the relaxation rate alone determines
$D_\theta$ but cannot distinguish a change in spatial phase
stiffness from a temporal renormalization. We therefore perform
an independent static-response experiment by adding the term
$if_\theta(x)\psi$ to the collective equation, with
$f_\theta(x)=f_q\cos(qx)$. This acts as a direct angular drive
without directly perturbing the amplitude. Starting from the
homogeneous state, we integrate the forced equations with
$f_q=\epsilon D_Rq^2$ for $n=3$, $5$, and $8$. The stationary
Fourier amplitude $\theta_q^{\rm st}$ then determines the
angular-source-normalized dynamical phase stiffness through
\begin{equation}
\rho_\theta^{\rm num}
=\frac{f_q}{q^2\theta_q^{\rm st}}.
\label{eq:num_independent_phase_stiffness}
\end{equation}
As shown in Fig.~\ref{fig:memory_dressed_phase_dynamics}(d), the
extracted stiffness remains approximately $0.999992$ for all
three coupling strengths, in agreement with $\rho_\theta=D_R=1$.
Thus, the substantial slowing of the phase relaxation is not
accompanied by a change in the static spatial restoring response.
This result follows from the spatial locality of the memory
feedback, which cancels from the zero-frequency phase response
but remains in its frequency dependence.

The temporal renormalization coefficient is subsequently
extracted from the independent static and dynamical measurements,
\begin{equation}
\begin{aligned}
D_\theta^{\rm num}
=\lim_{q\to0}\frac{\gamma_\theta^{\rm num}(q)}{q^2},\qquad
Z_\theta^{\rm num}
=\frac{\rho_\theta^{\rm num}}{D_\theta^{\rm num}}.
\end{aligned}
\label{eq:num_extracted_temporal_renormalization}
\end{equation}
The extrapolation is performed by fitting
$\gamma_\theta^{\rm num}(q)/q^2$ linearly in $q^2$ for the three
smallest wave numbers.
Figure~\ref{fig:memory_dressed_phase_dynamics}(e)
shows the extracted values $Z_\theta^{\rm num}\simeq0.999992$,
$1.639890$, and $3.560146$ for $g=0$, $0.4$, and $0.8$,
respectively, in agreement with the theoretical values $1$,
$1.64$, and $3.56$. The self-energy derivative is therefore
recovered from independent static and dynamical responses rather
than used as an input to the numerical estimate.

The resulting enhancement of phase persistence is shown in
Fig.~\ref{fig:memory_dressed_phase_dynamics}(f). Relative to the
bare relaxation time $\tau_{\theta,0}(q)=1/(D_Rq^2)$, the
long-wavelength relaxation time is enhanced by
\begin{equation}
\lim_{q\to0}
\frac{\tau_\theta(q)}{\tau_{\theta,0}(q)}
=1+\frac{g^2}{\lambda^2}.
\label{eq:num_phase_persistence_enhancement}
\end{equation}
For the strongest coupling, $g=0.8$, this enhancement reaches a
factor of approximately $3.56$, while the static spatial phase
stiffness remains unchanged.

These numerical results distinguish two physical properties of
collective phase organization: the static restoring response
against spatial phase deformations and the temporal persistence
of these deformations. Recursive microscopic memory can enhance
the latter without increasing the former. The equality
$\rho_\theta=D_R$ is specific to the real, resonant, spatially
local feedback model; internal spatial propagation and
amplitude--phase mixing may generally renormalize both coefficients,
as discussed in Sec.~V. This controlled example provides a
reference for the microscopic complex spectral models investigated
in the following subsection.

\begin{figure}[t]
\centering
\paperfigure[scale=0.51, trim=0cm 0.8cm 0cm 0cm]{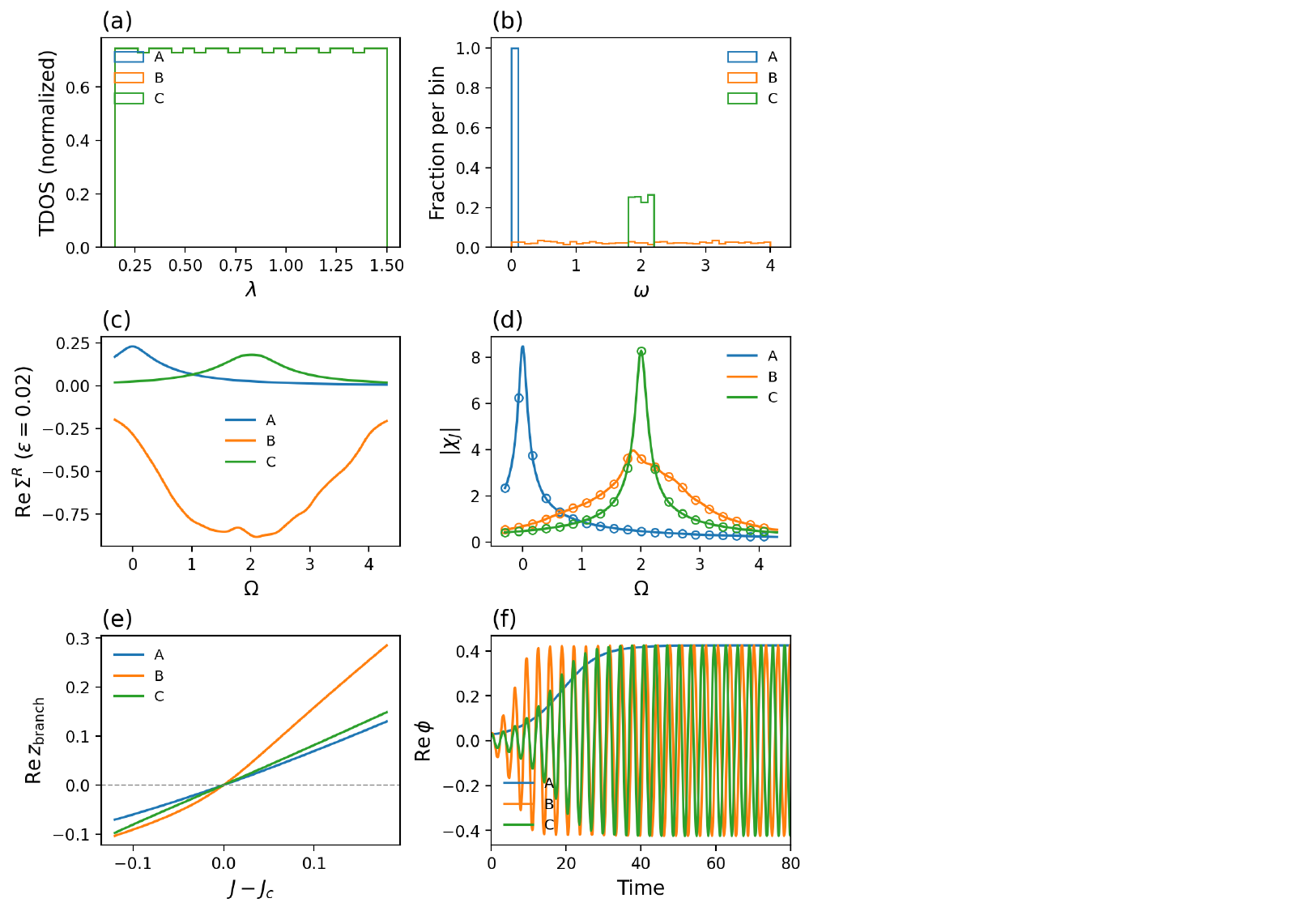}
\caption{
Emergence of complex collective dynamics from microscopic
relaxation and circulation spectra.
(a) Identical normalized relaxation-rate densities of states
for the three microscopic models.
(b) Distinct circulation frequency distributions corresponding
to purely relaxational dynamics (Model A), broadly distributed
circulation frequencies (Model B), and circulation frequencies
concentrated around a finite characteristic frequency (Model C).
The distributions are shown for the selected complex branch;
the conjugate branch is implicit in the real microscopic system.
(c) Real part of the collective memory self-energy extracted
from the microscopic projected resolvent.
(d) Magnitude of the collective susceptibility at $J=0.85J_c$.
Solid lines represent the microscopic rank-one resolvent
calculation in the complex representation, while open symbols
represent the equivalent memory-dressed collective response.
The spectral responses in (c) and (d) are evaluated at
$z=0.02-i\Omega$.
(e) Real part of the collective pole connected to the critical
instability as a function of $J-J_c$.
The horizontal dashed line indicates the stability boundary.
(f) Collective field $\operatorname{Re}\phi(t)$ obtained from
direct integration of the full microscopic nonlinear dynamics
at $J=J_c+0.18$.
Model A develops stationary collective order, whereas Models B
and C develop sustained collective oscillations.
Despite their identical relaxation-rate distributions, the
three models exhibit distinct collective instability thresholds
and collective dynamics due to their different circulation
spectra.
The microscopic system contains $N=2048$ real degrees of freedom
with relaxation rates $\lambda_\alpha\in[0.15,1.5]$.
The collective parameters are $A_c=1$, $u=1$, and $v=0$.
}
\label{fig:microscopic_complex_spectrum}
\end{figure}

\subsection{Emergence of complex collective dynamics from microscopic spectra}

The preceding numerical analyses investigated the formation of
memory-dressed collective oscillations, the organization of internal
oscillatory modes, and the spatial dynamics of collective phases
within effective collective--internal models. We now return to the
microscopic neural dynamics and examine how these collective phenomena
emerge from the underlying relaxation and circulation spectra.
In particular, we investigate whether microscopic systems possessing
identical relaxation-rate distributions can exhibit different
collective instabilities and oscillatory dynamics as a consequence
of their distinct circulation spectra. This analysis extends the
microscopic spectral framework developed in Part I to nonreciprocal
neural dynamics with complex relaxation eigenvalues.

We consider the microscopic nonlinear dynamics
\begin{equation}
\partial_t\mathbf x
=
-L_0\mathbf x
+JA_cP\mathbf x
+\mathbf F_{\rm nl}(\mathbf x),
\label{eq:num_complex_microscopic_dynamics}
\end{equation}
where $\mathbf x\in\mathbb R^N$ denotes the microscopic neural state,
$L_0$ is the bare microscopic relaxation operator, $P=EE^T$ is the
rank-two collective projector introduced in Sec.~III, and
$\mathbf F_{\rm nl}$ provides nonlinear saturation of the collective
instability. To construct a controlled microscopic reference model,
we introduce a block-diagonal relaxation operator
$L_0=\bigoplus_{\alpha=1}^{M}L_\alpha$, with $N=2M$, where
\begin{equation}
L_\alpha
=
\begin{pmatrix}
\lambda_\alpha & -\omega_\alpha\\
\omega_\alpha & \lambda_\alpha
\end{pmatrix},
\qquad
\mu_{\alpha,\pm}
=
\lambda_\alpha\pm i\omega_\alpha.
\label{eq:num_microscopic_circulation_block}
\end{equation}
Here, $\lambda_\alpha>0$ and $\omega_\alpha$ determine the intrinsic
relaxation rate and circulation frequency, respectively. Although
generally nonreciprocal, the microscopic operator satisfies
$[L_0,L_0^T]=0$. This normal reference model therefore allows us to
isolate the effects of complex microscopic eigenvalues from those
of eigenvector nonorthogonality and nonnormal transient amplification.

Introducing the complex microscopic variables
$\xi_\alpha=x_{2\alpha-1}+ix_{2\alpha}$ and the normalized collective
channel $e_\alpha=1/\sqrt{M}$, the complex collective field is defined
as $\phi(t)=\mathbf e^T\boldsymbol\xi(t)=
\sum_{\alpha=1}^{M}e_\alpha\xi_\alpha(t)$.
In the original real representation, this construction corresponds
to two orthonormal collective patterns supported on the two
components of each microscopic block. With $A_c=1$, the microscopic
dynamics becomes
\begin{align}
\partial_t\xi_\alpha
=
-(\lambda_\alpha+i\omega_\alpha)\xi_\alpha
+
e_\alpha
\left[J\phi-(u+iv)|\phi|^2\phi\right].
\label{eq:num_nonlinear_complex_microscopic_model}
\end{align}
The nonlinear saturation acts exclusively in the collective channel,
while the complementary internal degrees of freedom retain their
linear relaxation and circulation dynamics.

For the numerical analysis, we consider $N=2048$ real microscopic
degrees of freedom, corresponding to $M=1024$ complex microscopic
variables. The relaxation rates are uniformly spaced over the
interval $[0.15,1.5]$. Three microscopic models are constructed
using exactly the same relaxation rates but different circulation
frequency distributions:
\begin{align}
\text{Model A:}\quad&
\omega_\alpha=0,
\\
\text{Model B:}\quad&
\omega_\alpha\sim\mathcal U(0,4),
\\
\text{Model C:}\quad&
\omega_\alpha\sim\mathcal U(1.8,2.2),
\label{eq:num_microscopic_spectral_models}
\end{align}
where $\mathcal U$ denotes a uniform probability distribution.
The random seed is fixed to 42, and the nonlinear coefficients are
chosen as $u=1$ and $v=0$ to isolate the effects of microscopic
circulation from additional nonlinear frequency shifts.

As shown in Fig.~\ref{fig:microscopic_complex_spectrum}(a),
the three models possess exactly the same relaxation-rate TDOS,
$\rho(\lambda)=M^{-1}\sum_\alpha
\delta(\lambda-\lambda_\alpha)$.
Their circulation frequency distributions,
$\rho_\omega(\omega)=M^{-1}\sum_\alpha
\delta(\omega-\omega_\alpha)$, are, however, substantially different,
as illustrated in Fig.~\ref{fig:microscopic_complex_spectrum}(b).
Model A represents purely relaxational microscopic dynamics,
Model B contains a broadly distributed circulation spectrum,
and Model C represents a circulation spectrum concentrated around
a finite characteristic frequency. These models allow us to
distinguish the effects of microscopic circulation organization
from those of the relaxation-rate distribution itself.

Following the microscopic projection formalism developed in
Sec.~III, the bare projected collective response and the
corresponding irreducible memory self-energy are evaluated
directly from the microscopic spectrum:
\begin{align}
\Pi_0(z)
&=
\frac{1}{M}
\sum_{\alpha=1}^{M}
\frac{1}{z+\lambda_\alpha+i\omega_\alpha},
\label{eq:num_microscopic_projected_resolvent}
\\
\Sigma(z)
&=
z+r_0+i\Omega_0-\Pi_0^{-1}(z),
\label{eq:num_microscopic_memory_self_energy}
\end{align}
where the bare projected relaxation and circulation coefficients
are given by
$r_0+i\Omega_0=M^{-1}\sum_\alpha
(\lambda_\alpha+i\omega_\alpha)$.

Figure~\ref{fig:microscopic_complex_spectrum}(c) shows the real
part of the resulting memory self-energy evaluated at
$z=\varepsilon_z-i\Omega$, with $\varepsilon_z=0.02$ providing
a finite spectral broadening. Despite their identical
relaxation-rate TDOS, the three microscopic models exhibit
markedly different collective memory self-energies. Model A
develops a positive self-energy contribution concentrated around
zero frequency, whereas Model C exhibits a positive contribution
concentrated around its characteristic circulation frequency.
In contrast, the broadly distributed circulation spectrum of
Model B produces a negative real self-energy contribution over
the frequency range shown.

This behavior reflects the nonreciprocal structure of the
microscopic projection. Unlike the reciprocal relaxational case
studied in Part I, the spectral residues $h_\nu k_\nu$ entering
the complex memory self-energy are not generally restricted to
positive real values. Consequently, microscopic circulation
can either reduce or increase the effective collective damping
through the real part of the memory self-energy.

The collective susceptibility in the presence of the collective
interaction is obtained from the microscopic resolvent and
compared with the memory-dressed collective response:
\begin{align}
\chi_J(z)
=
\frac{\Pi_0(z)}{1-J\Pi_0(z)}
=\frac{1}{z+r_0+i\Omega_0-J-\Sigma(z)}.
\label{eq:num_microscopic_dressed_susceptibility}
\end{align}
Figure~\ref{fig:microscopic_complex_spectrum}(d) compares these
two representations for $J=0.85J_c$, where $J_c$ denotes the
critical collective coupling of each microscopic model.
The two responses coincide to numerical precision, with a
maximum relative deviation of approximately
$1.18\times10^{-15}$.

Since both representations employ the same projected resolvent,
we additionally perform an independent numerical verification
of the internal-space elimination. For a representative reduced
system containing 128 real microscopic degrees of freedom,
an explicit orthonormal basis of the complementary internal
space is constructed. The memory self-energy is then evaluated
through the Schur-complement expression
$\Sigma(z)=L_{PQ}(zI_Q+L_{QQ})^{-1}L_{QP}$, and the resulting
collective response is compared with that obtained by direct
matrix inversion. The maximum relative deviation is approximately
$3.37\times10^{-15}$ at the sampled complex frequencies.
These results numerically verify the equivalence between the
microscopic projected response and the memory-dressed collective
response for the present complex microscopic model.

We next investigate the collective instability generated by
the microscopic relaxation and circulation spectra.
At the instability, a collective pole satisfying
$1-J\Pi_0(z)=0$ reaches the imaginary axis at
$z_c=-i\Omega_H$. For a real positive collective coupling,
the critical conditions are
\begin{align}
\operatorname{Im}\Pi_0(-i\Omega_H)=0,\qquad
J_c=\frac{1}{\operatorname{Re}\Pi_0(-i\Omega_H)}.
\label{eq:num_microscopic_critical_coupling}
\end{align}
Equivalently, in terms of the memory self-energy, these
conditions become
$J_c=r_0-\operatorname{Re}\Sigma^R(\Omega_H)$ and
$\Omega_H=\Omega_0-\operatorname{Im}\Sigma^R(\Omega_H)$,
where $\Sigma^R(\Omega)=\Sigma(0^+-i\Omega)$.
The critical conditions are evaluated without the finite
spectral broadening used in the preceding response calculations.
Among the positive critical couplings associated with the
numerically identified frequency roots, the smallest value
is selected for each microscopic model.

For the present microscopic spectra, the resulting critical
couplings and frequencies are
\begin{align}
\text{Model A:}\quad&
J_c\simeq0.585638,
\quad \Omega_H=0,
\\
\text{Model B:}\quad&
J_c\simeq1.694916,
\quad \Omega_H\simeq1.955503,
\\
\text{Model C:}\quad&
J_c\simeq0.639721,
\quad \Omega_H\simeq2.003219.
\label{eq:num_microscopic_critical_values}
\end{align}
Figure~\ref{fig:microscopic_complex_spectrum}(e) shows the
evolution of the real part of the collective pole connected
to the critical instability as the collective coupling is
increased. In all three models, the tracked collective pole
crosses the stability boundary at the corresponding critical
coupling. Model A exhibits a zero-frequency instability
associated with stationary collective order, whereas Models B
and C exhibit finite-frequency instabilities associated with
the emergence of oscillatory collective order.

Importantly, the critical coupling of Model B is substantially
larger than that of Model C, with
$J_{c,B}/J_{c,C}\simeq2.65$, despite their identical relaxation
spectra. The concentration of microscopic circulation frequencies
around a common characteristic frequency therefore facilitates
the formation of collective oscillations relative to the broadly
distributed circulation spectrum considered here. This result
demonstrates that the relaxation-rate TDOS alone does not
determine the collective instability of a complex microscopic
dynamical system. The organization of microscopic circulation
frequencies modifies the frequency-dependent collective memory
feedback and thereby changes the conditions for collective
ordering.

Finally, we investigate the nonlinear collective dynamics by
directly integrating the full microscopic equations,
Eq.~(\ref{eq:num_nonlinear_complex_microscopic_model}), without
introducing an explicit effective memory kernel into the
numerical evolution. The microscopic initial condition is
chosen as $\xi_\alpha(0)=0.03e_\alpha$, corresponding to
$\phi(0)=0.03$. The equations are integrated using an adaptive
eighth-order Runge--Kutta method with relative and absolute
tolerances of $10^{-8}$ and $10^{-10}$, respectively.
To compare the nonlinear collective dynamics at the same
absolute coupling increment above the respective instabilities,
we choose $J=J_c+\delta J$, with $\delta J=0.18$.

As shown in Fig.~\ref{fig:microscopic_complex_spectrum}(f),
Model A develops a finite stationary collective field, whereas
Models B and C develop sustained collective oscillations.
These qualitatively different collective states emerge from
the same relaxation-rate TDOS through the different microscopic
circulation spectra.

The stationary collective amplitude and frequency can be
determined analytically for the present nonlinear model.
Substituting a uniformly rotating collective solution
$\phi_0(t)=A_0e^{-i\Omega_ct+i\theta_0}$ and the corresponding
microscopic responses into
Eq.~(\ref{eq:num_nonlinear_complex_microscopic_model}),
and applying the collective projection self-consistently,
we obtain
\begin{equation}
1=
\left[J-(u+iv)A_0^2\right]\Pi_0(-i\Omega_c).
\label{eq:num_microscopic_nonlinear_self_consistency}
\end{equation}
This equation determines the nonlinear collective state
directly from the microscopic relaxation and circulation
spectrum. For the present choice $v=0$, the nonlinear
saturation acts as a real reduction of the effective
collective interaction, $J_{\rm eff}=J-uA_0^2$.
On the stationary branch connected to the selected critical
instability, the self-consistency condition consequently
gives $J_{\rm eff}=J_c$, yielding
\begin{equation}
A_0^2=\frac{J-J_c}{u},
\qquad
\Omega_c=\Omega_H.
\label{eq:num_microscopic_collective_amplitude}
\end{equation}

For the parameters used in the present numerical analysis,
this expression predicts $A_0=\sqrt{0.18}\simeq0.4242641$.
The collective amplitudes extracted from the late-time
microscopic dynamics agree with this prediction for all
three models. The collective frequencies extracted from
the negative slopes of the unwrapped collective phases
likewise agree with the corresponding critical frequencies,
namely $\Omega_c=0$, $1.955503$, and $2.003219$ for Models A,
B, and C, respectively. The equality of the stationary
amplitudes follows from the chosen collective cubic saturation
and the identical coupling increment above the respective
critical couplings, rather than from the equality of the
microscopic relaxation spectra alone.

The present numerical results motivate a joint spectral
description of microscopic relaxation and circulation dynamics.
For the selected complex branch, we introduce the joint
spectral density
\begin{equation}
\rho(\lambda,\omega)
=
\frac{1}{M}
\sum_{\alpha=1}^{M}
\delta(\lambda-\lambda_\alpha)
\delta(\omega-\omega_\alpha).
\label{eq:num_joint_relaxation_circulation_density}
\end{equation}
The relaxation-rate TDOS and the circulation frequency
distribution are recovered as the marginal distributions
$\rho(\lambda)=\int d\omega\,\rho(\lambda,\omega)$ and
$\rho_\omega(\omega)=\int d\lambda\,\rho(\lambda,\omega)$,
respectively. For the uniformly weighted normal microscopic
model considered here, the bare projected collective response
can be expressed in the joint spectral representation as
\begin{equation}
\Pi_0(z)
=
\int d\lambda\,d\omega\,
\frac{\rho(\lambda,\omega)}
{z+\lambda+i\omega}.
\label{eq:num_joint_spectral_collective_response}
\end{equation}
Together with Eq.~(\ref{eq:num_microscopic_memory_self_energy}),
this expression establishes that the collective memory
self-energy depends on the joint organization of microscopic
relaxation and circulation spectra rather than on the
relaxation-rate distribution alone.

For general microscopic systems, the projected spectral
representation additionally involves the overlaps of the
collective patterns with the microscopic right and left
eigenvectors. The unweighted joint spectral density employed
here is sufficient because of the normal block structure
and the uniform collective projection of the present model.

The present analysis provides a controlled microscopic
demonstration of the emergence of memory-dressed complex
collective dynamics. The collective memory self-energy,
the collective susceptibility, the critical collective
coupling, and the nonlinear collective oscillatory state
are obtained from the same underlying microscopic relaxation
and circulation dynamics. In particular, the emergence of
stationary or oscillatory collective order is governed not
only by the organization of microscopic relaxation rates
but also by the organization of microscopic circulation
frequencies.

The numerical model is restricted to a finite-gapped normal
microscopic spectrum and a collective-channel nonlinearity.
It does not address nonnormal transient amplification,
gapless infrared spectral scaling, or general microscopic
nonlinear interactions. Nevertheless, it establishes a
direct connection between the microscopic projection
formalism and the effective complex collective dynamics
investigated in the preceding subsections.

In the following subsection, we examine how the resulting
collective oscillations and microscopic internal fluctuations
are manifested in experimentally relevant neural observables,
including power spectra and phase coherence.

\begin{figure}[t]
\centering
\paperfigure[scale=0.5, trim=0cm 0.8cm 0cm 0cm]{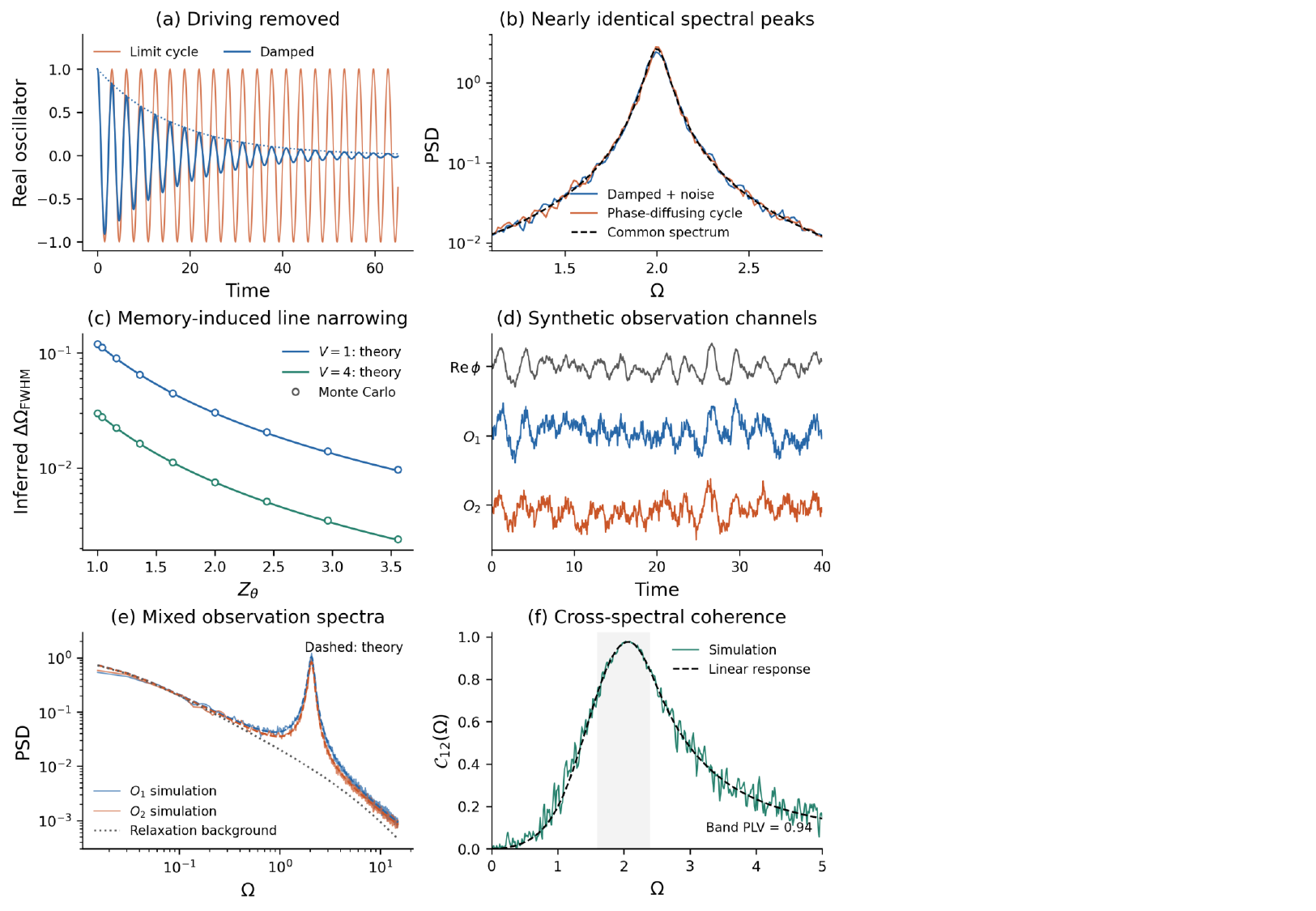}
\caption{
Collective oscillations and observable neural spectra.
(a) Deterministic evolution after removal of stochastic driving
for a damped oscillator and an autonomous limit-cycle oscillator.
(b) Numerically estimated power spectra of the noise-sustained
damped oscillator and the phase-diffusing limit cycle, compared
with their common theoretical spectrum (dashed line).
(c) Memory-induced narrowing of the asymptotic phase-diffusion
linewidth as a function of the temporal renormalization
coefficient $Z_\theta$ for coherent volumes $V=1$ and $4$.
Symbols denote finite-time Monte Carlo estimates inferred from
phase increments, with error bars of two statistical standard
errors. Solid curves denote the theoretical prediction
$\Delta\Omega_{\rm FWHM}=2\mathcal D_\theta/(VZ_\theta^2)$
at fixed angular noise strength $\mathcal D_\theta=0.06$.
(d) Representative time traces of $\operatorname{Re}\phi$
and two synthetic observation channels constructed from a
stable linear collective--internal system, vertically offset
for clarity.
(e) Power spectra of the two observation channels, displaying
an oscillatory peak superimposed on a broad relaxation
background (dotted line). Dashed curves denote the sampled
linear-response predictions.
(f) Magnitude-squared cross-spectral coherence of the
observation channels and the corresponding theoretical
prediction. The shaded region indicates the frequency band
used to evaluate the phase-locking value.
The results in (a) and (b), together with (d)--(f), illustrate
that narrow spectral peaks and high cross-channel coherence
alone do not establish autonomous collective oscillatory order.
All panels represent controlled numerical models rather than
experimental neural recordings.
}
\label{fig:collective_observables}
\end{figure}

\subsection{Collective oscillations and observable neural spectra}

The preceding numerical examples demonstrated the emergence of
memory-dressed collective oscillations, the organization of internal
oscillatory phases, and the dynamical rigidity of the collective phase.
We now investigate how these dynamical properties are reflected in
observable neural signals. Rather than directly modeling a particular
electrophysiological recording, we construct synthetic observations
from the coupled collective and internal dynamics and examine their
power spectra, spectral linewidths, and cross-channel coherence.
The numerical results are summarized in
Fig.~\ref{fig:collective_observables}.

We first distinguish noise-sustained damped oscillations from
self-sustained collective oscillations. For the damped oscillator,
we use the complex Ornstein--Uhlenbeck process with decay rate
$\gamma=0.06$ and angular frequency $\Omega_0=2$. Its noise intensity
is chosen such that $\langle|\phi|^2\rangle=A_0^2$, where $A_0=1$.
For comparison, the self-sustained oscillator is represented by the
fixed-amplitude phase reduction of a stable limit cycle, with angular
frequency $\Omega_0$ and phase diffusion coefficient $\gamma$.
The two real-valued oscillator signals consequently possess the same
stationary autocorrelation function,
\begin{equation}
C(t)=\frac{A_0^2}{2}
e^{-\gamma|t|}\cos(\Omega_0t).
\label{eq:numerical_matched_oscillator_correlation}
\end{equation}
As shown in Fig.~\ref{fig:collective_observables}(a), removal of the
stochastic driving leads to an exponential amplitude decay in the
damped oscillator, whereas the autonomous limit cycle retains its
finite amplitude. Nevertheless, their stationary power spectra under
stochastic driving are nearly indistinguishable and agree with the
common theoretical spectrum [Fig.~\ref{fig:collective_observables}(b)].
The existence of a narrow spectral peak is therefore insufficient,
by itself, to distinguish a noise-sustained resonance from an
autonomous collective oscillatory state.

We next examine the influence of microscopic memory on the spectral
linewidth of an ordered collective state. To retain the phase-memory
mechanism of the preceding numerical analysis, we consider the spatially
uniform phase fluctuation coupled to a single auxiliary relaxation mode,
\begin{align}
\partial_t\delta\theta
&=-\frac{g^2}{\lambda}\delta\theta+gy+\xi_\theta,
\nonumber\\
\partial_ty
&=-\lambda y+g\delta\theta,
\label{eq:numerical_linewidth_model}
\end{align}
where the angular noise satisfies
$\langle\xi_\theta(t)\xi_\theta(t')\rangle
=2\mathcal D_\theta\delta(t-t')/V$.
The memory-induced temporal renormalization is
$Z_\theta=1+g^2/\lambda^2$, while the uniform static phase direction
remains neutral. We set $\lambda=0.5$, $\mathcal D_\theta=0.06$,
and vary $g$ from $0$ to $0.8$ for two coherent volumes, $V=1$ and $4$.
For each parameter set, the exact joint Gaussian evolution of the
neutral and relaxing components is sampled over a time interval
$T=300$ using $6\times10^4$ independent realizations. The long-time
phase diffusion coefficient, and hence the asymptotic phase-diffusion
linewidth, is estimated from the phase increments as
\begin{equation}
\widehat{\Delta\Omega}_{\rm FWHM}
=
\frac{\operatorname{Var}
[\delta\theta(t+T)-\delta\theta(t)]}{T}.
\label{eq:numerical_linewidth_estimator}
\end{equation}

Figure~\ref{fig:collective_observables}(c) shows that the numerical
linewidth estimates follow the theoretical dependence
$\Delta\Omega_{\rm FWHM}=2\mathcal D_\theta/(VZ_\theta^2)$.
For $V=1$, increasing $Z_\theta$ from $1$ to $3.56$ reduces the estimated
linewidth from $0.11967$ to $0.00970$, in comparison with the
corresponding asymptotic values of $0.12000$ and $0.00947$.
The maximum relative deviation across the parameter sets is about
$2.4\%$, with finite-time corrections and statistical fluctuations
in the diffusion estimates. These results illustrate how retarded
feedback can enhance the temporal persistence of collective
oscillations through phase diffusion suppression, even in the absence
of a restoring force for a uniform phase displacement. The linewidth
reduction is conditional on the regular low-frequency phase response
and the prescribed angular noise strength; it is not a universal
consequence of memory alone.

We finally construct two observation channels from a stable linear
system consisting of a complex collective field $\phi$ and a complex
internal mode $X$. The collective and internal relaxation rates
are $r=0.25$ and $\lambda=0.45$, respectively, with intrinsic
frequencies $\Omega_0=2$ and $\omega=2.25$ and a reciprocal
real coupling $g=0.22$. Defining
$\mathbf{x}_c=(\operatorname{Re}\phi,\operatorname{Im}\phi,
\operatorname{Re}X,\operatorname{Im}X)^T$, we use the observation model
\begin{align}
\mathbf{O}(t)
&=\mathsf H\mathbf{x}_c(t)
+\mathbf{b}(t)+\boldsymbol\epsilon(t),
\nonumber\\
\mathsf H
&=
\begin{pmatrix}
1 & 0 & 0.15 & 0\\
0.65 & 0.35 & 0.45 & -0.15
\end{pmatrix},
\label{eq:numerical_observation_channels}
\end{align}
where $\mathbf{b}$ represents independent multiscale relaxation
backgrounds in the two channels and $\boldsymbol\epsilon$ represents
independent measurement noise. The real-component driving noise
covariance of the coupled system is
$\operatorname{diag}(0.14,0.14,0.035,0.035)$ per unit time.
Each background comprises $48$ independent relaxation modes with
rates distributed over $[0.015,8]$. Their driving intensities are
weighted by the corresponding rate intervals to approximate a flat
noise-weighted relaxation spectrum. The standard deviation of the
discrete measurement noise is $0.12$.

The example time traces in Fig.~\ref{fig:collective_observables}(d)
show that the two observation channels retain common oscillatory
features of the collective field while containing distinct
fluctuations. The corresponding spectra are estimated from $2^{19}$
samples with temporal spacing $\Delta t=0.05$, using
Welch averaging \cite{welch1967} over segments of $8192$
samples with $50\%$ overlap. The plotted
power spectra are one-sided densities per unit angular frequency.
As shown in Fig.~\ref{fig:collective_observables}(e), an oscillatory
peak emerges on a broad relaxation background exhibiting an
approximately inverse-frequency dependence within an intermediate
frequency interval. The numerical spectra agree with the sampled
linear-response prediction, including the effects of the finite
sampling interval. The nearly inverse-frequency background here
results from the chosen noise-weighted relaxation spectrum, rather
than from the unweighted density of relaxation modes alone.

Figure~\ref{fig:collective_observables}(f) further demonstrates the
frequency-selective coherence between the two observation channels.
At $\Omega\simeq1.994$, the numerical magnitude-squared coherence
is $0.9719$, compared with the theoretical value of $0.9695$.
The phase-locking value calculated from the band-limited signals
over $1.6\leq\Omega\leq2.4$ is $0.9360$. The coherence enhancement
arises from the common collective and internal oscillatory dynamics
sampled by the two observation channels. Since the underlying
linear system is stable, these results explicitly demonstrate that
high spectral coherence and phase locking between measured signals
need not imply spontaneous collective symmetry breaking or a
direct dynamical interaction between the observation channels.

Taken together, these numerical examples connect the complex
collective field and its microscopic relaxation environment to
observable oscillatory spectra. They illustrate how a broad
relaxation background, a collective oscillation peak, its temporal
linewidth, and cross-channel phase coherence can coexist within a
common dynamical description. The examples also distinguish
observable signatures of collective dynamics from sufficient
evidence for autonomous collective order. Although the present
calculations use synthetic observations rather than experimental
neural recordings, they provide a controlled basis for subsequent
comparisons with electrophysiological measurements.

%==================================================
\section{Discussion}
%==================================================

\paragraph*{From collective order to complex collective dynamics.}

Part I established a microscopic connection between the emergence
of collective neural order, the organization of internal relaxation
modes, and temporal persistence through retarded memory feedback.
The present theory extends this construction to nonreciprocal neural
dynamics, in which internal relaxation and circulation coexist.
The collective response in the two-dimensional real collective
subspace admits a complex scalar representation when the
required rotational symmetry is satisfied.

In this reduction, the real and imaginary components of the retarded
self-energy modify the dissipative and reactive parts of the inverse
collective response, respectively. The zero-frequency instability
considered in Part I is thereby generalized to a possible
finite-frequency instability. A regular crossing of an isolated
complex-conjugate eigenvalue pair, with the remaining modes stable
and supercritical nonlinear saturation, can produce a stable
collective oscillation. Its onset and frequency are determined
self-consistently by the collective coupling and microscopic memory,
rather than prescribed independently. A regular Hopf description
requires a finite dynamical renormalization coefficient; singular
resonant memory can invalidate this local reduction.

\medskip
\paragraph*{Structural emergence and temporal phase organization.---}
Part II examined how the collective field modifies the dynamical
response of internal neural structures. In the complex formulation,
the same field-mediated interaction acquires a frequency-dependent
phase as well as an amplitude. The internal response involves both
the incoming and outgoing collective couplings, which need not be
reciprocal. Around a finite-amplitude oscillatory state, the
corresponding dressing involves the coupled amplitude--phase
propagator [Eq.~(\ref{eq:ordered_complex_structural_dressing})],
rather than a scalar response alone.

Structural dressing and temporal phase organization are thus
complementary consequences of the same collective interaction.
The collective field can modify which internal modes respond to
a perturbation, their response amplitudes, and their relative
temporal phases. Under suitable amplitude and time-scale separation,
the resulting retarded phase interaction reduces to a
Kuramoto--Sakaguchi-type dynamics, with coupling strengths and phase
lags determined by the microscopic interactions and collective
response. Entrainment of damped modes by a common collective field
must nevertheless be distinguished from synchronization among
independently sustained nonlinear oscillators.

\medskip
\paragraph*{Dynamical phase stiffness and collective stability.---}
A finite collective amplitude and alignment of internal phases do
not establish resistance to spatial phase deformations. In a
globally phase-rotation-invariant oscillatory state, a uniform,
static phase displacement is neutral, whereas nonuniform phase
variations can generate a restoring response. The dynamical phase
stiffness of Sec.~V characterizes this response without assuming
an equilibrium free-energy functional. Elimination of the amplitude
fluctuation through the Schur complement accounts for
amplitude--phase mixing in the effective phase susceptibility.

For a noncritical amplitude sector and a regular, unpinned infrared
phase response, the inverse susceptibility contains the terms
$-iZ_{\theta}\Omega+\rho_{\theta}q^2$, and the phase diffusion
coefficient is $D_{\theta}=\rho_{\theta}/Z_{\theta}$.
The spatial coefficient $\rho_{\theta}$ measures the static
restoring response, whereas $Z_{\theta}$ characterizes temporal
renormalization. Spatially nonlocal memory can modify the restoring
response directly through its wave-vector dependence, while local
temporal memory can modify the rate of phase relaxation even without
increasing the static stiffness. Amplitude--phase mixing can
contribute to both coefficients.

Memory therefore does not necessarily enhance phase rigidity or
stability. Depending on the microscopic coupling structure, it
may strengthen or weaken the restoring response or destabilize
long-wavelength phase modes. The stability of the ordered state
must also be checked beyond the regular infrared regime and in
the remaining amplitude and internal dynamical sectors.

\medskip
\paragraph*{Finite-frequency infrared organization and temporal persistence.---}
In Part I, the organization of microscopic modes with small
relaxation rates governed the long-time memory. In the presence
of circulation, the relevant spectral weight is a joint distribution
of relaxation rates and circulation frequencies. In the frame
rotating at the collective frequency $\Omega_c$, the resonant
infrared sector is characterized by $\lambda\to0$ together with
$\omega-\Omega_c\to0$.

A broad population of slow modes does not alone guarantee persistent
oscillatory memory: their phase factors can interfere destructively
when their frequencies are dispersed relative to the collective
frequency. Conversely, appreciably weighted slow modes concentrated
near resonance can sustain long-lived feedback in the rotating
frame. The coupling weights and mode overlaps, including their
complex phases in a nonreciprocal system, are therefore essential
alongside the joint microscopic spectrum.

This finite-frequency infrared organization generalizes the
relaxational memory mechanism of Part I. For sufficiently slow
memory tails, the temporal derivative of the self-energy can become
singular, and an ordinary phase diffusion equation ceases to be an
adequate description. The frequency-dependent response then retains
its non-Markovian structure and may exhibit nonanalytic infrared
scaling.

\medskip
\paragraph*{Relation to observable neural dynamics.---}
The observable spectrum depends jointly on the retarded response,
stochastic driving, and observation geometry, as expressed by
Eq.~(\ref{eq:general_neural_observable_spectrum}). Consequently,
neither a microscopic eigenvalue distribution alone nor a measured
power spectrum uniquely determines the collective memory
self-energy. Even an approximately inverse-frequency background
depends on the noise and observation weights of the underlying
relaxation modes.

A narrow spectral peak can arise from a stable damped resonance
maintained by noise or from a self-sustained oscillation broadened
by phase diffusion. Likewise, high cross-channel coherence or
phase locking can result from common driving or observation mixing
without spontaneous collective symmetry breaking. Perturbation
responses, amplitude restoration, and the dependence on driving
are therefore needed to distinguish these mechanisms.

The linewidth of a coherent oscillation can be reduced by temporal
phase renormalization at fixed effective phase-noise strength; this
does not by itself imply increased spatial phase stiffness.
Calibrated static and dynamical phase perturbations can instead
separate spatial rigidity from temporal persistence. The controlled
numerical examples of Sec.~VII illustrate these distinctions
using synthetic signals and specified dynamical models, rather
than experimental neural recordings.

Conventional neural frequency bands provide phenomenological
frequency ranges in which such mechanisms may operate. The present
theory does not assign a unique microscopic mode or a distinct phase
transition to each band. Its connection to particular
electrophysiological measurements depends on the microscopic
parameters, noise, and observation operator.

\medskip
\paragraph*{Relation to existing collective dynamical theories
and limitations.---}
The theory connects generalized Langevin dynamics, complex
Ginzburg--Landau descriptions, and phase synchronization models
through a microscopic collective response framework. The projection
determines the retarded memory and self-energy, while the collective
propagator governs the mediated interaction between internal degrees
of freedom. Local amplitude equations and phase-only descriptions
arise under appropriate symmetry, analyticity, nonlinear reduction,
and time-scale separation conditions. Outside these regimes, the
matrix response and temporal nonlocality must generally be retained.

The explicit memory construction is exact for a linear complementary
sector; elimination of nonlinear internal dynamics may generate
nonlinear memory and state-dependent fluctuations. The complex
scalar channel also assumes a symmetry-restricted reduction of the
two-component response. Anisotropy, explicit phase pinning, and
generic nonreciprocal interactions can require a full matrix
formulation. Moreover, the response-based phase stiffness is not
generally identical to an equilibrium helicity modulus, and
nonanalytic memory, additional soft modes, or long-range spatial
interactions may invalidate the regular diffusive approximation.

The microscopic models and synthetic observations constitute
controlled reference systems rather than complete biological models.
Collective oscillations, phase coherence, or finite phase stiffness
do not by themselves establish a specific cognitive function.
Connecting these dynamical properties to cognition requires empirical
identification of the collective variables and investigation of
their relation to neural structure, dynamical responses, and
experimentally characterized cognitive processes.

%==================================================
\section{Conclusion}
%==================================================

Parts I--III develop a common microscopic framework for the
emergence, structural influence, and temporal organization of
collective neural dynamics. Part I established the origin of
memory-dressed collective order and its relation to temporal
persistence. Part II examined the collective field-mediated
dynamical dressing of internal neural structures. Part III extends
this construction to nonreciprocal dynamics with complex relaxation
spectra, collective oscillatory instabilities, and phase organization.

In the rotationally symmetric complex-channel reduction with
spatially local memory and a leading local gradient expansion,
the resulting effective collective equation is
\begin{equation}
\begin{aligned}
\partial_t\phi
={}&(a-i\Omega_0)\phi-(u+iv)|\phi|^2\phi\\
&+(D_R+iD_I)\nabla^2\phi\\
&+\int_0^t ds\,K_{\Sigma}(t-s)\phi(s)\\
&+I_{\rm eff}+\eta_{\rm eff}.
\end{aligned}
\label{eq:discussion_final_complex_collective_equation}
\end{equation}
The equation combines collective growth and relaxation, nonlinear
amplitude saturation, circulation, spatial dynamics, and retarded
microscopic memory. Its response also governs the mediated internal
interactions through which collective activity can shape structural
responses and relative phase relationships.

The principal implication is that collective amplitude, structural
response, temporal persistence, phase alignment, and spatial phase
rigidity are distinct but interconnected properties. Their
organization depends on the microscopic spectrum, coupling weights,
and fluctuations, and cannot generally be inferred from a single
spectral or synchronization measure. The joint organization of slow
relaxation and near-resonant circulation provides a route by which
microscopic memory can influence collective oscillations and their
temporal coherence.

Together, the three parts provide a theoretical basis for examining
how neural interactions generate collective order and how collective
dynamics organize internal neural structures in space and time.
Further experimental investigations are required to establish the
relevance of these mechanisms to biological neural systems and
specific cognitive processes.

\medskip
\emph{Acknowledgements}---This work was partially supported by the Institute of Information
\& Communications Technology Planning \& Evaluation (IITP) grant 
funded by the Korea government (MSIT) (IITP-RS-2025-02214780).

% ==========================================
% SUPPLEMENTAL MATERIAL
% ==========================================

\clearpage
\onecolumngrid

% Reset counters
\setcounter{section}{0}
\setcounter{subsection}{0}
\setcounter{equation}{0}
\setcounter{figure}{0}
\setcounter{table}{0}

% Section numbering: S1, S2, ...
\renewcommand{\thesection}{S\arabic{section}}

% Subsection numbering: S1.1, S1.2, S2.1, ...
\renewcommand{\thesubsection}{\thesection.\arabic{subsection}}

% Equation numbering: (S1.1), (S1.2), ...
\numberwithin{equation}{section}
\renewcommand{\theequation}{S\arabic{section}.\arabic{equation}}

% Figure and table numbering: S1, S2, ...
\renewcommand{\thefigure}{S\arabic{figure}}
\renewcommand{\thetable}{S\arabic{table}}

% Enable section and subsection numbering
\setcounter{secnumdepth}{2}

\begin{center}
{\large\bfseries
Supplementary Materials
}
\end{center}

This supplement documents the numerical procedures underlying Figs.~6--11 of Part
III. The general microscopic projection, effective phase dynamics, and observable
response theory are developed in Secs.~II--VI of the main text; the numerical
results and their physical interpretation are given in Sec.~VII. Here we retain
the analytical formulas needed to implement and independently check the numerical
calculations, with additional derivations for the stochastic phase increments and
sampled observation spectra of Fig.~11. The six sections correspond directly to
Secs.~VII.A--VII.F. All simulations use model-time units; frequencies are angular
frequencies, not frequencies in Hz. The code excerpts are taken or condensed from
the corresponding NumPy/SciPy scripts, with emphasis on the numerical algorithms.
Where a mathematical benchmark is derived separately from the original numerical
algorithm, this distinction is stated explicitly. All examples are controlled
reference systems, not fits to experimental neural recordings. The six numerical
calculations were independently repeated using NumPy 2.3.5 and SciPy 1.17.0;
reported implementation residuals can vary slightly with numerical-library
versions.

\section{Minimal two-component oscillatory model}
\label{sup:minimal}

\subsection{Analytical amplitude and phase benchmarks}

The reference model for Fig.~6 is the memoryless complex collective equation
\begin{equation}
\dot\phi=(a-\mathrm{i}\Omega_0)\phi-(u+\mathrm{i} v)|\phi|^2\phi,
\qquad u=1,\quad v=0.3,\quad \Omega_0=2.
\label{eq:s_minimal}
\end{equation}
Writing $\phi=Ae^{\mathrm{i}\theta}$ gives $\dot A=aA-uA^3$ and
$\dot\theta=-\Omega_0-vA^2$. Thus a positive angular frequency is extracted from
the negative slope of the unwrapped phase. For the nonzero initial amplitude the
squared amplitude $p=A^2$ obeys $\dot p=2ap-2up^2$. An independent analytical
benchmark, obtained by solving the linear equation for $p^{-1}$, is
\begin{equation}
p(t)=
\begin{cases}
\displaystyle
\frac{p(0)e^{2at}}{1+\frac{up(0)}{a}(e^{2at}-1)}, & a\ne0,\\[6pt]
\displaystyle
\frac{p(0)}{1+2up(0)t}, & a=0.
\end{cases}
\label{eq:s_logistic}
\end{equation}
For $a>0$, $A_0^2=a/u$ and $\Omega_c=\Omega_0+v a/u$. Linearization in $\delta
A=A-A_0$ yields $\delta\dot A=-2a\delta A$, whereas a pure global phase shift at
fixed amplitude remains unchanged. A pure phase displacement must be distinguished
from the additional phase drift that can be caused by amplitude fluctuations when
$v\ne0$.

\subsection{Direct integration and extraction of observables}

The code integrates the complex ordinary differential equation directly, without
simulating separate amplitude and phase equations. The relative and absolute
tolerances of DOP853 are $10^{-9}$ and $10^{-11}$. The time traces use
$a=-0.3,0,0.3$, $\phi(0)=0.15$ and final time $30$. The parameter scan uses 15
evenly spaced negative and 20 positive values in $[-0.5,-0.025]$ and
$[0.025,0.5]$, respectively. The final time is $T=\max(100,15/|a|)$, with 2001
output samples; stationary quantities are estimated using $t>0.8T$.

\begin{lstlisting}
def simulate(a, phi0, T, n=2001):
    def rhs(t, y):
        phi = y[0]
        return [(a-1j*Omega0)*phi
                -(u+1j*v)*abs(phi)**2*phi]
    t = np.linspace(0, T, n)
    sol = solve_ivp(rhs, (0,T), [complex(phi0)], t_eval=t,
                    method="DOP853", rtol=1e-9, atol=1e-11)
    if not sol.success:
        raise RuntimeError(sol.message)
    return t, sol.y[0]

tail = t > 0.8*t[-1]
A2 = np.mean(abs(phi[tail])**2)
freq = (-np.polyfit(t[tail], np.unwrap(np.angle(phi))[tail], 1)[0]
        if a > 0 else np.nan)
\end{lstlisting}

The amplitude-relaxation comparison uses $a=0.3$, initial amplitudes
$A_0(1\pm0.01)$ and $T=12$; the response is divided by the signed initial
displacement and compared with $e^{-2at}$. The phase test uses
$\phi(0)=A_0e^{\pm0.2\mathrm{i}}$ and compares $\arg[\phi(t)\phi_{\rm ref}^*(t)]$ with
the prescribed shift. No frequency is reported for $a<0$ in the stationary scan,
because the asymptotic field is zero. Re-execution of the source script gives
maximum absolute errors of $1.69\times10^{-10}$ for $A_0^2$ and
$1.37\times10^{-10}$ for the positive-branch frequency relative to the analytical
predictions.

\section{Memory dressing of a single oscillatory mode}
\label{sup:single}

\subsection{Collective pole and finite-frequency threshold}

For Fig.~7 the code integrates the two complex variables
\begin{align}
\dot\phi&=(a-\mathrm{i}\Omega_0)\phi-(u+\mathrm{i} v)|\phi|^2\phi+gX,\\
\dot X&=-(\lambda+\mathrm{i}\omega)X+g\phi,
\end{align}
with $u=1$, $v=0.3$, $\Omega_0=2$, $\lambda=0.5$ and $g=0.4$. The feedback residue
is $B=g^2$; in this reciprocal special case the projected linear pole equation is
\begin{equation}
f(z,a)=z-a+\mathrm{i}\Omega_0-\frac{B}{z+\lambda+\mathrm{i}\omega}=0.
\end{equation}
The poles are obtained independently as the eigenvalues of the complex drift
matrix in the code. At resonance $\omega=\Omega_0$, let $s=z+\mathrm{i}\Omega_0$. The
marginal pole is $s=0$ at $a_c=-B/\lambda=-0.32$. Expanding the pole equation
gives
\begin{equation}
f=-(a-a_c)+Z_Hs+O(s^2),\qquad
Z_H=1+\frac{B}{\lambda^2}=1.64,
\end{equation}
so that the real growth rate is $(a-a_c)/Z_H$ to leading order. Away from
resonance the first instability is located by the crossing of the maximum real
eigenvalue, and the frequency is minus the imaginary part of that eigenvalue. The
detuning scan uses 151 offsets in $[-1.5,1.5]$, with a bracket $[-1,0.5]$ for the
growth parameter.

\begin{lstlisting}
def poles(a, omega=Omega0):
    return np.linalg.eigvals([[a-1j*Omega0, g],
                              [g, -lam-1j*omega]])

def threshold(omega):
    aH = brentq(lambda a: max(poles(a,omega).real), -1, .5)
    z = max(poles(aH,omega), key=lambda z: z.real)
    return aH, -z.imag
\end{lstlisting}

\subsection{Nonlinear rotating solution and direct integration}

For a rotating solution $\phi=A_0e^{-\mathrm{i}\Omega_ct+\mathrm{i}\theta_0}$ the internal ratio
is $X/\phi=g/[\lambda+\mathrm{i}(\omega-\Omega_c)]$. Inserting it into the collective
equation yields
\begin{align}
uA_0^2&=a+\operatorname{Re}\Sigma(-\mathrm{i}\Omega_c),\\
\Omega_c&=\Omega_0+vA_0^2-\operatorname{Im}\Sigma(-\mathrm{i}\Omega_c),
\qquad
\Sigma(z)=\frac{B}{z+\lambda+\mathrm{i}\omega}.
\end{align}
In the resonant scan, writing $\delta=\Omega_c-\Omega_0$ reduces the calculation
to a scalar root:
\begin{equation}
\delta\left(1+\frac{B}{\lambda^2+\delta^2}\right)
=\frac{v}{u}\left(a+\frac{B\lambda}{\lambda^2+\delta^2}\right).
\label{eq:s_single_steady}
\end{equation}
For the positive-amplitude branch of the parameters used in Fig.~7, the code
solves this equation with a bracket between zero and $v(a+B/\lambda)/u+10^{-10}$.

\begin{lstlisting}
def steady(a):
    if a <= ac:
        return 0., np.nan
    def equation(delta):
        A2 = (a+B*lam/(lam**2+delta**2))/u
        return delta*(1+B/(lam**2+delta**2))-v*A2
    delta = brentq(equation, 0, v*(a+B/lam)/u+1e-10)
    return (a+B*lam/(lam**2+delta**2))/u, Omega0+delta
\end{lstlisting}

The original coupled equations are integrated independently by DOP853 ($10^{-9}$
relative and $10^{-11}$ absolute tolerance), with $\phi(0)=0.05$, $X(0)=0$. The
trajectory at $a=-0.15$ uses $T=80$; the stationary scan takes 9 values in
$[-0.55,a_c-0.025]$ and 18 values in $[a_c+0.025,0.4]$ with
$T=\max(120,30/|a-a_c|)$. The output grid has $\max(2001,\lfloor12T\rfloor+1)$
points. Late-time amplitude and frequency are extracted as in
Sec.~\ref{sup:minimal}. This calculation compares a self-consistent periodic
branch with the direct nonlinear evolution; it does not substitute the critical
pole frequency for the nonlinear frequency away from the threshold. The reproduced
maximum absolute deviations are $2.20\times10^{-10}$ for $A_0^2$ and
$1.40\times10^{-10}$ for the ordered-branch frequency.

\section{Collective phase organization of distributed oscillatory modes}
\label{sup:organization}

\subsection{Frequency-dependent internal response}

The model of Fig.~8 contains $M=64$ complex internal modes with $\lambda_\alpha$
sampled uniformly in $[0.3,0.7]$ and
$\omega_\alpha=\Omega_0+\operatorname{linspace}(-0.9,0.9,M)$. Here $a=-0.10$,
$u=1$, $v=0.3$, $\Omega_0=2$, and $h_\alpha=k_\alpha=g/\sqrt M$ with $g=0.55$. The
random generator is initialized with seed 42. The input and output couplings are
explicitly retained even though they are equal in this example:
\begin{align}
\dot\phi&=(a-\mathrm{i}\Omega_0)\phi-(u+\mathrm{i} v)|\phi|^2\phi
+\sum_\alpha h_\alpha X_\alpha,\\
\dot X_\alpha&=-(\lambda_\alpha+\mathrm{i}\omega_\alpha)X_\alpha+k_\alpha\phi .
\end{align}
For a uniformly rotating solution the complex internal response ratio and
self-energy are
\begin{equation}
R_\alpha(\Omega_c)=\frac{X_\alpha}{\phi}
=\frac{k_\alpha}{\lambda_\alpha+\mathrm{i}(\omega_\alpha-\Omega_c)},
\qquad
\Sigma(-\mathrm{i}\Omega_c)=\sum_\alpha h_\alpha R_\alpha(\Omega_c).
\end{equation}
The complex ratio specifies both the internal amplitude and its phase displacement
relative to the collective field. Solving the two real self-consistency conditions
of Sec.~\ref{sup:single} gives $A_0$ and $\Omega_c$ with the multimode self-energy
in place of the single-mode expression.

\begin{lstlisting}
def self_energy(Omega):
    return np.sum(h*k/(lam+1j*(omega-Omega)))

def stationary():
    def residual(y):
        A2, Omega = y
        S = self_energy(Omega)
        return [u*A2-a-S.real,
                Omega-Omega0-v*A2+S.imag]
    sol = root(residual, [0.2, Omega0])
    if not sol.success or sol.x[0] <= 0:
        raise RuntimeError("No positive rotating solution found")
    return np.sqrt(sol.x[0]), sol.x[1]
\end{lstlisting}

\subsection{Numerical phase and feedback measures}

The time-domain calculation evolves all $M+1$ complex variables with DOP853
($10^{-9}$ relative and $10^{-11}$ absolute tolerance). The initial collective
amplitude is $0.05$ with zero phase, and the internal amplitudes are $0.025$ with
independent phases uniform on $[-\pi,\pi]$. The output grid has 6001 points over
$[0,150]$ and the late-time estimates use $t>120$. A vectorized right-hand side
and the principal observables are

\begin{lstlisting}
def rhs(t,y):
    phi, X = y[0], y[1:]
    return np.r_[(a-1j*Omega0)*phi
                 -(u+1j*v)*abs(phi)**2*phi+h@X,
                 -(lam+1j*omega)*X+k*phi]

tail = t > 120
ratio = np.mean(X[:,tail]/phi[tail], axis=1)
theory = k/(lam+1j*(omega-Oc))
phase = np.unwrap(np.angle(X), axis=1)
freq = -np.polyfit(t[tail], phase[:,tail].T, 1)[0]
Q = abs(np.mean(X/np.maximum(abs(X),1e-15), axis=0))
Qfb = abs(h@X)/np.maximum(abs(h)@abs(X),1e-15)
Qth = abs(np.mean(theory/abs(theory)))
Qfbth = abs(h@theory)/(abs(h)@abs(theory))
\end{lstlisting}

The two coherence measures are, respectively, $\mathcal Q=|M^{-1}\sum_\alpha
e^{\mathrm{i}\vartheta_\alpha}|$ and $\mathcal Q_{\rm fb}=|\sum_\alpha h_\alpha
X_\alpha|/\sum_\alpha |h_\alpha||X_\alpha|$. The denominators in the code are
regularized only to avoid division by zero. For the rotating branch one replaces
$X_\alpha$ by its ratio $R_\alpha$ in both measures, since the common field
cancels. The internal frequency estimates and the complex ratios are compared
directly with the predicted common $\Omega_c$ and $R_\alpha(\Omega_c)$. The
internal modes are intrinsically damped; their sustained motion is driven by the
collective field. The measures quantify organization of these driven modes rather
than synchronization of initially autonomous limit cycles. Re-execution gives
$A_0=0.50865063$, $\Omega_c=2.06388011$, $\mathcal Q=0.747027$ and $\mathcal
Q_{\rm fb}=0.782257$ at late times. The maximum absolute errors of the complex
ratio and frequency relative to the self-consistent solution are
$3.95\times10^{-11}$ and $1.65\times10^{-10}$, respectively.

\section{Spatial phase rigidity and memory-renormalized phase dynamics}
\label{sup:spatial}

\subsection{Exact linear phase dispersion}

Figure~9 uses the resonant rotating-frame fields $\psi=e^{\mathrm{i}\Omega_0t}\phi$ and
$Y=e^{\mathrm{i}\Omega_0t}X$:
\begin{align}
\dot\psi&=(a-u|\psi|^2)\psi+D_R\partial_x^2\psi+gY,\\
\dot Y&=-\lambda Y+g\psi .
\end{align}
The homogeneous equilibrium is $\psi_0=A_0$, $Y_0=gA_0/\lambda$, with
$a=uA_0^2-g^2/\lambda$. We set $u=D_R=1$, $A_0=\lambda=0.5$, $\omega=\Omega_0=2$
and $g=0,0.4,0.8$. The spatially uniform amplitude is consequently held constant
when the feedback is varied. Linearizing the imaginary parts as $\delta\psi=\mathrm{i}
A_0\delta\theta$ and $\delta Y=\mathrm{i} A_0 y$, at a Fourier wave number $q$ one
obtains
\begin{equation}
\partial_t
\begin{pmatrix}\delta\theta_q\\y_q\end{pmatrix}
=-
\begin{pmatrix}
D_Rq^2+g^2/\lambda & -g\\
-g & \lambda
\end{pmatrix}
\begin{pmatrix}\delta\theta_q\\y_q\end{pmatrix}
+\begin{pmatrix}f_q\\0\end{pmatrix}.
\label{eq:s_spatial_linear}
\end{equation}
The forcing $f_q$ is an angular torque. The trace and determinant of the
relaxation block are $b=D_Rq^2+g^2/\lambda+\lambda$ and $\lambda D_Rq^2$. The
slower rate is evaluated without subtracting nearly equal numbers:
\begin{equation}
\gamma_-(q)=
\frac{2\lambda D_Rq^2}{b+\sqrt{b^2-4\lambda D_Rq^2}},
\qquad
\gamma_-(q)\simeq\frac{D_Rq^2}{Z_\theta},\qquad
Z_\theta=1+\frac{g^2}{\lambda^2}.
\end{equation}
The expansion applies to the branch connected to the neutral uniform phase
direction. At zero frequency and finite $q$, eliminating $y_q$ gives
$f_q=D_Rq^2\delta\theta_q$. The static dynamical stiffness is therefore
$\rho_\theta=D_R$, whereas the phase diffusivity is $D_\theta=D_R/Z_\theta$. The
latter is a spatial relaxation coefficient, distinct from the stochastic global
phase-diffusion coefficient of Sec.~\ref{sup:observables}.

\subsection{Fourier spatial discretization and time integration}

The periodic domain has length $L=40\pi$ and $N_x=64$ equally spaced points
$x_j=jL/N_x$. The spectral derivative acts on each discrete Fourier component by
multiplication with $-q_k^2$, using signed FFT frequencies. Phase perturbations
have amplitude $\epsilon=0.01$ at $q=2\pi n/L$. The free evolution starts from
$\psi=A_0e^{\mathrm{i}\epsilon\cos(qx)}$ and $Y=g\psi/\lambda$; the static test instead
begins from the uniform stationary state and applies $f(x)=\epsilon
D_Rq^2\cos(qx)$ through the term $\mathrm{i} f(x)\psi$.

\begin{lstlisting}
def exact_rate(q,g):
    b = D*q*q+g*g/lam+lam
    return 2*lam*D*q*q/(b+np.sqrt(b*b-4*lam*D*q*q))

wave = 2*np.pi*np.fft.fftfreq(N, d=L/N)
mode = np.cos(q*x)
a = u*A0**2-g*g/lam
force = eps*D*q*q*mode if static else 0.
psi = (np.full(N,A0,dtype=complex) if static
       else A0*np.exp(1j*eps*mode))
Y = g/lam*psi
def rhs(t,y):
    psi,Y = y[:N],y[N:]
    lap = np.fft.ifft(-wave**2*np.fft.fft(psi))
    return np.r_[(a-u*abs(psi)**2)*psi+D*lap+g*Y
                 +1j*force*psi, -lam*Y+g*psi]
\end{lstlisting}

Here \texttt{D} denotes $D_R$ and \texttt{N} denotes $N_x$. DOP853 integrates the
full nonlinear spatial fields with relative and absolute tolerances of
$2\times10^{-9}$ and $2\times10^{-11}$. There are 601 output times up to
$6/\gamma_-(q)$ for free decay and $14/\gamma_-(q)$ for static response. The
uniform $q=0$ mode is not used in this finite-time decay or torque protocol. The
phase amplitude is extracted by
\begin{equation}
\theta_q(t)=\frac{2}{N_x}\sum_{j=0}^{N_x-1}
\cos(qx_j)\arg\psi(x_j,t).
\end{equation}
The perturbations are small and remain in the local phase chart. The cosine
normalization is valid for the nonzero, non-Nyquist modes used here.

\begin{lstlisting}
theta = np.angle(sol.y[:N])
amplitude = 2/N*(mode@theta)
mask = (t > .55*t[-1]) & (t < .9*t[-1])
gamma = -np.polyfit(t[mask], np.log(abs(amplitude[mask])), 1)[0]
# In the static run:
rho = eps*D*q*q/amplitude[-1]/q**2
\end{lstlisting}

For each $g$, the relaxation rates are sampled at $n=2,3,4,5,6,8,10$, and the
static torques at $n=3,5,8$. The first three rate points are used to extrapolate
$\gamma_-(q)/q^2$ linearly in $q^2$ to zero wave number, removing the leading
finite-$q$ correction. The mean static stiffness divided by this diffusivity
estimates $Z_\theta$; the ratio $D_R/D_\theta$ gives the infrared phase-relaxation
enhancement at fixed $q$. The reproduced maximum relative rate error compared with
the exact linear dispersion is $2.10\times10^{-6}$, and the inferred static
stiffness is approximately $0.999992$ at all three couplings. The infrared
extrapolation yields $Z_\theta=0.999992,1.639890,3.560146$ for $g=0,0.4,0.8$,
respectively. Because this is a resonant, spatially local internal-memory model,
the finding that $\rho_\theta$ is unchanged does not imply that general
microscopic memory leaves spatial stiffness unchanged.

\section{Emergence of complex collective dynamics from microscopic spectra}
\label{sup:microscopic}

\subsection{Reference spectra and projected resolvent}

The microscopic reference model of Fig.~10 consists of $N=2048$ real degrees of
freedom or $M=1024$ complex coordinates $\xi_\alpha=x_{2\alpha-1}+\mathrm{i}
x_{2\alpha}$. Each real $2\times2$ relaxation block has eigenvalues
$\lambda_\alpha\pm\mathrm{i}\omega_\alpha$. In the selected complex branch the operator
is diagonal, $\mathsf L_0=\operatorname{diag}(\mu_\alpha)$ with
$\mu_\alpha=\lambda_\alpha+\mathrm{i}\omega_\alpha$. The normalized collective vector has
entries $e_\alpha=M^{-1/2}$. All models use identical uniformly spaced rates in
$[0.15,1.5]$, but the circulation frequencies differ:
\begin{lstlisting}
M = 1024
rng = np.random.default_rng(42)
lam = np.linspace(.15, 1.5, M)
e = np.ones(M)/np.sqrt(M)
models = {"A": np.zeros(M),
          "B": rng.uniform(0,4,M),
          "C": rng.uniform(1.8,2.2,M)}

def bare(z,mu):
    return np.mean(1/(z+mu))
\end{lstlisting}

The random draws are performed in the order shown. The relaxation-rate TDOS
histogram uses 24 density-normalized bins; the circulation histogram uses 42 bins
between $-0.1$ and $4.1$ with weight $1/M$ per mode (fraction per bin). For these
normal, uniformly projected spectra, the scalar projected response and memory
self-energy follow directly:
\begin{align}
\Pi_0(z)&=\bm e^T(zI+\mathsf L_0)^{-1}\bm e
=\frac{1}{M}\sum_\alpha\frac{1}{z+\mu_\alpha},\\
\Sigma(z)&=z+\overline\mu-\Pi_0(z)^{-1},\qquad
\overline\mu=M^{-1}\sum_\alpha\mu_\alpha .
\end{align}
These expressions require no dense diagonalization. In the presence of the
rank-one complex update $J\bm e\bm e^T$, the response is
$\chi_J=\Pi_0/(1-J\Pi_0)=(z+\overline\mu-J-\Sigma)^{-1}$. The response curves use
500 frequencies in $[-0.3,4.3]$ at $z=0.02-\mathrm{i}\Omega$ and $J=0.85J_c$.

\subsection{Independent Schur-complement verification}

The preceding two representations use the same scalar projected resolvent and are
algebraically identical. A separate test constructs a real orthonormal basis $U$
of the complex-coordinate complement of $\bm e$ and explicitly forms all
projection blocks. The actual code selects every sixteenth mode, giving 64 complex
or 128 real microscopic coordinates, and renormalizes the collective direction in
this reduced model.

\begin{lstlisting}
def explicit_projection(mu,z,J):
    m = len(mu)
    ec = np.ones(m)/np.sqrt(m)
    U = null_space(ec[None,:])
    r = ec@(mu*ec)
    Lpq = (ec*mu)@U
    Lqp = U.T@(mu*ec)
    Lqq = U.T@(mu[:,None]*U)
    sigma = Lpq@np.linalg.solve(z*np.eye(m-1)+Lqq,Lqp)
    dressed = 1/(z+r-J-sigma)
    direct = ec@np.linalg.solve(
        np.diag(z+mu)-J*np.outer(ec,ec),ec)
    return direct,dressed
\end{lstlisting}

Here $U^TU=I_Q$ and $UU^T=I-\bm e\bm e^T$; the self-energy is
$L_{PQ}(zI_Q+L_{QQ})^{-1}L_{QP}$. Ordinary transposes, rather than complex
conjugation of the residues, occur because the basis is real and the reference
complex operator is complex symmetric. In general nonreciprocal models $L_{PQ}$
and $L_{QP}$ need not be related by transpose. The relative response error is
sampled at $z=0.1-0.4\mathrm{i},0.1-2\mathrm{i},0.1-3\mathrm{i}$ for all three reduced models, at the
same $J=0.85J_c$ chosen from each full-size model. The reproduced full-size
algebraic comparison has maximum relative residual $1.18\times10^{-15}$ and the
independent reduced-size comparison has maximum residual $3.37\times10^{-15}$.
This is an independent numerical check of the elimination, not a finite-size
extrapolation of the full response.

\subsection{Instability search and nonlinear microscopic evolution}

With no artificial spectral broadening, the threshold satisfies
$\operatorname{Im}\Pi_0(-\mathrm{i}\Omega_H)=0$ and
$J_c=[\operatorname{Re}\Pi_0(-\mathrm{i}\Omega_H)]^{-1}>0$. Since $\lambda_\alpha>0$, the
imaginary part of the projected response has a definite sign outside the interval
of microscopic frequencies. The implemented search samples 3001 frequencies from
$\min\omega_\alpha-0.01$ to $\max\omega_\alpha+0.01$, brackets sign changes and
keeps the smallest positive candidate coupling.

\begin{lstlisting}
def threshold(mu):
    grid = np.linspace(mu.imag.min()-.01,mu.imag.max()+.01,3001)
    vals = np.array([bare(-1j*w,mu).imag for w in grid])
    roots = []
    for i in np.where(vals[:-1]*vals[1:]<=0)[0]:
        w = brentq(lambda w: bare(-1j*w,mu).imag,
                   grid[i],grid[i+1])
        b = bare(-1j*w,mu).real
        if b>0:
            roots.append((1/b,w))
    return min(roots)

def pole(J,mu,z0):
    z = complex(z0)
    for _ in range(80):
        f = 1-J*bare(z,mu)
        df = J*np.mean(1/(z+mu)**2)
        dz = f/df
        z -= dz
        if abs(dz)<1e-12:
            return z
    raise RuntimeError("Pole iteration failed")
\end{lstlisting}

The pole Newton iteration is initialized at $-\mathrm{i}\Omega_H$ separately at each of
60 couplings in $[J_c-0.12,J_c+0.18]$. The plotted branch is the one connected to
the identified marginal pole. This finite-grid root search is appropriate for the
chosen reference spectra; it is not a general guarantee of finding tangential or
unresolved roots in arbitrary nonreciprocal systems. The nonlinear integration
uses the full microscopic variables,
\begin{equation}
\dot\xi_\alpha=-\mu_\alpha\xi_\alpha+
e_\alpha\left[J\phi-(u+\mathrm{i} v)|\phi|^2\phi\right],
\qquad \phi=\bm e^T\bm\xi,
\end{equation}
where $u=A_c=1$, $v=0$ and $J=J_c+0.18$ for each model. The initial state is
$0.03\bm e$. The direct code uses DOP853 with $10^{-8}$ relative and $10^{-10}$
absolute tolerance and 3201 output points over $[0,160]$.

\begin{lstlisting}
def rhs(t,x):
    phi = e@x
    return -mu*x+e*(J*phi-(u+1j*v)*abs(phi)**2*phi)
t = np.linspace(0,160,3201)
sol = solve_ivp(rhs,(0,t[-1]),.03*e.astype(complex),
                t_eval=t,method="DOP853",
                rtol=1e-8,atol=1e-10)
if not sol.success:
    raise RuntimeError(sol.message)
phi = e@sol.y
tail = t>120
amp = np.mean(abs(phi[tail]))
freq = -np.polyfit(t[tail],np.unwrap(np.angle(phi))[tail],1)[0]
\end{lstlisting}

For a uniformly rotating solution, each microscopic coefficient is proportional to
$e_\alpha/[\lambda_\alpha+\mathrm{i}(\omega_\alpha-\Omega_c)]$. Projecting back onto $\bm
e$ gives $1=[J-(u+\mathrm{i} v)A_0^2]\Pi_0(-\mathrm{i}\Omega_c)$. With $v=0$, on the branch
connected to the selected threshold one has $J-uA_0^2=J_c$ and
$\Omega_c=\Omega_H$. Thus all three models predict
$A_0=\sqrt{0.18}=0.4242641\ldots$, but not the same frequency or threshold.

\begin{table}[h]
\caption{Critical values for the microscopic realizations in Fig.~10, as reported
in the main text.}
\begin{ruledtabular}
\begin{tabular}{lrr}
Model & $J_c$ & $\Omega_H$ \\
\hline
A & 0.585638 & 0 \\
B & 1.694916 & 1.955503 \\
C & 0.639721 & 2.003219 \\
\end{tabular}
\end{ruledtabular}
\end{table}

The equality of the amplitudes is a consequence of the particular nonlinear
saturation and the chosen absolute coupling increment, not of the identical TDOS.
The joint spectral density in the main text is sufficient here because the
collective weights are uniform; for a general microscopic resolvent one must
retain the appropriate left and right eigenvector overlaps.

\section{Collective oscillations and observable neural spectra}
\label{sup:observables}

This section provides the analytical and computational details underlying Fig.~11.
The first calculation compares two distinct oscillatory mechanisms with identical
two-point correlations. The second isolates the phase-memory contribution to the
asymptotic linewidth and computes the finite-time correction to the estimator used
in the figure. The third constructs synthetic observation channels from a stable
coupled linear system and derives their exact sampled power and coherence spectra.
The three tests use independent random streams constructed from a common NumPy
seed sequence, as specified below.

\subsection{Matched correlations of damped and autonomous oscillations}
\label{sup:matched}

The complex Ornstein--Uhlenbeck (OU) oscillator is defined by the It\^o stochastic
equation
\begin{equation}
\mathrm{d}\phi=-(\gamma+\mathrm{i}\Omega_0)\phi\,\mathrm{d} t
+\sqrt{\gamma A_0^2}(\mathrm{d} W_1+\mathrm{i}\mathrm{d} W_2),
\label{eq:s_ou}
\end{equation}
where $W_1,W_2$ are independent standard Wiener processes. Here $\gamma=0.06$,
$\Omega_0=2$, and $A_0=1$. It\^o's rule gives
\begin{equation}
\frac{\mathrm{d}}{\mathrm{d} t}\langle |\phi|^2\rangle
=-2\gamma\langle |\phi|^2\rangle+2\gamma A_0^2,
\end{equation}
so that the stationary complex variance is $A_0^2$, with equal real and imaginary
variances $A_0^2/2$. For $t\ge0$, the exact solution is
\begin{equation}
\phi(t)=e^{-(\gamma+\mathrm{i}\Omega_0)t}\phi(0)
+\sqrt{\gamma A_0^2}\int_0^t
e^{-(\gamma+\mathrm{i}\Omega_0)(t-s)}(\mathrm{d} W_1(s)+\mathrm{i}\mathrm{d} W_2(s)).
\end{equation}
The stochastic integral is independent of the stationary initial state. Since this
state is circular complex Gaussian,
\begin{equation}
\langle \phi(t)\phi^*(0)\rangle=A_0^2e^{-(\gamma+\mathrm{i}\Omega_0)t},
\qquad \langle \phi(t)\phi(0)\rangle=0 .
\end{equation}
Taking the real projection $x_{\rm OU}=\operatorname{Re}\phi$ and using
stationarity yields
\begin{equation}
C_{\rm OU}(t)=\langle x_{\rm OU}(t)x_{\rm OU}(0)\rangle
=\frac{A_0^2}{2}e^{-\gamma|t|}\cos(\Omega_0t).
\label{eq:s_matched_ou}
\end{equation}

The second oscillator is the fixed-amplitude phase reduction of a stable limit cycle:
\begin{equation}
\phi_{\rm lc}(t)=A_0e^{\mathrm{i}\theta(t)},\qquad
\mathrm{d}\theta=-\Omega_0\mathrm{d} t+\sqrt{2\gamma}\,\mathrm{d} W .
\end{equation}
The initial phase is uniform on $[0,2\pi)$ and independent of the phase
increments. For $t\ge0$, the centered phase increment has variance $2\gamma t$.
Its characteristic function is
\begin{equation}
\langle e^{\mathrm{i}[\theta(t)-\theta(0)+\Omega_0t]}\rangle
=\exp\left[-\tfrac12(2\gamma t)\right]=e^{-\gamma t}.
\end{equation}
The uniform initial phase makes the anomalous correlation vanish; hence the real
projection $x_{\rm lc}=A_0\cos\theta$ has
\begin{equation}
C_{\rm lc}(t)=\frac{A_0^2}{2}e^{-\gamma|t|}\cos(\Omega_0t)
=C_{\rm OU}(t).
\label{eq:s_matched_lc}
\end{equation}
The same symbol $\gamma$ therefore denotes a linear decay rate in one model and a
phase-diffusion coefficient in the other. In the absence of stochastic forcing,
the first real signal decays as $A_0e^{-\gamma t}\cos(\Omega_0t)$ for the real
initial condition $A_0$, while the second follows $A_0\cos(\Omega_0t)$. These
deterministic curves are evaluated directly in Fig.~11(a); no numerical
approximation to a noisy trajectory with the noise removed is required.

To specify all spectral normalization factors, define the two-sided
angular-frequency Fourier spectrum of a real stationary signal by
\begin{equation}
\mathcal S_x(\Omega)=\int_{-\infty}^{\infty}\mathrm{d} t\,
e^{-\mathrm{i}\Omega t}C_x(t),\qquad
C_x(0)=\frac{1}{2\pi}\int_{-\infty}^{\infty}
\mathcal S_x(\Omega)\,\mathrm{d}\Omega .
\end{equation}
Using $\int\mathrm{d} t\,e^{-\gamma|t|-\mathrm{i}\omega t}=2\gamma/(\gamma^2+\omega^2)$ and the
exponential representation of the cosine gives
\begin{equation}
\mathcal S_{\rm OU}(\Omega)=\mathcal S_{\rm lc}(\Omega)
=\frac{A_0^2\gamma}{2}
\left[
\frac{1}{(\Omega-\Omega_0)^2+\gamma^2}
+\frac{1}{(\Omega+\Omega_0)^2+\gamma^2}
\right].
\end{equation}
The plotted continuous reference is the one-sided density per unit angular frequency:
\begin{equation}
P_{\rm ref}^{+}(\Omega)=\frac{A_0^2\gamma}{2\pi}
\left[
\frac{1}{(\Omega-\Omega_0)^2+\gamma^2}
+\frac{1}{(\Omega+\Omega_0)^2+\gamma^2}
\right],\qquad \Omega>0 .
\label{eq:s_matched_psd}
\end{equation}
It integrates over positive frequencies to $A_0^2/2$. Equality of two-point
correlations is exact for the stated stochastic models; it does not imply equality
of higher-order statistics. The OU oscillator has a fluctuating amplitude, whereas
the phase-reduced limit cycle has a fixed amplitude.

\subsection{Exact discrete sampling of the matched oscillators}

For a finite sampling interval $\Delta t$, the exact OU step following
Eq.~(\ref{eq:s_ou}) is
\begin{equation}
\phi_{n+1}=a_d\phi_n+\sigma_d(\zeta_{1,n}+\mathrm{i}\zeta_{2,n}),
\qquad
a_d=e^{-(\gamma+\mathrm{i}\Omega_0)\Delta t},
\qquad
\sigma_d^2=\frac{A_0^2}{2}(1-e^{-2\gamma\Delta t}),
\end{equation}
with independent unit normal innovations. The phase-only oscillator uses
\begin{equation}
\theta_{n+1}=\theta_n-\Omega_0\Delta t
+\sqrt{2\gamma\Delta t}\,\zeta_n .
\end{equation}
Both recurrences are exact at the sample times. The code uses $\Delta t=0.05$ and
$N_s=2^{19}$ samples. The OU recursion is implemented using the compiled
first-order filter; \texttt{zi=[a*z0]} makes its first output the first
post-initial sample, and prepending \texttt{z0} restores the trajectory beginning
at $t=0$.

\begin{lstlisting}
a = np.exp(-(GAMMA+1j*OMEGA)*DT)
sig = A0*np.sqrt((-np.expm1(-2*GAMMA*DT))/2)
z0 = A0/np.sqrt(2)*(rng.normal()+1j*rng.normal())
eta = sig*(rng.normal(size=NS-1)+1j*rng.normal(size=NS-1))
z, _ = signal.lfilter([1.], [1.,-a], eta, zi=[a*z0])
z = np.r_[z0,z]

t = DT*np.arange(NS)
theta = rng.uniform(0,2*np.pi)-OMEGA*t
theta += np.r_[0,np.cumsum(rng.normal(
    scale=np.sqrt(2*GAMMA*DT),size=NS-1))]
cycle = A0*np.cos(theta)
\end{lstlisting}

Welch averaging is performed on the real signals with segments of 8192 samples,
50\% overlap, the SciPy default Hann window, and constant detrending. The sampling
frequency is $1/\Delta t$ in cycles per unit model time. The returned frequency
$f$ and density $P_f$ are converted to angular frequency and density by
$\Omega=2\pi f$, $P^+=P_f/(2\pi)$.

\begin{lstlisting}
def psd(x):
    f,p = signal.welch(x,fs=1/DT,nperseg=NPER,
                       noverlap=NPER//2,detrend="constant")
    return 2*np.pi*f,p/(2*np.pi)
w,p_ou = psd(z.real)
_,p_cycle = psd(cycle)
p_exact = A0**2*GAMMA/(2*np.pi)*(
    1/((w-OMEGA)**2+GAMMA**2)
    +1/((w+OMEGA)**2+GAMMA**2))
\end{lstlisting}

The reference curve in Fig.~11(b) is Eq.~(\ref{eq:s_matched_psd}), not a
Welch-window-convolved curve; the sampled processes themselves also have identical
correlations at the discrete lags. The continuous reference is a good
approximation around the resolved resonance, far from the Nyquist frequency. For
the complete sampled-frequency range the exact discrete spectral construction
described below retains aliasing.

\subsection{Exact phase-memory propagator and long-time linewidth}
\label{sup:linewidth}

Figure~11(c) uses the spatially uniform noisy phase model
\begin{align}
\dot{\delta\theta}&=-\frac{g^2}{\lambda}\delta\theta+gy+\xi_\theta,\nonumber\\
\dot y&=-\lambda y+g\delta\theta,\qquad
\langle \xi_\theta(t)\xi_\theta(t')\rangle=q_\theta\delta(t-t'),\qquad
q_\theta=\frac{2\mathcal D_\theta}{V}.
\label{eq:s_phase_memory}
\end{align}
Only the collective angular coordinate is driven directly. The matrix has a
neutral static direction $y=g\delta\theta/\lambda$. Eliminating $y$ from the
linear response (zero initial conditions for the response kernel) gives
\begin{align}
G_\theta^{-1}(z)
&=z+\frac{g^2}{\lambda}-\frac{g^2}{z+\lambda}
=\frac{z(z+\lambda Z_\theta)}{z+\lambda},\\
Z_\theta&=1+\frac{g^2}{\lambda^2}.
\end{align}
Defining $c=g/\lambda$ and $\kappa_\theta=\lambda Z_\theta$, the exact
partial-fraction decomposition reads
\begin{equation}
G_\theta(z)=\frac{Z_\theta^{-1}}{z}
+\frac{1-Z_\theta^{-1}}{z+\kappa_\theta}.
\label{eq:s_phase_partial}
\end{equation}
Thus $G_\theta^{-1}(0)=0$, but the residue of the neutral pole is reduced from
unity to $1/Z_\theta$. Its causal impulse response is
$Z_\theta^{-1}+(1-Z_\theta^{-1})e^{-\kappa_\theta t}$ for $t>0$.

The calculation of stochastic phase increments is most transparent in coordinates
that separate the neutral and stable directions:
\begin{equation}
n_\theta=\frac{\delta\theta+cy}{Z_\theta},\qquad
d_\theta=y-c\delta\theta,\qquad
\delta\theta=n_\theta-\frac{c}{Z_\theta}d_\theta .
\label{eq:s_phase_coords}
\end{equation}
Inserting Eq.~(\ref{eq:s_phase_memory}) gives the exact decoupling of their
deterministic drift,
\begin{equation}
\mathrm{d} n_\theta=\frac{\sqrt{q_\theta}}{Z_\theta}\mathrm{d} W,\qquad
\mathrm{d} d_\theta=-\kappa_\theta d_\theta\mathrm{d} t-c\sqrt{q_\theta}\mathrm{d} W .
\label{eq:s_neutral_ou}
\end{equation}
Although these drift equations are diagonal, the two coordinates are driven by the
\emph{same} Wiener process. Omitting their noise cross-correlation would change
the predicted finite-time variance.

For $T\gg\kappa_\theta^{-1}$ the stable-coordinate increment has a bounded
variance while the neutral increment grows diffusively. Defining $D_{\theta,\rm
eff}$ by $\operatorname{Var}[\delta\theta(t+T)-\delta\theta(t)]\sim2D_{\theta,\rm
eff}T$, one obtains
\begin{equation}
D_{\theta,\rm eff}=\frac{\mathcal D_\theta}{VZ_\theta^2},\qquad
\Delta\Omega_{\mathrm{FWHM}}^{\rm asym}
=2D_{\theta,\rm eff}=\frac{2\mathcal D_\theta}{VZ_\theta^2}.
\label{eq:s_linewidth}
\end{equation}
Indeed, for a fixed-amplitude rotating field
$\phi=A_0e^{-\mathrm{i}\Omega_ct+\mathrm{i}\delta\theta(t)}$, Gaussian phase increments give
\begin{equation}
\langle \phi(t+T)\phi^*(t)\rangle
=A_0^2e^{-\mathrm{i}\Omega_c T}
\exp\left[-\tfrac12\operatorname{Var}(\delta\theta(t+T)-\delta\theta(t))\right].
\end{equation}
At long times the phase-diffusion contribution decays at $D_{\theta,\rm eff}$,
giving a narrow Lorentzian component of width $2D_{\theta,\rm eff}$. The widths in
Fig.~11(c) are inferred from phase diffusion, not obtained by fitting the entire
finite-frequency spectrum. In particular, the additional short-time relaxing
component can modify the actual full spectral line shape; the asymptotic width
equals the FWHM of the isolated Lorentzian in the regime where that component
dominates the peak. The suppression also depends on the prescribed angular noise,
not on the temporal coefficient alone if the noise changes with memory coupling.

\subsection{Finite-time phase increments and correlated Gaussian sampling}
\label{sup:finite_time}

An exact finite-lag benchmark can be obtained for the particular stationary
initialization of the stable coordinate used in the code. Let
$E_T=e^{-\kappa_\theta T}$, and let $d_0$ be drawn from the stationary OU
distribution with variance
\begin{equation}
s_d^2=\frac{c^2 q_\theta}{2\kappa_\theta}.
\end{equation}
The noise over the next time interval is independent of this initialization.
Integrating Eq.~(\ref{eq:s_neutral_ou}) gives
\begin{align}
\Delta n_\theta&=\frac{\sqrt{q_\theta}}{Z_\theta}
\int_0^T\mathrm{d} W_s,\\
d_1&=E_Td_0+\eta_d,\qquad
\eta_d=-c\sqrt{q_\theta}\int_0^T e^{-\kappa_\theta(T-s)}\mathrm{d} W_s .
\end{align}
The two increments form a centered joint Gaussian pair. It\^o isometry and the
common driving noise give
\begin{align}
s_n^2&=\operatorname{Var}(\Delta n_\theta)=q_\theta T/Z_\theta^2,\\
s_\eta^2&=\operatorname{Var}(\eta_d)=s_d^2(1-E_T^2),\\
C_{n\eta}&=\operatorname{Cov}(\Delta n_\theta,\eta_d)
=-\frac{c q_\theta(1-E_T)}{Z_\theta\kappa_\theta}.
\label{eq:s_increment_cov}
\end{align}
The joint samples may be generated from two independent standard normals $w_1,w_2$
through
\begin{align}
\Delta n_\theta&=s_n w_1,\\
\eta_d&=\frac{C_{n\eta}}{s_n}w_1+
\sqrt{s_\eta^2-\frac{C_{n\eta}^2}{s_n^2}}\,w_2.
\end{align}
A separate normal sample generates $d_0$. The actual angular increment is
reconstructed as $\Delta\theta=\Delta n_\theta-c(d_1-d_0)/Z_\theta$.

To derive the finite-lag correction, stationarity of $d_\theta$ gives
$\operatorname{Var}(d_1-d_0)=2s_d^2(1-E_T)$, while $\operatorname{Cov}(\Delta
n_\theta,d_1-d_0)=C_{n\eta}$. Consequently,
\begin{align}
\operatorname{Var}(\Delta\theta)
&=s_n^2+\frac{c^2}{Z_\theta^2}2s_d^2(1-E_T)
-\frac{2c}{Z_\theta}C_{n\eta}\nonumber\\
&=\frac{q_\theta}{Z_\theta^2}
\left[T+\frac{(c^4+2c^2)(1-E_T)}{\kappa_\theta}\right].
\end{align}
Since $c^4+2c^2=Z_\theta^2-1$, the exact result is
\begin{equation}
\operatorname{Var}(\Delta\theta)=
\frac{2\mathcal D_\theta}{VZ_\theta^2}
\left[T+
\frac{Z_\theta^2-1}{\lambda Z_\theta}
\left(1-e^{-\lambda Z_\theta T}\right)\right].
\label{eq:s_finite_variance}
\end{equation}
The initial short-time derivative of this variance is $q_\theta$, as required by
the directly driven angular coordinate, whereas the long-time derivative is
$q_\theta/Z_\theta^2$. In the implemented Monte Carlo procedure the inferred width
is the sample variance divided by $T$. Its expectation is therefore
\begin{equation}
\langle \widehat{\Delta\Omega}_{\mathrm{FWHM}}(T)\rangle=
\Delta\Omega_{\mathrm{FWHM}}^{\rm asym}
\left[1+\frac{Z_\theta^2-1}{\lambda Z_\theta T}
(1-e^{-\lambda Z_\theta T})\right].
\label{eq:s_finite_width}
\end{equation}
The second term is a positive finite-time correction for $g\ne0$; it vanishes at
$g=0$ and as $T\to\infty$. It is independent of $V$ as a relative correction. This
expression is an additional analytical benchmark for the original width-estimation
algorithm; the solid curves in Fig.~11(c) remain the asymptotic prediction of
Eq.~(\ref{eq:s_linewidth}).

The code samples $6\times10^4$ independent joint realizations over $T=300$, with
$\lambda=0.5$, $\mathcal D_\theta=0.06$, $g=0,0.1,\ldots,0.8$ and $V=1,4$. The
essential implementation is

\begin{lstlisting}
q = 2*noise/volume
c = g/lam
Z = 1+c*c
rate = lam*Z
e = np.exp(-rate*lag)
var_d = c*c*q/(2*rate)
d0 = rng.normal(scale=np.sqrt(var_d),size=ntrial)
var_n = q*lag/Z**2
var_eta_d = var_d*(1-e*e)
cov = -c*q*(1-e)/(Z*rate)
n1,n2 = rng.normal(size=ntrial),rng.normal(size=ntrial)
dn = np.sqrt(var_n)*n1
eta_d = (cov/np.sqrt(var_n))*n1
eta_d += np.sqrt(max(0,var_eta_d-cov**2/var_n))*n2
d1 = e*d0+eta_d
dtheta = dn-c*(d1-d0)/Z
width_mc = np.var(dtheta,ddof=1)/lag
width_th = 2*noise/(volume*Z**2)
sem = width_mc*np.sqrt(2/(ntrial-1))
\end{lstlisting}

The clipping of the conditional variance protects against roundoff and is not an
additional noise model. The unbiased sample variance of independent Gaussian
increments has relative standard error $\sqrt{2/(N_{\rm trial}-1)}$ (approximately
$0.577\%$); the plotted error bars are twice the estimated standard error. They do
not include the deterministic finite-time correction. At $g=0.8$, $V=1$,
$Z_\theta=3.56$, $\kappa_\theta=1.78$ and the relative finite-lag correction in
Eq.~(\ref{eq:s_finite_width}) is approximately $2.19\%$. Thus the expected
finite-lag width is $0.00968$ rather than the asymptotic $0.00947$, close to the
original estimate $0.00970$. This accounts for most of the discrepancy without
attributing it solely to Monte Carlo fluctuations. Across all 18 parameter sets,
comparison to the exact finite-lag expectation reduces the maximum relative
deviation from 2.414\% to about 1.01\%; the largest absolute residual is about
1.77 estimated statistical standard errors. These additional values are obtained
by applying Eq.~(\ref{eq:s_finite_width}) to the reproduced Monte Carlo output.

\begin{table}[h]
\caption{Comparison of the asymptotic linewidth, the exact finite-lag expectation
derived here, and the reported Monte Carlo estimate for $V=1$.}
\label{tab:s_linewidth}
\begin{ruledtabular}
\begin{tabular}{rrrr}
$g$ & Asymptotic & Finite lag ($T=300$) & Monte Carlo \\
\hline
0   & 0.12000 & 0.12000 & 0.11967 \\
0.8 & 0.00947 & 0.00968 & 0.00970 \\
\end{tabular}
\end{ruledtabular}
\end{table}

\subsection{Coupled collective dynamics and exact stationary sampling}
\label{sup:sampled}

The synthetic observations in Fig.~11(d)--(f) use a different, stable linear
reference model,
\begin{equation}
\partial_t
\begin{pmatrix}\phi\\X\end{pmatrix}=
\begin{pmatrix}
-r-\mathrm{i}\Omega_0 & g\\g & -\lambda-\mathrm{i}\omega
\end{pmatrix}
\begin{pmatrix}\phi\\X\end{pmatrix}+
\begin{pmatrix}\eta_\phi\\\eta_X\end{pmatrix},
\end{equation}
with $r=0.25$, $\lambda=0.45$, $g=0.22$, $\Omega_0=2$ and $\omega=2.25$. In the
real coordinates $\bm
x_c=(\operatorname{Re}\phi,\operatorname{Im}\phi,\operatorname{Re}X,\operatorname{Im}X)^T$,
denote the drift matrix by
\begin{equation}
\mathsf B_c=
\begin{pmatrix}
-r&\Omega_0&g&0\\
-\Omega_0&-r&0&g\\
g&0&-\lambda&\omega\\
0&g&-\omega&-\lambda
\end{pmatrix}.
\label{eq:s_real_drift}
\end{equation}
It is the negative of the relaxation operator $L_c$ when that operator is defined
through $\dot{\bm x}_c=-L_c\bm x_c+\bm\eta_c$. The variable named \texttt{L} in
the original Python script denotes the \emph{drift} $\mathsf B_c$, not the
positive-sign relaxation operator. The real driving-noise covariance per unit time
is
\begin{equation}
\langle \bm\eta_c(t)\bm\eta_c^T(t')\rangle
=Q_c\delta(t-t'),\qquad
Q_c=\operatorname{diag}(0.14,0.14,0.035,0.035).
\end{equation}
The symmetric part of the negative drift is positive definite since $r,\lambda>0$
and $r\lambda-g^2=0.0641>0$. Thus all drift eigenvalues have negative real parts
and a unique stationary Gaussian state exists.

The stationary covariance $P=\langle \bm x_c\bm x_c^T\rangle$ solves the continuous Lyapunov
equation
\begin{equation}
\mathsf B_cP+P\mathsf B_c^T+Q_c=0.
\label{eq:s_lyapunov}
\end{equation}
Solving the linear stochastic equation over one time step gives
\begin{equation}
\bm x_{n+1}=A_d\bm x_n+\bm\zeta_n,\qquad
A_d=e^{\mathsf B_c\Delta t},
\end{equation}
where the centered Gaussian innovations are independent between intervals and have
covariance
\begin{align}
Q_d&=\int_0^{\Delta t}\mathrm{d} s\,e^{\mathsf B_c s}Q_c
e^{\mathsf B_c^T s}\nonumber\\
&=P-A_dPA_d^T .
\label{eq:s_exact_discretization}
\end{align}
The last identity follows by differentiating $e^{\mathsf B_cs}Pe^{\mathsf B_c^Ts}$
and using Eq.~(\ref{eq:s_lyapunov}). This avoids time-stepping error in the linear
stochastic dynamics. In particular, $\bm x_0$ is sampled directly from $\mathcal
N(0,P)$, so no burn-in is needed for the covariance.

\begin{lstlisting}
# L is the real drift B_c, N is Q_c.
P = linalg.solve_continuous_lyapunov(L,-N)
Ad = linalg.expm(L*DT)
Qd = P-Ad@P@Ad.T
Qd = (Qd+Qd.T)/2
x = np.empty((NS,4))
x[0] = rng.multivariate_normal(np.zeros(4),P)
innovations = rng.standard_normal((NS-1,4))@linalg.cholesky(
    Qd,lower=True).T
for n in range(1,NS):
    x[n] = Ad@x[n-1]+innovations[n-1]
obs = x@H.T
\end{lstlisting}

The observation matrix and additive backgrounds are
\begin{equation}
\bm O=H\bm x_c+\bm b+\bm\epsilon,\qquad
H=\begin{pmatrix}
1&0&0.15&0\\
0.65&0.35&0.45&-0.15
\end{pmatrix}.
\label{eq:s_observation}
\end{equation}
The two independent background processes and discrete measurement noise are
generated independently of the coupled process. The latter has standard deviation
$\sigma_\epsilon=0.12$ per sample and is independent across time and channels. Its
variance is a discrete-time variance, not a continuous-time white-noise intensity.

\subsection{Multiscale relaxation background and inverse-frequency scaling}
\label{sup:background}

Each noise background is a sum of 48 independent real OU modes obeying
\begin{equation}
\mathrm{d} b_{a,j}=-\lambda_j b_{a,j}\mathrm{d} t+\sqrt{2D_j}\,\mathrm{d} W_{a,j},
\qquad a=1,2 .
\end{equation}
With logarithmically spaced bin edges $\ell_j$ between $0.015$ and $8$, the code
assigns $\lambda_j=\sqrt{\ell_{j-1}\ell_j}$ and $D_j=0.022(\ell_j-\ell_{j-1})$.
The stationary variance of a single mode is $D_j/\lambda_j$. Its exact real OU
recursion is $b_{n+1}=a_j b_n+\zeta_n$, with $a_j=e^{-\lambda_j\Delta t}$ and
innovation variance
\begin{equation}
q_j^{(d)}=\frac{D_j}{\lambda_j}(1-a_j^2).
\end{equation}
Consequently the total background is generated with no Euler approximation:

\begin{lstlisting}
def stationary_ou(rate,variance,n,rng):
    a = np.exp(-rate*DT)
    x0 = rng.normal(scale=np.sqrt(variance))
    eta = rng.normal(scale=np.sqrt(
        variance*(-np.expm1(-2*rate*DT))),size=n-1)
    x,_ = signal.lfilter([1.],[1.,-a],eta,zi=[a*x0])
    return np.r_[x0,x]

edges = np.geomspace(0.015,8.0,49)
rates = np.sqrt(edges[1:]*edges[:-1])
D = 0.022*np.diff(edges)
for rate,intensity in zip(rates,D):
    for ch in range(2):
        obs[:,ch] += stationary_ou(rate,intensity/rate,NS,rng)
obs += rng.normal(scale=0.12,size=obs.shape)
\end{lstlisting}

\begin{figure*}[t]
\centering
\includegraphics[width=0.45\linewidth, trim=0.3cm 0.2cm 0cm 0cm]{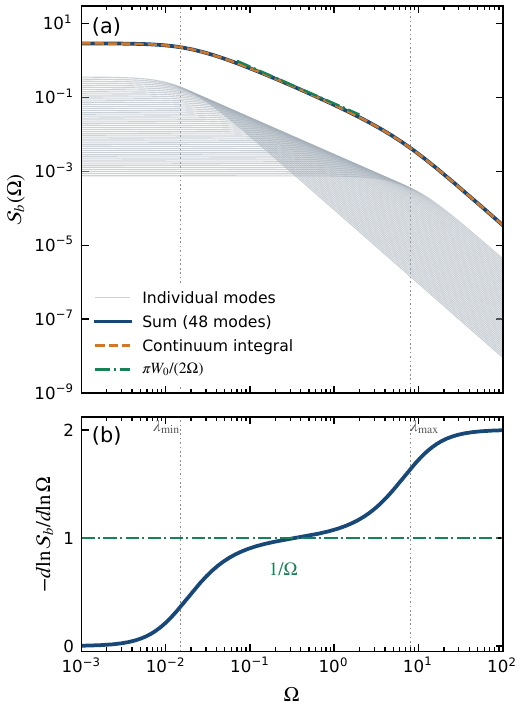}
\caption{Broadband spectral organization generated by multiscale
relaxation modes.
(a) Individual spectral contributions of 48 relaxation modes
(gray curves), their sum (solid blue curve), and the corresponding
continuum approximation (dashed orange curve).
The green dash-dotted line represents the intermediate-frequency
inverse-frequency scaling.
(b) Local spectral exponent
$\alpha_b(\Omega)=-d\ln\mathcal{S}_b/d\ln\Omega$,
illustrating the crossover from a frequency-independent spectrum
to approximately inverse-frequency scaling and eventually to
inverse-square-frequency decay.
The vertical dotted lines indicate the lower and upper cutoffs
of the relaxation-rate distribution.}
\label{fig:s_multiscale_relaxation}
\end{figure*}

The weighting by the bin widths is essential. In the two-sided Fourier convention
of Sec.~\ref{sup:matched}, the continuous background spectrum is
\begin{equation}
\mathcal S_b(\Omega)=\sum_{j=1}^{48}
\frac{2D_j}{\lambda_j^2+\Omega^2}.
\label{eq:s_bg_sum}
\end{equation}
In the continuum approximation to the noise-weighted measure
$W(\lambda)=\sum_j2D_j\delta(\lambda-\lambda_j)$, the bin-width prescription
corresponds to $W_0=0.044$ over the finite interval. Integrating explicitly,
\begin{align}
\mathcal S_b(\Omega)
&\simeq W_0\int_{\lambda_{\min}}^{\lambda_{\max}}
\frac{\mathrm{d}\lambda}{\lambda^2+\Omega^2}\nonumber\\
&=\frac{W_0}{|\Omega|}
\left[\tan^{-1}\frac{\lambda_{\max}}{|\Omega|}
-\tan^{-1}\frac{\lambda_{\min}}{|\Omega|}\right].
\label{eq:s_bg_int}
\end{align}
We therefore obtain the intermediate asymptotics
\begin{equation}
\mathcal S_b(\Omega)\simeq\frac{\pi W_0}{2|\Omega|},
\qquad \lambda_{\min}\ll|\Omega|\ll\lambda_{\max}.
\end{equation}
At frequencies far below the lower cutoff, the spectrum tends instead to
$W_0(1/\lambda_{\min}-1/\lambda_{\max})$; far above the upper cutoff it
decays as $W_0(\lambda_{\max}-\lambda_{\min})/\Omega^2$.
Figure~\ref{fig:s_multiscale_relaxation}(a) shows how the individual
relaxation spectra combine into a broadband background and how closely
the finite-mode sum agrees with the continuum approximation.
The local spectral exponent
$\alpha_b(\Omega)=-d\ln\mathcal{S}_b/d\ln\Omega$, shown in
Fig.~\ref{fig:s_multiscale_relaxation}(b), approaches 0 and 2 in the
low- and high-frequency limits, respectively, and is close to 1
over an intermediate frequency range. Thus the inverse-frequency
behavior is confined to a finite scaling regime.

The dotted background in Fig.~11(e) of the main text is the
continuous-frequency \emph{finite-mode sum} in Eq.~(\ref{eq:s_bg_sum})
divided by $\pi$ to obtain a positive-frequency density, not the
integral approximation itself. Equation~(\ref{eq:s_bg_int}) explains
its approximate inverse-frequency sector. This is a prescribed flat
\emph{noise-weighted} rate measure, not a flat unweighted count of
modes in logarithmically spaced bins, and it is distinct from the
coupling-weighted measure entering a collective memory kernel.

\subsection{Continuous and sampled observation spectral matrices}
\label{sup:spectral_matrix}

With the Fourier transform convention of Sec.~\ref{sup:matched}, the real-state
continuous response is
\begin{equation}
G_c(\Omega)=(\mathrm{i}\Omega I-\mathsf B_c)^{-1}.
\end{equation}
This is the response evaluated in the Fourier convention used for the
observation-spectrum code; with the opposite convention, replace $\Omega$ by
$-\Omega$ (for real states the matrices are conjugate). The continuous spectral
matrix of the coupled process follows directly from the driving covariance:
\begin{equation}
\mathcal S_c(\Omega)=G_c(\Omega)Q_cG_c^\dagger(\Omega).
\end{equation}
The contribution of this process to the observed matrix is $H\mathcal S_cH^T$. The
independent backgrounds add a diagonal term. This identity does not require a
fluctuation--dissipation relation.

For an exact comparison to the sampled numerical trajectories, use dimensionless
discrete frequency $\nu=\Omega\Delta t$. The Fourier transform of the recurrence
$\bm x_n=A_d\bm x_{n-1}+\bm\zeta_{n-1}$ is
\begin{equation}
(I-A_de^{-\mathrm{i}\nu})\bm x(\nu)=e^{-\mathrm{i}\nu}\bm\zeta(\nu).
\end{equation}
The factor $e^{-\mathrm{i}\nu}$ on the noise cancels in the spectral matrix. Thus the
exact discrete transfer function and the discrete spectrum are
\begin{equation}
G_d(\nu)=(I-e^{-\mathrm{i}\nu}A_d)^{-1},\qquad
\mathcal S_c^{(d)}(\nu)=G_d(\nu)Q_dG_d^\dagger(\nu).
\end{equation}
The spectrum is periodic in $\nu$ with period $2\pi$ and its integral divided by
$2\pi$ yields the stationary covariance. The discretely sampled independent OU
backgrounds have
\begin{equation}
\mathcal S_b^{(d)}(\nu)
=\sum_{j=1}^{48}\frac{q_j^{(d)}}{|1-a_je^{-\mathrm{i}\nu}|^2}.
\end{equation}
Independent measurement noise adds $\sigma_\epsilon^2 I_2$ to the discrete matrix.
The complete two-channel spectrum is therefore
\begin{equation}
\mathcal S_O^{(d)}(\nu)=
HG_dQ_dG_d^\dagger H^T+[\mathcal S_b^{(d)}(\nu)+\sigma_\epsilon^2]I_2.
\end{equation}
Because $\mathrm{d}\nu=\Delta t\,\mathrm{d}\Omega$, the one-sided spectrum per unit angular
frequency used in Fig.~11(e)--(f), for interior positive frequencies, is
\begin{equation}
P_O^+(\Omega)=\frac{\Delta t}{\pi}
\mathcal S_O^{(d)}(\Omega\Delta t),\qquad
0<\Omega<\frac{\pi}{\Delta t}.
\label{eq:s_sampled_psd}
\end{equation}
At DC and the Nyquist bin the factor is $\Delta t/(2\pi)$ rather than $\Delta
t/\pi$, consistent with one-sided Welch normalization for an even segment length.
In this way the exact sampled theoretical spectrum includes aliasing via the
discrete transition and innovation covariance. It is not an unaliased continuous
spectrum evaluated on a grid, nor is it further convolved with the finite Welch
window.

\begin{lstlisting}
eye = np.eye(4)
zz = np.exp(-1j*w*DT)
Gd = np.linalg.inv(eye[None,:,:]-zz[:,None,None]*Ad)
G = H@Gd
S = G@Qd@G.conj().transpose(0,2,1)
ar = np.exp(-rates*DT)
q_ou = D/rates*(-np.expm1(-2*rates*DT))
bg = np.sum(q_ou[:,None]/np.abs(
    1-ar[:,None]*zz[None,:])**2,axis=0)
S += (bg+sigma_e**2)[:,None,None]*np.eye(2)
S *= DT/np.pi
S[[0,-1]] *= 0.5
p1th,p2th = S[:,0,0].real,S[:,1,1].real
coth = np.abs(S[:,0,1])**2/(p1th*p2th)
\end{lstlisting}

The off-diagonal elements of the matrix describe the cross spectra due to the
common coupled source; independent backgrounds and sensor noise contribute only to
its diagonal. The exact sampled auto-spectra appear as dashed curves in
Fig.~11(e). The time traces in Fig.~11(d) use sample indices 8000--8799 (a
duration of approximately 40 model-time units), with vertical offsets for
visualization.

\subsection{Cross-spectral coherence and band-limited phase locking}
\label{sup:coherence}

The magnitude-squared coherence is calculated as
\begin{equation}
\mathcal C_{12}(\Omega)=
\frac{|P_{O,12}^+(\Omega)|^2}
{P_{O,11}^+(\Omega)P_{O,22}^+(\Omega)}.
\end{equation}
The common density normalization cancels in this ratio. The software's
cross-spectral convention may use the complex conjugate of the matrix off-diagonal
convention above; the magnitude-squared coherence is unaffected. For
interpretation, consider a scalar common source $s$ with sensor signals $O_a=b_a
s+n_a$, where the $n_a$ are independent of the common source and of one another.
Then
\begin{equation}
\mathcal C_{12}=\frac{|b_1b_2|^2 P_s^2}
{(|b_1|^2P_s+P_{n_1})(|b_2|^2P_s+P_{n_2})}.
\end{equation}
A dominant common oscillatory source thus produces large coherence even without
direct dynamical coupling between observation channels. The actual calculation
uses the full four-dimensional coupled source and the matrix spectrum of
Eq.~(\ref{eq:s_sampled_psd}), rather than this scalar illustration.

The Welch auto-spectra and cross-spectrum are estimated from $N_s=2^{19}$ samples
at $\Delta t=0.05$, using length 8192 segments and 4096-sample overlap. The
angular-frequency spacing is $2\pi/(8192\Delta t)\simeq0.01534$, and the bin
closest to $\Omega_0=2$ is near $1.9942$. The phase-locking value (PLV) is a
separate time-domain statistic. After a zero-phase forward--backward bandpass
filter, the analytic signal of each filtered real trace is constructed with the
Hilbert transform,
\begin{equation}
s_a(t)=O_a^{\rm band}(t)+\mathrm{i}\mathcal H[O_a^{\rm band}](t)
=|s_a(t)|e^{\mathrm{i}\theta_a(t)}.
\end{equation}
For the retained sample indices $\mathcal I$, the statistic is
\begin{equation}
\mathrm{PLV}_{12}
=\left|\frac{1}{|\mathcal I|}\sum_{n\in\mathcal I}
e^{\mathrm{i}[\theta_1(t_n)-\theta_2(t_n)]}\right|.
\end{equation}
The fourth-order Butterworth prototype is transformed to the bandpass
$1.6\le\Omega\le2.4$ and implemented as second-order sections with SciPy's
forward--backward filter and its default boundary handling. The first and last
2000 samples are discarded after phase extraction. The sample-rate argument is
$2\pi/\Delta t$ so that the specified filter edge frequencies are angular
frequencies rather than cycles per time.

\begin{lstlisting}
w,p1 = psd(obs[:,0])
_,p2 = psd(obs[:,1])
f,s12 = signal.csd(obs[:,0],obs[:,1],fs=1/DT,
                   nperseg=NPER,noverlap=NPER//2)
coh = np.abs(s12/(2*np.pi))**2/np.maximum(p1*p2,1e-30)

sos = signal.butter(4,[1.6,2.4],btype="bandpass",
                    fs=2*np.pi/DT,output="sos")
narrow = signal.sosfiltfilt(sos,obs,axis=0)
phase = np.angle(signal.hilbert(narrow,axis=0))
dphase = phase[2000:-2000,0]-phase[2000:-2000,1]
plv = np.abs(np.mean(np.exp(1j*dphase)))
\end{lstlisting}

The magnitude-squared coherence and PLV are not identical observables; the latter
averages unit phase-difference vectors in a filtered band, without the
spectral-amplitude weighting implicit in the former. Neither measures the internal
phase order parameter of Fig.~8 directly.

\subsection{Random streams, numerical validation, and interpretation}

The original calculation uses NumPy's default random generator initialized by a
seed sequence with seed 24681; three independently spawned streams are passed to
the matched-oscillator test, phase-memory Monte Carlo test, and
observation-channel calculation, respectively. Preserving this separation and the
order of random draws is important when reproducing the displayed realization.

\begin{lstlisting}
SEED = 24681
DT,NS,NPER = 0.05,2**19,8192
seeds = np.random.SeedSequence(SEED).spawn(3)
comp = spectral_comparison(np.random.default_rng(seeds[0]))
rows = memory_linewidth(np.random.default_rng(seeds[1]))
data = observation_model(np.random.default_rng(seeds[2]))
\end{lstlisting}

The numerical results were independently reproduced (NumPy 2.3.5, SciPy 1.17.0).
The real OU and phase-only oscillator variances are 0.49689 and 0.50060, compared
with 0.50000. The maximum real drift eigenvalue of the stable observation system
is $-0.13515$. At the sampled frequency $\Omega=1.9942$, numerical coherence
0.9719 agrees with the exact sampled prediction 0.9695, while the band-limited PLV
is 0.9360. The maximum relative linewidth deviation from the \emph{asymptotic}
prediction is 2.414\%; Eq.~(\ref{eq:s_finite_width}) explains the systematic
finite-lag contribution to this comparison. The supplementary derivation does not
replace the original numerical curves.

These examples distinguish the existence of a resonance, its temporal phase
persistence, and common-source coherence. The phase-memory calculation refers to
the infrared temporal response of a neutral ordered phase at prescribed noise
strength. The observation-channel calculation instead uses a stable linear system
and independently prescribed multiscale backgrounds. The simultaneous presence of
narrow peaks, an approximate inverse-frequency background, and large sensor
coherence in synthetic observations consequently does not by itself establish
autonomous oscillatory order or microscopic collective criticality. The analytical
benchmarks provide controlled criteria for interpreting such quantities rather
than a direct identification of the modeled variables with biological recordings.

\end{document}